\documentclass[11pt,a4paper]{article}
\usepackage[margin=25mm,top=24mm,bottom=25mm,headheight=16pt]{geometry}
\usepackage[T1]{fontenc}
\usepackage{lmodern,amsmath,booktabs,graphicx,xcolor,fancyhdr}
\usepackage{tikz}
\definecolor{marine}{HTML}{17384E}
\definecolor{sea}{HTML}{006F64}
\newcommand{\microN}{\ensuremath{\mathrm{\mu N}}}
\newcommand{\mmc}{\ensuremath{\mathrm{mm}^3}}
\newcommand{\mms}{\ensuremath{\mathrm{mm\,s}^{-1}}}
\newcommand{\appnumbers}[1]{\setcounter{table}{0}\setcounter{figure}{0}\renewcommand{\thetable}{#1\arabic{table}}\renewcommand{\thefigure}{#1\arabic{figure}}\renewcommand{\theHtable}{#1.\arabic{table}}\renewcommand{\theHfigure}{#1.\arabic{figure}}}
\newcommand{\appstart}{\clearpage\appendix\renewcommand*{\theHequation}{\Alph{section}.\arabic{equation}}\setcounter{equation}{0}\renewcommand{\theequation}{A\arabic{equation}}}
\usepackage{caption}
\usepackage{placeins}
\usepackage[hypertexnames=false,pdfpagelabels=false,bookmarks=true,colorlinks=true,linkcolor=sea,citecolor=sea,urlcolor=sea,pdfencoding=auto]{hyperref}
\hypersetup{pdftitle={Stages and features of the transient rise of a single bubble in a viscoelastic liquid},pdfauthor={Dieter Bothe, Matthias Niethammer, Guenter Brenn}}
\renewcommand{\arraystretch}{1.15}

\newcommand{\ms}{\,\mathrm{ms}}
\newcommand{\dd}{\,\mathrm d}
\newcommand{\tr}{\mathrm{tr}}
\newcommand{\grad}{\boldsymbol\nabla}
\newcommand{\uu}{\mathbf u}
\newcommand{\CC}{\mathbf C}
\newcommand{\PP}{\boldsymbol\tau_p}

\newcommand{\polyhoop}{\tau_{p,\varphi\varphi}}
\newcommand{\barhead}[2]{\textcolor{teal}{\sffamily\small\bfseries TRANSIENT BUBBLE RISE\qquad / \qquad SUPPLEMENTARY FIELD ATLAS}\hfill\textcolor{marine}{\sffamily\small\bfseries #1\qquad #2}\par\vspace{1pt}{\color{teal}\rule{\linewidth}{.8pt}}\par\medskip}
\begin{document}
\pdfbookmark[0]{Article}{articlebegin}
{\color{marine}\sffamily\bfseries\fontsize{21}{24.5}\selectfont\raggedright Stages and features of the transient rise of a single bubble in a viscoelastic liquid\par}
\medskip
{\large Dieter Bothe$^{1}$ \quad Matthias Niethammer$^{1}$ \quad G\"unter Brenn$^{2}$\par}
{\small $^{1}$Institute of Mathematical Modelling and Analysis, Technische Universit\"at Darmstadt,\\ Peter-Gr\"unberg-Stra{\ss}e 10, 64287 Darmstadt, Germany\\
$^{2}$Institute of Fluid Mechanics and Heat Transfer, Graz University of Technology,\\ Inffeldgasse 25/F, 8010 Graz, Austria\\
Correspondence to D.~Bothe, \href{mailto:bothe@mma.tu-darmstadt.de}{bothe@mma.tu-darmstadt.de}\par}
\smallskip
{\color{sea}\rule{\linewidth}{.9pt}}\par\vspace{-1.5em}
\pdfbookmark[1]{Abstract}{ab}
\section*{Abstract}
When does the rise of a bubble in a viscoelastic liquid begin to depend sharply on its volume? We follow air bubbles of 40, 50, 60 and 70~\mmc{} from rest in an aqueous polyacrylamide solution by three-dimensional direct numerical simulation. All four reach their first velocity maximum within 13~ms, lose 84--91\% of their upward velocity and accelerate again. A linear calculation for a spherical bubble predicts all four peak velocities to within 4~\mms{}. The distinction between slow and fast rise emerges during recovery. At 150~ms after their respective velocity minima the bubbles have regained 5, 39, 80 and 94\% of the preceding loss. At 60~\mmc{} the bubble has nearly the same elongation as it slows through 50~\mms{} and as it regains this velocity. The slope of its outline near the lower tip is 2.7 times as large on the second passage. In a reduced model the resistance on the upper half weakens before the lower half assists the rise. The model admits slow and fast steady rise at the same volume when transport depends on shape and stretched liquid is replaced at a rate that increases with velocity. We use both assumptions to test a possible mechanism for the jump. Vertical cuts through the simulated stress field reveal a further change during fast rise. At two instants with nearly identical rise velocities and rear slopes, the distance from the upper pole to a curved layer of high polymer stress more than doubles. As the layer moves down one side, the circumferential stress decreases close to the surface but remains high farther out.

\smallskip
\textbf{Keywords}\quad viscoelastic two-phase flow, bubble deformation, volume of fluid, stress transport, transient motion, reduced modelling

\section{Introduction}
The rise velocity jump discovered by Astarita and Apuzzo~\cite{Ast} concerns the terminal velocity of a single bubble in a viscoelastic liquid. Near a critical volume, a small increase in bubble size can produce a large increase in terminal velocity. How does this difference develop when the bubbles start from rest?

A bubble that eventually rises slowly can initially move almost as fast as one that sustains rapid rise. Both may then lose most of their velocity and accelerate again. We call this first increase in rise velocity after the first minimum of the rise velocity the \emph{rebound}. By following the bubbles through the rebound we can distinguish the processes common to both regimes from those that sustain fast rise.

\subsection{Polymer deformation during steady rise and after release}
Several changes accompany the jump. The rear of the bubble can sharpen, and the liquid immediately behind it can move downwards in the laboratory frame, forming a negative wake~\cite{Has}. The apparent point in a side view can be the projection of an extended edge~\cite{Liu}. Velocimetry and birefringence measurements have linked the observed shapes to the flow and to the deformation of the polymer around the bubble~\cite{Fun,Herr,Kem}. Even the critical volume depends on the response of the liquid in extension~\cite{PB}.

In our analysis of steady rise~\cite{Mol} we followed the deformation of a liquid element moving close to the bubble surface. A circumferential material line lengthens as the element travels from near the upper (north) pole of the bubble towards the equator. The time spent on the upper half determines how much of this extension relaxes there. A faster bubble can carry more deformation past the equator. Relaxation on the lower half can in turn favour faster rise. This feedback offers an explanation for the pronounced dependence of terminal velocity on volume.

At release, the polymer is relaxed throughout the liquid. As the bubble accelerates, liquid already alongside it can stretch locally, well before liquid initially near the north pole arrives there. We refer to the curved sides of the bubble between its poles as the \emph{flanks}. The surface orientation and the rise velocity change while polymer deformation builds up and relaxes. How much deformation reaches the lower half of the bubble therefore depends on where and when the stretching began.

\subsection{What is known about the transition to fast rise?}
Pillapakkam et al.~\cite{Pil} followed bubbles from release to steady rise and found a sharp change in velocity and wake structure with volume. Tracking stationary solutions as the volume varies revealed multiple branches and hysteresis~\cite{Fra}. A stationary solution describes a possible end state. Following a bubble from release shows which rise velocity it approaches and whether the surrounding stress field settles on the same time scale.

Eribol et al.~\cite{Eri} measured how surfactant affected elongation, the rear cusp and the birefringence pattern. In a dissolving bubble, Hosen and Solsvik~\cite{Hosen} found that fast rise and a pointed shape could persist as the volume decreased through the critical range. The present calculations isolate the evolution at constant volume and uniform surface tension.

Three-dimensional simulations resolve the changing shape together with the surrounding stress and velocity fields~\cite{JCP,Yuan}. Studies of shear thinning and polymer extension have examined the origins of the cusp and the role of the negative wake~\cite{Ji,Zha}. The rear can also lose symmetry through a local elastic instability~\cite{Mos}. Yang et al.~\cite{Yang} distinguished an early stage dominated by pressure, viscous and capillary forces from a later stage in which elastic stresses become important. Jo et al.~\cite{Jo} found a ring of stretched polymer near the front and delayed loading at the rear. Here we follow the stress maximum ahead of the bubble as it moves away from the surface and then off the axis.

Following a stress maximum requires sufficient resolution both along the interface and normal to it. Logarithmic conformation methods~\cite{Do24}, coupled finite-volume schemes~\cite{Maz} and smoothed particle hydrodynamics~\cite{Xu} provide different ways of computing viscoelastic flows around bubbles. Even for a well-resolved rise velocity, the shape of the rear tip can depend on how the interface normal and curvature are evaluated~\cite{Do26}. We therefore measure the rear slope over a finite distance and vary the distance at which we start sampling stress above the bubble. This tests whether the images resolve two distinct local maxima near the surface.

\subsection{From release to sustained rise}
Our conference paper~\cite[Fig.~1]{ICMF} presented velocity histories at four bubble volumes, integrals of stresses over a surface enclosing the bubble at two volumes and an angular transport model. Here we place the motion, the changing interface and the surrounding stress fields on a common time axis. From our three-dimensional direct numerical simulations (DNS) we follow the recovery of all four bubbles and resolve the shape, polymer stress, extra stress and total stress at two bubble volumes on opposite sides of the jump. By following individual bubbles through repeated passages at the same velocity we distinguish the evolution of the rear from a later redistribution of stress ahead of the bubble. Three questions guide the analysis.\nopagebreak[4]
\begin{enumerate}
\setlength{\itemsep}{2pt}
\item How much of the common early motion follows from the liquid properties alone, and when do the velocities begin to diverge?
\item Which changes in shape and stress precede the rebound, and which continue after the rise velocity has nearly levelled off?
\item Can the same mechanisms account for the first rebound and for the persistence of two distinct velocities at long times?
\end{enumerate}
We first compare the rise histories with the motion of a spherical bubble (Sections~\ref{sec:method}--\ref{sec:early}). We then use the changing rear shape and stress distribution to identify the mechanisms of rebound and test them in a reduced model (Sections~\ref{sec:rear}--\ref{sec:coupled}). Section~\ref{sec:arch} returns to the simulations to examine a later change ahead of the bubble, when its velocity has nearly levelled off.

\section{Physical problem and direct numerical simulations}
\label{sec:method}
\subsection{Release and observations}
A spherical air bubble of volume $V$ starts from rest in a quiescent aqueous solution containing 0.8~wt\% of the flexible polyacrylamide Praestol~2500. The polymer is initially relaxed. The simulations are three-dimensional and isothermal, with constant surface tension and no mass transfer. We measure time $t$ from release. The vertical unit vector $\mathbf e_z$ points upwards and the gravitational acceleration is $\mathbf g=-g\mathbf e_z$. We follow the bubble with a translating computational window. We use the upward component $U$ of the window velocity as the bubble rise velocity.

We have numerical histories of $U$ for all four bubble volumes (Table~\ref{tab:cases}). At 40 and 60~\mmc{} we also have images of the simulated fields in vertical planes and plots of stresses integrated over a closed surface around the bubble. We digitized these plots to recover the time histories of the vertical pressure, solvent and polymer contributions. We describe the surface and the plotted quantities below.

\subsection{Bubble size and time scales}
We use the initial radius and diameter
\begin{equation}
 R=[3V/(4\pi)]^{1/3},\qquad d=2R
\end{equation}
as fixed length scales even when the bubble deforms. The inertial--capillary time $t_\sigma=(\rho_l R^3/\sigma)^{1/2}$ compares liquid inertia with surface tension $\sigma$. The E\"otv\"os number $Eo=(\rho_l-\rho_g)gd^2/\sigma$ compares buoyancy with capillarity. Subscripts $l$ and $g$ refer to liquid and gas. The scales in Table~\ref{tab:cases} use the gravitational acceleration $g=9.80665~\mathrm{m\,s^{-2}}$ and neglect the small gas density in $Eo$.

\begin{table}[htbp]\centering
\caption{Bubble sizes and time intervals covered by each record. The last four columns give times in ms after release. Numerical records of $U$ start at 0.018~ms. The velocity plots provide values at 1~ms intervals for comparison with the stress integrals and for model calibration. The last two columns concern the images of polymer stress and the integrated stresses, respectively.}
\label{tab:cases}
\setlength{\tabcolsep}{4.6pt}\begin{tabular}{@{}rrrrrrrr@{}}
\toprule
$V$ (\mmc)& $R$ (mm)& $t_\sigma$ (ms)& $Eo$ & Last $U$ & $U$ plot & Images & Integrals\\
\midrule
40 & 2.12 & 11.25 & 2.34 & 357.52 & 4--225 & 2--114 & 3--122\\
50 & 2.29 & 12.58 & 2.71 & 376.35 & 4--370 & --- & ---\\
60 & 2.43 & 13.78 & 3.07 & 499.87 & 4--490 & 2--514 & 3--261\\
70 & 2.56 & 14.88 & 3.40 & 394.46 & 4--225 & --- & ---\\
\bottomrule
\end{tabular}
\end{table}

The four bubble volumes studied here straddle the critical value of about 46~\mmc{} measured in the bulk liquid~\cite{Mol,PB}. In the same nominal solution seeded for particle image velocimetry, the jump occurred near 37~\mmc{}, possibly because the surface tension differed~\cite{Mol}. We identify the bubbles by volume throughout.

\subsection{Field equations}\label{sec:constitutive}
Let $\uu$ be the fluid velocity in the laboratory frame and $p$ the full pressure. We write $L_{ij}=\partial u_i/\partial x_j$, $\mathbf D=(\mathbf L+\mathbf L^\top)/2$ and $D_t=\partial_t+\uu\cdot\grad$. Within either phase, incompressibility and momentum conservation give
\begin{align}
\grad\cdot\uu &=0,\\
 \rho D_t\uu&=\grad\cdot\mathbf T-\rho g\mathbf e_z,\\
 \mathbf T&=-p\mathbf I+2\eta_{\rm N}\mathbf D+\PP .
\end{align}
The Newtonian contribution has the solvent viscosity $\eta_{\rm N}=\eta_s$ in the solution and $\eta_{\rm N}=\eta_g$ in the gas, where $\PP=0$. Velocity is continuous across the material interface. With unit normal $\mathbf n$ from gas to liquid and $\kappa=\grad_\Sigma\cdot\mathbf n$, the stress jump condition at the interface is
\begin{equation}
 (\mathbf T_l-\mathbf T_g)\cdot\mathbf n=\sigma\kappa\mathbf n.
\end{equation}
For a static sphere this gives $p_g-p_l=2\sigma/R$. A spatially uniform surface tension excludes a Marangoni stress.

For the liquid we use the exponential Phan-Thien--Tanner model~\cite{Mol,JCP,PTT}. The conformation tensor $\CC$ describes polymer deformation. The polymer stress $\PP$ and the rate of relaxation depend on this tensor through
\begin{align}
 \PP &=G(\CC-\mathbf I),\qquad G=\frac{\eta_p}{\lambda(1-\zeta)},\\
 D_t\CC&=\mathbf L_\zeta\CC+\CC\mathbf L_\zeta^\top
       -\frac{f(\CC)}{\lambda}(\CC-\mathbf I),\qquad \mathbf L_\zeta=\mathbf L-\zeta\mathbf D, \label{eq:eptt}\\
 f(\CC)&=\exp\left[\frac{\epsilon}{1-\zeta}(\tr\CC-3)\right].\label{eq:relax}
\end{align}
Here $\eta_p$ is the polymer contribution to the zero-shear viscosity, $\lambda$ the relaxation time, $\epsilon$ the extensibility parameter and $\zeta$ the non-affinity parameter. The function $f$ increases the relaxation rate as the trace of $\CC$ grows. We call the circumferential component $\polyhoop=\mathbf e_\varphi\cdot\PP\mathbf e_\varphi$ of the polymer stress the \emph{hoop stress}. The initial condition is $\CC=\mathbf I$.

\begin{table}[htbp]\centering
\caption{Properties of the solution used for the spherical calculation and the dimensional scales. We use the viscosity contributions specified in Table~3 of~\cite{Mol}.}
\label{tab:mat}
\begin{tabular}{llr}
\toprule
Quantity& Symbol & Value\\
\midrule
Liquid density & $\rho_l$ & $1000.9~\mathrm{kg\,m^{-3}}$\\
Polymer viscosity parameter & $\eta_p$ & $1.483~\mathrm{Pa\,s}$\\
Solvent viscosity parameter & $\eta_s$ & $0.030~\mathrm{Pa\,s}$\\
Relaxation time & $\lambda$ & $0.203~\mathrm s$\\
Surface tension & $\sigma$ & $0.07555~\mathrm{N\,m^{-1}}$\\
Extensibility and non-affinity parameters & $\epsilon,\zeta$ & $0.05,\ 0.12$\\
\bottomrule
\end{tabular}
\end{table}

The relaxation time follows from elongational measurements and the remaining rheological parameters from the steady shear curve~\cite{Mol,PB}. Table~\ref{tab:mat} gives $\eta_0=\eta_s+\eta_p=1.513~\mathrm{Pa\,s}$. The value 1.483~Pa\,s also appears in~\cite{ICMF}. Section~\ref{sec:early} tests how the prediction changes if this value is interpreted as the total viscosity.

\subsection{Polymer normal stresses at release}
In the images used to follow polymer deformation we plot the mean of the three polymer normal stresses,
\begin{equation}
 q=\tfrac13\tr\PP=\tfrac G3(\tr\CC-3) \label{eq:q}
\end{equation}
in Pa. This choice influences the time at which a signal first becomes visible. To see why, put $\mathbf A=\CC-\mathbf I$. Along a liquid trajectory the stress power per unit volume is $\mathcal P_p=\PP:\mathbf D$, where the colon denotes contraction over both tensor indices. Positive $\mathcal P_p$ means that the flow does work on the polymer. Since $\mathbf L_\zeta+\mathbf L_\zeta^\top=2(1-\zeta)\mathbf D$ and $\tr\mathbf D=0$, Eq.~\eqref{eq:eptt} and its trace give
\begin{align}
 D_t\mathbf A&=2(1-\zeta)\mathbf D+\mathbf L_\zeta\mathbf A+
 \mathbf A\mathbf L_\zeta^\top-(f/\lambda)\mathbf A,\label{eq:A}\\
 D_t q&=\tfrac23(1-\zeta)\mathcal P_p-(f/\lambda)q .\label{eq:production}
\end{align}
The trace eliminates the term linear in $\mathbf D$. In the two remaining products, symmetry of $\mathbf A$ eliminates the antisymmetric part of $\mathbf L$.

Along a smooth trajectory in the bulk, let $\mathbf L=O(t)$ and $\mathbf D=t\mathbf D_1+O(t^2)$, where $\mathbf D_1$ is the initial rate of change of $\mathbf D$. Starting from $\mathbf A=0$, integration of~\eqref{eq:A} gives $\mathbf A=(1-\zeta)\mathbf D_1t^2+O(t^3)$. Substitution into $\mathcal P_p=G\mathbf A:\mathbf D$ then gives $\mathcal P_p=(\eta_p/\lambda)(\mathbf D_1:\mathbf D_1)t^3+O(t^4)$. As $f$ tends to unity, integration of~\eqref{eq:production} from $q=0$ yields
\begin{equation}
 \PP=\frac{\eta_p}{\lambda}\mathbf D_1 t^2+O(t^3),\qquad
 q=\frac{(1-\zeta)\eta_p}{6\lambda}(\mathbf D_1:\mathbf D_1)t^4+O(t^5).
 \label{eq:initialtrace}
\end{equation}
An individual component can therefore grow quadratically while the mean normal stress first appears at fourth order. These estimates assume a bounded second time derivative of $\mathbf D$ along the trajectory.

\subsection{Absolute fluid velocity and transport in the moving window}
For the simulations we use the extended algebraic volume-of-fluid (VOF) method~\cite{JCP}. The main change for the transient calculations was to separate the frames used for the momentum balance and the transport of the volume fraction~\cite{ICMF}.

In our earlier formulation~\cite{Mol} we solved for the velocity relative to a frame translating with the bubble. Acceleration of that frame introduces a fictitious force per unit volume equal to minus the local density times the frame acceleration. Its vertical component changes sign each time the bubble passes from acceleration to deceleration.

In the present simulations we solve the momentum balance for the absolute velocity $\uu$ in the inertial laboratory frame. We transport the liquid volume fraction $\alpha$ in a window of position $\mathbf X_F(t)$ and velocity $\uu_F=\dot{\mathbf X}_F(t)$ moving with the bubble. This combination keeps the bubble centred in the finely resolved region and eliminates the frame-acceleration source from the momentum equation at all times. The momentum of a fluid element depends on its laboratory velocity. The rate at which it crosses a moving cell face depends on its velocity relative to that face.

At fixed window coordinates $\mathbf x'=\mathbf x-\mathbf X_F(t)$, the continuum transport equation for $\alpha$ reads
\begin{equation}
 \left.\partial_t\alpha\right|_{\mathbf x'}+
 \grad\cdot\big[\alpha(\uu-\uu_F)\big]=0 .
 \label{eq:vof}
\end{equation}
In laboratory coordinates $\mathbf x$, with $\rho=\rho_g+(\rho_l-\rho_g)\alpha$, the corresponding momentum balance reads
\begin{equation}
 \left.\partial_t(\rho\uu)\right|_{\mathbf x}+
 \grad\cdot(\rho\uu\otimes\uu)
 =-\grad p+\grad\cdot(2\eta_{\rm mix}\mathbf D+\alpha\PP)+\rho\mathbf g+\mathbf f_\sigma .
 \label{eq:one}
\end{equation}
Here $\eta_{\rm mix}(\alpha)$ interpolates between the gas and solvent viscosities, and $\mathbf f_\sigma$ is the surface-tension force distributed per unit volume. On a face translating with the window, the flux of laboratory momentum per unit area is $\rho\uu[(\uu-\uu_F)\cdot\mathbf n]$. Thus the velocity relative to the face determines the mass flux per unit area, while the transported momentum per unit mass is the laboratory velocity.

In this frame the reported rise velocity is $U=\uu_F\cdot\mathbf e_z$. If $z'_c$ is the height of the gas centroid within the window, the vertical velocity of the centroid in the laboratory is $U+\dot z'_c$. The two velocities coincide when the centroid stays at a fixed height in the window. The plots do not resolve any residual motion relative to the window.

\subsection{Discretization near the interface}\label{sec:discretization}
The finite-volume method in OpenFOAM uses successive pressure corrections, bounded multidimensional flux correction for the phase fraction and an implicit treatment of solvent diffusion~\cite{JCP}. The published implementation~\cite{Mol,Stab} transports the fourth root of the positive-definite conformation tensor for numerical stability and weights the deformation and relaxation terms by $\alpha$. Translation of the window leaves the velocity gradient unchanged.

For the force analysis, the important feature of the extended VOF method is the separation of the polymer stress divergence into a bulk and an interfacial term,

\begin{equation}
 \grad\cdot(\alpha\PP)=\alpha\grad\cdot\PP+\PP\cdot\grad\alpha .
 \label{eq:div}
\end{equation}
The interfacial term $\PP\cdot\grad\alpha$ is a tensor acting on a vector. Its $i$th component is $\sum_j(\tau_p)_{ij}\partial_j\alpha$. It is evaluated on cell faces consistently with the pressure correction~\cite{JCP}. Cells in which $\alpha$ varies and neighbouring cells used to approximate its derivatives contribute to the numerical transition.

We analyse the three vertical force contributions reported for the closed surface $\Sigma_*=\{\alpha=\alpha_*\}$ with $\alpha_*=0.90$~\cite[Fig.~1(b,c)]{ICMF}. Its unit normal $\mathbf n$ points out of the region containing the gas, towards the liquid. The traction $\mathbf T\cdot\mathbf n$ is the force per unit area. We denote the sum of the three vertical forces read from the plots by
\begin{equation}
 S=S_{\rm press}+S_s+S_{\rm pol}.\label{eq:sum}
\end{equation}
Let $p_{\rm rec}$, $\mathbf T_{s,\rm rec}$ and $\mathbf T_{p,\rm rec}$ denote the pressure and the two extra stresses used to generate the original plots. With $n_z=\mathbf e_z\cdot\mathbf n$, the corresponding surface integrals are
\begin{align*}
 S_{\rm press}&=-\int_{\Sigma_*}p_{\rm rec}\,n_z\dd A,\\
 S_s&=\int_{\Sigma_*}\mathbf e_z\cdot(\mathbf T_{s,\rm rec}\cdot\mathbf n)\dd A,\qquad
 S_{\rm pol}=\int_{\Sigma_*}\mathbf e_z\cdot(\mathbf T_{p,\rm rec}\cdot\mathbf n)\dd A .
\end{align*}
The value $\alpha_*=0.90$ specifies the location of the integration surface. The one-field momentum balance~\eqref{eq:one} uses the mixture stresses $2\eta_{\rm mix}\mathbf D$ and $\alpha\PP$. For the comparisons below we digitized the three force curves and used $S_{\rm pol}$ as reported, without applying a further factor of $\alpha_*$. Appendix~\ref{app:forces} relates these forces to the momentum balance and describes the pressure adjustment.

\subsection{Computational domain and resolution}
We ran the three-dimensional simulations on the Lichtenberg~II high-performance computing (HPC) system at TU~Darmstadt. The reference configuration documented in~\cite{Mol,JCP} places the sphere at the centre of a cube of side length $21.7d$. The locally refined mesh contains about $1.58\times10^6$ cells and resolves the initial diameter with 108 cells in the fine region. A proportional--derivative controller uses the motion of the centre of mass to position the window.

At the top and on the four sides, the prescribed velocity represents liquid at rest in the laboratory. Pressure, polymer stress and liquid fraction have zero normal gradients there. At the lower outflow, the pressure is prescribed and the other three fields have zero normal gradients.

In the refinement test of Niethammer et al.~\cite[Section~5.3, Fig.~4]{JCP}, the two meshes with 84 and 108 cells per diameter give nearly the same first maximum of the bubble rise velocity at a time step of $2~\mu\mathrm s$. The velocities differ by about 3~\mms{} at 120~ms. On the coarser mesh the velocity histories for time steps of 2 and $4~\mu\mathrm s$ nearly coincide. The Courant number was limited to 0.25. The published comparison does not identify the bubble volume in that test. We use it to characterize the reference discretization and take $d/108$ as a reference spacing. The mesh files, time-step histories, controller gains and gas properties of the individual runs are unavailable. We neglect gas inertia and viscosity in the spherical approximation. The density estimate in Appendix~\ref{app:mass} uses an illustrative air density of $1.2~\mathrm{kg\,m^{-3}}$.

Both the earlier simulations in a frame accelerating with the bubble and the present simulations with laboratory velocities show an early maximum of $U$ followed by pronounced deceleration. At 60~\mmc{} the first velocity maximum occurs at about 12~ms here and at 20--25~ms in the earlier series~\cite[Fig.~5]{JCP}. The corresponding velocity minima occur at about 55 and 80--85~ms. The principal change between the calculations was the split between laboratory momentum and moving-window transport~\cite{ICMF}. The comparison does not isolate its effect on timing. We therefore register velocity, shape and stress within each run.

\subsection{Measurements and time registration}
We measure velocities, shapes and stresses from the DNS records, plots and images. We locate the first velocity maximum in 4--25~ms and the first velocity minimum in 25--70~ms. If several samples in a search interval have the same extreme value, we assign the time of its first occurrence. Linear interpolation gives $U$ at a chosen time or the time of a given velocity on a specified rising or falling part of the curve.

For comparison with the stress integrals in~\eqref{eq:sum} and for the original model calibration, we use velocities digitized at 1~ms intervals. At 40 and 70~\mmc{} these readings end at 225~ms, when the plot ends for the former and overlapping curves prevent further readings for the latter. \par Two documents accompany this article. The \emph{Numerical supplement} reports the model calculations and sensitivity tests. The \emph{Supplementary field atlas} shows eight views of each of fifteen selected DNS sections. Section~11 of the numerical supplement compares the digitized velocities with the numerical output at 1,298 common times. The longer numerical records let us test the model beyond the calibration intervals without refitting.

\begin{figure}[htbp]\centering
\begin{minipage}[t]{.31\linewidth}\centering
{\footnotesize\sffamily\color{marine}(a) Mean polymer stress $q$\par}\vspace{1pt}%
\includegraphics[width=\linewidth]{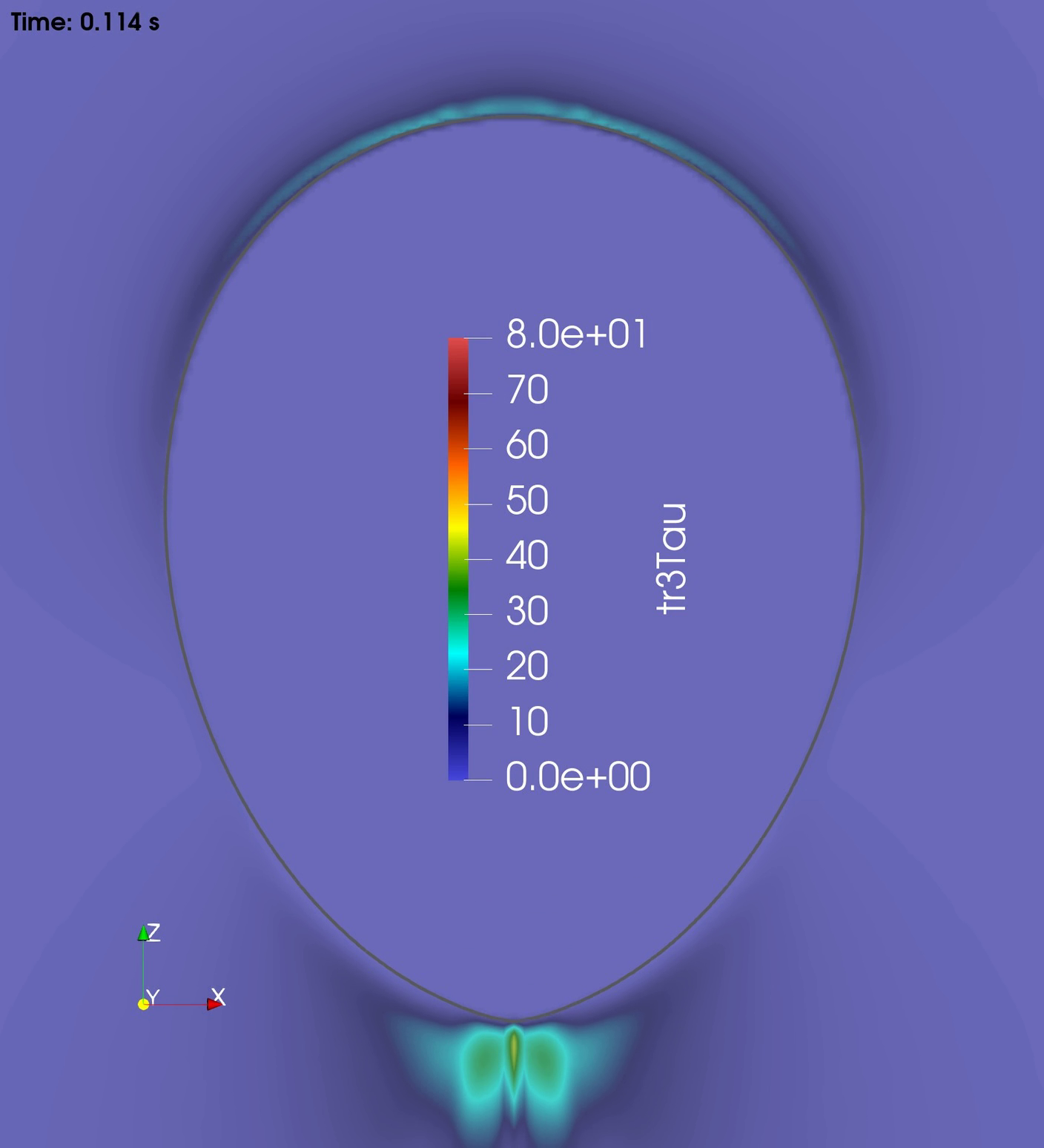}%
\end{minipage}\hfill
\begin{minipage}[t]{.31\linewidth}\centering
{\footnotesize\sffamily\color{marine}(b) Extra stress\par}\vspace{1pt}%
\includegraphics[width=\linewidth]{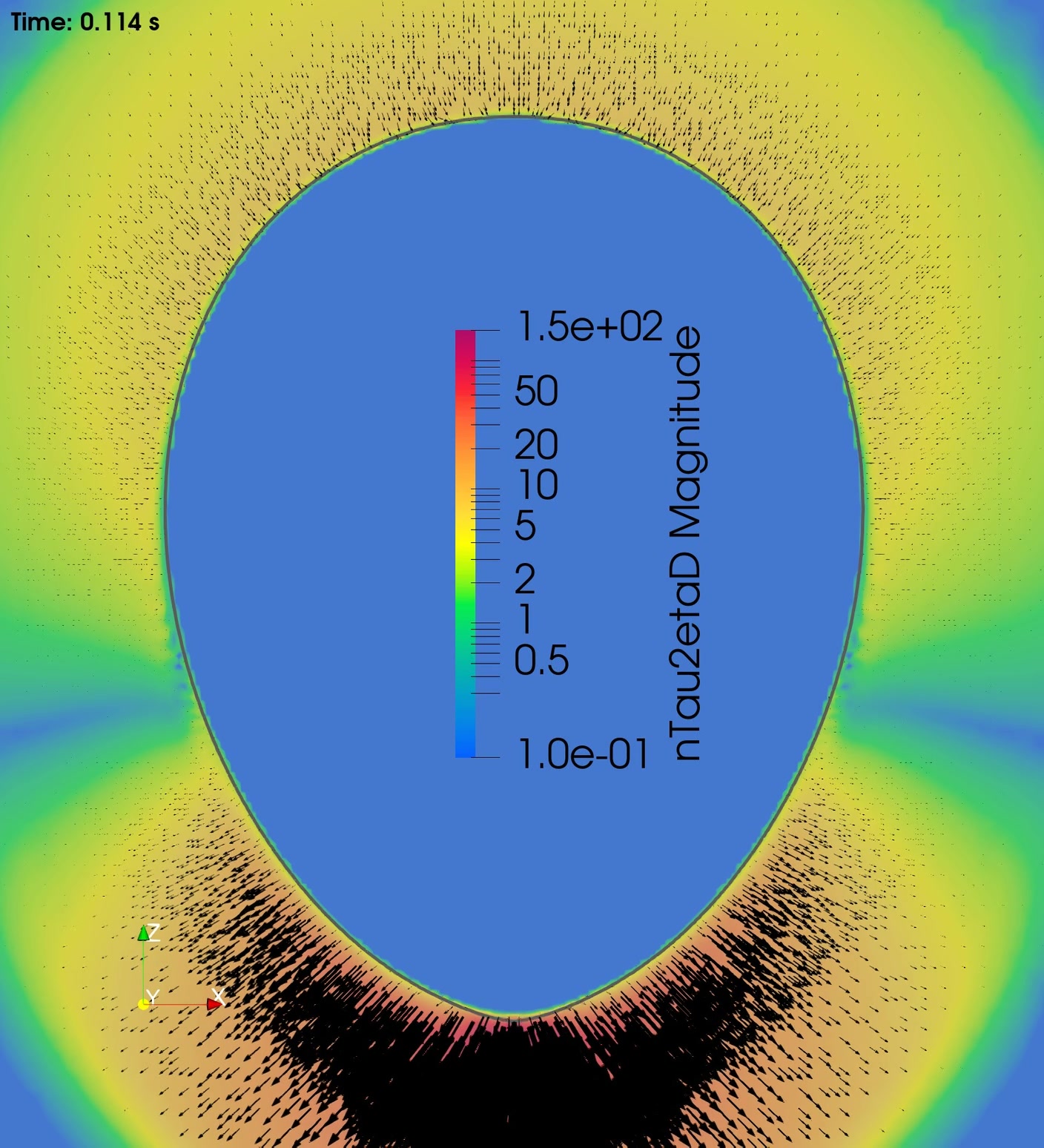}%
\end{minipage}\hfill
\begin{minipage}[t]{.31\linewidth}\centering
{\footnotesize\sffamily\color{marine}(c) Total stress\par}\vspace{1pt}%
\includegraphics[width=\linewidth]{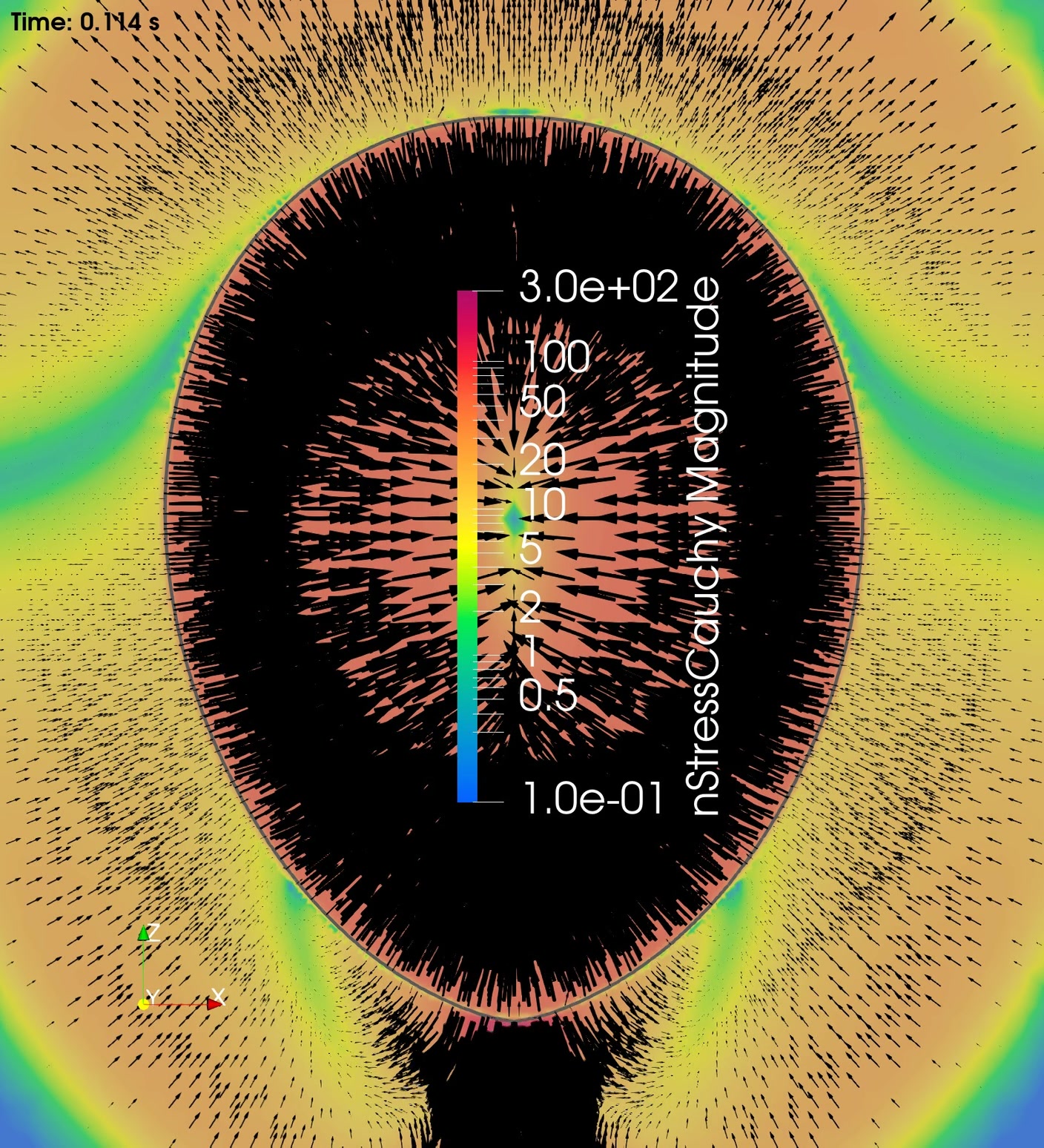}%
\end{minipage}
\caption{Three views of the 60~\mmc{} bubble at 114~ms. Panel (a) shows $q$ on a linear scale from 0 to 80~Pa. In (b,c) the background colours give the magnitudes of projected stress on separate logarithmic scales. Black arrows indicate direction and vary in length with magnitude.}\label{fig:sample}
\end{figure}

For the 40 and 60~\mmc{} bubbles, three image sequences show vertical cuts through the simulated fields. We call each cut a \emph{section}. Figure~\ref{fig:sample} illustrates all three at one instant. The first sequence maps $q$ in~\eqref{eq:q} linearly to colour. The scale runs from 0 to $q_{\rm scale}=25$~Pa for the 40~\mmc{} bubble and from 0 to $q_{\rm scale}=80$~Pa for the 60~\mmc{} bubble. Each scale stays fixed throughout its sequence. We call $q/q_{\rm scale}$ the \emph{colour fraction}. For example, 0.264 at 60~\mmc{} corresponds to about 21~Pa. The second shows projections of the extra stress $2\eta_s\mathbf D+\PP$, the third those of the total stress $\mathbf T$, including pressure.
We match images to velocities by bubble volume and simulation time. The usual 2~ms spacing is the interval between saved images. At 40~\mmc{} each sequence has 57 images through 114~ms. At 60~\mmc{} the sequences have 252, 248 and 210 images through 514, 506 and 420~ms, respectively. We leave the gap at 470--478~ms in the two longer sequences unfilled. Appendix~\ref{app:measure} describes the spatial measurements. Plates S01--S06 of the field atlas show the smaller bubble and S07--S15 the larger one.

\begin{figure}[!htbp]\centering
\begin{minipage}[c]{.364\linewidth}\centering
{\small\sffamily\color{marine}(a) Vertical section\par}\smallskip
\includegraphics[width=\linewidth]{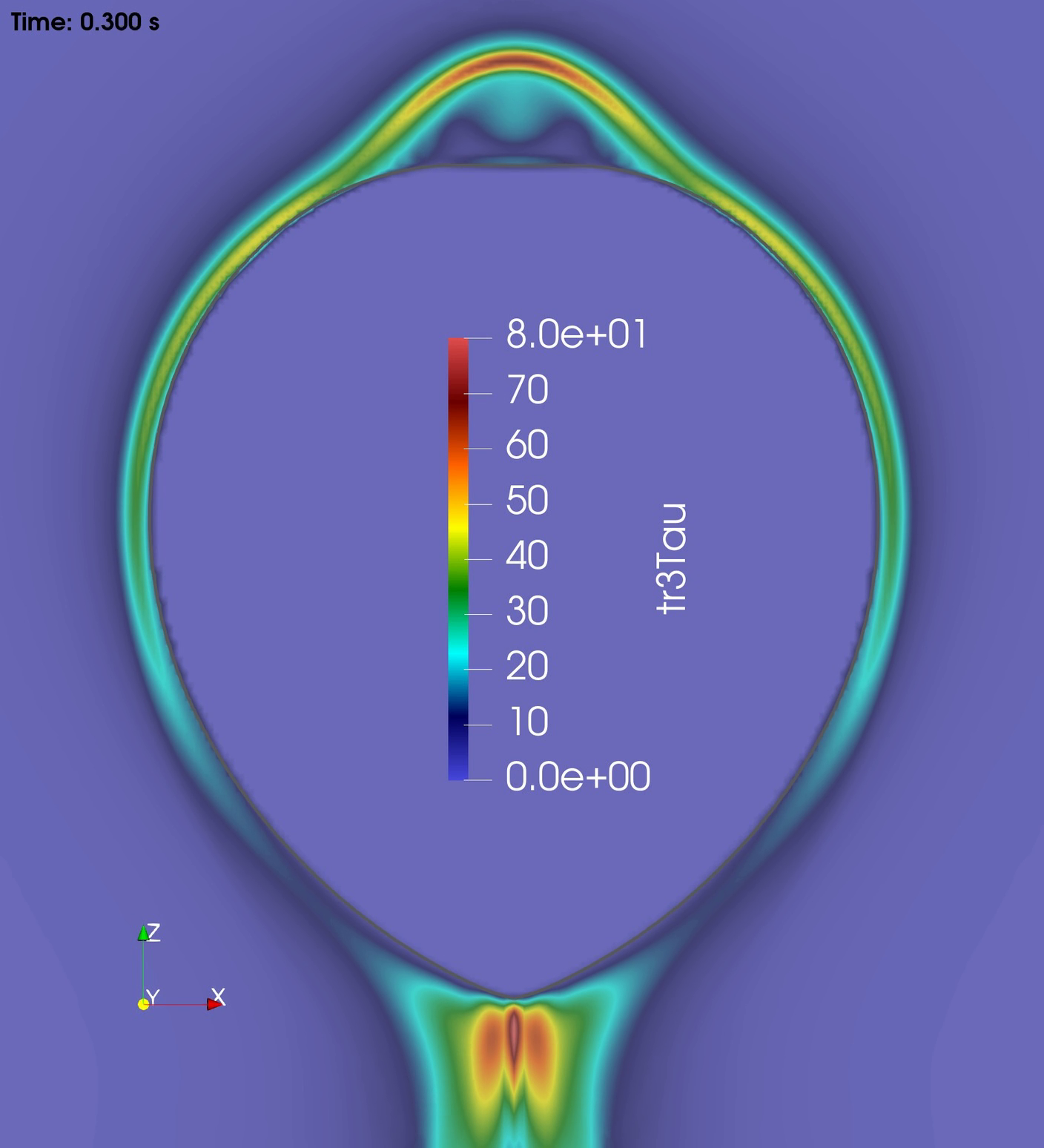}
\end{minipage}\hfill
\begin{minipage}[c]{.594\linewidth}\centering
{\small\sffamily\color{marine}(b) Above the north pole\par}\smallskip
\begin{tikzpicture}[x=.115mm,y=-.115mm,font=\sffamily\small]
\begin{scope}
\clip (0,0) rectangle (800,414);
\node[anchor=north west,inner sep=0pt] at (-293,0) {\includegraphics[width=161.92mm]{figures/TransientBubbleRise_DNSTrace_V60Time300ms_20261231_163244_CET.png}};
\end{scope}
\draw[white,densely dashed,thin] (400,0)--(400,74) (400,228)--(400,414);
\draw[white,line width=1.15pt,stealth-stealth] (400,80)--(400,222);
\draw[white,line width=.9pt] (383,80)--(417,80) (383,222)--(417,222);
\node[text=white,anchor=west,inner sep=1pt] at (412,151) {$h$};
\draw[white,-stealth,line width=.8pt] (194,80)--(286,122);
\node[anchor=east,text=white] at (200,70) {Stress arch};
\draw[white,-stealth,line width=.8pt] (521,318)--(408,226);
\node[anchor=west,text=white] at (522,333) {North pole};
\draw[white,line width=1.1pt] (65,381)--(274,381);
\node[text=white] at (170,342) {1 mm};
\end{tikzpicture}\par\smallskip
{\small\sffamily\color{marine}$h=0.281R\simeq0.68$~mm \quad $R=2.43$~mm\par}
\end{minipage}
\caption{Stress arch in a vertical $x$--$z$ section through a 60~\mmc{} air bubble rising in 0.8~wt\% polyacrylamide solution, 300~ms after release ($U\simeq94$~\mms{}). The colour scale shows the mean polymer normal stress $q$ from 0 to 80~Pa. The enlargement marks the distance $h$ along the reference axis from the north pole to the local maximum in the arch. The scale bar applies to (b).}
\label{fig:archintro}
\end{figure}

The vertical through the initial sphere centre serves as the reference axis in the moving window. Its upper intersection with the bubble is the north pole. At 60~\mmc{} a curved layer of high $q$ forms above this pole. We call its image in a vertical plane the \emph{stress arch} (Fig.~\ref{fig:archintro}). The \emph{axial gap} $h$ is the distance from the north pole to the strongest resolved maximum of $q$ on this axis. On rays from the initial centre we measure the distance from the local interface to the strongest resolved maximum of $q$. The point of greatest separation on the arch is its \emph{crest}. In the $x$--$z$ view the crest moves to the right (positive $x$). The transverse $y$--$z$ plane contains the same vertical axis. Images of laboratory velocity, pressure and individual polymer stresses let us compare the two flanks and detect downward flow behind the bubble.

Table~\ref{tab:observables} summarizes the measurements.
\begin{center}\begin{minipage}{\linewidth}\centering\small
\captionof{table}{Quantities used to relate rise velocity, shape and stress.}\label{tab:observables}
\begin{tabular}{@{}p{.20\linewidth}p{.75\linewidth}@{}}\toprule
\textbf{Symbol}&\textbf{Meaning in the transient measurements}\\\midrule
$U,\ \uu$ & Vertical window velocity and local laboratory velocity, respectively\\
$t_{\rm peak},\ t_{\rm min}$ & Times of the first maximum $U_{\rm peak}$ and subsequent velocity minimum $U_{\rm min}$\\
$\Delta t,\ r_V$ & Time since $t_{\rm min}$ and percentage of the preceding velocity loss recovered\\
$A,\ Q_{0.2}$ & Height-to-width ratio and rear slope over one fifth of the initial radius\\
$q,\ h$ & Mean polymer normal stress and axial gap from pole to dominant peak\\
$S$ & Sum of vertical stress integrals at $\alpha=0.90$, positive upwards\\
$Y,\ Z$ & Rise velocity scaled by $U_{\rm peak}$ and change in $S$ scaled by $\rho_l g V$\\
$\theta_c$ & Polar angle of the crest of the stress arch, measured from the upward axis\\\bottomrule
\end{tabular}
\end{minipage}\end{center}

\FloatBarrier
\section{Divergence of the rise velocities}
\subsection{The first peak in rise velocity and the subsequent deceleration}
\begin{figure}[htbp]\centering%
\includegraphics[width=\linewidth]{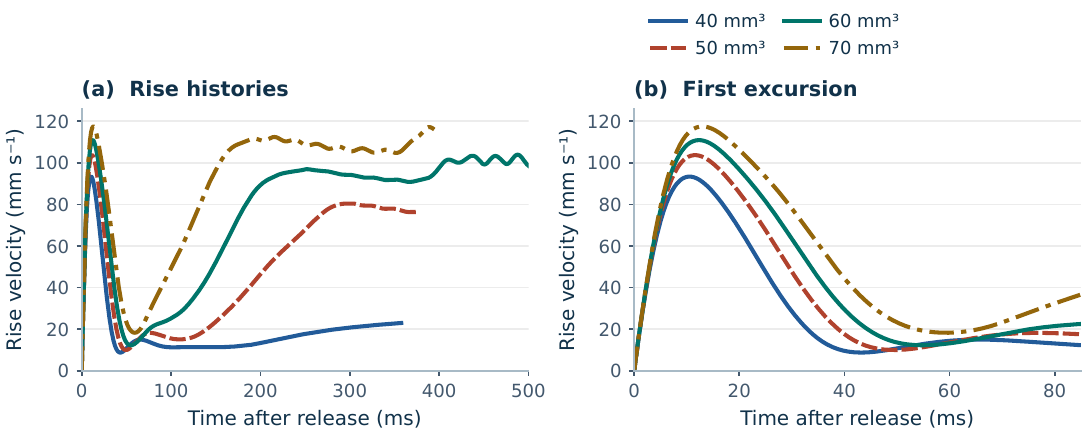}%
\caption{Bubble rise velocity for the four bubble volumes studied in~\cite[Fig.~1(a)]{ICMF}. Panel (a) shows the numerical output from release to the final time reported for each bubble in Table~\ref{tab:cases}. Panel (b) shows the first 85~ms on an expanded time scale.}\label{fig:U}\end{figure}

From rest the rise velocity increases rapidly, reaches a sharp maximum, falls to a broader minimum and increases again. We call the initial rise above the subsequent velocity minimum the first overshoot. Its height gives little indication of the eventual difference between slow and fast rise. As the bubble volume increases from 40 to 70~\mmc{}, the peak velocity rises gradually from 93 to 117~\mms{} (Fig.~\ref{fig:U}). All four bubbles then lose 84--91\% of that velocity. The first velocity minimum occurs progressively later, from 43 to 59~ms (Table~\ref{tab:turn}). The readings taken at 1~ms intervals locate these broad velocity minima up to 1.4~ms earlier, within one interval between successive images.

\begin{table}[htbp]\centering
\caption{First maximum and subsequent minimum of the rise velocity in the numerical output. The last two columns give the velocity minimum read from the velocity plot at 1~ms intervals. Times are in ms and velocities in \mms{}.}
\label{tab:turn}
\begin{tabular}{rrrrrrr}\toprule
$V$ (\mmc)&$t_{\rm peak}$&$U_{\rm peak}$&$t_{\rm min}$&$U_{\rm min}$&$t_{\rm min}$ (plot)&$U_{\rm min}$ (plot)\\\midrule
40&10.5&93.3&43.2&8.7&42&9.4\\
50&11.5&103.7&49.5&10.0&49&10.5\\
60&12.4&110.9&54.9&12.3&54&12.7\\
70&12.9&117.4&59.3&18.3&58&18.9\\\bottomrule
\end{tabular}
\end{table}

The timing of the changes in shape and stress helps us distinguish the onset of recovery from its subsequent development (Table~\ref{tab:order}). At both imaged volumes the first maximum of elongation precedes the velocity minimum. At 60~\mmc{} an outer maximum of polymer stress ahead of the pole becomes prominent only after the bubble has regained much of its lost velocity.

\begin{table}[!htbp]\centering\small\renewcommand{\arraystretch}{1.07}
\caption{Timing of changes in velocity, shape and stress at the two imaged volumes. All times are in ms from release. Ranges allow for sampling and broad extrema. The three vertical integrals in~\eqref{eq:sum} refer to $\alpha=0.90$. A dash indicates that the event was not resolved within the observation interval. Right and left refer to positive and negative $x$ in the vertical image.}
\label{tab:order}
\begin{tabular}{@{}p{.57\linewidth}rr@{}}\toprule
Observation &40~\mmc&60~\mmc\\\midrule
Minimum of solvent stress integral &8--9&9--10\\
First maximum of rise velocity &10--11&12--13\\
Pressure integral reaches its minimum &24&30--31\\
Polymer integral reaches its minimum &28--31&35--36\\
First maximum of the height-to-width ratio &30&40\\
First minimum of rise velocity &42--44&54--56\\
First peak or shoulder in $U$ after $t_{\rm min}$ &62--66&74--78\\
Last simultaneous comparison of the two shapes &114&114\\
Velocity again reaches 50~\mms{} &---&147\\
Outer stress maximum first exceeds the inner one$^{*}$ &---&154--156\\
Stress arch clearly separated from the interface &---&180--200\\
Gap widens at nearly constant rise velocity &---&240--350\\
Rear tip and stress centroid farthest to the right &---&406,\ 410\\
Crest reaches the equatorial direction &---&414--416\\
Tip and stress centroid cross the axis to the left &---&$\simeq446$\\
Largest recorded axial gap after equatorial passage &---&448--450\\\bottomrule
\end{tabular}
\par\smallskip\raggedright $^{*}$The time depends on how far from the surface sampling begins (Section~\ref{sec:maxima}). The stress centroid locates the high-$q$ region below the tip (Section~\ref{sec:passage}).
\end{table}
\subsection{A rebound in all four cases}
Even the 40~\mmc{} bubble rebounds, yet it rises at only 16~\mms{} at 225~ms and 23~\mms{} at 358~ms. At 50~\mmc{} the velocity rises from about 10 to 18~\mms{} by 76~ms, falls to 15~\mms{} near 109~ms and then reaches 50~\mms{} near 207~ms and about 80~\mms{} by 300~ms. Thus a weak rebound can precede either slow rise throughout the observation interval or a delayed return to rapid rise.

At 60~\mmc{} a shoulder precedes sustained acceleration. The 70~\mmc{} bubble recovers fastest. We quantify \emph{recovery} by the percentage of the preceding velocity loss regained at a given time. This percentage can decrease again after a rebound.
\subsection{Recovery measured from each velocity minimum}
\begin{figure}[htbp]\centering%
\includegraphics[width=\linewidth]{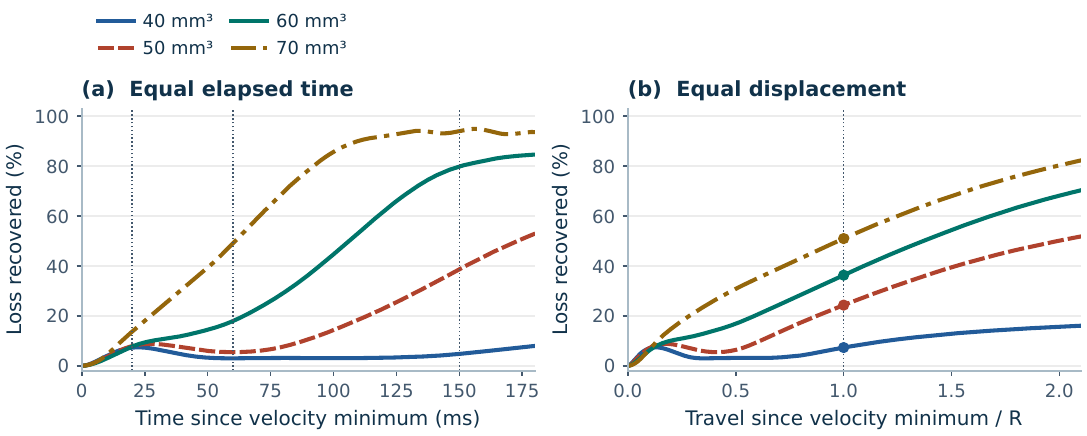}%
\caption{Percentage of the initial velocity loss recovered after the first velocity minimum. (a) Elapsed times 20, 60 and 150~ms are indicated by dotted lines. (b) The filled points correspond to one initial radius of integrated motion since $t_{\rm min}$. Each curve starts at the corresponding velocity minimum.}\label{fig:rec}\end{figure}

We compare the bubbles at equal times $\Delta t$ after their respective velocity minima. To avoid having to extrapolate a terminal velocity, we divide the gain in velocity by the loss between the first maximum and the subsequent minimum of $U$,
\begin{equation}
 r_V(\Delta t)=100\,\%\;\frac{U(t_{\rm min}+\Delta t)-U_{\rm min}}{U_{\rm peak}-U_{\rm min}},\qquad \Delta t\geq0 .
 \label{eq:r}
\end{equation}
At the first velocity minimum $r_V=0\,\%$. Returning to the first peak velocity gives $r_V=100\,\%$, and exceeding that velocity gives $r_V>100\,\%$. Figure~\ref{fig:rec}(a) and Table~\ref{tab:rec} show how the initially similar recoveries separate.\par\FloatBarrier

\begin{table}[htbp]\centering
\caption{Recovery at three delays after the first velocity minimum, followed by the delays to half recovery, to an upward crossing of 50~\mms{} and to one radius of travel. The final column gives the percentage recovered at that distance. Dashes indicate thresholds still unreached at the last reading.}
\label{tab:rec}
\small\begin{tabular}{@{}rrrrrrrr@{}}\toprule
&\multicolumn{3}{c}{Recovery (\%) at $\Delta t$}&\multicolumn{3}{c}{Delay (ms) to}&Recovery (\%)\\
\cmidrule(lr){2-4}\cmidrule(lr){5-7}
$V$ (\mmc)&20 ms&60 ms&150 ms&half&50~\mms&one $R$&at one $R$\\\midrule
40&7.3&3.0&4.8&---&---&174&7\\
50&7.9&5.4&38.7&173&158&123&24\\
60&7.7&17.9&79.8&106&92&90&36\\
70&13.7&49.0&94.0&61&41&62&51\\\bottomrule
\end{tabular}
\end{table}

At 20~ms after the first velocity minimum, the three smaller bubbles have each recovered 7--8\% of the preceding loss. Forty milliseconds later this percentage has decreased for the two smallest bubbles and more than doubled for the 60~\mmc{} bubble. At 150~ms the percentages for 40 and 50~\mmc{} differ by 34 percentage points. Applying the same calculation to the digitized plots gives 4, 38, 79 and 94\%, respectively. The choice of velocity record changes these percentages by at most 1.3 percentage points, compared with 34 points between the two smallest bubbles.

\subsection{Comparison after the same displacement}
If recovery were controlled by the downstream displacement of liquid relative to the bubble and the corresponding velocity scaled directly with rise velocity, the recovery percentages might agree more closely at equal normalized displacement. To test this hypothesis we define
\begin{equation}
 X_V(t)=\frac{1}{R}\int_{t_{\rm min}}^{t}U(t')\dd t'.
\end{equation}
The integral measures translation of the bubble as represented by the moving window. Liquid close to the interface follows its own path. When the window has travelled one radius, the four bubbles have recovered about 7, 24, 36 and 51\% of their respective losses (Fig.~\ref{fig:rec}(b)). The three larger bubbles reach half recovery after 1.99, 1.37 and 0.98 radii. The smallest has travelled 2.31 radii since its velocity minimum by the end of its record and has yet to reach half recovery.

One radius of travel takes between $0.31\lambda$ and $0.86\lambda$. Bubbles at the same relative displacement have therefore allowed different times for relaxation. Displacement alone cannot explain the recovery. To understand where the common early behaviour ends, we first calculate how far a spherical bubble in a linear viscoelastic liquid would follow the observed motion.

\FloatBarrier
\section{How far does the motion of a spherical bubble explain the transient?}
\label{sec:early}
\subsection{The instant of release}
For a sphere initially at rest in unbounded incompressible fluids the buoyancy-induced centroid acceleration is~\cite{Rel}
\begin{equation}
 a_B(0^+)=2g\frac{\rho_l-\rho_g}{\rho_l+2\rho_g}.
\end{equation}
The pressure field adjusts to satisfy the conditions on both sides of the accelerating interface. For air in this liquid the acceleration is close to $2g$. At release the liquid has zero rate of strain and the relaxed polymer carries no extra stress. Thus neither solvent nor polymer stress contributes to the initial acceleration in this bulk calculation. The first numerical sample, at about 0.018~ms, gives the window velocity. A derivative of the gas centroid at $0^+$ would additionally require the motion of the centroid relative to the window.

\subsection{The first peak for a sphere}
To assess the first velocity maximum in the absence of changes in the surface geometry, we consider a clean spherical bubble of negligible gas inertia and viscosity in an unbounded liquid. We retain unsteady liquid inertia and neglect momentum convection and surface deformation. In~\eqref{eq:A} take $\mathbf A$ and $\uu$ to be first-order perturbations of the relaxed state at rest. The advection of $\mathbf A$ and the products of $\mathbf L_\zeta$ with $\mathbf A$ are then second order. Since $f=1+O(\|\mathbf A\|)$, the linear relaxation term is $-\mathbf A/\lambda$. Multiplying by $G$ gives
\begin{equation}
 \partial_t\PP+\lambda^{-1}\PP=2\eta_p\mathbf D/\lambda .
\end{equation}
In the Laplace domain, with variable $s$, the viscosity therefore becomes $\eta^*(s)=\eta_s+\eta_p/(1+\lambda s)$. Solving the exterior unsteady Stokes problem with zero tangential stress at the bubble surface gives
\begin{equation}
\widehat U(s)=\frac{2g}{s[s+\mathcal K(s)]},\quad
 \mathcal K(s)=\frac{18\eta^*(s)}{\rho_l R^2}\frac{1+\Lambda_s}{3+\Lambda_s},\qquad
 \Lambda_s=R\sqrt{\rho_l s/\eta^*(s)} .
 \label{eq:sphere}
\end{equation}
For the time histories we invert the transform numerically. Subtracting the transform of the initial ramp gives the rapidly decaying integrand in
\begin{equation}
 U(t)=2gt+\frac{e^{ct}}{\pi}\int_0^\infty
 \mathrm{Re}\!\left\{e^{i\omega t}\left[\widehat U(s)-\frac{2g}{s^2}\right]\right\}\dd\omega,
 \qquad s=c+i\omega .\label{eq:inverse}
\end{equation}
We invert along $\mathrm{Re}\,s=c=15~\mathrm{s}^{-1}$, to the right of the singularities of $\widehat U(s)-2g/s^2$. These include the singularity at $s=0$ and the branch points introduced by the square root in $\Lambda_s$. Zeros of $s+\mathcal K(s)$ can also give poles. Appendix~\ref{app:lin} derives the hydrodynamic force opposing translation of a spherical bubble and describes the inversion. Even in a Newtonian liquid the unsteady motion of the surrounding fluid makes the resistance depend on the past motion of the bubble~\cite{Mei}. Here a second delay arises because polymer stress builds up as the liquid deforms. This delayed resistance can bring the acceleration through zero and slow the bubble down while the bubble is still spherical.

\begin{figure}[htbp]\centering%
\includegraphics[width=\linewidth]{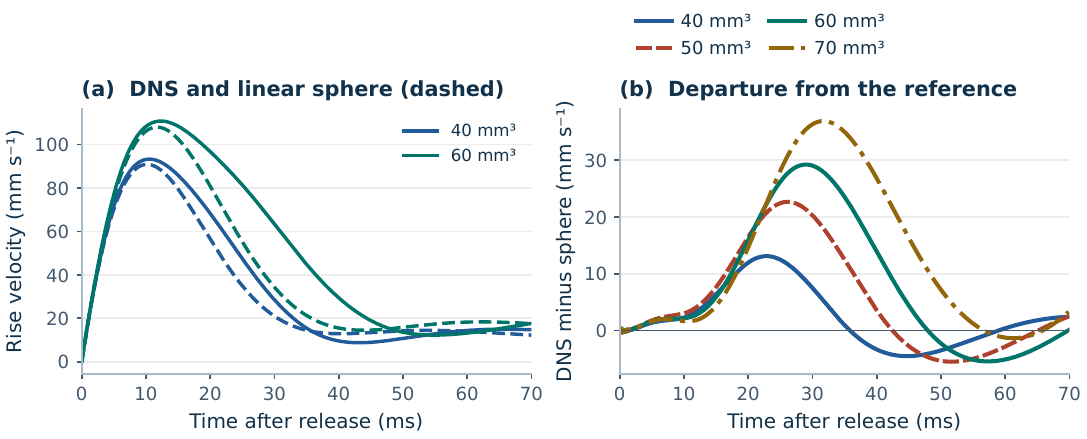}%
\caption{Bubble rise velocity after release. (a) Numerical window velocities (solid) and the inverse transform~\eqref{eq:inverse} for a spherical bubble (dashed) at 40 and 60~\mmc{}. The calculation uses the bubble radius and the material parameters in Table~\ref{tab:mat}, without fitting to the velocity histories. (b) DNS velocity minus the spherical prediction at each time for all four volumes.}\label{fig:release}\end{figure}
\begin{table}[htbp]\centering
\caption{Times and velocities at the first maximum and minimum of $U$ for a spherical bubble with the properties in Table~\ref{tab:mat}. The last column gives the time of the first DNS velocity minimum from the numerical output (Table~\ref{tab:turn}) divided by $t_\sigma$.}
\label{tab:early}
\begin{tabular}{rrrrrr}\toprule
$V$ (\mmc)& $t_{\rm peak}$ (ms)& $U_{\rm peak}$ (\mms)& $t_{\rm min}$ (ms)& $U_{\rm min}$ (\mms)& $t_{\rm min,DNS}/t_\sigma$\\\midrule
40 &10.2&90.9&40.3&12.9&3.84\\
50 &11.0&100.0&42.1&13.8&3.94\\
60 &11.7&108.1&43.9&14.5&3.99\\
70 &12.4&115.3&45.5&15.1&3.99\\\bottomrule
\end{tabular}
\end{table}

\subsection{Departure from spherical bubble motion during deceleration}
Using only the liquid properties and radius, the calculation gives peak velocities within 4~\mms{} of all four DNS peak velocities (Fig.~\ref{fig:release}(a,b) and Table~\ref{tab:early}). The discrepancy grows during deceleration. At 30~ms the 60~\mmc{} bubble is still rising at about 63~\mms{}, whereas the sphere has slowed to 34~\mms{}. The time of minimum velocity for the spherical bubble precedes the DNS velocity minimum by about 3~ms at 40~\mmc{} and 14~ms at 70~\mmc{}.

We first test the sensitivity of this difference to the viscosity. Interpreting 1.483~Pa\,s as the total viscosity gives $\eta_p=1.453$~Pa\,s. At 60~\mmc{} the peak changes from 108.1 to 108.9~\mms{} and the velocity at 30~ms from 34.3 to 35.9~\mms{}. This resolves less than 2~\mms{} of the 29~\mms{} discrepancy. The peak itself is sensitive to the solvent contribution because $\eta^*(s)$ tends to $\eta_s$ at high frequency. To isolate this effect we reduce $\eta_s$ to a water-like value of 0.001~Pa\,s while holding $\eta_0=1.513$~Pa\,s and $\lambda=0.203$~s fixed. The peak rises to 143.3~\mms{} and the velocity at 30~ms falls to 3.9~\mms{}. Both changes increase the disagreement with the DNS.

In the DNS, the first velocity minimum occurs between $3.84t_\sigma$ and $3.99t_\sigma$ in all four cases. This places all four velocity minima on the time scale of capillary deformation. The narrow range of radii at fixed surface tension leaves the scaling with $t_\sigma$ open. Convective inertia and nonlinear polymer response can also contribute to the departure from the linear solution. We now use the vertical images to determine how the bubble shape changes between the first maximum and minimum of the rise velocity.

\section{Rear deformation and the changing stress contributions}
\label{sec:rear}
\subsection{Elongation and rear slope over the common observation interval}
A bubble can elongate as a whole while its rear is still rounded. To distinguish these changes we use two measurements in each vertical section. The elongation $A$ is the axial height divided by the length of the horizontal chord through the centre of the initial circular section in the translating window. Let $z_b(x,t)$ be the height of the lower boundary in the $x$--$z$ section. We draw secants on this contour from the initial centreline ($x=y=0$) to $x=\pm\delta R$. The dimensionless rear slope is the magnitude of their mean vertical rise divided by the horizontal offset $\delta R$,
\begin{equation}
 Q_\delta(t)=\frac{\left|[z_b(-\delta R,t)+z_b(\delta R,t)]/2-z_b(0,t)\right|}{\delta R}.
 \label{eq:sec}
\end{equation}
We use $\delta=0.2$. For a sphere of radius $R$, $Q_{0.2}=(1-\sqrt{1-0.2^2})/0.2\simeq0.101$. A larger value indicates a sharper rear. The secants distinguish rounded tips with the same horizontal tangent and remain defined even for a cone.

\begin{figure}[htbp]\centering
\begin{minipage}[t]{.238\linewidth}\centering
{\footnotesize\sffamily\color{marine}(a) 40~\mmc{}, 10~ms\par}\vspace{1pt}%
\includegraphics[width=\linewidth]{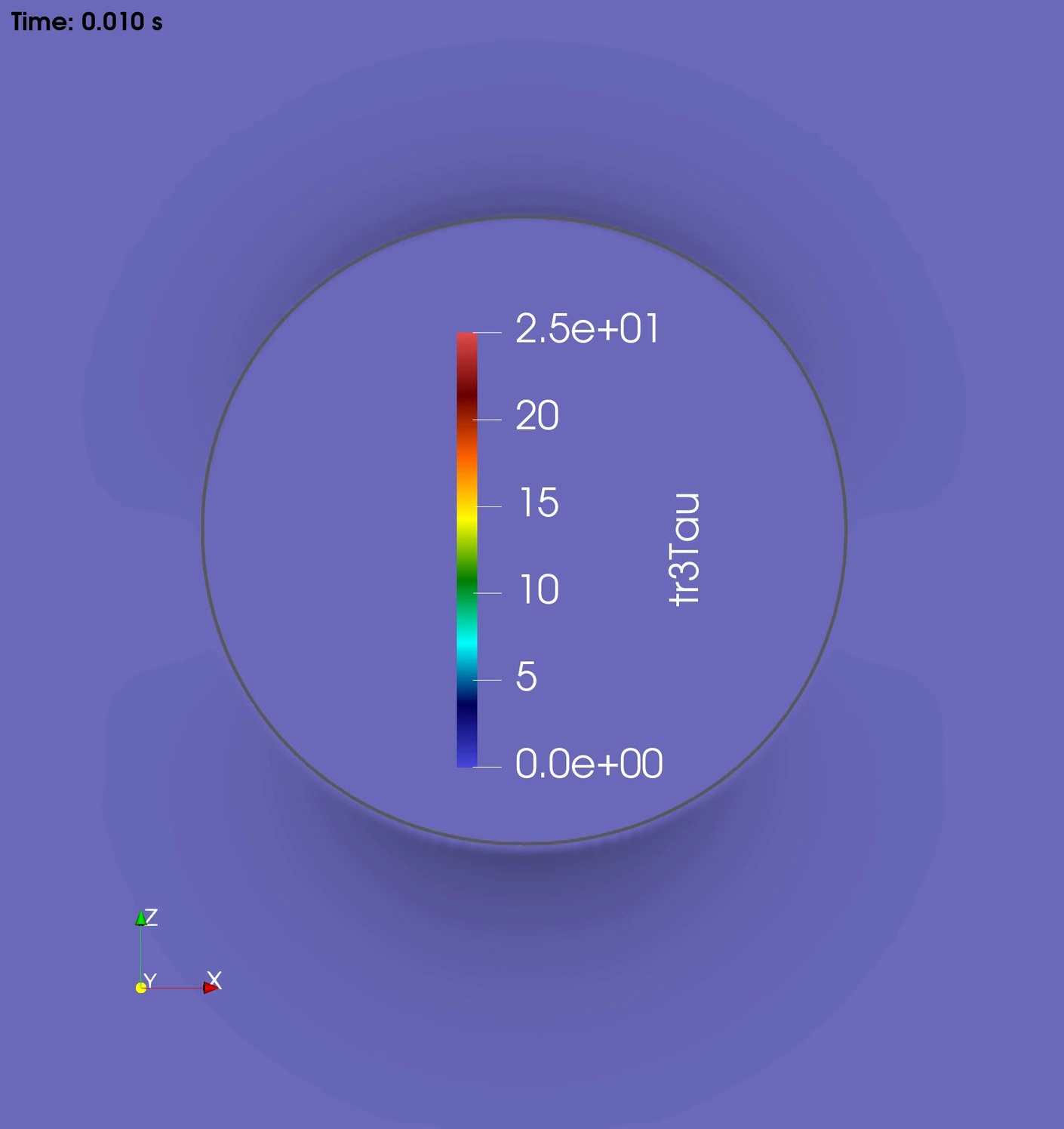}%
\end{minipage}\hfill%
\begin{minipage}[t]{.238\linewidth}\centering
{\footnotesize\sffamily\color{marine}(b) 40~\mmc{}, 30~ms\par}\vspace{1pt}%
\includegraphics[width=\linewidth]{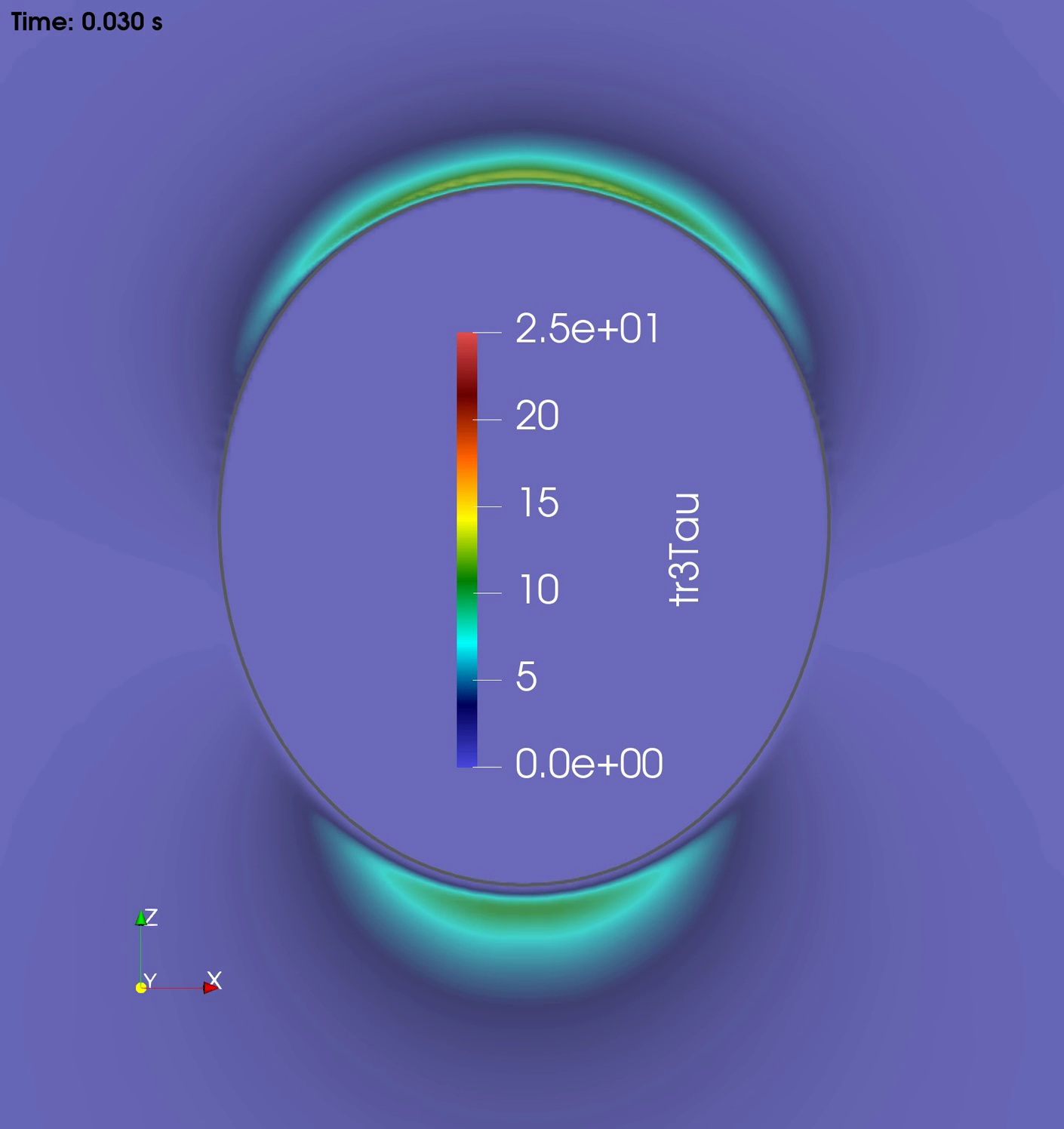}%
\end{minipage}\hfill%
\begin{minipage}[t]{.238\linewidth}\centering
{\footnotesize\sffamily\color{marine}(c) 40~\mmc{}, 56~ms\par}\vspace{1pt}%
\includegraphics[width=\linewidth]{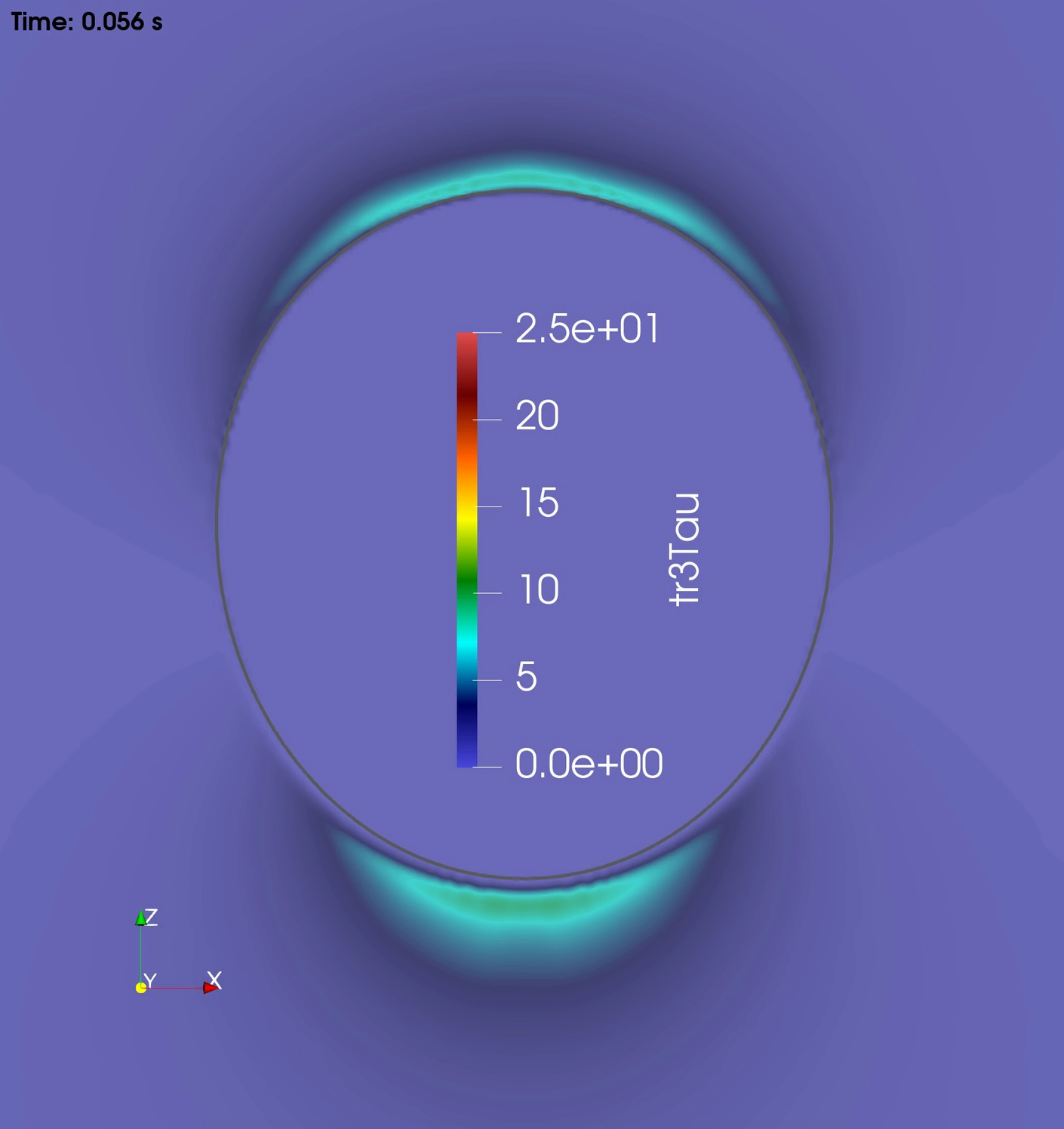}%
\end{minipage}\hfill%
\begin{minipage}[t]{.238\linewidth}\centering
{\footnotesize\sffamily\color{marine}(d) 40~\mmc{}, 114~ms\par}\vspace{1pt}%
\includegraphics[width=\linewidth]{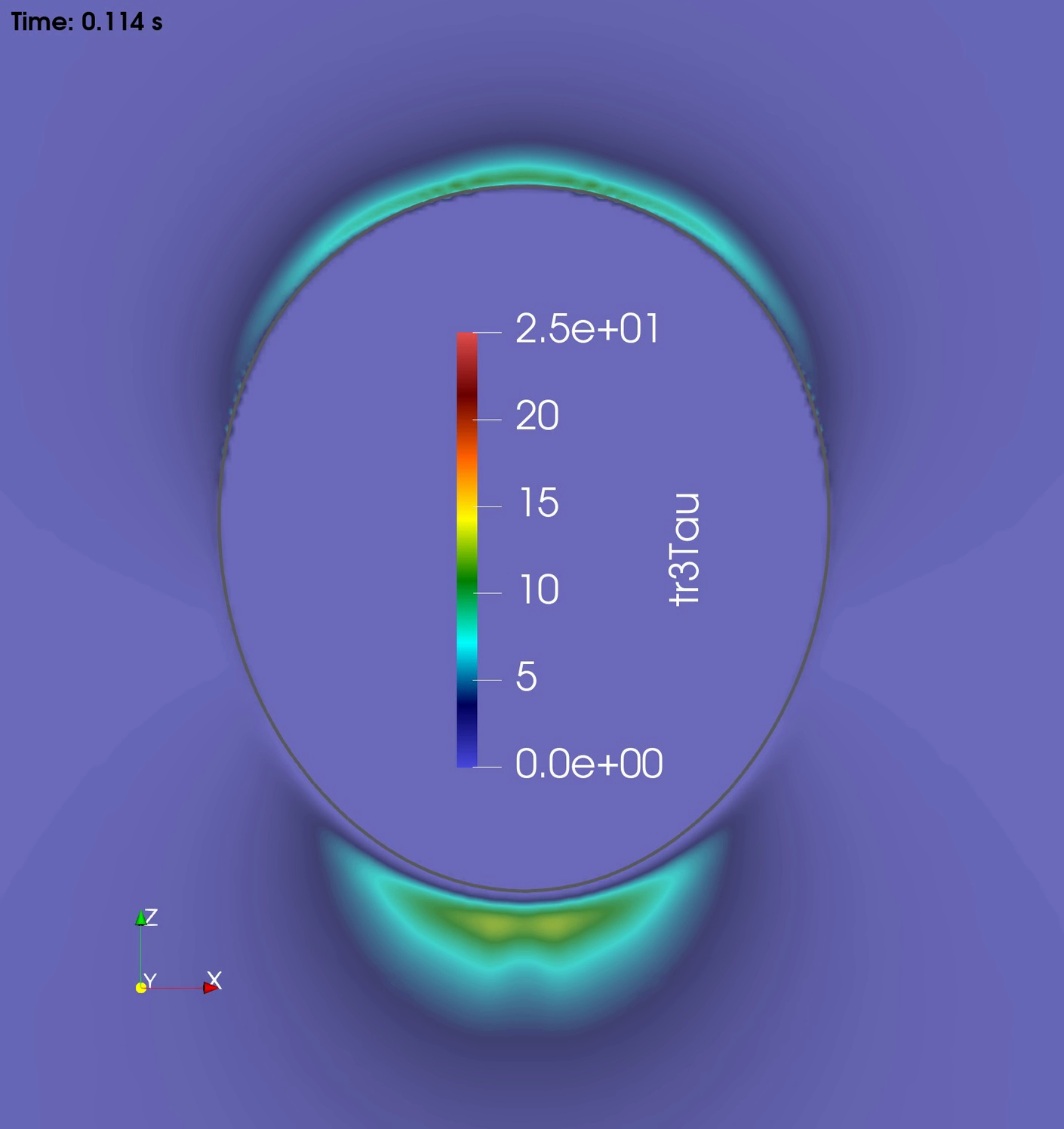}%
\end{minipage}\\[6pt]
\begin{minipage}[t]{.238\linewidth}\centering
{\footnotesize\sffamily\color{marine}(e) 60~\mmc{}, 12~ms\par}\vspace{1pt}%
\includegraphics[width=\linewidth]{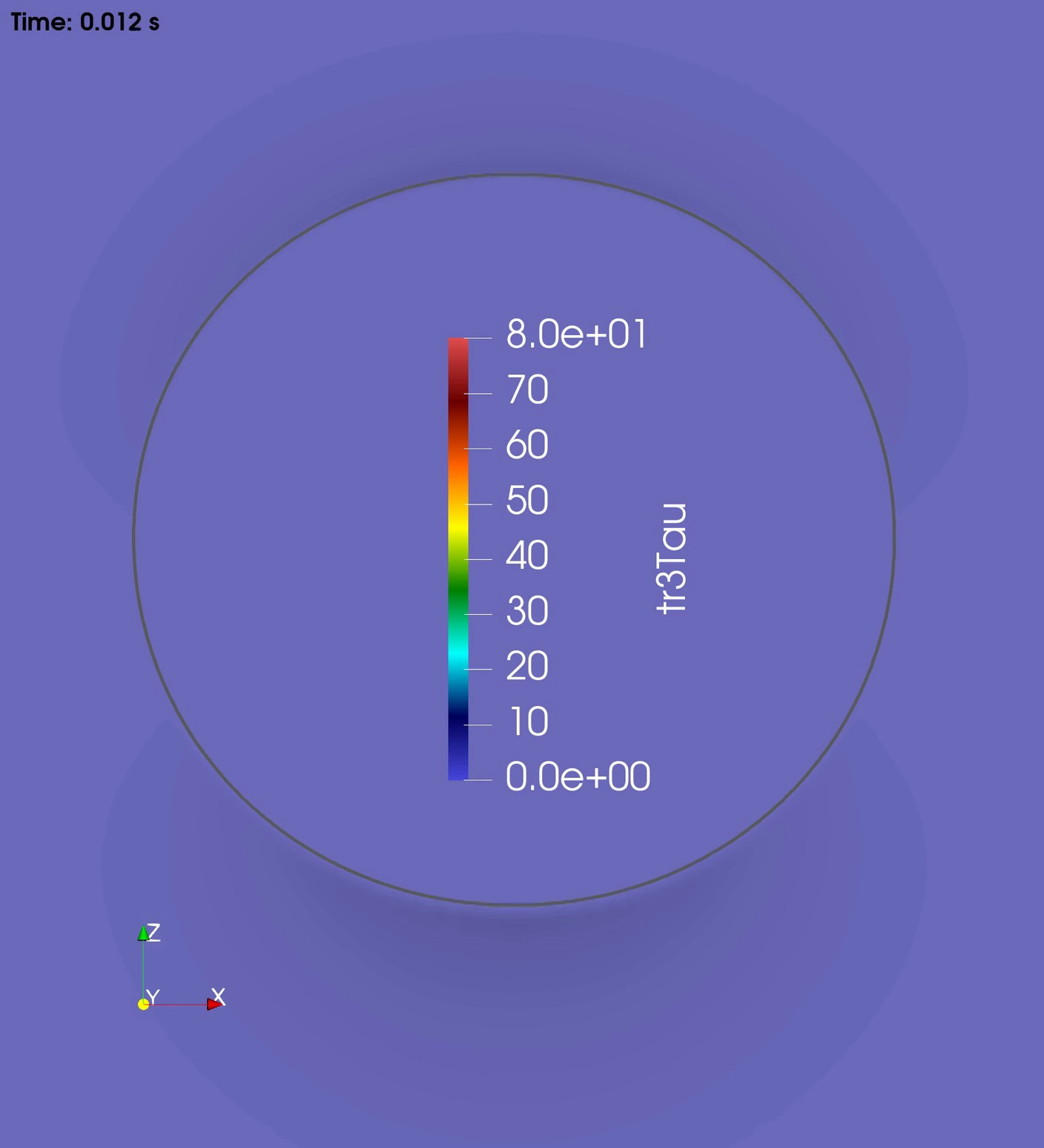}%
\end{minipage}\hfill%
\begin{minipage}[t]{.238\linewidth}\centering
{\footnotesize\sffamily\color{marine}(f) 60~\mmc{}, 30~ms\par}\vspace{1pt}%
\includegraphics[width=\linewidth]{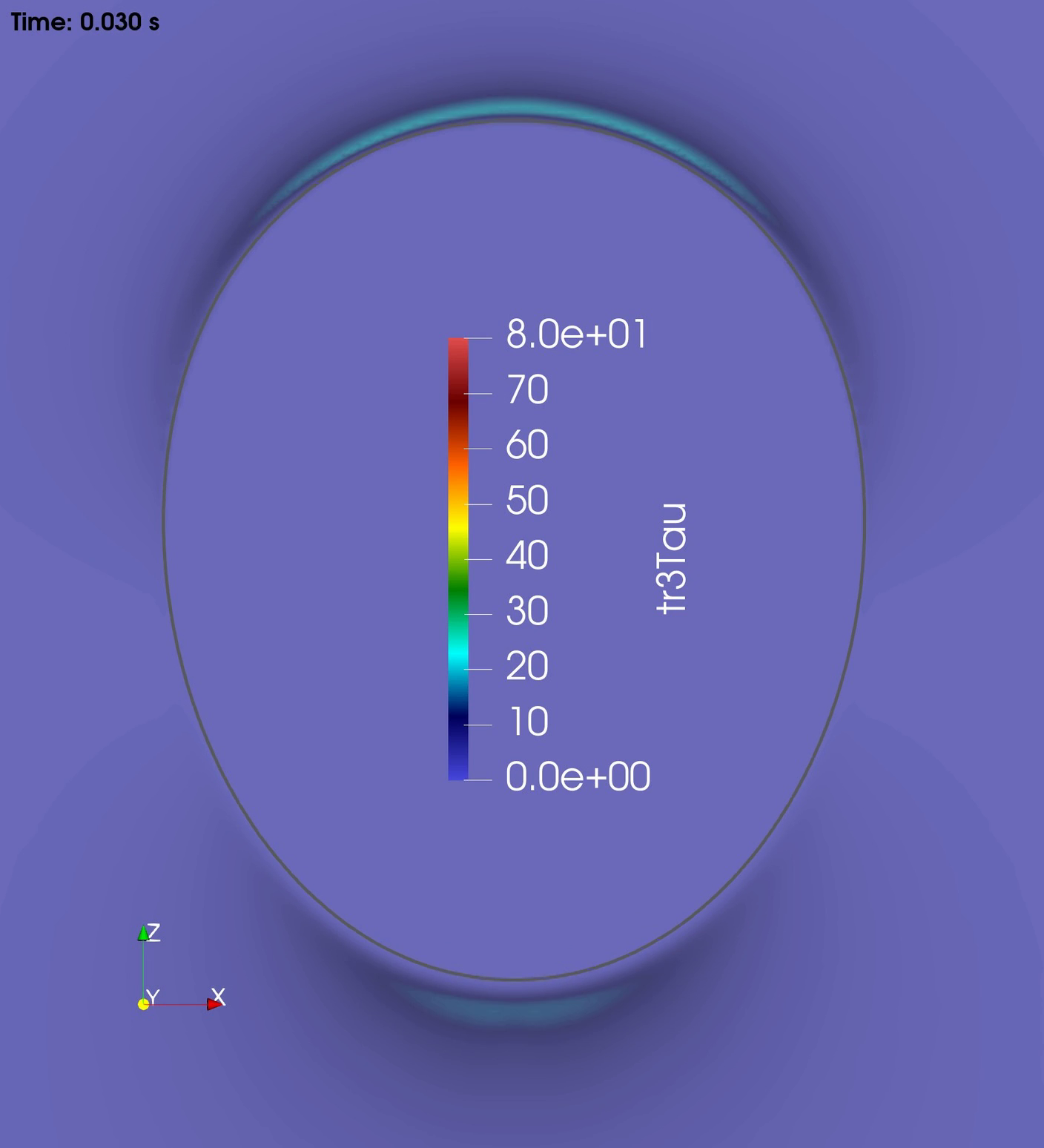}%
\end{minipage}\hfill%
\begin{minipage}[t]{.238\linewidth}\centering
{\footnotesize\sffamily\color{marine}(g) 60~\mmc{}, 56~ms\par}\vspace{1pt}%
\includegraphics[width=\linewidth]{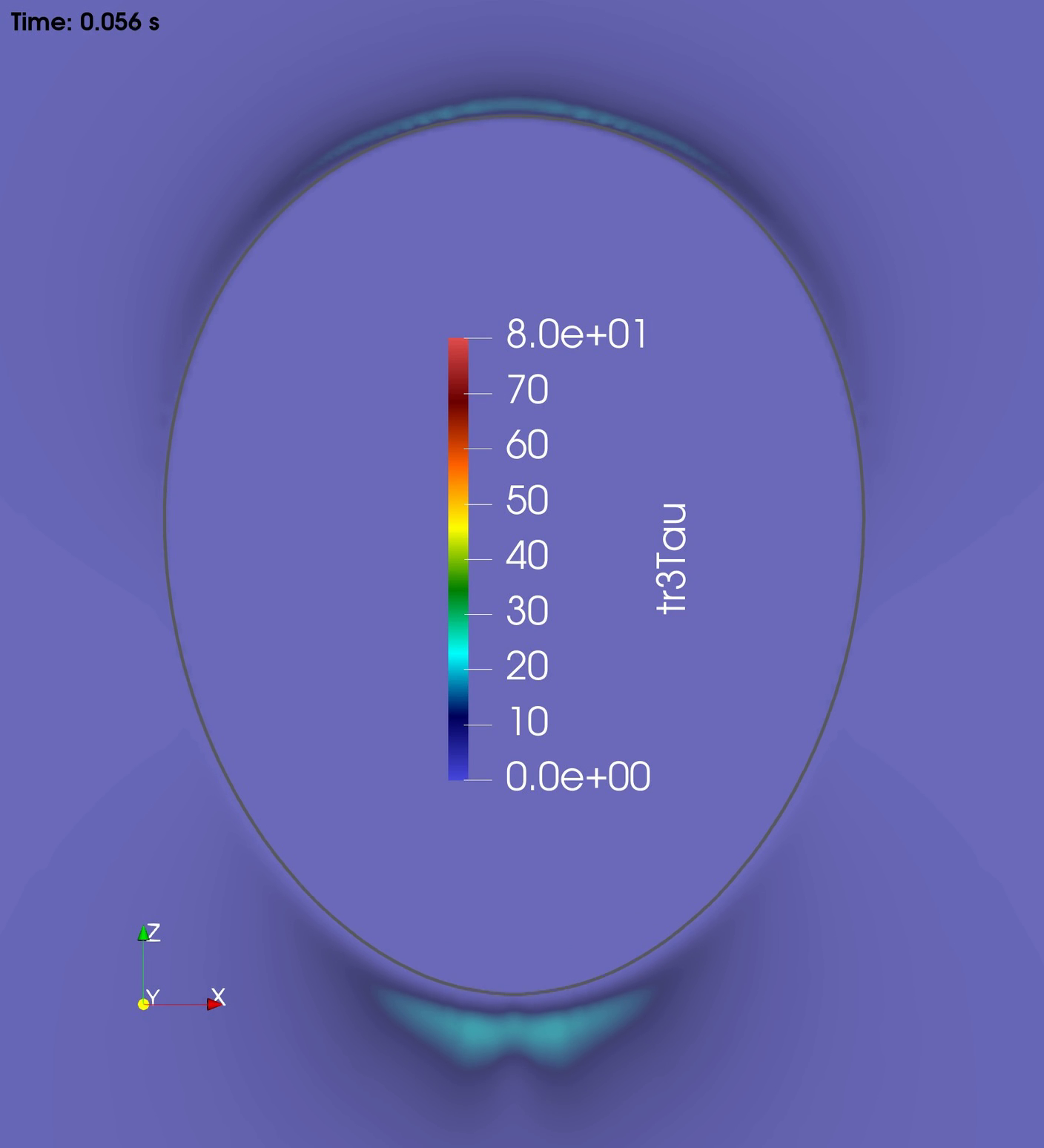}%
\end{minipage}\hfill%
\begin{minipage}[t]{.238\linewidth}\centering
{\footnotesize\sffamily\color{marine}(h) 60~\mmc{}, 114~ms\par}\vspace{1pt}%
\includegraphics[width=\linewidth]{figures/TransientBubbleRise_DNSTrace_V60Time114ms_20261231_163244_CET.png}%
\end{minipage}
\caption{Mean polymer normal stress $q$ near the first velocity peak (a,e) and at three later times common to both bubbles after release. The colour ranges are 0--25~Pa in the upper row and 0--80~Pa in the lower row. By 114~ms the field below the larger bubble has narrowed around the rear tip.}
\label{fig:earlyimages}\end{figure}

\begin{figure}[htbp]\centering%
\includegraphics[width=\linewidth]{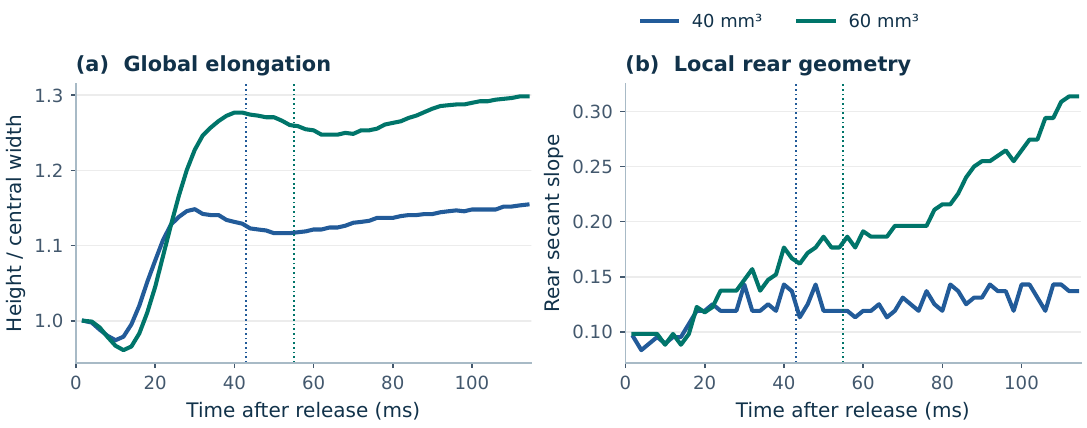}%
\caption{Elongation and rear slope in the common observation interval. The first maximum of elongation and the subsequent increase in rear slope describe different aspects of the deformation. Dotted lines mark the approximate times of the respective velocity minima. Small fluctuations in slope reflect the spatial resolution of the interface.}\label{fig:shape}\end{figure}

Near the first velocity peak both bubbles are slightly flattened, with $A=0.974$ and 0.961 for 40 and 60~\mmc{} (Figs.~\ref{fig:earlyimages} and~\ref{fig:shape}). During deceleration $A$ increases to about 1.15 at 30~ms and 1.28 at 40~ms, respectively. Consequently, the height-to-width ratio is already decreasing during the last 13--15~ms before each velocity minimum. The early flattening and development of stress near the front agree with the sequence described by Jo et al.~\cite{Jo}.

At 30~ms the rear slopes are still close. For the larger bubble the rear then continues to sharpen through the velocity minimum even as the overall elongation decreases. By 114~ms the slope is 0.314, more than twice the value of 0.137 for the smaller bubble. The larger bubble has developed a narrow central region of high $q$ behind its tip. Below the smaller bubble this region remains broad. Above the north pole of each bubble, the largest value of $q$ on the vertical axis still lies close to the interface.

\begin{figure}[htbp]\centering
\begin{minipage}[t]{.239\linewidth}\centering
{\footnotesize\sffamily\color{marine}(a) Extra, 40~\mmc\par}\vspace{1pt}%
\includegraphics[width=\linewidth]{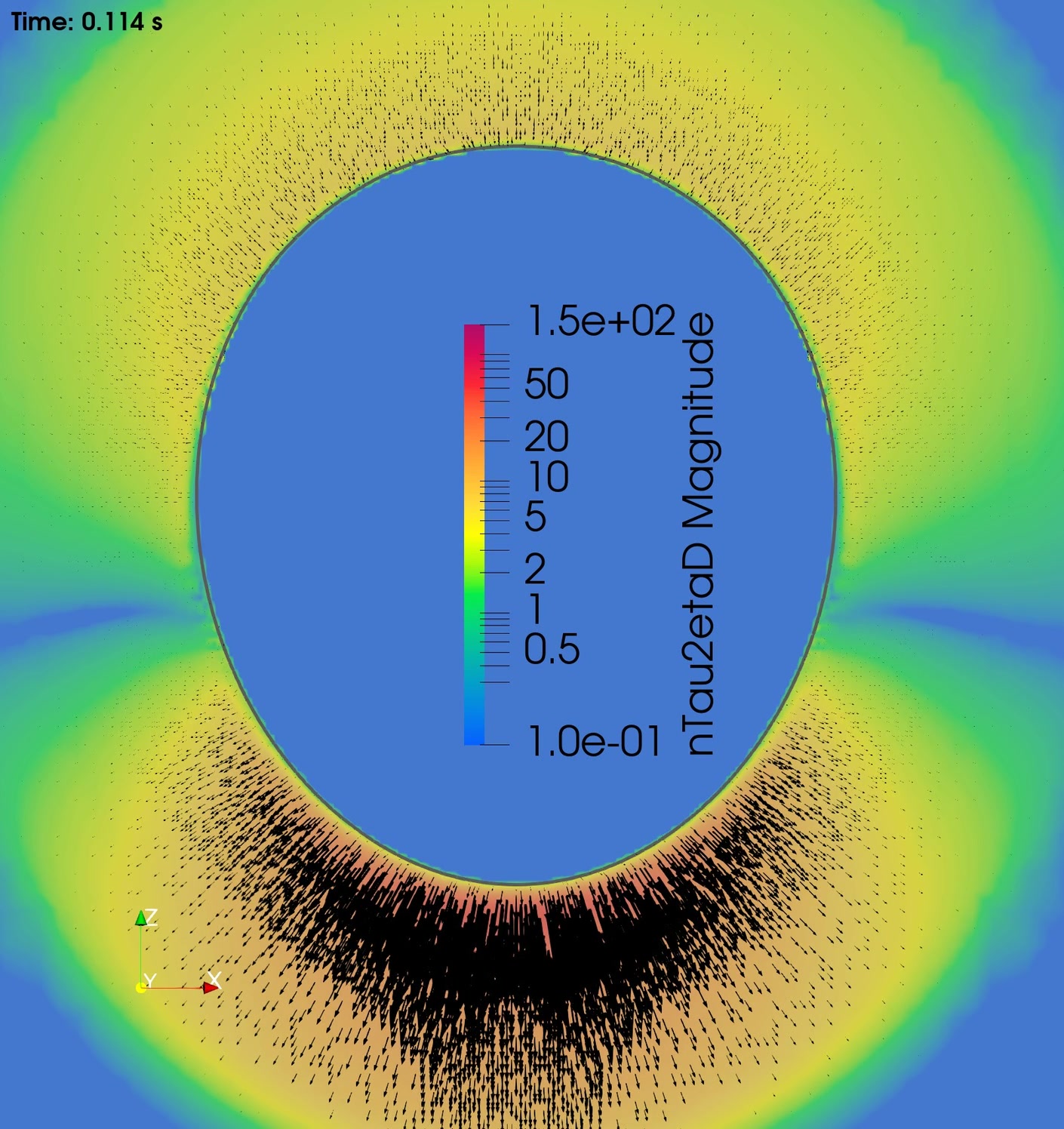}%
\end{minipage}\hfill%
\begin{minipage}[t]{.239\linewidth}\centering
{\footnotesize\sffamily\color{marine}(b) Extra, 60~\mmc\par}\vspace{1pt}%
\includegraphics[width=\linewidth]{figures/TransientBubbleRise_DNSField_Extra60t114ms_20261231_163244_CET.jpg}%
\end{minipage}\hfill%
\begin{minipage}[t]{.239\linewidth}\centering
{\footnotesize\sffamily\color{marine}(c) Total, 40~\mmc\par}\vspace{1pt}%
\includegraphics[width=\linewidth]{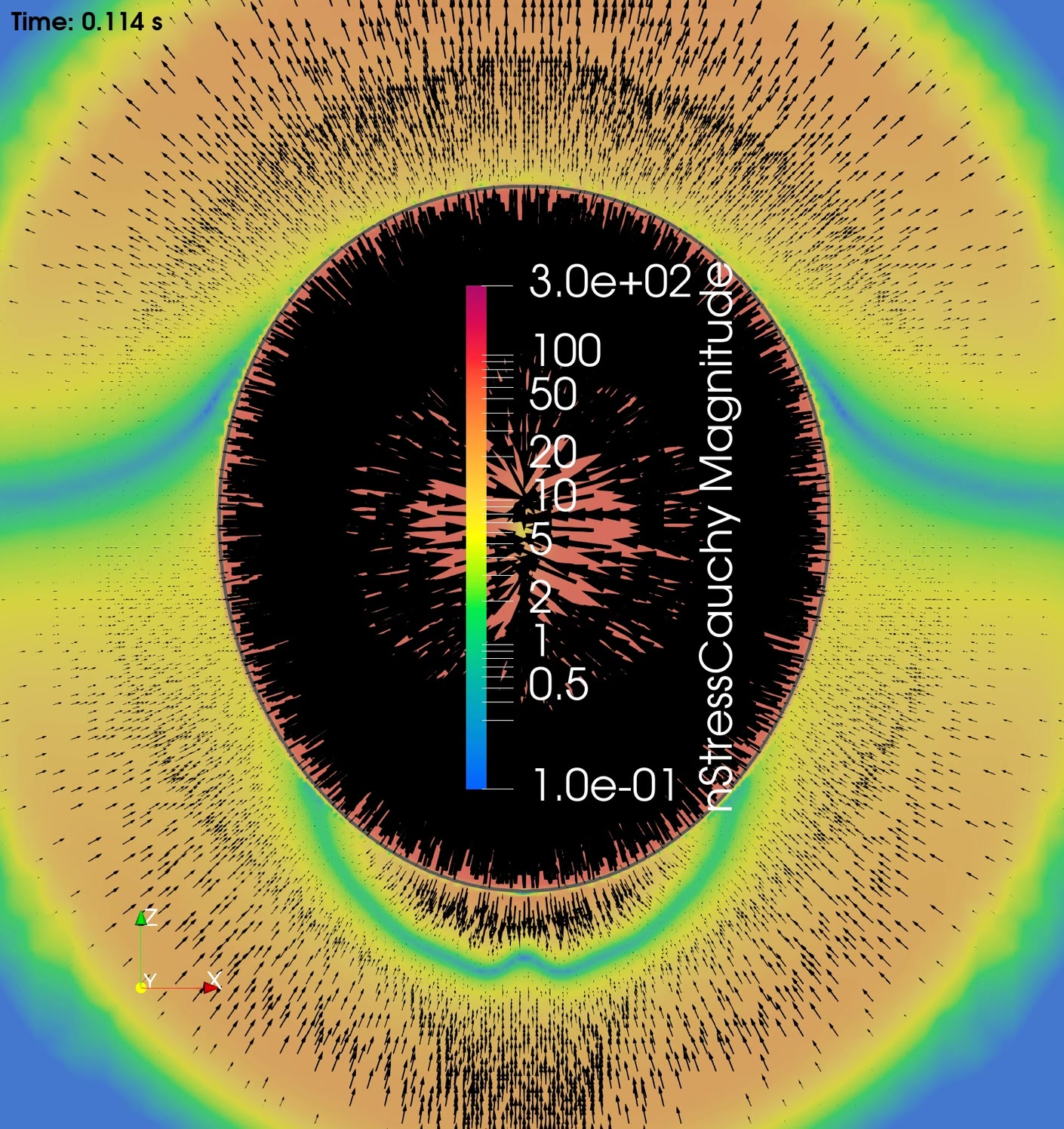}%
\end{minipage}\hfill%
\begin{minipage}[t]{.239\linewidth}\centering
{\footnotesize\sffamily\color{marine}(d) Total, 60~\mmc\par}\vspace{1pt}%
\includegraphics[width=\linewidth]{figures/TransientBubbleRise_DNSField_Cauchy60t114ms_20261231_163244_CET.jpg}%
\end{minipage}
\caption{Stress projections at 114~ms. The extra stress combines solvent and polymer stresses. The total stress includes pressure. The coloured background gives the magnitude in Pa on a logarithmic scale. The black arrows show the direction and vary in length with magnitude. Arrows can overlap, especially below the tip.}
\label{fig:114}\end{figure}

The region of high extra stress also narrows below the larger bubble (Fig.~\ref{fig:114}). Including pressure reveals a band curving around the protruding tip. We can now compare the evolution of the rear with the sign of the liquid velocity beneath it.

At 60~\mmc{} the vertical laboratory velocity on the vertical line through the initial bubble centre in the moving window, $0.20R$ below the moving tip, decreases from about $+10$~\mms{} at 54~ms to $-11$~\mms{} at 72~ms. It changes sign between 64 and 66~ms. At $0.45R$ below the tip the corresponding interval is 74--76~ms. Both reversals follow the first velocity minimum near 55~ms. The negative wake thus develops at these positions during recovery as the rear sharpens. These measurements leave open when downward flow first occurs elsewhere.

\subsection{Two passages through the same velocity}\label{sec:equal}
\begin{figure}[htbp]\centering
\begin{minipage}[t]{.238\linewidth}\centering
{\footnotesize\sffamily\color{marine}(a) 34~ms\par}\vspace{1pt}%
\includegraphics[width=\linewidth]{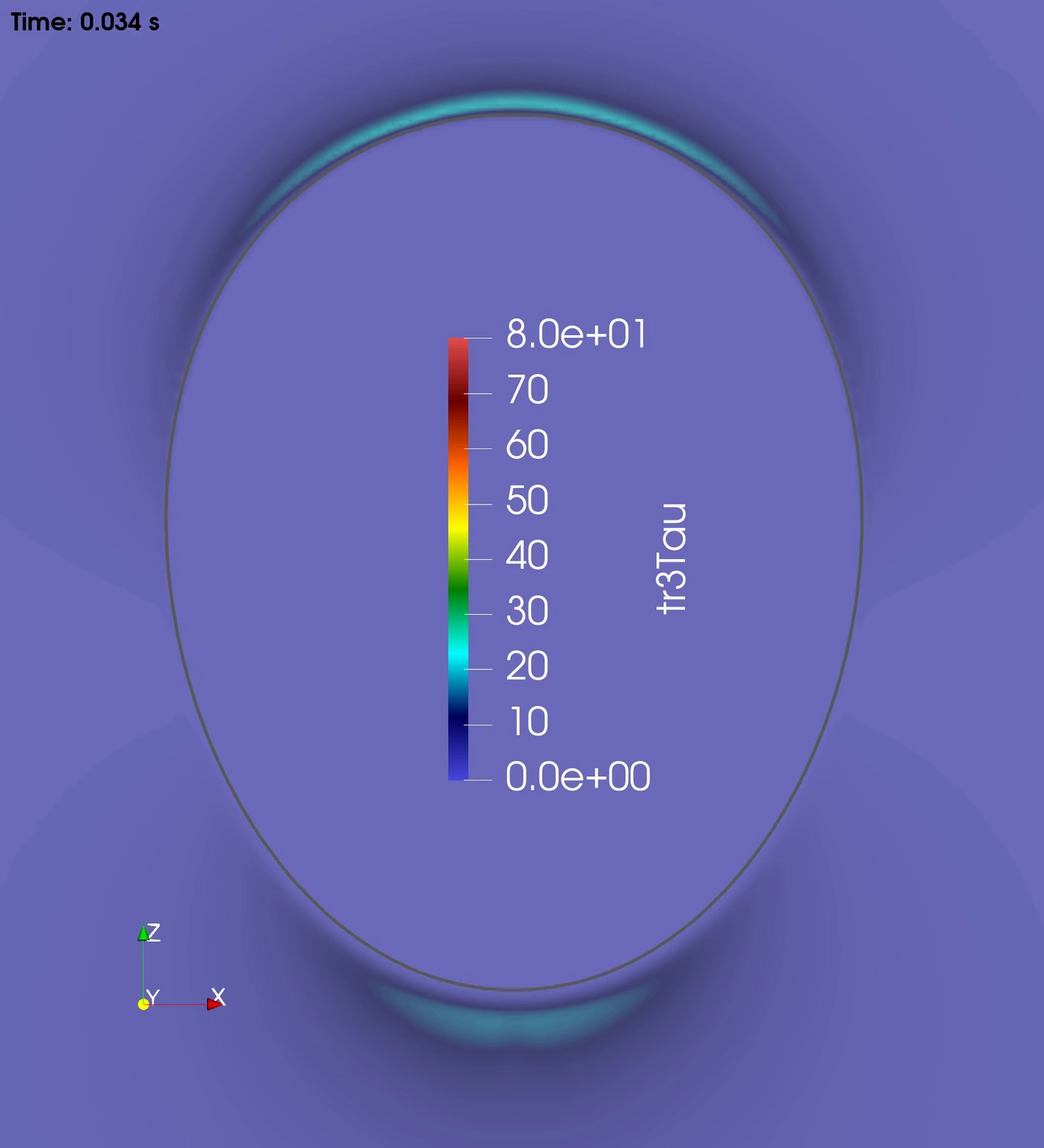}%
\end{minipage}\hfill%
\begin{minipage}[t]{.238\linewidth}\centering
{\footnotesize\sffamily\color{marine}(b) 148~ms\par}\vspace{1pt}%
\includegraphics[width=\linewidth]{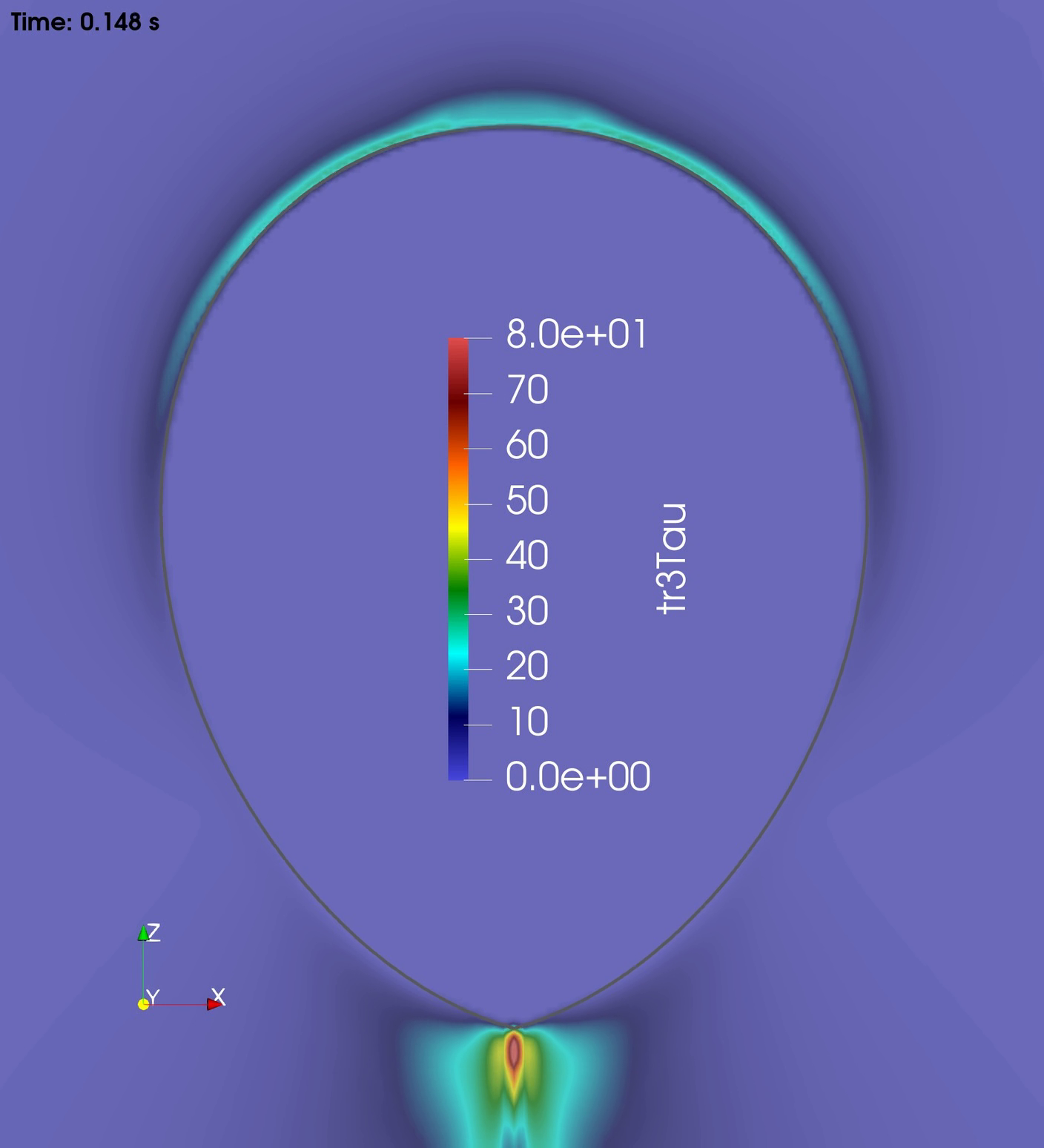}%
\end{minipage}\hfill%
\begin{minipage}[t]{.238\linewidth}\centering
{\footnotesize\sffamily\color{marine}(c) 30~ms\par}\vspace{1pt}%
\includegraphics[width=\linewidth]{figures/TransientBubbleRise_DNSTrace_V60Time30ms_20261231_163244_CET.png}%
\end{minipage}\hfill%
\begin{minipage}[t]{.238\linewidth}\centering
{\footnotesize\sffamily\color{marine}(d) 170~ms\par}\vspace{1pt}%
\includegraphics[width=\linewidth]{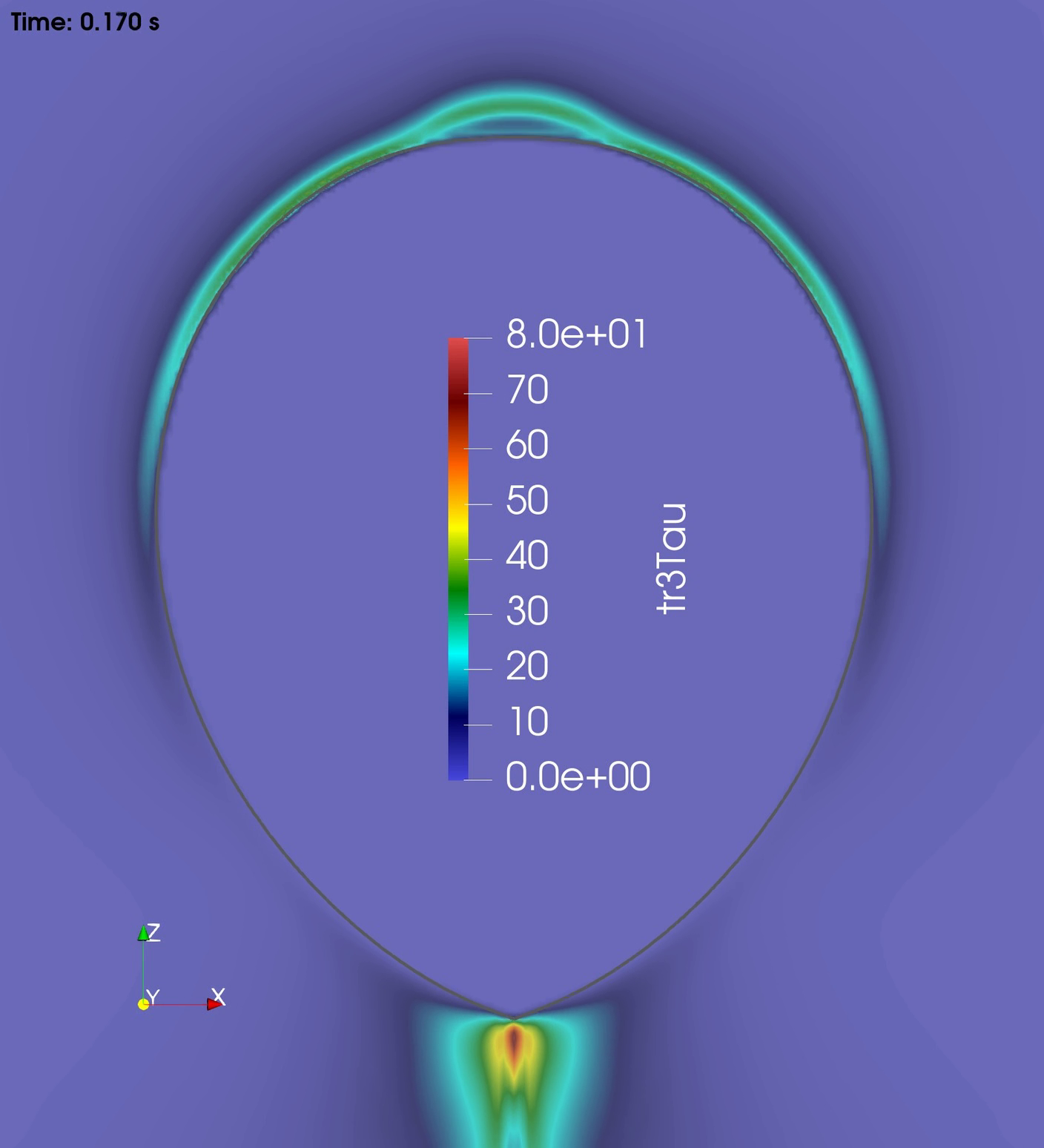}%
\end{minipage}\\[4pt]
\includegraphics[width=1\linewidth]{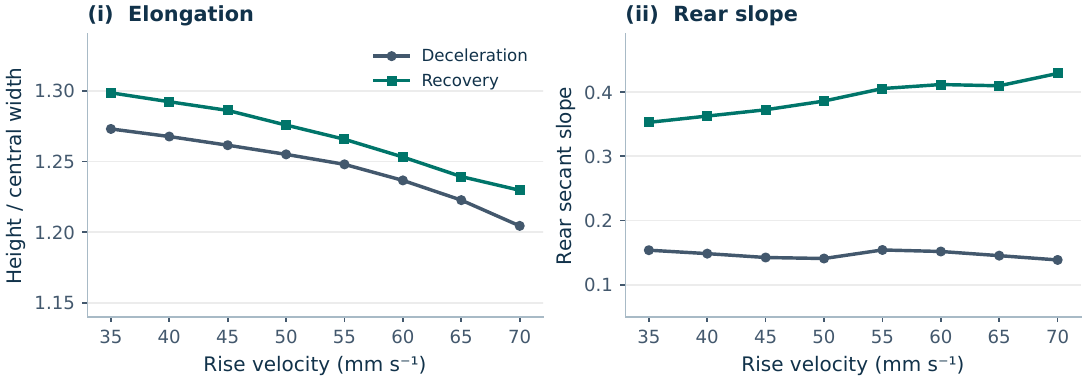}
\caption{Rear shape of the 60~\mmc{} bubble. Images (a,b) show nearly equal rise velocities (about 50~\mms{}) and (c,d) nearly equal elongations. Colours show the mean polymer normal stress $q$ (0--80~Pa). At matched velocities, the bubble has nearly the same elongation $A$ (i) but a sharper rear during recovery than during deceleration (ii). The rear slope $Q_{0.2}$ is the mean vertical rise of the lower contour from the axis to either side divided by the horizontal offset $0.2R$ (one fifth of the initial radius). For a sphere, $Q_{0.2}\simeq0.101$.}
\label{fig:pair}\end{figure}

The 40 and 60~\mmc{} bubbles differ in both rise velocity and rear shape. To separate these effects, we follow the 60~\mmc{} bubble through the same velocity twice. Using the digitized velocity curve and the corresponding images, we find that it crosses 50~\mms{} near 34~ms during deceleration and near 147~ms during recovery. The closest images, at 34 and 148~ms, correspond to about 49 and 51~\mms{} (Fig.~\ref{fig:pair}).

\begin{figure}[htbp]\centering%
\includegraphics[width=\linewidth]{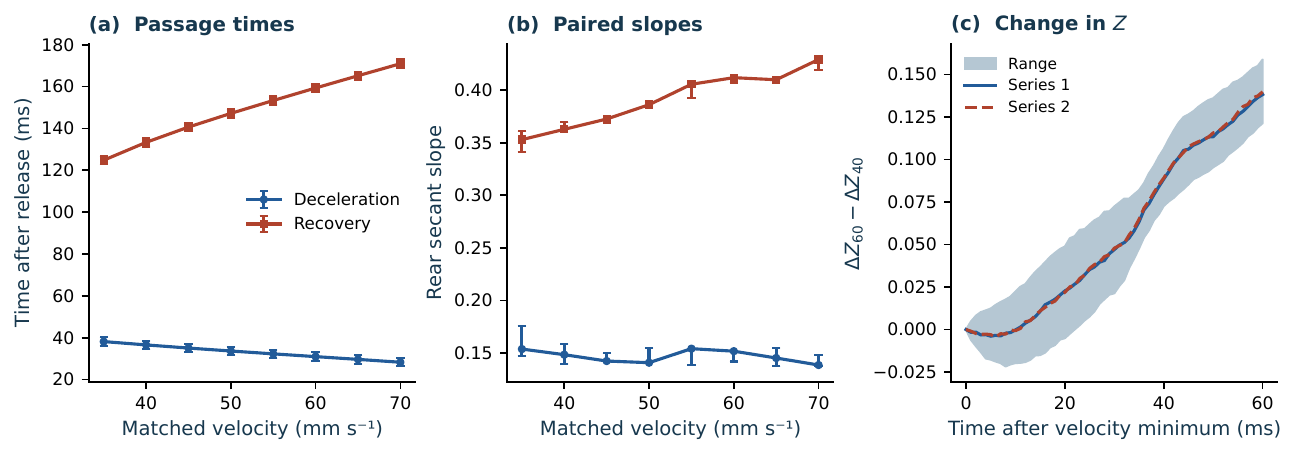}%
\caption{Sensitivity to the time assigned to each image. (a) Crossing times at each matched velocity at 60~\mmc{}. Each bar extends 2~ms before and after the interpolated time. (b) Rear slopes at the same crossings. Bars span the slopes read at the nominal time and at both shifted times. (c) Difference $\Delta Z_{60}-\Delta Z_{40}$ in normalized increments measured from each velocity minimum. The band spans independent 1~ms shifts up to $\pm2$~ms in the time of each velocity minimum and both pressure series introduced in Section~\ref{sec:contributions}.}\label{fig:sensitivity}\end{figure}

At the two crossings the interpolated elongations are almost equal, 1.255 and 1.276, yet the rear slope rises from 0.141 to 0.386. Replacing the plot readings by the numerical velocities gives 0.142 and 0.384, again a factor of 2.7. Repeating the comparison in steps of 5~\mms{} from 35 to 70~\mms{} changes $A$ by less than 3\% in each pair. The rear slope increases by a factor of 2.3 to 3.1. Figure~\ref{fig:sensitivity}(a) gives the two crossing times for each velocity. Moving each time independently by one frame in either direction leaves the slope ratio above 1.9 throughout this range (panel b).

The same distinction emerges when we choose two images solely by elongation, independently of the velocity readings. At 30 and 170~ms, $A$ is 1.228 and 1.233, respectively, while the slopes are 0.147 and 0.431. Appendix~\ref{app:measure} tests the effect of varying the secant width and crossing times.
Equal velocities with opposite accelerations exclude an autonomous law $\dot U=\mathcal F(U,V)$ for a bubble of fixed volume. Even at nearly equal elongation, the rear retains a clear signature of the preceding motion. The integrated stresses provide an independent way to compare the two passages.

\subsection{Pressure and extra stresses on the two passages}
\label{sec:contributions}
\begin{figure}[htbp]\centering
\includegraphics[width=.98\linewidth]{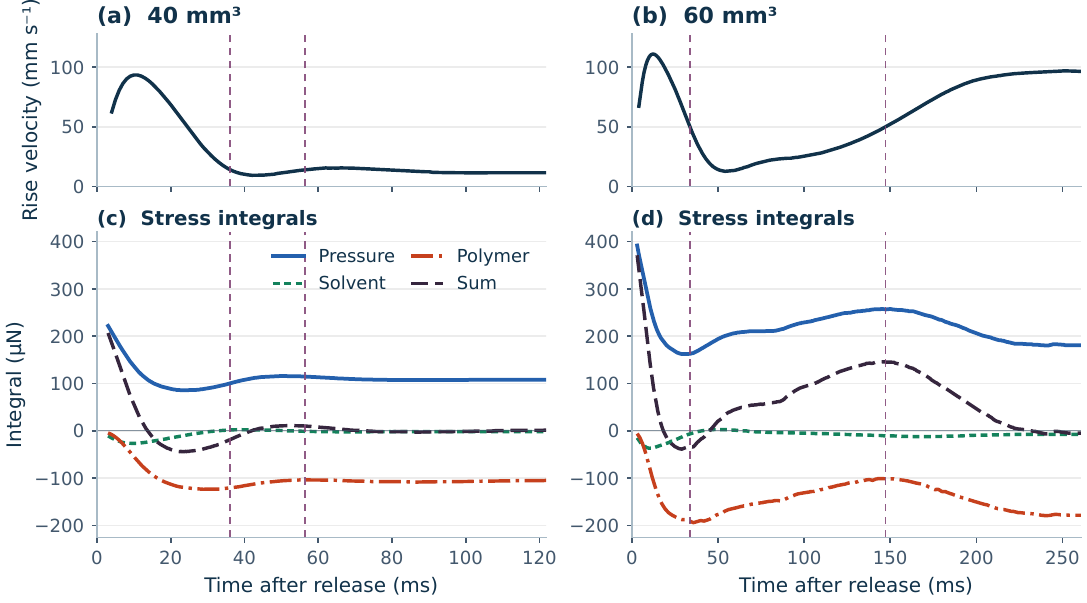}
\caption{Rise velocity and integrated stresses for the 40 and 60~\mmc{} bubbles. Panels (a,b) give the digitized velocity and (c,d) the pressure, solvent and polymer contributions and their sum after the late-time pressure adjustment (series~2). The vertical lines mark the two passages through 14 and 50~\mms{}, respectively. Each column covers the interval for which both records are available.}\label{fig:parts}
\end{figure}

Figure~\ref{fig:parts} places the three integrated stresses of~\eqref{eq:sum} alongside the rise velocity. Positive values correspond to upward forces on the region enclosed by $\alpha=0.90$. We have two records from the same simulations. Series~1 retains the original pressure integral. In series~2 the pressure integral was raised by a constant for each bubble, chosen to bring the sum of the three contributions to zero during nominally steady late rise. The median shifts read from the plots are 67~\microN{} at 40~\mmc{} and 145~\microN{} at 60~\mmc{} (Appendix~\ref{app:pressures}). Subtraction at two times cancels the shift. For each selected velocity we interpolate the 1~ms velocity readings to find the time when the bubble slows through that velocity and the time when it regains it. We then interpolate each force at these two times.
The solvent contribution reaches its minimum near 8--9~ms for 40~\mmc{} and 9--10~ms for 60~\mmc{}, just before the respective velocity peaks. The minimum of the pressure force follows during deceleration, near 24 and 30--31~ms. The polymer contribution is most negative near 28--31 and 35--36~ms (Table~\ref{tab:order}). Thus, in both cases it already opposes the rise less strongly by the time the bubble begins to accelerate again.

At 60~\mmc{} the bubble passes through 50~\mms{} at 33.6 and 147.2~ms. Between these times the pressure contribution increases by 94~\microN{} and the polymer contribution by 90~\microN{}, while the solvent contribution changes by $-4$~\microN{}. Before rounding the interpolated differences to the nearest micronewton, we obtain $+94.12$ and $+89.67$~\microN{} in series~2. They amount to 16.0 and 15.2\% of the displaced liquid weight, $\rho_l gV=589$~\microN{}. This common scale is independent of the pressure adjustment. The polymer integral remains negative, changing from about $-191$ to $-101$~\microN{}. The magnitude of the recorded polymer force thus falls by 47\%. By 240~ms the bubble is rising at about 96~\mms{} and the polymer contribution has again become more negative (Fig.~\ref{fig:parts}(d)).

Does the late-time adjustment also give the force responsible for acceleration throughout the transient? Suppose $S=S_0+m(U)\dot U$, with constant $S_0$ and inertia depending only on the instantaneous velocity. The mean of $S$ between any two passages through the same velocity must then equal $S_0$, because the integral of $m(U)\,\dd U$ vanishes. For the 60~\mmc{} bubble, the mean for the 50~\mms{} interval exceeds that for 20~\mms{} by 37.5 and 37.6~\microN{} in series~1 and~2, respectively. The difference persists when we vary the crossing times (Appendix~\ref{app:offset}). The integrals quantify changes in loading. To relate them to acceleration, one must also account for the liquid enclosed by the moving surface and for momentum crossing it.

\subsection{Rise velocity and the sum of the vertical forces during recovery}
\label{sec:ph}
\begin{figure}[htbp]\centering%
\includegraphics[width=\linewidth]{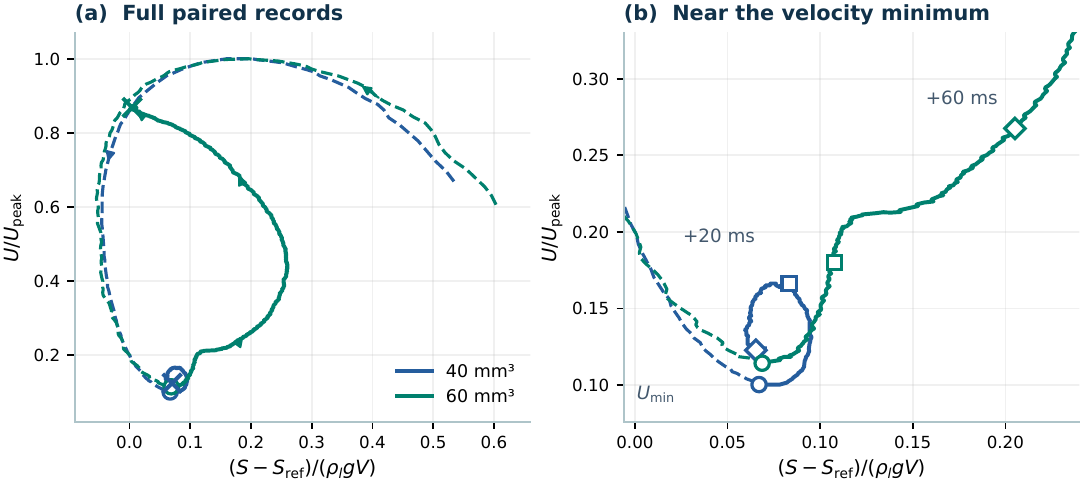}%
\caption{Scaled rise velocity plotted against the change in the sum of vertical forces (series~1) for 40 and 60~\mmc{}. (a) Dashed curves run to the first velocity minimum and solid curves continue to the last paired reading (cross). (b) The enlargement marks the velocity minimum (circle) and the states 20~ms (square) and 60~ms (diamond) later.}\label{fig:phase}\end{figure}

We now plot the bubble rise velocity against the change in $S=S_{\rm press}+S_s+S_{\rm pol}$, pairing readings at the same time. This comparison shows whether the two volumes differ primarily during the initial slowdown or during the recovery. To remove any constant offset in each stress record we subtract the value at a common fraction of peak velocity on the descending part of the curve. With the displaced liquid weight as the force scale, the coordinates are
\begin{equation}
Y(t)=\frac{U(t)}{U_{\rm peak}},\quad
 Z(t)=\frac{S(t)-S(t_{\rm ref})}{\rho_l gV},\qquad
 U(t_{\rm ref})=0.2\,U_{\rm peak},\quad t_{\rm peak}<t_{\rm ref}<t_{\rm min} .
 \label{eq:phase}
\end{equation}
Using the original series~1 and $S_{\rm ref}=S(t_{\rm ref})$ in Fig.~\ref{fig:phase}, the reference times are about 34 and 43~ms, and the respective weights are 393 and 589~\microN{}. Both curves pass through $(Z,Y)=(0,0.2)$ by construction. A bias that varies in time survives the subtraction.

During deceleration the curves in Fig.~\ref{fig:phase}(a) remain close. At $Y=0.3,0.4,\ldots,0.9$ the largest difference in $Z$ is 0.012, or 0.020 with series~2 after the shift. Even at the velocity minima the coordinates are still close, $(0.067,0.100)$ and $(0.069,0.114)$.

Both curves then turn upwards (Fig.~\ref{fig:phase}(b)). Within 60~ms the smaller bubble has completed a small loop and lies near $(0.065,0.123)$. The larger bubble has reached $(0.205,0.268)$ and continues to higher velocities. At high velocity its stress sum begins to decrease again (Fig.~\ref{fig:phase}(a)).

To quantify the separation independently of the reference time, define $\Delta Z_V(\Delta t)=Z(t_{\rm min}+\Delta t)-Z(t_{\rm min})$ for each volume. At $\Delta t=60\ms$, $\Delta Z_{60}-\Delta Z_{40}$ is 0.138 in series~1 and 0.140 in series~2. For each bubble we assign the velocity minimum to one of five times within $\pm2$~ms of the nominal value, in 1~ms steps. Over the 25 pairs of times and both records, the difference at 60~ms remains positive, between 0.12 and 0.16 (Fig.~\ref{fig:sensitivity}(c)).

These observations separate the start of the rebound from the subsequent divergence of the rise velocities. At both volumes the integrated polymer stress offers less resistance before acceleration resumes. Where on the bubble can this change originate?
\FloatBarrier
\section{Transport and relaxation of polymer deformation}\label{sec:mechanisms}
A tensile polymer stress can oppose rise on one part of the bubble and favour it on another. We first estimate how far a liquid element can travel by the first velocity minimum. We then examine how circumferential tension can do work on the surrounding flow.

\subsection{Transport distance before the rebound}

\begin{figure}[htbp]\centering%
\includegraphics[width=\linewidth]{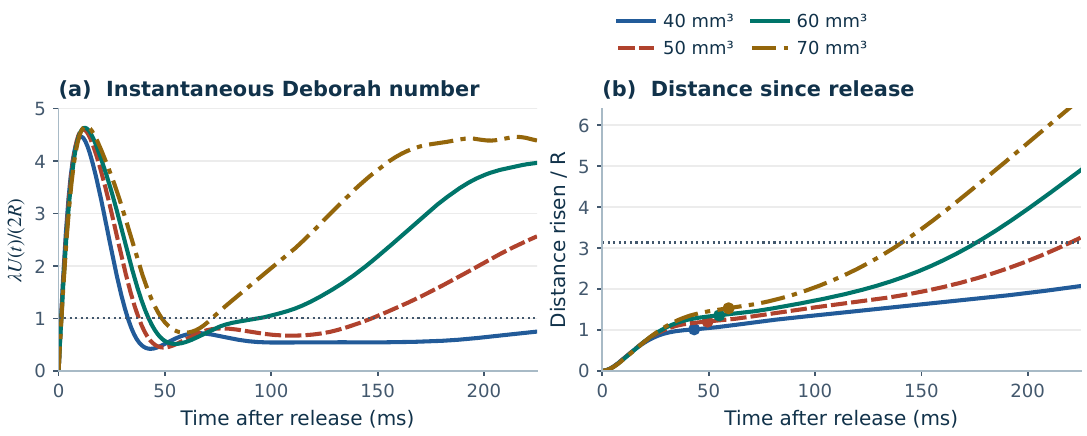}%
\caption{Two kinematic diagnostics. (a) Instantaneous substitution in the steady convective Deborah number. (b) Accumulated displacement in radii from release, integrated from rest using the numerical velocity records. Dots indicate the first velocity minima. The line at 3.13 marks the distance required for travel from $5^\circ$ to $90^\circ$ under the assumed surface law with $c=1$.}\label{fig:transport}\end{figure}

In the steady near-surface analysis of~\cite{Mol} the convective Deborah number $\lambda U_T/(2R)$ compares a relaxation time with a travel time scaled by the terminal velocity $U_T$. Substitution of the instantaneous window velocity $U$ for $U_T$ gives values between 4.47 and 4.66 at the first peak across the four volumes (Fig.~\ref{fig:transport}(a)). The corresponding range is between 0.42 and 0.73 at the first velocity minimum. The instantaneous ratio thus exceeds unity at the first maximum even for 40~\mmc{}. At this stage polymer stretch is still building up along the path. The instantaneous ratio therefore cannot serve as a criterion for sustained fast rise.

A second diagnostic tests whether a specified surface element could have reached the equator by a particular event. Consider a sphere and the tangential law $R\dot\theta=cU(t)\sin\theta$. The polar angle is measured from the north pole. For constant $c$ integration gives
\begin{equation}
 \mathcal A(t_0,t)=\frac{c}{R}\int_{t_0}^t U(t')\dd t'
 =\ln\frac{\tan[\theta(t)/2]}{\tan[\theta(t_0)/2]} .
 \label{eq:path}
\end{equation}
Here $c=1/2$ describes the tangential surface velocity of a clean gas sphere in steady creeping flow. We also prescribe the values 1 and 1.25 to examine faster transport. This estimate concerns the path of a liquid element. A stress maximum can move at a different rate.

From $5^\circ$ to the equator the required $\mathcal A$ is $\ln\cot(2.5^\circ)\simeq3.13$. By the first velocity minimum the integrated travel in Fig.~\ref{fig:transport}(b) amounts to about 1.0, 1.2, 1.35 and 1.53 radii, respectively. Even for the fastest assumed surface transport, $c=1.25$, the largest value of $\mathcal A$ is only $1.25\times1.53\simeq1.91$. For initial angles of $15^\circ$ and $60^\circ$ the required integrals are 2.03 and 0.55, respectively. Under these kinematic assumptions, material originating near the pole cannot reach the lower hemisphere before the first velocity minimum. A liquid element initially at $60^\circ$, however, has a much shorter journey and could already have crossed the equator. Resistance can also weaken while an element is still on the upper half.

A circumferential line element of angular width $\dd\varphi$ has length $R\sin\theta\dd\varphi$. It therefore lengthens by about 15\% from $60^\circ$ to the equator and shortens to its original length by $120^\circ$. Even when these endpoint lengths agree, relaxation acts throughout the passage. The accumulated relaxation $\int f(\CC(t'))\dd t'/\lambda$ depends on the history of the liquid element. The bubble displacement alone cannot specify it.

\subsection{Stored energy and the sign of the polymer work}
For the exponential Phan-Thien--Tanner model of Section~\ref{sec:constitutive}, the free energy per unit liquid volume is
\begin{equation}
 \psi=\frac{G}{2(1-\zeta)}
       (\tr\CC-\ln\det\CC-3).
\end{equation}
Contracting~\eqref{eq:eptt} with $G(\mathbf I-\CC^{-1})/[2(1-\zeta)]$ gives the balance below. The antisymmetric part of $\mathbf L$ rotates the principal directions but leaves the eigenvalues of $\CC$ unchanged. Its contribution to the rate of stored energy therefore vanishes. We obtain
\begin{align}
 D_t\psi&=\PP:\mathbf D-\mathcal D_p,\label{eq:work}\\
 \mathcal D_p&=\frac{G f}{2\lambda(1-\zeta)}
 \tr(\CC+\CC^{-1}-2\mathbf I)\geq 0 .
\end{align}
For each eigenvalue $\nu>0$ of $\CC$, the contribution to $\tr(\CC+\CC^{-1}-2\mathbf I)$ is $(\nu-1)^2/\nu\geq0$. Hence relaxation can only dissipate stored energy. Where $\PP:\mathbf D>0$, the liquid does work on the polymer. Where $\PP:\mathbf D<0$, the polymer does work on the liquid. A decrease in $\psi$ alone does not establish the latter sign, since relaxation dissipates energy. The energy balance of a fixed region also includes transport across its boundary. The trace alone does not determine the determinant required to evaluate $\psi$.

Let $r_\perp$ be the distance from the vertical axis of symmetry and $u_r$ the radial velocity. In axisymmetric flow without swirl the polymer stress power includes $\polyhoop u_r/r_\perp$. Along a converging portion of the flow, a tensile circumferential stress can make a negative contribution. How can this circumferential tension affect vertical motion? The tensor $\polyhoop\mathbf e_\varphi\otimes\mathbf e_\varphi$ has zero traction on an axisymmetric surface whose normal lies in a meridional plane. The divergence of this tensor nevertheless contains the inward radial term $-\polyhoop\mathbf e_r/r_\perp$. This contribution redistributes momentum in the liquid and can alter the pressure and meridional stresses at the interface. The comparable changes of the pressure and polymer integrals on the two 50~\mms{} passages are compatible with such coupling. These surface integrals give vertical forces in newtons. To determine whether the polymer supplies energy to the flow we need the local stress power $\PP:\mathbf D$ in watts per cubic metre. Its sign cannot be inferred from either force.

\subsection{Can transport on a sphere sustain two rise velocities?}\label{sec:sphericaltransport}
The scalar model in Appendix~\ref{app:scalar}, Eqs.~\eqref{eq:scalar} and~\eqref{eq:scalardef}, tests whether advection and relaxation alone can give two steady velocities at one volume. Consider a spherical bubble moving under buoyancy, linear drag and resistance from a scalar measure of polymer deformation near its surface~\cite{ICMF}. We transport this deformation with the angular velocity $(U/R)\sin\theta$ and let it relax on the time scale $\lambda$. Its local production is proportional to $U\cos\theta$ or, in a second version, to $U\max(\cos\theta,0)$. A separate factor $\cos\theta$ in the force integral makes positive deformation resist rise above the equator and assist rise below it.

For a radius of 2.45~mm the first version gives a velocity maximum near 95~\mms{} at 11~ms and a velocity minimum near 4~\mms{} at 51~ms. Yet for either production law the steady resistance increases strictly with velocity (Appendix~\ref{app:scalar}). Thus each radius admits only one positive steady velocity in this model. Reproducing the first rebound alone is insufficient to explain the coexistence of slow and fast steady rise at the same bubble volume. We next allow shape to affect transport and account for the replacement of stretched liquid around the bubble.

\FloatBarrier
\section{A reduced model for the rebound and sustained rise}
\label{sec:coupled}
All four bubbles accelerate again after the first minimum of their rise velocity $U$. Only the three larger ones go on to rise rapidly. What allows the acceleration to become positive again, and what sustains the subsequent motion? The spherical model of Appendix~\ref{app:scalar} already gives a rebound, yet it admits only one steady rise velocity at each volume. We therefore examine the two processes separately.

Consider the 60~\mmc{} bubble as it passes through 50~\mms{} during deceleration and again during recovery. Its height-to-width ratio is nearly the same on both occasions. Its rear has sharpened and the polymer exerts less downward force on the second passage (Section~\ref{sec:contributions}). To predict the acceleration we need to know how much deformation the liquid has retained and where that deformation lies.

We follow two histories. A signed strain $y$ travels with liquid passing along the bubble from the upper flank towards the rear. A second variable $\Pi$ measures the deformation retained in the surrounding liquid as deformed liquid leaves and fresh liquid enters. Both affect the rise velocity and the shape of the bubble. In turn, the velocity and shape determine how rapidly deformation travels along the surface. We test whether this coupling, together with a velocity-dependent rate of replacement of liquid, can account for the separation of the rise histories.

Each reference calculation starts with a spherical bubble at rest in relaxed liquid. We use one set of coefficients for all four volumes and follow the motion for 20~s. The DNS records of $U$ cover at most the first half second.

\subsection{Rear orientation and the work of circumferential stress}
\label{sec:geometry}

Follow a circumferential material line in the liquid close to the bubble. Its length is proportional to its distance from the vertical axis. As the liquid spreads out from the north pole towards the widest section, the line lengthens. Work against circumferential tension can increase the elastic energy of the polymer. Relaxation dissipates stored energy. Farther down the flank, the liquid approaches the axis and the line shortens. If the polymer is still in tension, it can now do work on the liquid. How much energy remains available depends on how long the passage has taken compared with the relaxation time.

The inclination of the surface determines how this radial motion can contribute to translation. To see the geometrical effect, consider a virtual upward displacement of the bubble. A liquid element sliding along an inclined surface acquires a radial displacement, whose sign changes between the two flanks.

Write the outward unit normal as $\mathbf n=n_r\mathbf e_r+n_z\mathbf e_z$. For the test field in Appendix~\ref{app:coupled}, the radial component of the virtual motion is proportional to $n_r n_z$. Here $n_r$ is positive along the side, while $n_z$ changes from positive above the widest section to negative below it. The radial motions therefore have opposite signs. To quantify the contribution of geometry alone, we integrate the absolute weight along the meridian from the widest section to the rear tip,
\begin{equation}
 B_-=\frac{1}{R}\int_{\rm rear} n_r|n_z|\dd s_\Sigma .
 \label{eq:rearweight}
\end{equation}
For a sphere $B_-=1/2$. This quantity depends only on geometry. Evaluation of the mechanical work also requires the stress distribution and the liquid velocity field.

Between the two passages $B_-$ increases from 0.535 to 0.627. To locate the change, define the dimensionless radial position $x_r=r_\perp/r_{\max}$, where $r_{\max}$ is the largest distance of the measured meridian from the axis. The axis has $x_r=0$ and the widest section $x_r=1$. Averaging $n_r|n_z|$ uniformly in $x_r$ over $0\le x_r\le0.2$ gives 0.133 on the first passage and 0.299 on the second. Over $0.6\le x_r\le0.8$ the mean changes only from 0.470 to 0.464. Stress concentrated near the axis would thus be particularly sensitive to rear sharpening.

To separate the change of the rear from the elongation of the bubble, we approximate the radial distance $\rho_s$ to the surface by
\begin{equation}
 \frac{\rho_s}{R}=\frac{F}{(\tfrac12\int_{-1}^1 F^3\dd\mu)^{1/3}},
 \quad F=1+a P_2(\mu)+b\left(\frac{1-\mu}{2}\right)^{48},
 \quad \mu=\cos\theta .
 \label{eq:radialshape}
\end{equation}
The global shape coefficient $a$ multiplies the second Legendre polynomial $P_2=(3\mu^2-1)/2$. The rear extension $b$ multiplies a function concentrated near the south pole. The normalization preserves the volume exactly. We fit $a$ and $b$ to each measured outline independently of the rise velocity (Appendix~\ref{app:meridians}). At 40~\mmc{} the rear extension stays small. At 60~\mmc{} it continues to grow after $a$ has reached its first maximum. Linear interpolation at the two passages through 50~\mms{} gives a decrease in $a$ from 0.140 to 0.110 and an increase in $b$ from 0.077 to 0.209. Thus, part of the axial extent initially associated with elongation of the entire bubble is later accounted for by the rear extension. The two coefficients contain information lost in the height-to-width ratio $A$.
\FloatBarrier
\subsection{How motion, deformation and resistance are coupled}\label{sec:closure}
We describe the bubble by its rise velocity $U$, overall deformation $a$ and rear extension $b$. We allow the transport of $y$ to respond to changes in velocity over a finite time by introducing a recent average $w$. We retain one value of $y$ at each angular position, regardless of distance from the interface, and one value of $\Pi$ for the surrounding liquid. Both strains are dimensionless. The measured mean normal stress $q$ has units of Pa.

We scale velocity by $U_*=100$~\mms{}, length by the initial radius $R_*$ at 60~\mmc{} and time by $t_*=R_*/U_*$. Thus $\widetilde U=U/U_*$, $r=R/R_*$, $\tau=t/t_*$ and a prime denotes differentiation with respect to $\tau$. Table~\ref{tab:state} lists the six quantities used to describe the motion. Initially all six vanish and $a'=0$.
\begin{center}\begin{minipage}{\linewidth}\centering\small
\captionof{table}{Evolving quantities in the reduced model.}\label{tab:state}
\begin{tabular}{@{}ll@{}}\toprule
Variable & Physical role in the reduced model\\\midrule
$\widetilde U(\tau)$ & Rise velocity scaled by $U_*$\\
$w(\tau)$ & Rise velocity averaged over the recent past, scaled by $U_*$\\
$y(X,\tau)$ & Signed strain transported along a meridian\\
$\Pi(\tau)$ & Polymer strain retained in the surrounding liquid\\
$a(\tau)$ & Quadrupole coefficient, negative for flattening\\
$b(\tau)$ & Rear extension relative to the global shape\\\bottomrule
\end{tabular}
\end{minipage}\end{center}

\textit{What sets the rise velocity?}
With all loads scaled by the spherical added mass times $U_*/t_*$, our translation equation is
\begin{equation}
 (M\widetilde U)'=g_*-\Gamma\widetilde U
 -\frac K r\langle B,y\rangle-\frac{K_o}r\Pi,\qquad g_*=\frac{2gR_*}{U_*^2}.
 \label{eq:redmotion}
\end{equation}
The four terms on the right represent buoyancy, drag at the current shape, the load from strain distributed along the meridian and the load from deformation retained in the surrounding liquid. The constants $K,K_o>0$ set the two polymer load scales. In the meridional integral $\langle B,y\rangle=\int_0^\infty B(X,b)y(X,\tau)\dd X$, the weight $B$ depends on position $X$ and rear extension $b$. Positive $By$ gives local resistance to rise and negative $By$ gives assistance. These model loads describe exchanges of momentum and work. The contour integrals in~\eqref{eq:sum} group the forces by stress tensor, so there is no one-to-one correspondence between the two decompositions.

The bubble accelerates liquid as it rises. We measure the associated added mass $M$ in units of the added mass $\rho_l V/2$ of a sphere. We neglect the gas inertia and take
\[
 M=e^{-\kappa_a a},\qquad \Gamma=\frac{\gamma}{r^2}e^{d_a a+d_b b}.
\]
With the coefficients of Table~\ref{tab:parameters}, elongation reduces both $M$ and the drag coefficient $\Gamma$, whereas rear extension increases $\Gamma$. At fixed shape the drag is linear in velocity. As the shape changes, the acceleration also depends on the rate of change of the added mass,
\[
 M\widetilde U'=g_*-\Gamma\widetilde U-\frac{K}{r}\langle B,y\rangle
              -\frac{K_o}{r}\Pi-M'\widetilde U .
\]
At release $M=1$ and all terms on the right except buoyancy vanish. Dividing the displaced liquid weight by the spherical added mass gives the initial dimensional acceleration $2g$. At a subsequent velocity extremum $\widetilde U'=0$, the term $M'\widetilde U$ can still be appreciable.

\textit{Position and transport along the bubble.}
On a sphere, a liquid element with $R\dot\theta=cU\sin\theta$ moves slowly near the poles. Since $\dd\ln\tan(\theta/2)/\dd\theta=1/\sin\theta$, its motion becomes uniform in space in the coordinate
\[
 X=\ln\!\left(\frac{\tan(\theta/2)}{\tan(\theta_i/2)}\right)
\]
with $X=0$ at the inlet angle $\theta_i$ and $X\to\infty$ at the rear. In particular, $\dd X/\dd\tau=c\widetilde U/r$ for the spherical law. We keep this angular coordinate for the deforming bubble and replace $c\widetilde U/r$ by a rate $v(\tau)$ that responds to both velocity and shape.

On a sphere with instantaneous transport ($\delta_w=0$), the choice $v=\widetilde U/r$ recovers the trajectory law of Section~\ref{sec:sphericaltransport}. Keeping the same coordinate on a deformed surface is an approximation. In particular, we prescribe the transport rate $\dd X/\dd\tau$ along this coordinate.

\textit{How translation and shape load the polymer.}
We choose smooth functions $\phi_j$ of $X$ to weight deformation at different positions. Each is proportional to $(X/\ell_X)^j\exp(-X/\ell_X)$, has unit $L^2$ norm and peaks at $j\ell_X$. We place the equator at $X_e=4\ell_X$ by choosing $\tan(\theta_i/2)=e^{-4\ell_X}$. The reference width $\ell_X=0.48$ then gives $\theta_i\simeq16.7^\circ$. The width is a model parameter. Fitting the width together with seven other coefficients to the transient histories gives $\ell_X=0.514$ (numerical supplement, Table~S7).

\begin{figure}[htbp]\centering
\includegraphics[width=\linewidth]{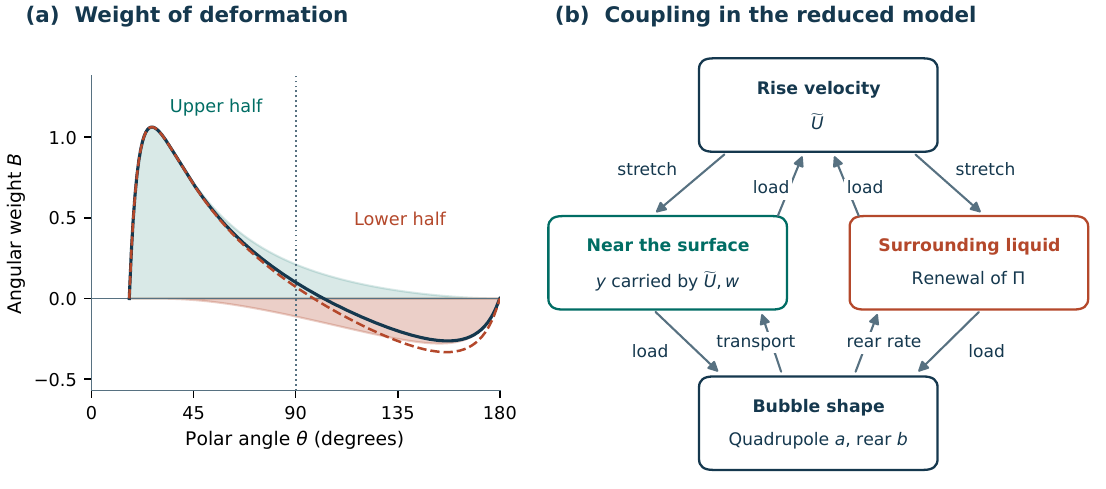}
\caption{How shape enters the model. (a) The weight $B$ for a sphere (solid) and a bubble with rear extension $b=0.20$ (dashed). Shading shows the two contributions for a sphere. They overlap near the equator. (b) Translation of the bubble deforms the liquid. The resulting loads change the velocity and shape, which in turn change transport and the stored deformation. The arrows show the couplings to the two deformation variables.}
\label{fig:couplings}\end{figure}

The translation weight in Fig.~\ref{fig:couplings}(a) is
\begin{equation}
 B(X,b)=\phi_1(X)-c_r(1+c_b b)\phi_7(X).\label{eq:Bmain}
\end{equation}
The two lobes play the role of the signed cosine in the spherical model. They allow different weights on the two flanks. Their shapes and positions are modelling choices. The virtual work in Appendix~\ref{app:coupled} motivates the change of sign, but does not determine the functions $\phi_j$.

The coefficient $c_r$ sets the relative rear weight for a sphere. The factor $1+c_b b$ approximates the measured value of $2B_-$ (Appendix~\ref{app:meridians}). To describe how the two shape rates also load the polymer, define
\begin{equation}
 \Psi=(1-\omega)\phi_1+\omega\phi_3,\quad
 m=\langle\Psi,y\rangle,\quad C_a=A_a m\Psi,\quad C_b=A_b e^{-\xi_b b}\phi_5 .
 \label{eq:sources}
\end{equation}
With these choices $C_a$ depends on deformation already present near the front, while $C_b$ is concentrated farther back and decreases as the rear extends. The coefficients $A_a,A_b$ set the strengths, $\omega$ distributes the front weight and $\xi_b$ controls the attenuation.

Figure~\ref{fig:couplings}(a) shows how the model weights the effect of translation at each position. The positive front contribution and negative rear contribution overlap. Extending the tip increases the magnitude of the latter. Panel (b) shows the resulting feedback. Deformation changes the velocity and shape of the bubble, and both in turn change how rapidly the liquid travels towards the rear.

\textit{Transport and relaxation.}
The liquid entering at $X=0$ is taken to be relaxed, $y(0,\tau)=0$. We let $w$ track the scaled velocity $\widetilde U$ with a delay. The dimensionless coefficient $\tau_w$ is the response time of $w$ at $r=1$ in units of $t_*$. With zero initial deformation the governing equations are
\begin{align}
 \partial_\tau y+v\,\partial_X y
 &= (\widetilde U/r) B-a'C_a-b'C_b-\beta y,\qquad \beta=R_*/(U_*\lambda),
 \label{eq:meridional}\\
 v&=\frac{(1-\delta_w)\widetilde U+\delta_w w}{r}\exp(\chi_a a+\chi_b b),\label{eq:drift}\\
 \tau_w r^2 w'&=\widetilde U-w .\label{eq:lag}
\end{align}
Along a path with $\dd X/\dd\tau=v$, translation produces strain at rate $(\widetilde U/r)B$ and changes of shape contribute $-a'C_a-b'C_b$. Molecular relaxation removes strain at rate $\beta y$, where $\beta=t_*/\lambda$. Of the strain $y$ present in a liquid element at time $t_0$, the fraction $\exp[-(t-t_0)/\lambda]$ survives at time $t$. Further stretching or shortening along the path adds to this surviving strain with the appropriate sign.

On the upper flank, positive $B$ stretches initially relaxed material. The resulting positive strain resists translation. As the liquid enters a region where $B<0$, the same positive strain can assist the rise. Relaxation weakens this stretch. If continued shortening drives $y$ below zero, the load again opposes rise. Thus the sign of the load depends both on the position of the element and on its history. Even at constant rise velocity, different elements can be storing and returning energy simultaneously.

In~\eqref{eq:lag}, $w$ is an exponentially weighted average of the scaled rise velocity $\widetilde U$. We assume that its response time scales with $R^2$, giving $\tau_w r^2 t_*$ in dimensional units. At 60~\mmc{}, $r=1$ and $t_*=R_*/U_*=24.286$~ms. With $\tau_w=0.5$ (Table~\ref{tab:parameters}) the response time is therefore $0.5\times24.286$~ms, or about 12~ms. During initial acceleration $w$ lags behind $\widetilde U$. During deceleration it can exceed $\widetilde U$, so that previously stretched liquid continues to move towards the rear even when the bubble has slowed considerably. In steady motion $w=\widetilde U$.

In~\eqref{eq:drift} the weight $\delta_w$ and the effect of shape on transport are empirical. With Table~\ref{tab:parameters}, an increase in the global elongation $a$ slows transport along $X$, whereas an increase in the rear extension $b$ accelerates it. At fixed $a$, $\widetilde U$ and $w$, increasing $b$ by 0.10 multiplies $v$ by $e^{0.46}\simeq1.58$. The shorter transit time leaves less time for relaxation before the liquid reaches the lower flank. This change in transit time is distinct from the change in mechanical weight $1+c_b b$ in~\eqref{eq:Bmain}.

\textit{Deformation in the surrounding liquid.}
As the bubble rises, liquid enters and leaves the region of strong deformation around it. We assume that the incoming liquid is less deformed on average than the liquid it displaces. Faster rise then has two competing effects. It stretches the liquid more rapidly and it replaces deformed liquid more rapidly. We describe these processes by a source $\widetilde U/r$ and a loss $\beta f_o\Pi$, respectively, with molecular relaxation included in the loss. We use the instantaneous convective Deborah number to prescribe the rate of replacement,
\begin{equation}
 \Pi'=\frac{\widetilde U}{r}-\beta f_o\Pi+\mu_o\Pi b',\qquad
 f_o=1+\left|\frac{\mathrm{De}}{\mathrm{De}_{\rm r}}\right|^n,\qquad
 \mathrm{De}=\frac{\lambda U}{2R}=\frac{\widetilde U}{2r\beta}.
 \label{eq:renewal}
\end{equation}
The term $\mu_o\Pi b'$ exchanges work with the extending rear. Molecular relaxation and replacement of deformed liquid contribute $\beta$ and $\beta(f_o-1)$, respectively, to the loss rate. We denote by $\mathrm{De}_{\rm r}$ the dimensionless Deborah number at which these rates are equal ($f_o=2$). At fixed shape and velocity, $\Pi$ approaches its steady value on the dimensional time scale $\lambda/f_o$. Slow replacement allows deformation to persist for nearly a molecular relaxation time. Rapid replacement shortens the time over which the region retains strain. The molecular relaxation time in the model remains $\lambda$. The function $f_o$ describes renewal of the liquid. The ePTT function $f(\CC)$ in~\eqref{eq:relax} describes relaxation within a material element and supplies neither $\mathrm{De}_{\rm r}$ nor $n$.

\pagebreak[4]
\textit{When does faster rise reduce the resistance of the surrounding liquid?}
At fixed radius and shape, setting $\Pi'=0$ in~\eqref{eq:renewal} gives the following steady resistance and its slope for positive rise velocities,
\[
 R_o=\frac{K_o}{r}\Pi
     =\frac{K_o}{r^2\beta}\frac{\widetilde U}{1+x^n},\qquad
 x=\frac{\mathrm{De}}{\mathrm{De}_{\rm r}},\qquad
 \frac{\partial R_o}{\partial\widetilde U}
 =\frac{K_o}{r^2\beta}\frac{1-(n-1)x^n}{(1+x^n)^2}.
\]
For $n>1$ this slope changes from positive to negative at $(n-1)x^n=1$. The surrounding liquid therefore offers its greatest steady resistance at
\[
 \mathrm{De}_{\rm max}=\mathrm{De}_{\rm r}(n-1)^{-1/n}
 \quad\Longrightarrow\quad
 \mathrm{De}_{\rm max}=\frac{\mathrm{De}_{\rm r}}{\sqrt[3]{2}}\simeq1.75
 \quad\text{for } n=3,\quad \mathrm{De}_{\rm r}=2.2 .
\]
For $n=3$ the resistance thus peaks before the renewal rate equals the molecular relaxation rate. The steady strain is proportional to $\widetilde U/f_o$. Below the peak, $f_o$ increases less than proportionally with velocity. Above it, $f_o$ increases more than proportionally, so $\Pi$ and $R_o$ fall. The total steady resistance falls only if this decrease outweighs any increase in drag and meridional load as the shape adjusts. The maximum of $R_o$ alone determines neither the number of steady states nor the outcome of release from rest.

\textit{How the shape responds.}
As the bubble elongates or flattens, it accelerates the surrounding liquid. The term $I a''$ accounts for this inertia. With $b$ fixed and no forcing or damping, $I=0.4r^2$ gives the capillary value for the squared angular frequency of the quadrupole mode, $\omega_2^2=H_{11}/(I t_*^2)=12\sigma/(\rho_l R^3)$ (Appendix~\ref{app:power}). We neglect inertia for the local rear extension $b$. With $\boldsymbol\eta=(a,b)^\top$, capillary stiffness matrix $H$, damping coefficients $\nu_a,\nu_b$ and $m_5=\langle\phi_5,y\rangle$, we use
\begin{align}
 I a'' &= K A_a m^2-(H\boldsymbol\eta)_1-\nu_a a'
            +\tfrac12 M_{,a}\widetilde U^2,\label{eq:globalshape}\\
 \nu_b b' &= K A_b e^{-\xi_b b}m_5-K_o\mu_o\Pi^2
                    -(H\boldsymbol\eta)_2 .\label{eq:rearshape}
\end{align}
The global shape responds to two competing effects. Stretch in the liquid along the upper flank, represented by $m^2$, favours elongation. Since $M_{,a}=-\kappa_a M<0$, the inertial term favours flattening. At the rear, positive $m_5$ promotes extension, with diminishing effect as $b$ grows. The term in $\Pi^2$ opposes extension. Surface tension provides the restoring forces through $H$, while viscous damping dissipates energy in both motions.

The same terms that change the strain when the shape moves enter the shape equations as reaction forces. Appendix~\ref{app:power} shows that the corresponding rates of work cancel in the total energy balance. Polymer tension can return energy stored earlier and thus assist the rise. Buoyancy supplies the net work required to maintain motion against drag, damping, relaxation and loss of deformation by renewal.

To advance one time step, we first evaluate $v$, $m$ and $m_5$ from the current state. The shape equations give $b'$ and $a''$. With $a'$ already known, the strain equations then give the rates of $y$ and $\Pi$ and the translation balance gives $\widetilde U'$. In practice eight weighted integrals of $y$ suffice to advance the motion (Appendix~\ref{app:moments}).

\subsection{Comparison with the transient rise and shape histories}\label{sec:histories}
We solve the coupled equations~\eqref{eq:redmotion}--\eqref{eq:rearshape} using two choices of the 22 coefficients in Table~\ref{tab:parameters}. The \emph{rounded coefficients} give the reference trajectories and stationary solutions. The \emph{history fit} estimates eight of the 22 coefficients jointly from the four digitized velocity histories and two shape histories, keeping the other fourteen fixed (numerical supplement, Section~5). The two calculations use the same equations. Neither is an independent validation on new bubbles.

To select the rounded coefficients we varied the strength and renewal rate of the surrounding load and the delay in transport over 240 combinations (numerical supplement, Section~3.1). We~sought the observed peak velocity, the time and value of the first velocity minimum and the delay to half recovery at 60~\mmc{}, limited subsequent acceleration and persistent slow rise at 40~\mmc{}, and fast rise at 50~\mmc{}. The shallow second dip at 50~\mmc{} was outside these criteria. The neighbouring outcomes therefore inform the calibration. The volume at which the solution switches between them and the velocities beyond the fitted intervals provide further tests.

\begin{figure}[htbp]\centering%
\includegraphics[width=\linewidth]{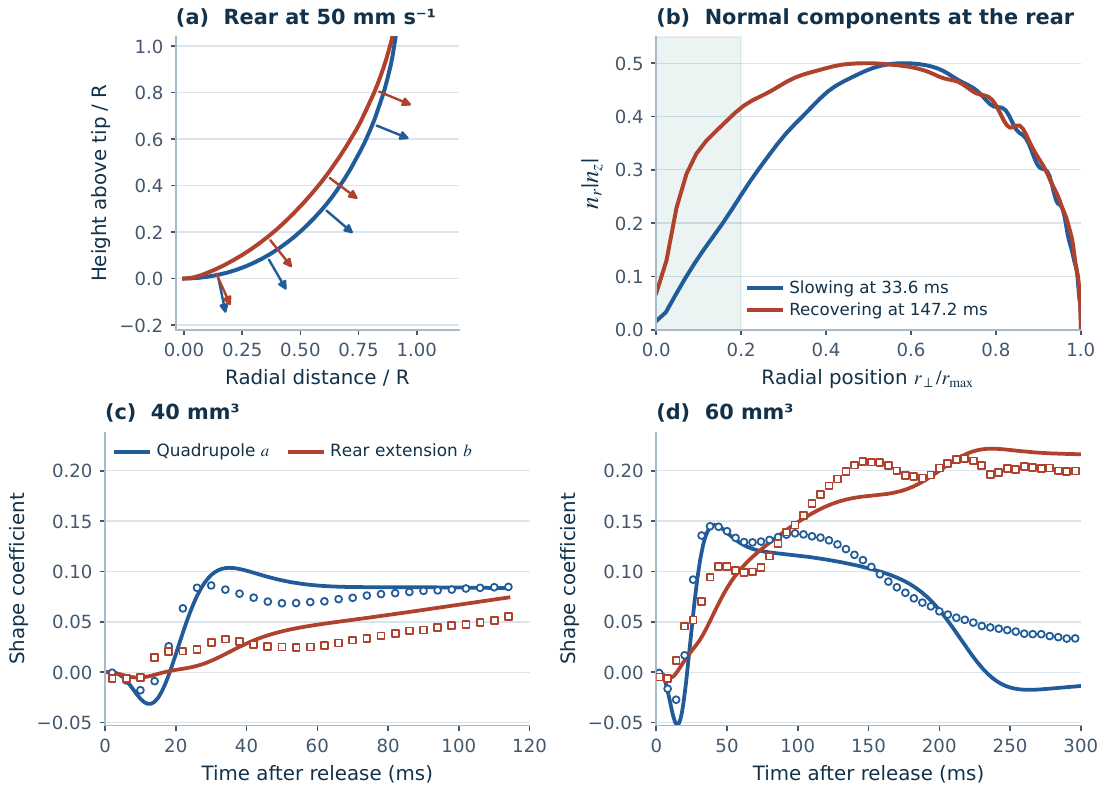}%
\caption{Shape and orientation of the surface. (a) Rear meridians of the 60~\mmc{} bubble at the same velocity during deceleration and recovery. Arrows indicate normals of equal length. (b) Product of normal components along the rear. Shading covers the inner fifth of the maximum radius of each profile. (c,d) Quadrupole coefficient $a$ and rear extension $b$ in~\eqref{eq:radialshape}. Circles and squares show selected estimates from the sections. Lines give the coupled calculation with the common rounded coefficients used in this section.}\label{fig:modes}\end{figure}

The geometry and dynamics can now be compared directly. Figure~\ref{fig:modes}(a,b) shows how the rear normals change between passages through 50~\mms{}. Panels (c,d) compare the shape coefficients extracted from the images with the solution of~\eqref{eq:globalshape} and~\eqref{eq:rearshape} coupled to translation and strain transport.
\FloatBarrier

\begin{figure}[htbp]\centering%
\includegraphics[width=\linewidth]{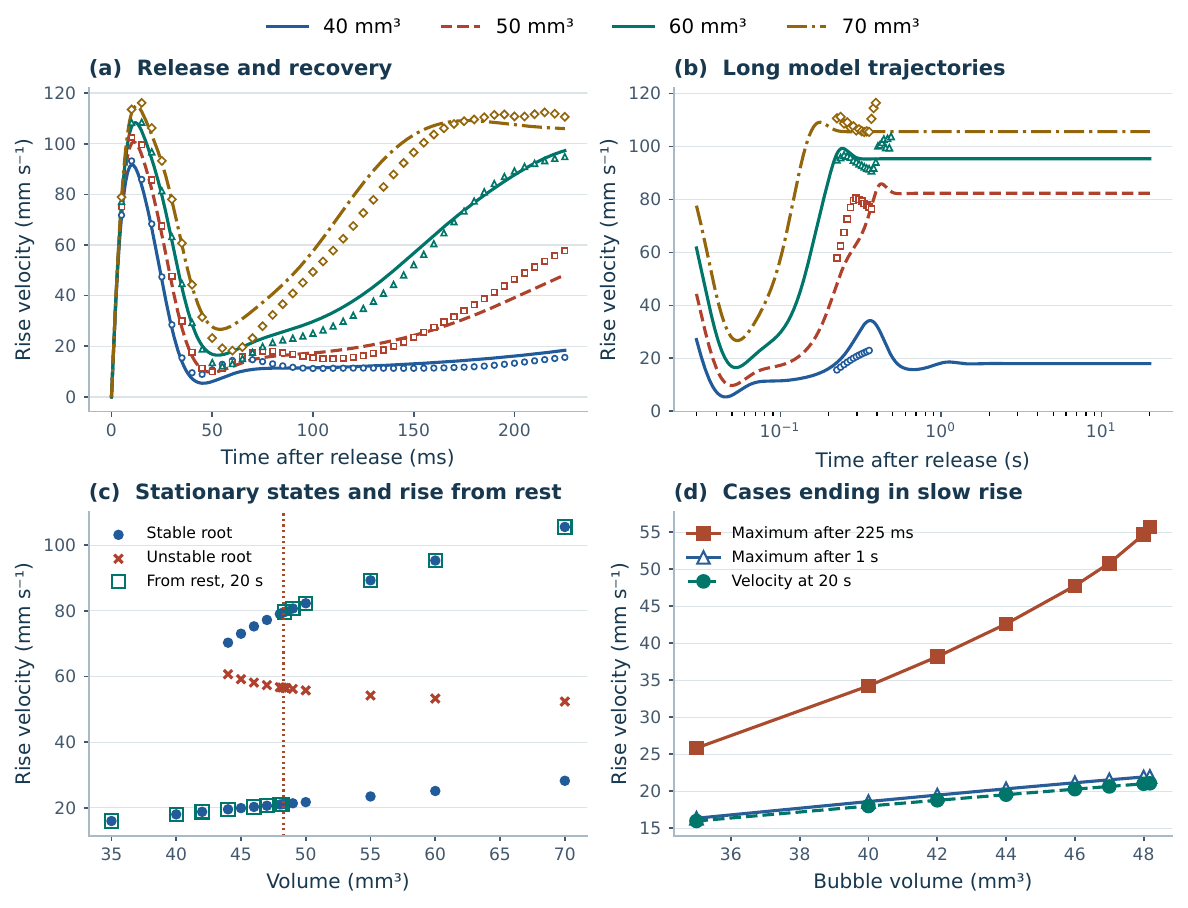}%
\caption{Rise from a spherical, relaxed state at rest, using the same rounded coefficients at all four bubble volumes. (a) Open symbols give numerical window velocities at 5~ms intervals through 225~ms. Lines show the model. (b) Model trajectories to 20~s on a logarithmic time axis. Symbols sample the remaining numerical records from 225~ms at 12~ms intervals. (c) Stationary solutions of the model, their linear stability and the velocity reached from rest. The dotted line marks the critical volume for release from rest. (d) For trajectories ending in slow rise, maxima over the intervals $[0.225,20]$ and $[1,20]$~s and velocities at 20~s.}\label{fig:redrise}\end{figure}

\begin{table}[htbp]\centering\small
\caption{DNS / reduced model for each pair of entries. Model extrema are sampled at 1~ms intervals. Times are in ms and velocities in \mms{}. The delay $\Delta t_{1/2}$ starts at the first velocity minimum of each history. Neither history at 40~\mmc{} reaches half recovery. The last column is a model prediction.}
\label{tab:rtimes}
\begin{tabular}{@{}rrrrrrr@{}}\toprule
$V$ (\mmc{}) & $t_{\rm peak}$ & $U_{\rm peak}$ & $t_{\rm min}$ & $U_{\rm min}$ & $\Delta t_{1/2}$ & $U(20~\mathrm s)$\\\midrule
40 & 10.5/10 & 93.3/91.7 & 43.2/46 & 8.7/5.4 & ---/--- & 18.0\\
50 & 11.5/11 & 103.7/100.7 & 49.5/50 & 10.0/9.7 & 173/200 & 82.3\\
60 & 12.4/12 & 110.9/108.3 & 54.9/53 & 12.3/16.5 & 106/105 & 95.3\\
70 & 12.9/12 & 117.4/114.9 & 59.3/54 & 18.3/26.7 & 61/58 & 105.6\\\bottomrule
\end{tabular}\end{table}

\FloatBarrier
The model reproduces the overshoot, deceleration and rebound at every volume (Fig.~\ref{fig:redrise}(a)). From 50 to 70~\mmc{} the delay to half recovery decreases by a factor of 2.8 in the DNS and 3.4 in the model. The model gives 200, 105 and 58~ms compared with 173, 106 and 61~ms in the DNS (Table~\ref{tab:rtimes}). The largest relative error in this delay is about 15\% at 50~\mmc{}. The first velocity minimum is 38\% too low at 40~\mmc{} and 46\% too high at 70~\mmc{}. At 50~\mmc{} the model reaches fast rise without the shallow second dip.

The two shape variables give a further test (Fig.~\ref{fig:modes}(c,d)). At 40~\mmc{} the root-mean-square differences from the section estimates of $a$ and $b$ through 114~ms are 0.015 and 0.017. At 60~\mmc{} and 200~ms the model gives $(a,b)=(0.062,0.200)$, close to the measured $(0.060,0.203)$. At 300~ms it still captures the rear extension ($b=0.216$ compared with 0.199), but predicts a flattened global shape ($a=-0.014$) while the measured shape remains elongated ($a=+0.033$).

At 40~\mmc{} the model overestimates the recovery beyond the calibration interval (Fig.~\ref{fig:redrise}(b)). From 225 to 357.5~ms the DNS velocity rises from 15.6 to 23.0~\mms{}, the model velocity from 18.4 to 34.2~\mms{}. The model reaches a secondary maximum at 362~ms, stays below 18.7~\mms{} from 1 to 20~s and approaches 18.0~\mms{}. The other three model velocities approach 82, 95 and 106~\mms{}. All four agree at 20~s with linearly stable stationary solutions (Fig.~\ref{fig:redrise}(c)). The DNS velocity records end before 0.5~s.
\subsection{From the first velocity maximum to the rebound}
\label{sec:rearload}

\textit{Why the velocity overshoots.}
The bubble accelerates before the liquid has had time to accumulate much strain. The first DNS velocity maxima occur 10--13~ms after release (Table~\ref{tab:turn}), compared with the relaxation time $\lambda=203$~ms. At these maxima the instantaneous convective Deborah numbers already exceed four, but this ratio gives no information about how long stretching has acted. In~\eqref{eq:meridional}, even as $\widetilde U$ starts to fall, newly generated strain adds to what survives from earlier times. The polymer can therefore exert an increasing resistance on a decelerating bubble.

For a quantitative example, consider the two resisting loads
\[
 R_y=\frac{K}{r}\langle B,y\rangle,\qquad R_o=\frac{K_o}{r}\Pi
\]
along the computed trajectory at 60~\mmc{}. We take resistance as positive here. Table~\ref{tab:rtimes} gives model extrema sampled at 1~ms intervals. For this example we interpolate between time steps of 0.1~ms (Appendix~\ref{app:branches}). The first velocity maximum occurs at 11.8~ms, when $R_y+R_o=2.36$. The sum continues to grow until 36.1~ms, when it reaches 4.67 and the rise velocity has fallen from 108.4 to 39.5~\mms{}. At this instant the polymer load alone is slightly smaller than the buoyancy, $g_*=4.76$. Adding drag and accounting for the changing added mass gives an acceleration of $-3.21~\mathrm{m\,s^{-2}}$. In the DNS the four bubbles lose 84--91\% of their first peak velocity before they accelerate again.

\textit{Different accelerations at the same velocity.}
The calculated velocity falls through 50~\mms{} at 33.1~ms and rises through it at 140.2~ms. On the second passage $R_y$ has decreased from 3.96 to 1.91, while $R_o$ has \emph{increased} from 0.69 to 1.30. The meridional strain has moved and relaxed, whereas the surrounding liquid retains more deformation. The net decrease in polymer resistance more than compensates for the increase in drag from 0.93 to 1.41. Including the change of added mass gives accelerations of $-3.70$ and $+0.67$~$\mathrm{m\,s^{-2}}$, respectively. These times and loads belong to the model. The two passages in the digitized DNS record occur at 33.6 and 147.2~ms (Section~\ref{sec:contributions}).

\textit{Which part of the meridian initiates the rebound?}
As the rise velocity falls, translation generates less new strain on the upper flank. Relaxation and transport towards the rear continue to reduce the strain remaining there. A reduction in resistance above the equator and the release of stored energy below it could both favour renewed acceleration. We can distinguish their timing by resolving the meridional load in space.

For this purpose we take upward loads as positive, as in~\eqref{eq:redmotion}, and distinguish the sign of a load from the sign of its rate of change. A negative load that becomes less negative still opposes rise. Its positive derivative helps the acceleration increase. The recorded DNS forces contain no spatial partition. The angular contribution in~\eqref{eq:redmotion} can be separated in two ways. First, use the two weights in~\eqref{eq:Bmain}. With $m_j=\langle\phi_j,y\rangle$ we obtain
\begin{equation}
 -\frac K r\langle B,y\rangle=-L_f+L_b,\qquad
 L_f=\frac K r m_1,\qquad L_b=\frac K r c_r(1+c_b b)m_7 .
 \label{eq:modal}
\end{equation}
The term $L_b$ measures the contribution of the rear weight $\phi_7$. It includes the part of its tail that extends above the equator.

Alternatively, we integrate the full load density $-KBy/r$ over two non-overlapping angular intervals. Only this second calculation answers a question about position. The widest section of a deformed bubble need not coincide with $\theta=90^\circ$. For this diagnostic we divide at the angular equator $X_e=4\ell_X$,
\begin{equation}
 L_{\rm lower}=-\frac{K}{r}\int_{X_e}^{\infty} B(X,b)y(X,\tau)\,\mathrm dX,\qquad
 L_{\rm upper}=-\frac{K}{r}\int_0^{X_e} B(X,b)y(X,\tau)\,\mathrm dX .
 \label{eq:spatialpart}
\end{equation}
The two partitions have the same sum, $L_{\rm lower}+L_{\rm upper}=-L_f+L_b$. Their zero crossings differ because one separates contributions by weight and the other by position.

With the rounded coefficients at 60~\mmc{} the model reaches its first velocity minimum at 52.8~ms. At that instant the two ways of dividing the signed load give
\[
 \underbrace{-3.067}_{-L_f}\ \underbrace{-\ 0.509}_{L_b}
 \;=\;\underbrace{-2.696}_{L_{\rm upper}}\ \underbrace{-\ 0.880}_{L_{\rm lower}}
 \;=\;-3.576 .
\]
Both parts of each sum oppose the rise. The contribution of the rear weight, $L_b$, becomes positive at 105.4~ms. The load integrated over the lower half of the bubble, $L_{\rm lower}$, still opposes rise then and changes sign at 130.5~ms. The order is the same at all four volumes. At 40~\mmc{} the corresponding reversals at about 226 and 285~ms fall within the numerical velocity record but well after the last image of polymer stress at 114~ms. The history fit preserves this ordering (numerical supplement, Section~4.1 and Fig.~S1).

To identify what brings the acceleration through zero, we expand $(M\widetilde U)'$ in~\eqref{eq:redmotion} and differentiate the resulting equation for $M\widetilde U'$ at the velocity minimum, where $\widetilde U'=0$. The derivative of the buoyancy term is zero. At 60~\mmc{} the remaining dimensionless terms give
\begin{equation}
 M\widetilde U''=\underbrace{(-\Gamma \widetilde U)'}_{-0.063}
      +\underbrace{(-L_f)'}_{+0.392}
      +\underbrace{L_b'}_{+0.141}
      +\underbrace{(-K_o\Pi/r)'}_{-0.078}
      +\underbrace{(-M'\widetilde U)'}_{+0.004}.
\end{equation}
The five terms give $M\widetilde U''\simeq0.396$. The largest positive term is the decrease in resistance associated with the front weight. The two meridional terms alone give $(-L_f)'+L_b'\simeq0.533$. Splitting this contribution at the equator gives $L'_{\rm upper}\simeq+0.507$ and $L'_{\rm lower}\simeq+0.025$, rounded separately. The load above the equator is negative and moving rapidly towards zero. The load below it is also negative and changes much more slowly. Thus resistance on the upper half weakens enough for the rebound to begin while the lower half still opposes rise. At 60~\mmc{} nearly 78~ms elapse between the onset of the rebound and the first assistance from the lower half. At the velocity minimum even the surrounding liquid still offers increasing resistance, as the contribution $-0.078$ shows. The other three volumes show the same ordering of rebound and lower-half assistance (numerical supplement, Tables~S5 and S6). This explains how the 40~\mmc{} bubble can rebound even though it eventually rises slowly.
\FloatBarrier
\subsection{Two stable rise velocities at the same volume}\label{sec:outcomes}
\textit{How the same buoyancy balances different loads.}
At fixed volume we seek constant values of $\widetilde U,w,\Pi,a,b$ and a strain profile $y(X)$ that is stationary relative to the bubble. In~\eqref{eq:redmotion} and~\eqref{eq:meridional}--\eqref{eq:rearshape} we therefore set $\widetilde U'=w'=\Pi'=a'=a^{\prime\prime}=b'=0$ and $\partial_\tau y=0$. Liquid still travels along the surface, so $v\,\partial_X y$ remains in~\eqref{eq:meridional}. Table~\ref{tab:steadyloads} gives the three solutions at 48~\mmc{} (Appendix~\ref{app:branches}). In each row the three resistances sum to the same buoyancy $g_*\simeq4.763$ before rounding.

\begin{center}\begin{minipage}{\linewidth}\centering\small
\captionof{table}{Steady solutions of the reduced model of Section~\ref{sec:closure} at 48~\mmc{} with the coefficients of Table~\ref{tab:parameters}. The rate $v$ gives the advance in $X$ per unit dimensionless time. The time $\lambda/f_o$ describes the adjustment of the surrounding deformation at fixed shape and velocity. The last three columns give the dimensionless drag and the two polymer resistances.}\label{tab:steadyloads}
\begin{tabular}{@{}lrrrrrrrr@{}}
\toprule
Stability & $U$ (\mms{}) & $a$ & $b$ & $v$ & $\lambda/f_o$ (ms) & $\Gamma\widetilde U$ & $R_y$ & $R_o$\\
\midrule
Stable   &21.0&0.137&0.092&0.286&188&0.528&2.536&1.700\\
Unstable &56.8&0.138&0.135&0.938& 79&1.613&1.220&1.930\\
Stable   &79.1&0.029&0.195&2.002& 39&2.978&0.467&1.318\\
\bottomrule
\end{tabular}
\end{minipage}\end{center}

\pagebreak
\textit{How much stretch survives the passage?}
Follow a liquid element in steady rise. Let $y_f=y(\ell_X)$ be its strain as it passes the maximum of the front weight $\phi_1$. It reaches the maximum of the rear weight $\phi_7$ at $X=7\ell_X$ after $\Delta t=6\ell_X t_*/v$. Integrating~\eqref{eq:meridional} along this path at fixed shape gives
\[
 y(7\ell_X)=
 \underbrace{y_f\,e^{-\Delta t/\lambda}}_{\text{strain retained from the front}}
 +\underbrace{\frac{\widetilde U}{rv}\int_{\ell_X}^{7\ell_X}
 B(X,b)\,e^{-\beta(7\ell_X-X)/v}\dd X}_{\text{stretching and shortening during passage}} .
\]
The exponential in the first term gives the fraction of $y_f$ that survives molecular relaxation. The second term accounts for the subsequent deformation and its relaxation.

In the slow state the transit takes 245~ms, longer than the relaxation time $\lambda=203$~ms. The element retains $e^{-245/203}\simeq30\%$ of $y_f$. Deformation $\Pi$ in the surrounding liquid adjusts over 188~ms. The two polymer loads together balance about 89\% of the buoyancy.

In the fast state the rear extends farther and the rest of the bubble is less elongated. Both changes increase the transport rate $v$ in~\eqref{eq:drift}. The rise velocity increases by a factor of 3.8, but $v$ increases sevenfold. The transit takes only 35~ms, so $e^{-35/203}\simeq84\%$ of $y_f$ survives. At $7\ell_X$ the surviving part of $y_f$ is 0.130, compared with 0.080 in slow rise. It assists rise because $B<0$ there. The net meridional resistance falls from 2.54 to 0.47. Faster replacement of stretched liquid by less deformed liquid around the bubble shortens the adjustment time of $\Pi$ to 39~ms. Despite faster stretching, less deformation is retained there. The polymer loads now balance 37.5\% of the buoyancy. The increase in drag balances the fall in $R_y+R_o$.

We linearize the time-dependent model about each steady state (Appendix~\ref{app:branches}). In order of increasing velocity, the largest real parts of the eigenvalues are $-3.55$, $+15.84$ and $-19.51~\mathrm{s^{-1}}$. Small perturbations decay on the slow and fast branches. The middle state has one growing mode. Which stable state the bubble approaches depends on its shape and strain history as well as its velocity.

\textit{How does volume enter the prediction?}
At release the displaced liquid weight $\rho_l Vg$ divided by the spherical added mass $\rho_l V/2$ gives $2g$ for every volume. Since $r=R/R_*=[V/(60~\mmc{})]^{1/3}$, the drag factor $r^{-2}$ in~\eqref{eq:massdrag} decreases by $1-(40/50)^{2/3}\simeq14\%$ from 40 to 50~\mmc{}. The polymer load factors $K/r$ and $K_o/r$ in~\eqref{eq:redmotion} decrease by $1-(40/50)^{1/3}\simeq7\%$. At fixed velocity, shape and strains these reductions favour acceleration. Yet the larger radius reduces $\mathrm{De}=\lambda U/(2R)$ and slows liquid renewal. For given $w$, the recent average of $\widetilde U$, equation~\eqref{eq:drift} also gives a lower transport rate $v=\mathrm{d}X/\mathrm{d}\tau$ along the meridian. This leaves more time for relaxation.

\textit{Which state is reached from rest?}
The \emph{critical volume for release from rest}, $V_c$, marks the change from slow to fast rise for a spherical bubble released in relaxed liquid. We classify a trajectory as fast if $U(20~\mathrm{s})\geq55$~\mms{}, a value between the stable velocities near the transition. Bisection in volume gives $V_c\simeq48.3$~\mmc{} ($R\simeq2.26$~mm) for Table~\ref{tab:parameters}. The slow outcome at 40~\mmc{} and fast outcome at 50~\mmc{} were selection criteria. The location within that interval is a model result. Bulk experiments give a jump near 46~\mmc{}~\cite{Mol,PB}.

This classification does not enter the evolution equations. For example, at 48.18~\mmc{} the recovering bubble reaches 55.7~\mms{} at 348~ms but eventually approaches 21.1~\mms{} (Fig.~\ref{fig:redrise}(d)). At 48.38~\mmc{} it approaches 79.7~\mms{}. Both stable solutions persist across $V_c$. The change at $V_c$ concerns which of them is reached from the prescribed initial state. A \emph{fold} of the steady velocity--volume curve, where two stationary solutions merge, is a different event.

At fixed coefficients, halving the time step or classifying the trajectories at 5, 10 or 20~s changes $V_c$ by less than 0.01~\mmc{} (numerical supplement, Section~2). The renewal law matters much more. With $n=2,3,4$ and the eight adjustable coefficients fitted again for each exponent, the respective critical volumes are 43.5, 47.9 and 48.8~\mmc{} under the 5~s test, despite similar velocity errors (numerical supplement, Section~8).

\clearpage
\subsection{How do shape, strain transport and liquid renewal sustain fast rise?}\label{sec:tests}
The two stable states suggest two ways in which faster rise can sustain itself. Changes in shape can shorten the transit time of stretched liquid to the lower flank, reducing the net resistance along the meridian. Faster renewal can reduce the deformation retained in the surrounding liquid. To separate these effects we repeat the release calculations at 40 and 50~\mmc{}, removing one link at a time between rise velocity, bubble shape and polymer deformation. We keep all other coefficients fixed.

\begin{table}[htbp]\centering\small
\caption{Sensitivity of the model velocity at 10~s to individual mechanisms. Each row gives the predictions in \mms{} for two bubbles starting from rest. The last DNS velocities for comparison are 23.0~\mms{} at 357.5~ms and 76.3~\mms{} at 376.4~ms, respectively. Neither simulation extends to 10~s.}
\label{tab:changes}
\begin{tabular}{@{}lrr@{}}\toprule
Model assumption &40~\mmc&50~\mmc\\\midrule
Full reduced model &18.0&82.3\\
Omit the load from the surrounding liquid &83.0&93.6\\
Allow only molecular relaxation of $\Pi$ &16.5&19.3\\
Make angular transport independent of shape &10.5&13.5\\
Keep the rear weight at its spherical value &19.1&75.5\\
Remove the delay in angular transport &18.0&82.3\\\bottomrule
\end{tabular}
\end{table}

\textit{Resistance of the surrounding liquid.}
Omitting the surrounding load ($K_o=0$) allows both bubbles to rise rapidly (Table~\ref{tab:changes}). The 40~\mmc{} bubble then reaches 83~\mms{} at 10~s. Retaining this load but allowing only molecular relaxation ($f_o=1$) leaves both bubbles slow. Thus the surrounding liquid provides enough resistance to sustain slow rise at the smaller volume, while its rapid replacement allows fast rise at the larger volume.

\textit{Shape and transport.}
Setting $\chi_a=\chi_b=0$ removes the effect of shape on the transport rate while preserving the influence of shape on added mass, drag and the weighting of strain. Both bubbles then rise slowly. Fixing the rear weight at its spherical value ($c_b=0$) while retaining the effect of shape on transport preserves the separation into slow and fast rise. The first test changes both $\chi_a$ and $\chi_b$, so it does not isolate the effect of rear extension on transport.

\textit{Transport delay.}
With $\delta_w=0$ the two bubbles approach the same respective velocities as in the full model. The first velocity minimum at 40~\mmc{}, however, falls from 5.4 to 1.6~\mms{}, and the delay to half recovery at 50~\mmc{} decreases from 200 to 173~ms (numerical supplement, Table~S4). The recent velocity history therefore matters during the transient even though it drops out of the steady equations.

We also tested 240 coefficient combinations without the surrounding load or transport delay ($K_o=\delta_w=0$). Four reproduced the peak velocity, the time and value of the first velocity minimum, and the delay to half recovery at 60~\mmc{} within 25\% of the reference values in Section~3.1 of the numerical supplement. All four gave fast rise at 40~\mmc{}, reaching 59--69~\mms{} at 10~s. Persistence of slow rise thus discriminates between models with similar early motion.

For the reference coefficients, shape-dependent transport and velocity-dependent renewal are both needed to obtain slow rise at 40~\mmc{} and fast rise at 50~\mmc{}. The tests establish this dependence within the chosen model. One limitation is already apparent from the choice of a single strain at each angle. Two distributions with different distances of the stress maximum from the interface can have the same angular description. We next examine how much the stress field changes in this radial direction.
\FloatBarrier
\clearpage
\section{Growth and motion of a stress arch ahead of the bubble}
\label{sec:arch}
\subsection{Emergence of a second stress maximum ahead of the north pole}\label{sec:maxima}
At 114~ms the mean polymer normal stress $q$ reaches its axial maximum just above the north pole of each bubble (Fig.~\ref{fig:earlyimages}(d,h)). The distance measured in the images is about 0.073~mm for the 40~\mmc{} bubble and 0.060~mm for the 60~\mmc{} bubble. We follow the redistribution of stress over the next 400~ms in the 60~\mmc{} record.

Let $\xi$ measure distance upwards from the north pole along the reference axis. We denote the distance to the strongest resolved axial maximum of $q$ by $h(t)$. The stress arch becomes visible when a region of lower $q$ separates this maximum from the pole. Later the crest moves off the axis, and we follow its angular position as well as $h(t)$.

\begin{figure}[htbp]\centering
\begin{minipage}[t]{.239\linewidth}\centering
{\footnotesize\sffamily\color{marine}(a) 140~ms\par}\vspace{1pt}%
\includegraphics[width=\linewidth]{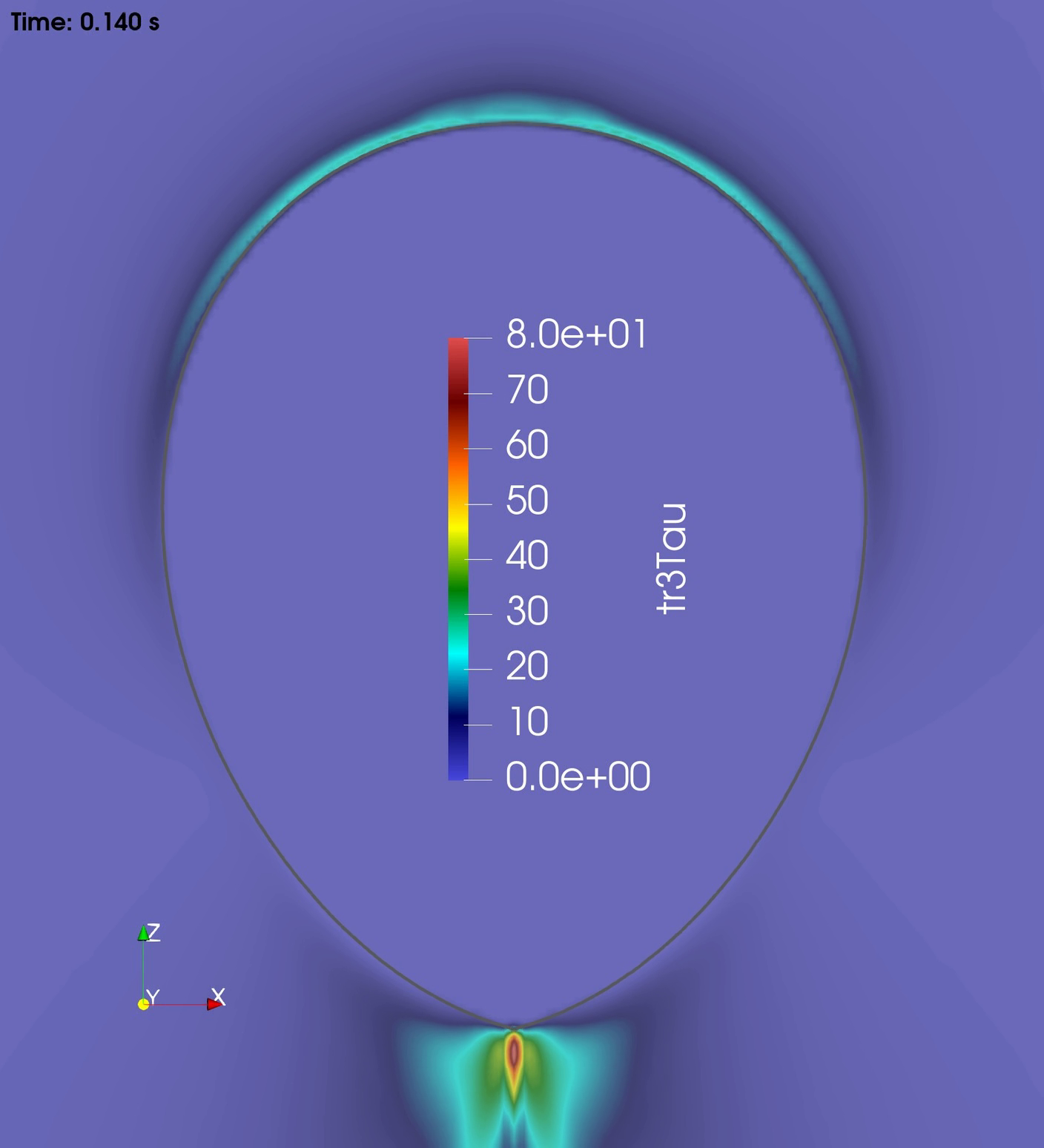}%
\end{minipage}\hfill%
\begin{minipage}[t]{.239\linewidth}\centering
{\footnotesize\sffamily\color{marine}(b) 156~ms\par}\vspace{1pt}%
\includegraphics[width=\linewidth]{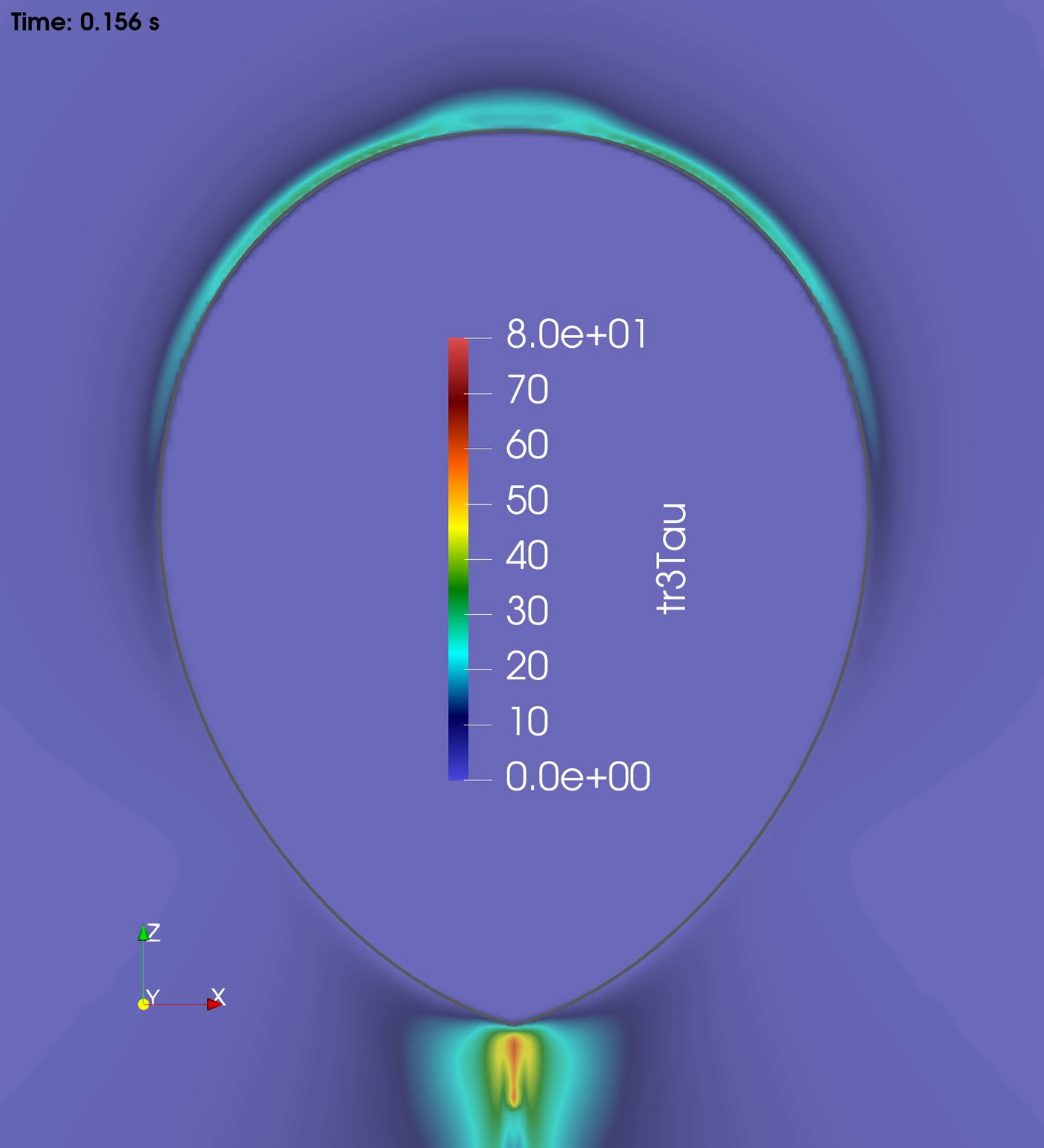}%
\end{minipage}\hfill%
\begin{minipage}[t]{.239\linewidth}\centering
{\footnotesize\sffamily\color{marine}(c) 170~ms\par}\vspace{1pt}%
\includegraphics[width=\linewidth]{figures/TransientBubbleRise_DNSTrace_V60Time170ms_20261231_163244_CET.png}%
\end{minipage}\hfill%
\begin{minipage}[t]{.239\linewidth}\centering
{\footnotesize\sffamily\color{marine}(d) 200~ms\par}\vspace{1pt}%
\includegraphics[width=\linewidth]{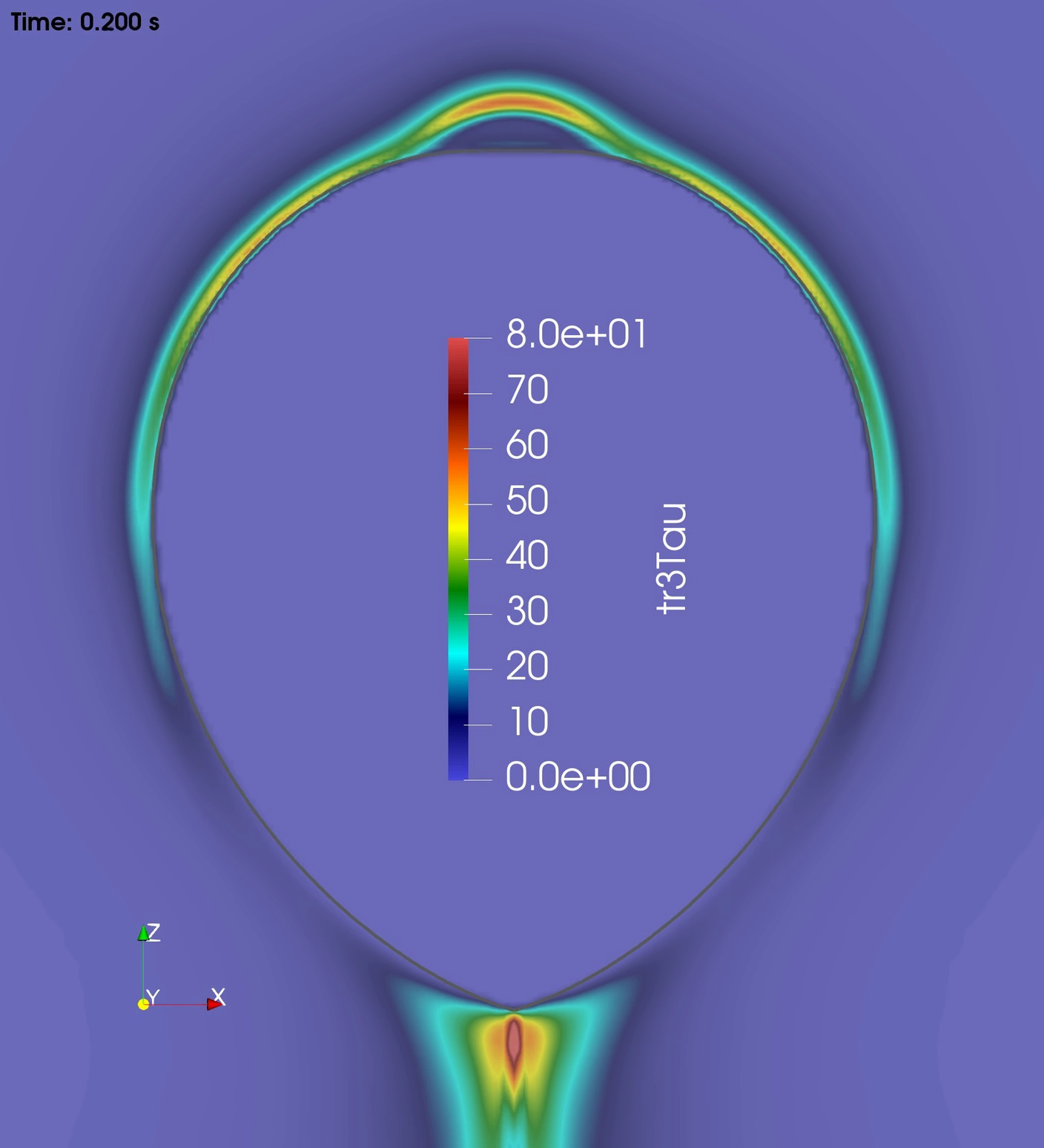}%
\end{minipage}\\[5pt]
\includegraphics[width=1\linewidth]{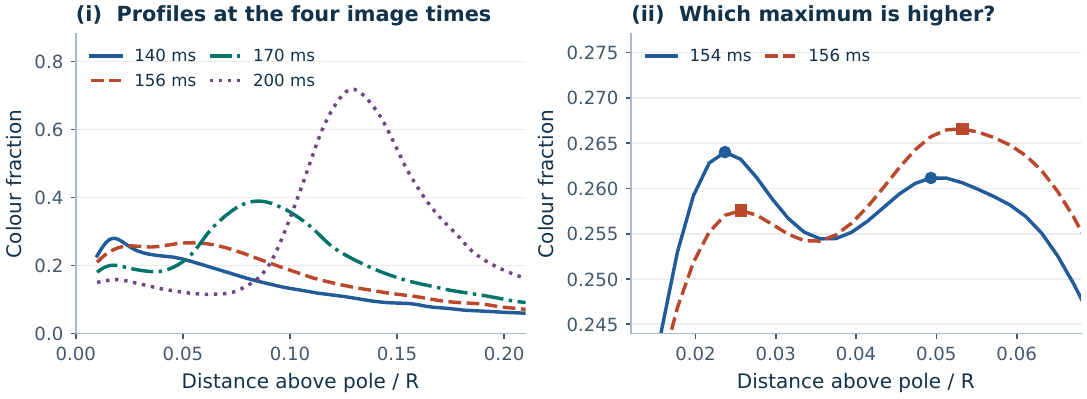}
\caption{Formation of the stress arch above the 60~\mmc{} bubble. Images (a--d) show $q$ on the 0--80~Pa scale. Plot (i) shows the axial profiles at the same four times. Plot (ii) enlarges the region close to the pole at 154 and 156~ms. The symbols identify the two local maxima on each profile. Unity on the colour scale corresponds to 80~Pa.}
\label{fig:profiles}\end{figure}

The early images give the impression of one broad layer. The enlarged profiles in Fig.~\ref{fig:profiles}(ii) resolve two shallow local maxima of $q$, one closer to the pole (inner) and the other farther into the liquid (outer). At 154~ms their positions are $0.024R$ and $0.049R$, and their colour fractions are 0.264 and 0.261. At 156~ms the positions are $0.026R$ and $0.053R$, with fractions 0.258 and 0.267. The outer peak has become the higher of the two. The position of each peak changes by at most $0.004R$, yet selecting the higher one gives an apparent jump of $0.030R$ in $h$. This change of identity does not require the liquid to move that distance in 2~ms.

\begin{figure}[htbp]\centering%
\includegraphics[width=\linewidth]{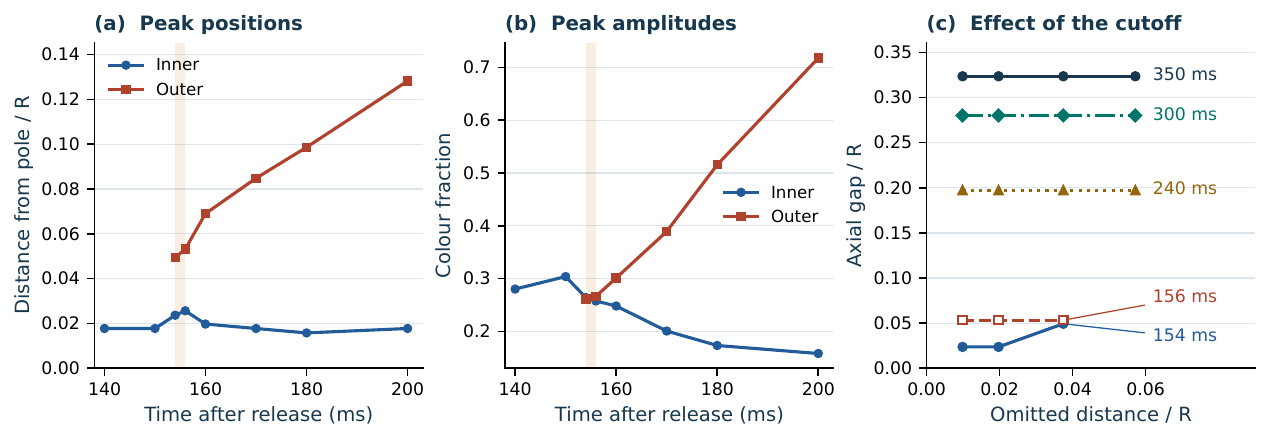}%
\caption{Axial maxima of $q$ above the 60~\mmc{} bubble. Panels (a,b) show the positions and heights of the inner and outer peaks in the profile averaged over seven vertical pixel columns centred on the axis. Shading marks the change in their relative heights at 154--156~ms. A colour fraction of 1 corresponds to 80~Pa. (c) The axial gap $h/R$ gives the distance from the north pole to the highest resolved peak divided by the initial radius. We progressively exclude pixels near the interface. If the largest retained value occurs at the first pixel still included, no peak can be resolved there and the curve stops. The later maxima at 240, 300 and 350~ms retain their positions.}\label{fig:archchecks}\end{figure}

\clearpage
From 156 to 200~ms the outer peak moves steadily away from the pole and grows, while the inner one weakens near the surface (Fig.~\ref{fig:archchecks}(a,b)). How reliably can we locate the higher peak when their heights are so close? We average seven vertical profiles. One pixel column lies on the reference axis and the other six are offset by $\pm3$, $\pm6$ and $\pm9$ pixels. We then omit the first 5, 10, 19 or 29 pixels above the pole and locate the highest remaining peak. At 154~ms, omitting 19 pixels removes the inner peak but retains the outer one. A cutoff of 29 pixels removes both peaks at both times. We therefore distinguish the early change in peak height from the much larger separation visible by 180--200~ms (Appendix~\ref{app:colour}).

The rise velocity has already passed its first minimum near 55~ms and returned to 50~\mms{} near 147~ms when the outer peak overtakes the inner one. Half of the initial velocity loss is recovered near 161~ms. The separated arch develops too late to initiate the rebound.

\FloatBarrier
\clearpage
\subsection{Evolution at nearly constant velocity}
\par\noindent\begin{minipage}{\linewidth}
\noindent Between 160 and 350~ms the axial gap $h$ grows from 0.17 to 0.79~mm, at a mean rate of 3.3~\mms{} (Fig.~\ref{fig:gap} and Table~\ref{tab:arch}).\par\smallskip\centering
\begin{minipage}[t]{.306\linewidth}\centering
{\footnotesize\sffamily\color{marine}(a) 240~ms\par}\vspace{1pt}%
\includegraphics[width=\linewidth]{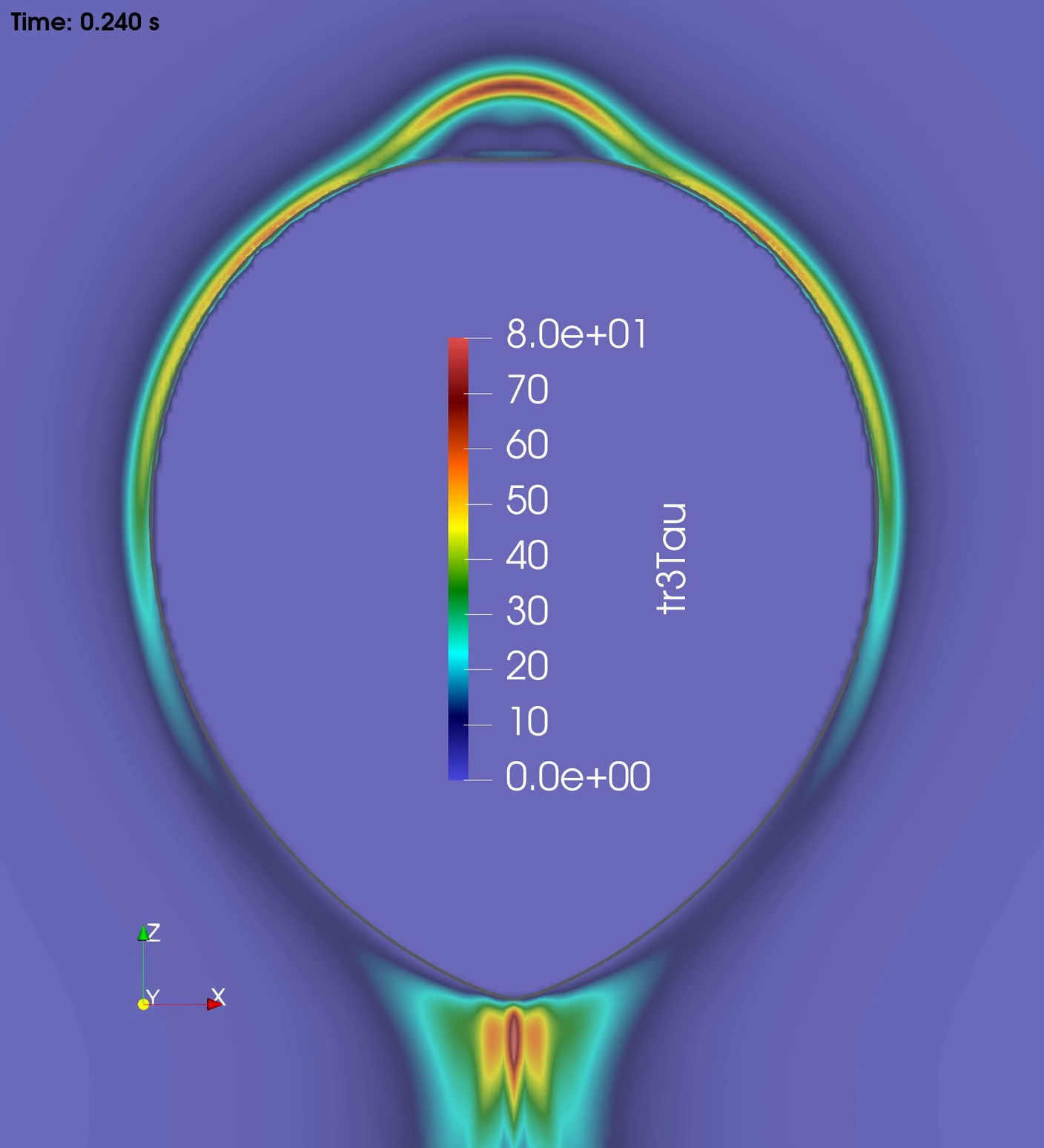}%
\end{minipage}\hfill%
\begin{minipage}[t]{.306\linewidth}\centering
{\footnotesize\sffamily\color{marine}(b) 300~ms\par}\vspace{1pt}%
\includegraphics[width=\linewidth]{figures/TransientBubbleRise_DNSTrace_V60Time300ms_20261231_163244_CET.png}%
\end{minipage}\hfill%
\begin{minipage}[t]{.306\linewidth}\centering
{\footnotesize\sffamily\color{marine}(c) 350~ms\par}\vspace{1pt}%
\includegraphics[width=\linewidth]{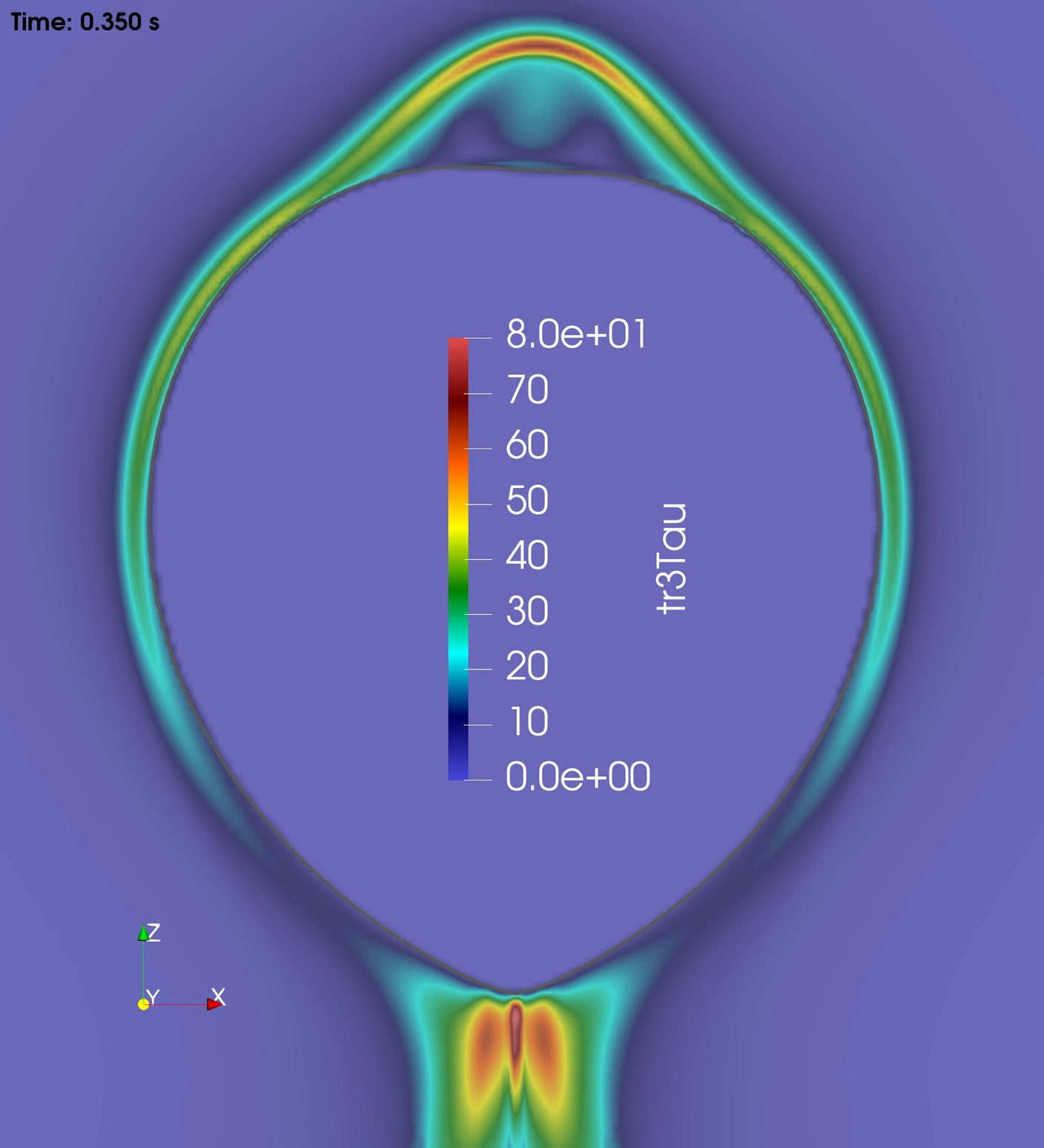}%
\end{minipage}\\[4pt]
\includegraphics[width=1\linewidth]{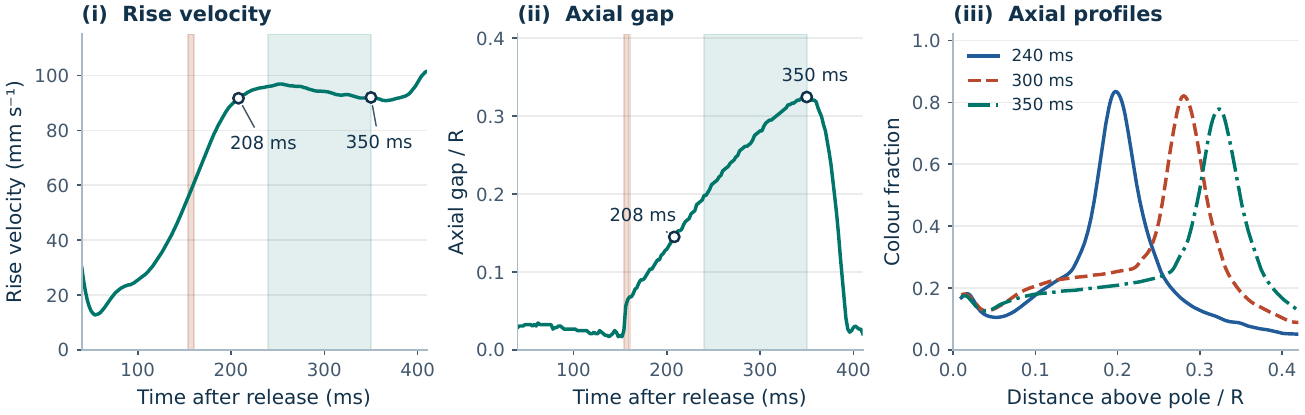}
\captionof{figure}{Continued separation of the stress arch at 60~\mmc{}. Images (a--c) show $q$ on the 0--80~Pa scale. Panels (i,ii) compare the rise velocity and the axial distance $h$ from the north pole. Panel (iii) shows the axial profiles of $q/(80~\mathrm{Pa})$ at the three image times. Open circles mark the nearly equal velocities at 208 and 350~ms and the corresponding values of $h/R$. Shading marks the change in which axial peak is higher and the subsequent growth of the gap at nearly constant velocity.}
\label{fig:gap}\end{minipage}\par

\begin{table}[htbp]\centering\small\setlength{\tabcolsep}{4.5pt}
\caption{Velocity and axial position of the strongest resolved maximum of $q$ for 60~\mmc{}. After 350~ms the crest moves away from the axis, so $h$ no longer describes its full separation from the interface.}
\label{tab:arch}
\begin{tabular}{rrrrrrrrrr}\toprule
$t$ (ms)&160&180&200&208&240&300&350&380&400\\\midrule
$U$ (\mms)&61&77&89&92&96&94&92&92&98\\
$h/R$&0.068&0.100&0.129&0.145&0.198&0.281&0.324&0.196&0.029\\
$h$ (mm)&0.17&0.24&0.31&0.35&0.48&0.68&0.79&0.48&0.07\\\bottomrule
\end{tabular}
\end{table}
In the translating window the stress maximum moves upwards by $0.16R$ and the north pole moves downwards by $0.095R$ between 160 and 350~ms. Their separation thus increases by $0.255R$, independently of the velocity of the window.
During the interval from 240 to 350~ms the bubble travels more than four radii. Its velocity falls from 96 to 92~\mms{}, while $h$ grows by about 64\% (Table~\ref{tab:arch}). At 240, 300 and 350~ms the maxima remain at 100, 142 and 164 pixels above the pole for all four choices of the distance excluded near the interface (Fig.~\ref{fig:archchecks}(c)). These distances agree with the values in Table~\ref{tab:arch} to within one pixel and span about 11--17.5 reference cell widths. The location of the late peak is therefore robust to removal of the near-surface pixels that determine which peak is higher near 155~ms.

Repeating the comparison at equal velocity reveals a second aspect of the transient (Fig.~\ref{fig:gap}(i,ii)). At 208 and 350~ms the bubble rises at about 92~\mms{} and the rear slope $Q_{0.2}$ is 0.41 in both sections. Yet the gap grows from 0.35 to 0.79~mm. Moving each observation by up to one image interval gives a gap ratio of 2.19--2.30 (Appendix~\ref{app:measure}). During the earlier passages through 50~\mms{} it was the rear that distinguished the two states (Section~\ref{sec:equal}). At the higher velocity even the rear slope is nearly unchanged while the stress field ahead of the bubble continues to evolve.

\subsection{Comparison of the stress and pressure fields}
\begin{figure}[htbp]\centering
\begin{minipage}[t]{.316\linewidth}\centering
{\footnotesize\sffamily\color{marine}(a) Mean stress $q$\par}\vspace{1pt}%
\includegraphics[width=\linewidth]{figures/TransientBubbleRise_DNSTrace_V60Time300ms_20261231_163244_CET.png}%
\end{minipage}\hfill%
\begin{minipage}[t]{.316\linewidth}\centering
{\footnotesize\sffamily\color{marine}(b) Extra stress\par}\vspace{1pt}%
\includegraphics[width=\linewidth]{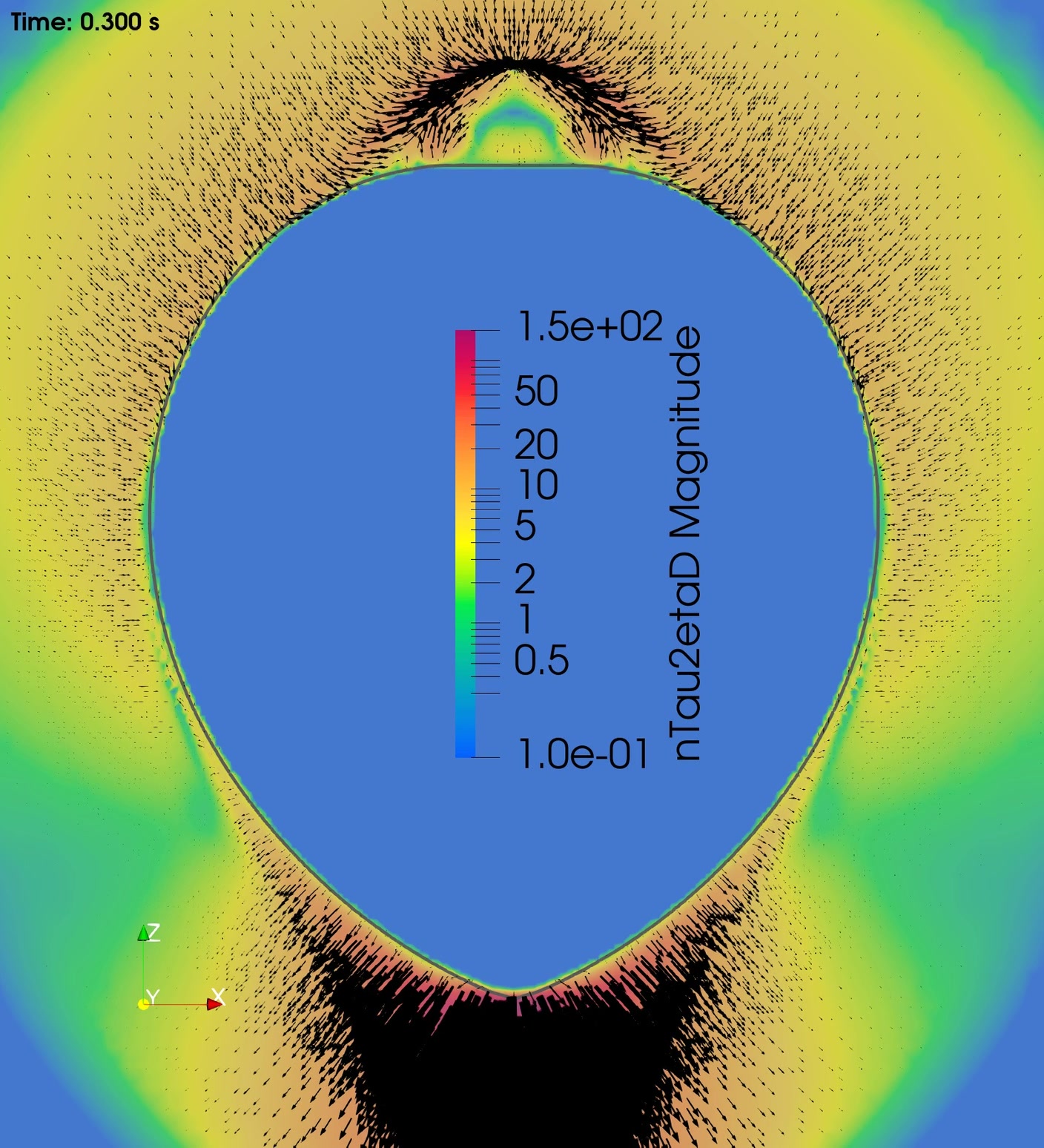}%
\end{minipage}\hfill%
\begin{minipage}[t]{.316\linewidth}\centering
{\footnotesize\sffamily\color{marine}(c) Total stress\par}\vspace{1pt}%
\includegraphics[width=\linewidth]{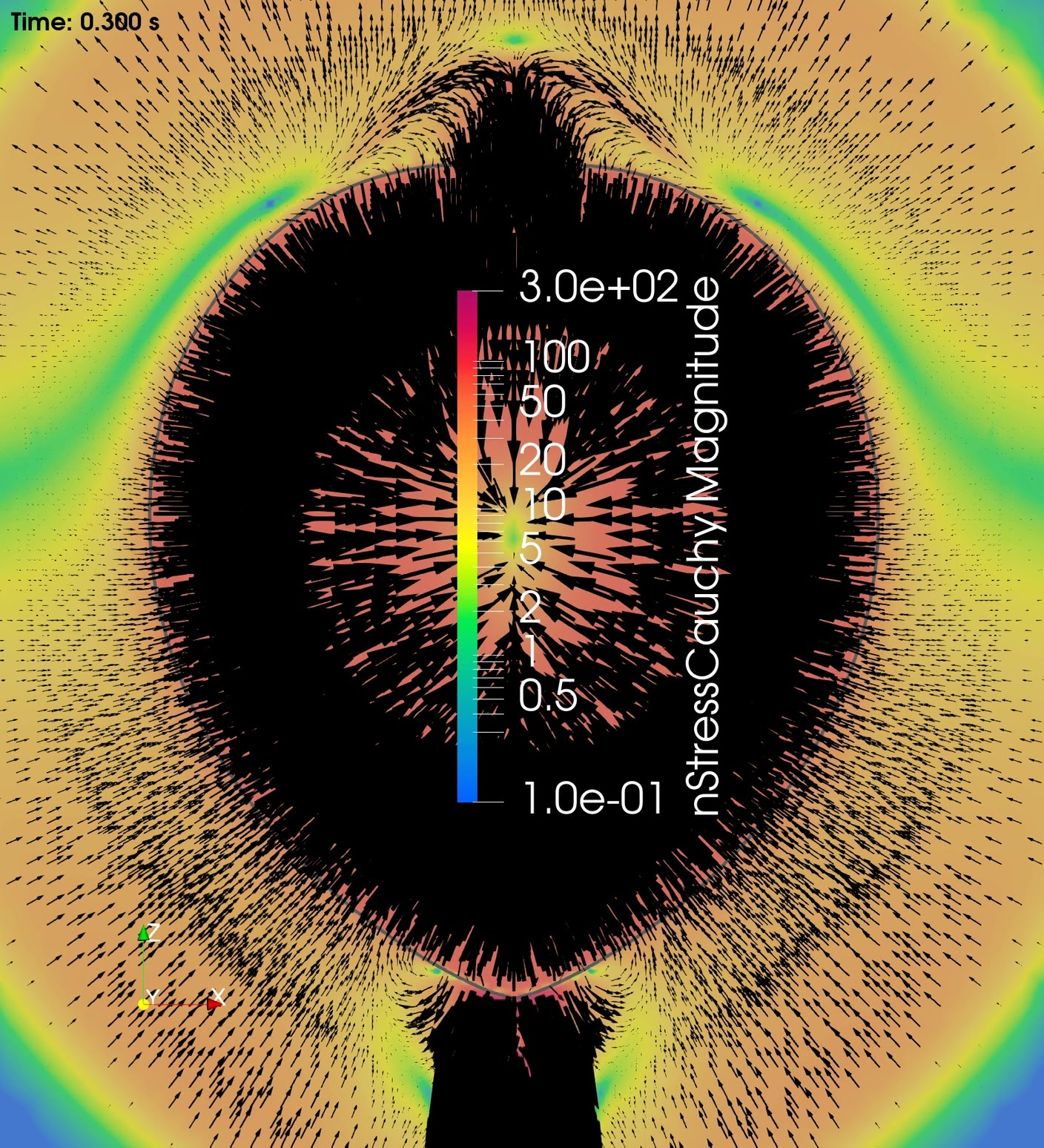}%
\end{minipage}\\[6pt]
\begin{minipage}[t]{.316\linewidth}\centering
{\footnotesize\sffamily\color{marine}(d) Circumferential\par}\vspace{1pt}
\includegraphics[width=1\linewidth,trim={0bp 0bp 606bp 201bp},clip]{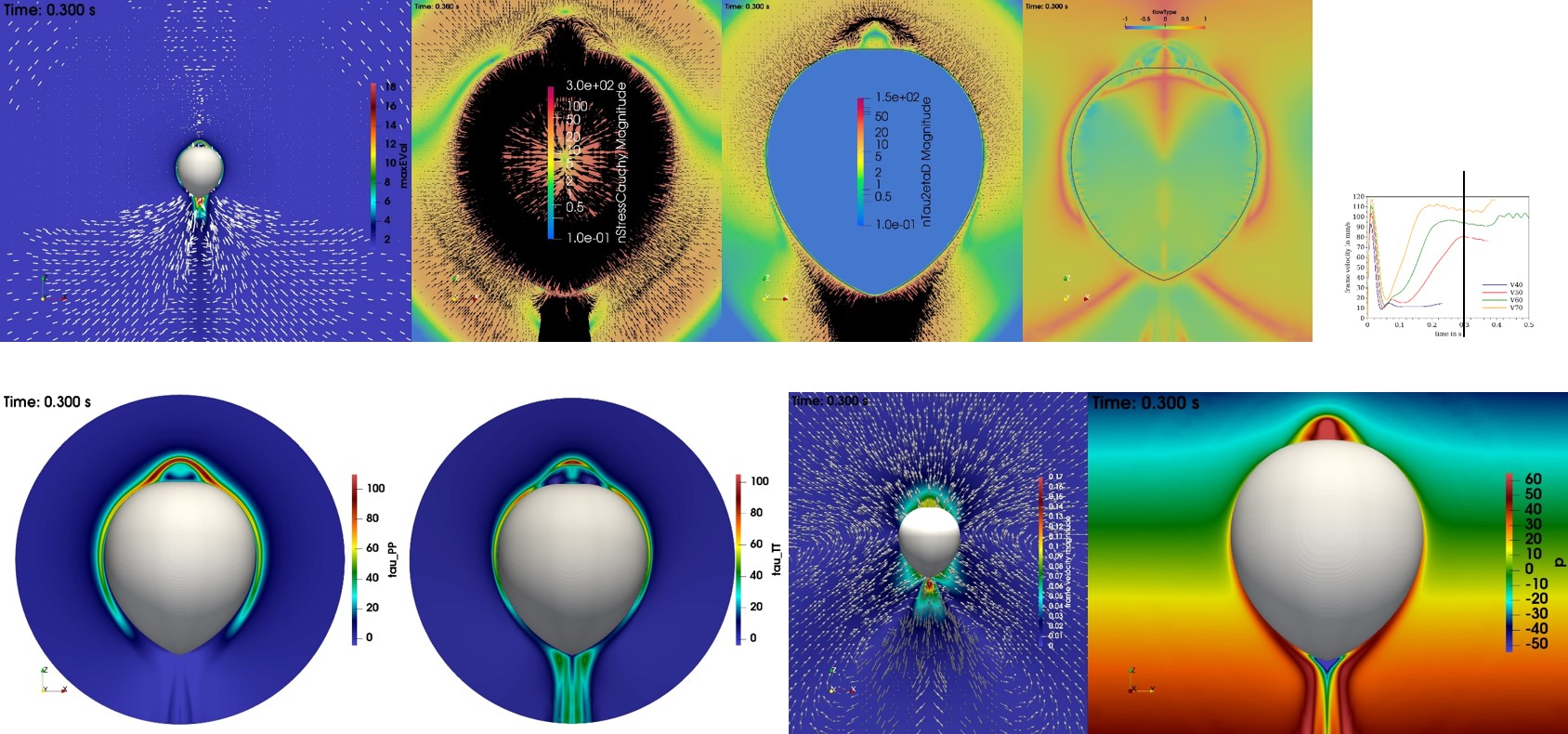}%
\end{minipage}\hfill
\begin{minipage}[t]{.316\linewidth}\centering
{\footnotesize\sffamily\color{marine}(e) Polar\par}\vspace{1pt}
\includegraphics[width=.985166\linewidth,trim={206.5bp 0bp 404.5bp 201bp},clip]{figures/TransientBubbleRise_DNSAtlas_V60Time300ms_20261231_163244_CET.jpg}%
\end{minipage}\hfill
\begin{minipage}[t]{.316\linewidth}\centering
{\footnotesize\sffamily\color{marine}(f) Pressure\par}\vspace{1pt}
\includegraphics[width=1\linewidth,trim={563bp 0bp 0bp 201bp},clip]{figures/TransientBubbleRise_DNSAtlas_V60Time300ms_20261231_163244_CET.jpg}%
\end{minipage}
\caption{The stress arch at 60~\mmc{} and 300~ms. (a) Mean polymer normal stress $q$ on the 0--80~Pa scale. (b,c) Magnitudes and directions of the extra and total stress projections. Black arrows indicate direction and vary in length with magnitude. The background colour shows magnitude on a logarithmic scale. (d,e) Circumferential and polar normal stresses, with ticks from 0 to 100~Pa. (f) Pressure, with ticks from $-50$ to 60~Pa relative to the displayed reference. The pressure is elevated on the side of the arch facing the bubble. Fields (d--f) are enlarged from plate S14 of the \emph{Supplementary field atlas}.}
\label{fig:fields}\end{figure}

At 300~ms the lower values of $q$ between the north pole and the arch coincide with a region of elevated pressure (Fig.~\ref{fig:fields}(a,f)). The circumferential and polar normal stresses (the latter along a meridian) both follow the arch above this region (Fig.~\ref{fig:fields}(d,e)). A thinner layer follows the interface along the flanks. The extra and total stress projections in panels (b,c) differ most visibly in the space beneath the arch, where pressure contributes to the total stress.

The ring of stretched polymer near the interface observed by Jo et al.~\cite{Jo} is a possible precursor. Tracing liquid elements from this ring would test whether they later form the arch. A shell, a torus and a laterally displaced region can all produce an arch in a single vertical cut.

\FloatBarrier
\subsection{Lateral motion of the crest}
After 350~ms the most distant part of the arch moves away from the reference axis. We draw rays from the centre of the initial circular section in the translating window, which we use as the polar origin. Along each ray we locate the strongest resolved maximum of $q$ and measure its radial distance from the interface. The \emph{crest} is the point of largest gap after angular smoothing. Its polar angle $\theta_c$ increases from the upward axis towards the right in the plane of departure. 

\begin{figure}[htbp]\centering
\begin{minipage}[t]{.237\linewidth}\centering
{\footnotesize\sffamily\color{marine}(a) 380~ms\par}\vspace{1pt}%
\includegraphics[width=\linewidth]{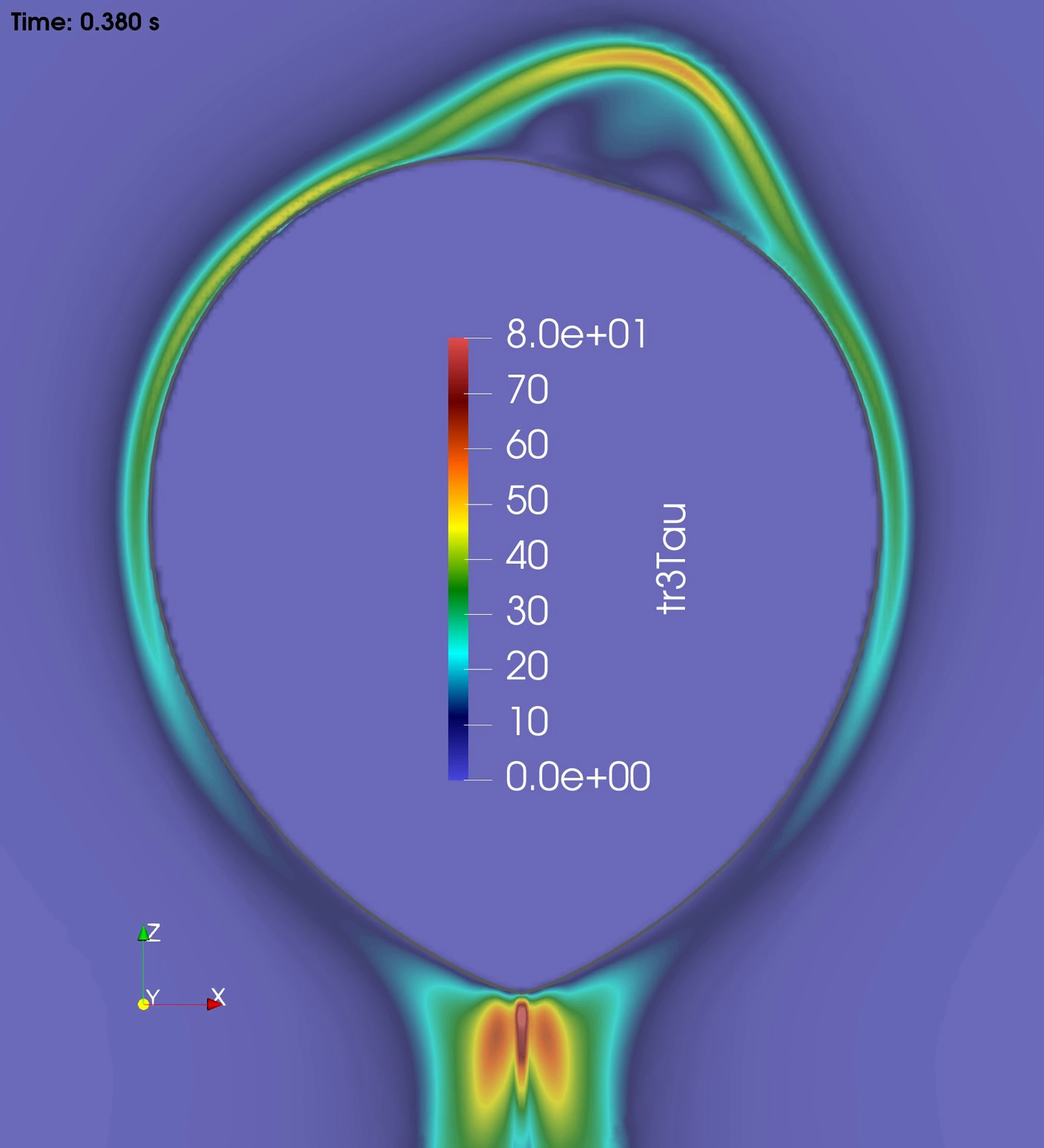}%
\end{minipage}\hfill%
\begin{minipage}[t]{.237\linewidth}\centering
{\footnotesize\sffamily\color{marine}(b) 400~ms\par}\vspace{1pt}%
\includegraphics[width=\linewidth]{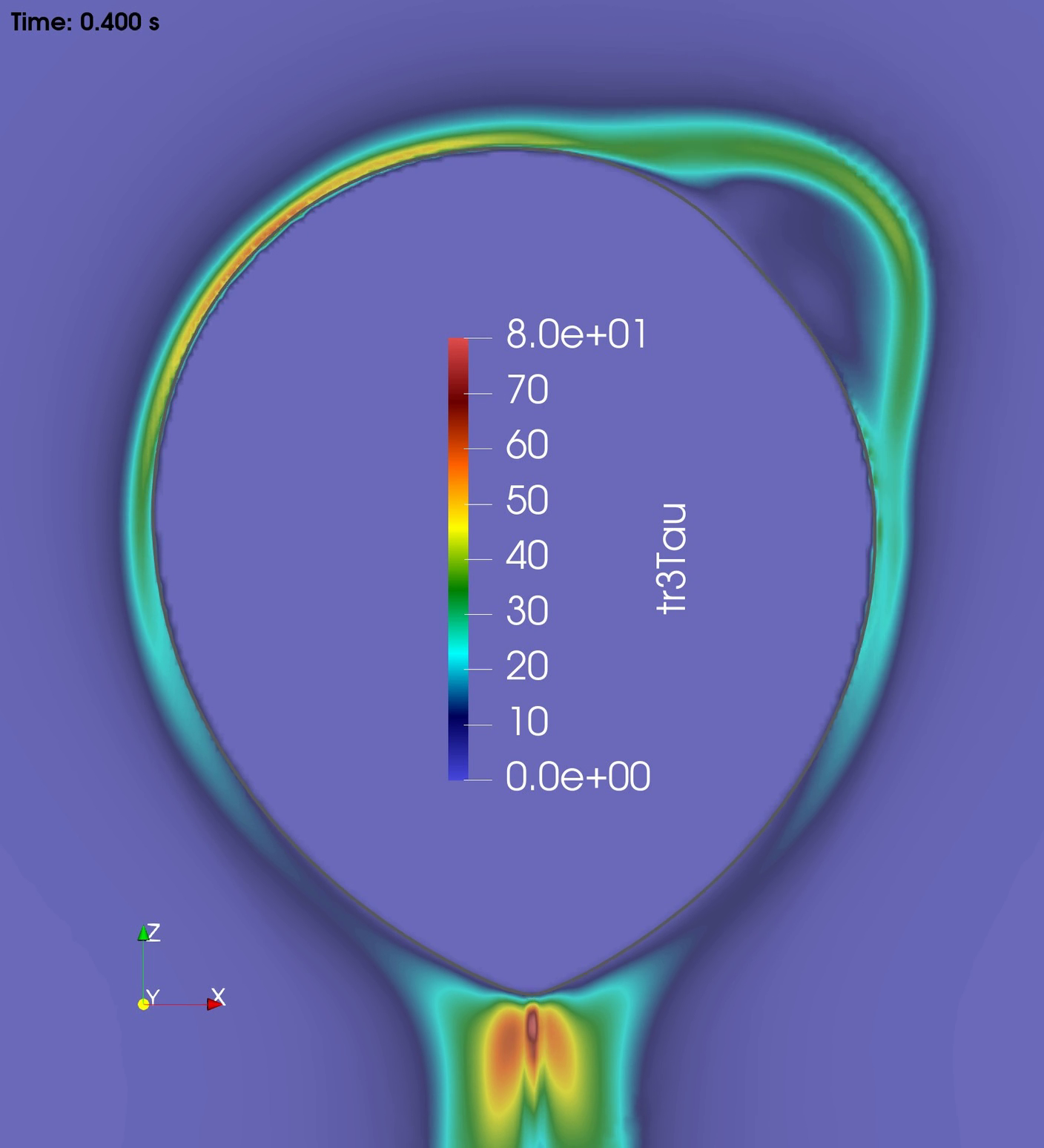}%
\end{minipage}\hfill%
\begin{minipage}[t]{.237\linewidth}\centering
{\footnotesize\sffamily\color{marine}(c) 416~ms\par}\vspace{1pt}%
\includegraphics[width=\linewidth]{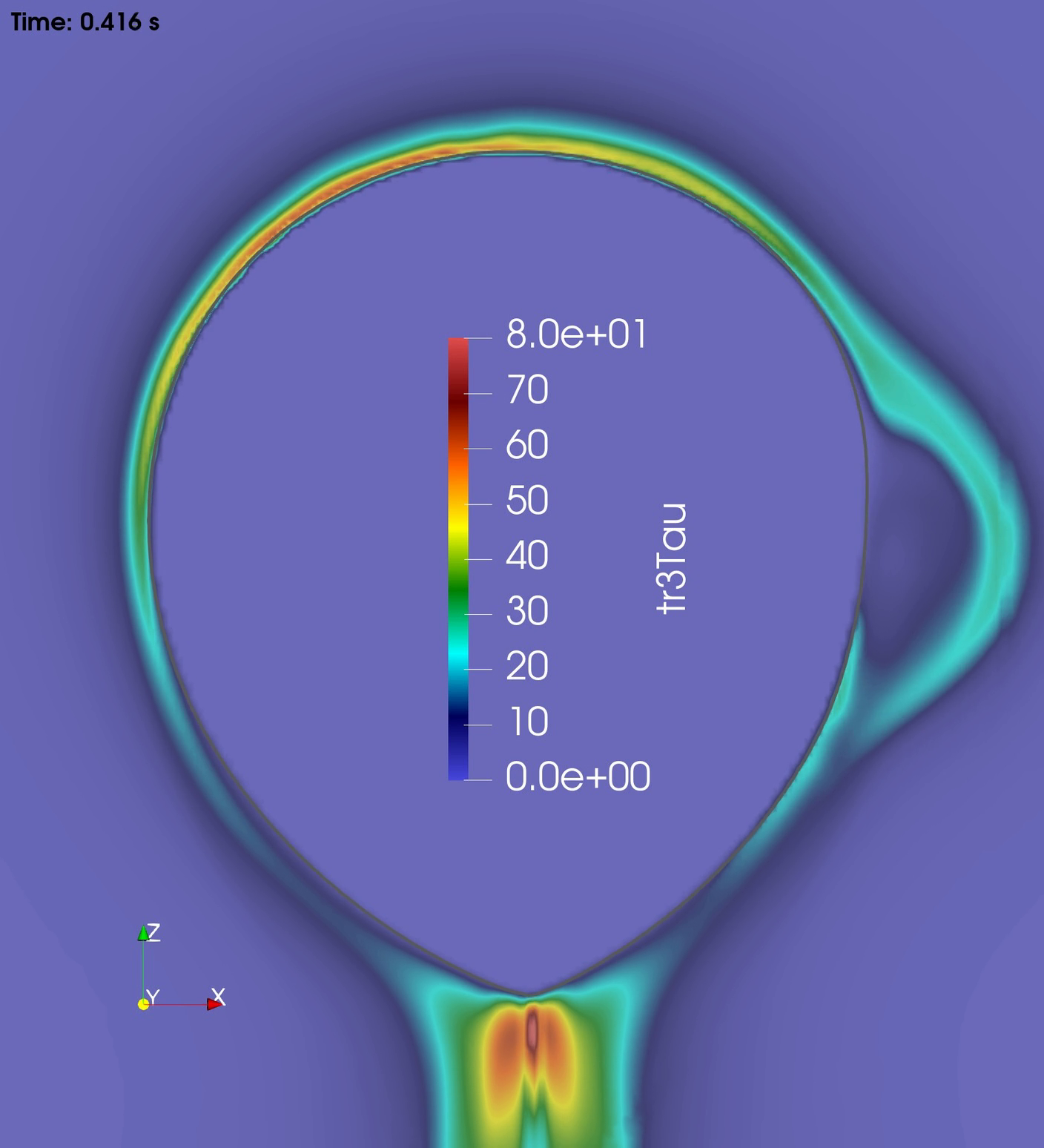}%
\end{minipage}\hfill%
\begin{minipage}[t]{.237\linewidth}\centering
{\footnotesize\sffamily\color{marine}(d) 430~ms\par}\vspace{1pt}%
\includegraphics[width=\linewidth]{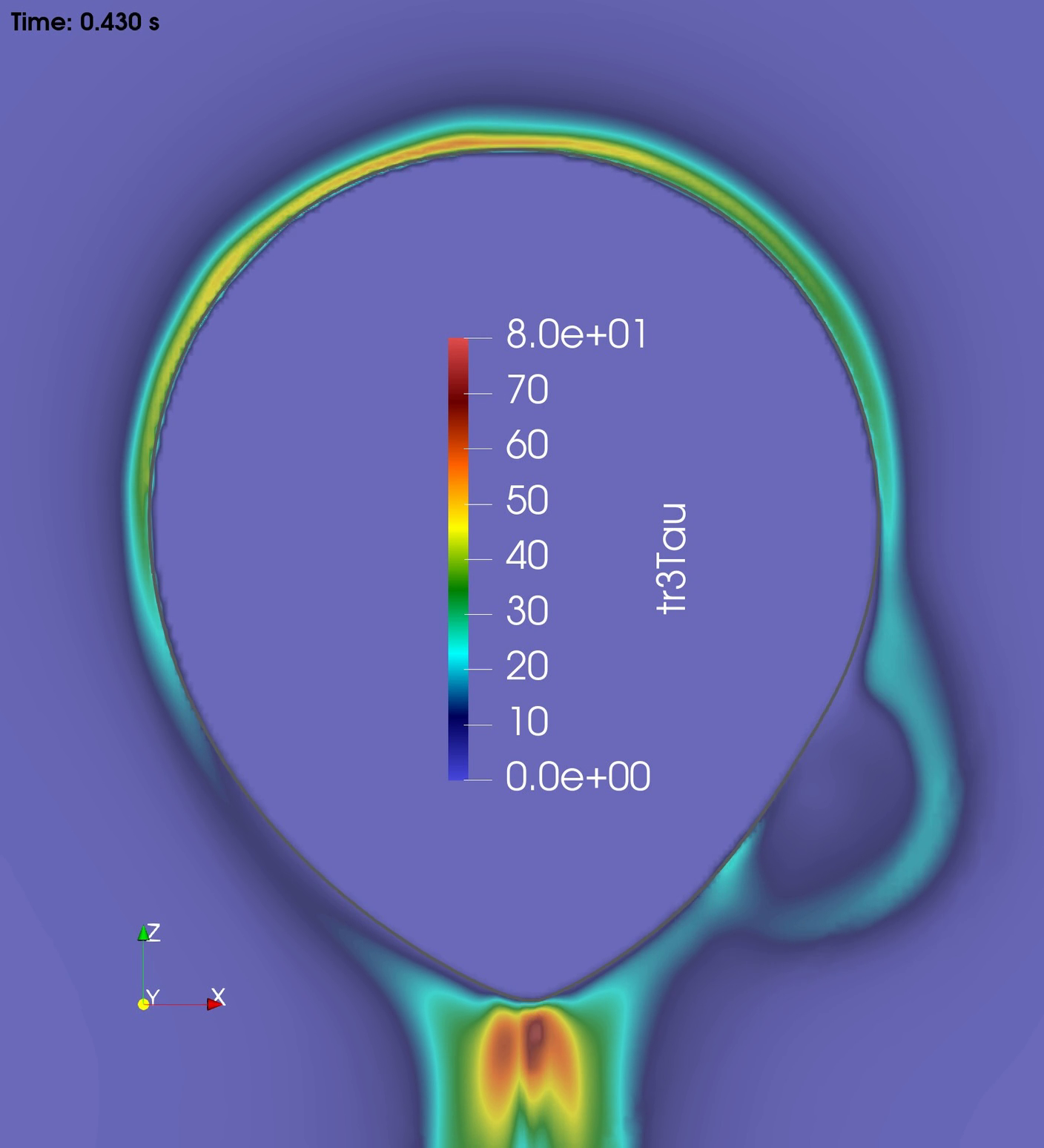}%
\end{minipage}\\[4pt]
\includegraphics[width=1\linewidth]{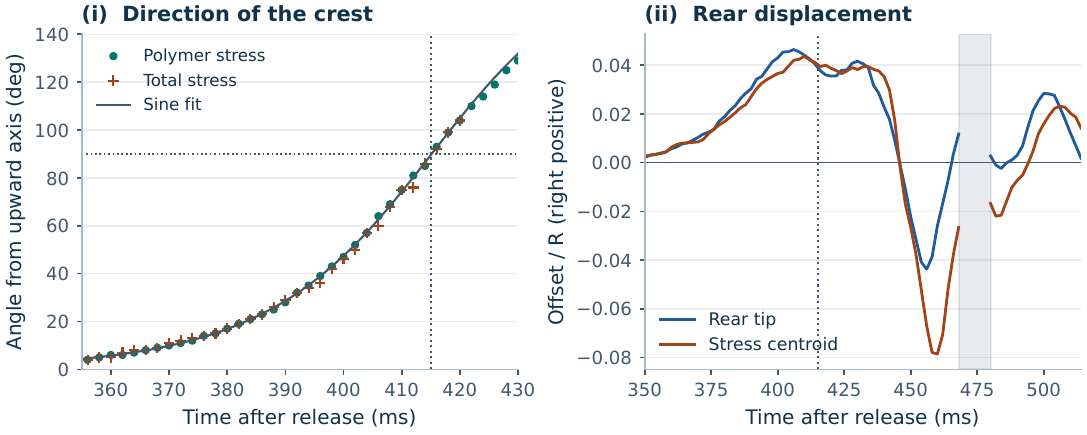}
\caption{Motion of the stress arch and the rear at 60~\mmc{}. Sections (a--d) show $q$ on the 0--80~Pa scale. (i) Polar angle of the point where the ridge of $q$ is farthest from the bubble, compared with an estimate from the total stress projection and a sine fit. (ii) Offset of the rear tip and of the centroid of the high-$q$ region below it, positive to the right of the reference axis. Both reach their rightmost positions before equatorial passage (vertical dotted line) and cross the axis afterwards. Shading indicates missing sections.}
\label{fig:sweep}\end{figure}
By 400~ms the axial gap has fallen to $0.029R$ (Table~\ref{tab:arch}), while the gap at the crest is still $0.34R$. An axial measurement alone would therefore suggest that the arch had almost disappeared.
The crest moves from $17^\circ$ at 380~ms to $47^\circ$ at 400~ms (Fig.~\ref{fig:sweep}(i)). It passes the equatorial direction between 414 and 416~ms, when the angles are $85^\circ$ and $93^\circ$, respectively, and reaches about $129^\circ$ by 430~ms. The rise velocity increases from 91.8~\mms{} at 380~ms to 97.6~\mms{} at 400~ms and 100.8~\mms{} at 416~ms. We describe the angular motion by the following fit to the motion of the stress maximum
\begin{equation}
 \dot\theta_c=k\sin\theta_c,\qquad
 \ln\tan(\theta_c/2)=k(t-t_e).
 \label{eq:sine}
\end{equation}
The sine fit from 360 to 414~ms gives $k=54.3~\mathrm{s^{-1}}$ and equatorial passage at $t_e=415.1$~ms. Ending the fit at 400~ms gives $104^\circ$ at 420~ms, in agreement with the image. The last angle at 430~ms lies close to the $130^\circ$ search boundary, so it is less reliable. Restricting the fit to angles below $110^\circ$ or $120^\circ$ puts the crossing at 415.2 or 415.3~ms. The total stress projections give a similar estimate of 416.0~ms with $k=52.7~\mathrm{s^{-1}}$.

Near the equator the crest lies about $1.28R$ from the polar origin. Its tangential velocity is then roughly $0.17~\mathrm{m\,s^{-1}}$, compared with a bubble rise velocity near $0.10~\mathrm{m\,s^{-1}}$. This tangential velocity describes the motion of the stress maximum. Transport of an existing distribution and growth of a lateral disturbance can both contribute to this motion.

\subsection{Redistribution of hoop stress on the upper flank}\label{sec:hoop}
\begin{figure}[htbp]\centering
\includegraphics[width=1\linewidth]{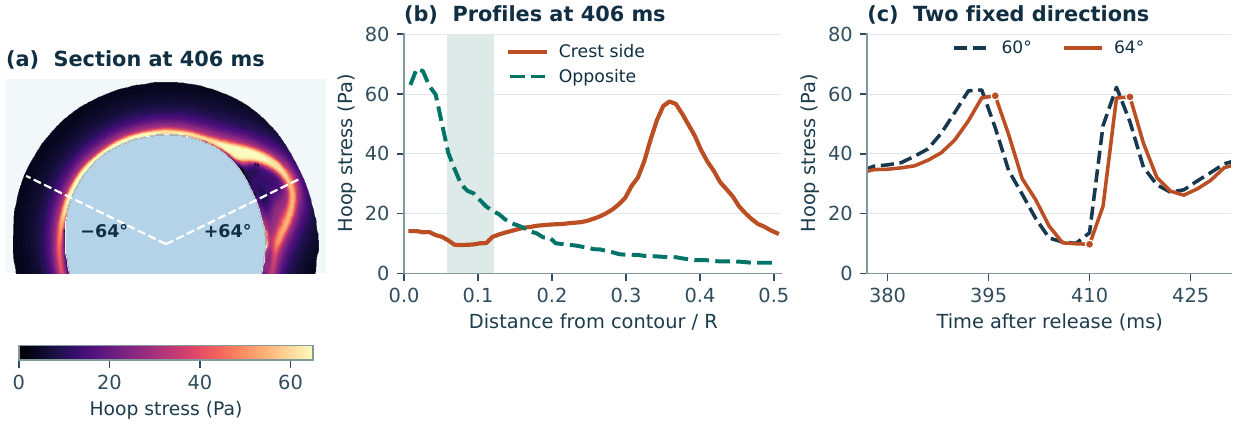}
\caption{Radial redistribution of hoop stress at 60~\mmc{}. (a) Vertical cut at 406~ms. Light blue denotes gas. (b) Profiles on rays through the crest at $64^\circ$ and on the opposite side, averaged over $\pm3^\circ$. Shading marks radial distances $0.060R$--$0.120R$ from the local interface. (c) Mean stress over these same distances at two fixed angles. The dots mark the two maxima and intervening minimum of the mean hoop stress at $64^\circ$.}
\label{fig:radial}\end{figure}

At 406~ms the crest lies at $64^\circ$, on the side of the bubble above the equator. We compare the hoop stress $\polyhoop$ along the ray through the crest with its value at the same polar angle on the opposite side (Fig.~\ref{fig:radial}). The contrast reverses with distance from the bubble.

Averaged over distances of $0.060R$--$0.120R$ from the local contour, the hoop stress is about 10~Pa beneath the crest and 28~Pa on the opposite side. Farther out it rises to nearly 60~Pa on the crest side. Over $0.043R$--$0.436R$ the radial integral on that side is 1.76 times the opposite value. A layer of highly stretched polymer thus persists farther from the bubble where the near-surface stress has fallen. These profiles establish redistribution of stress. Determining how the local stretching rate changes would also require the velocity gradients in the layer.

A fixed ray through the crest at 406~ms provides a check on the interpretation. At $64^\circ$ the mean hoop stress between $0.060R$ and $0.120R$ from the interface reaches 59~Pa at 396~ms, falls to about 10~Pa at 410~ms and returns to 59~Pa at 416~ms. At $60^\circ$ the corresponding values are 61, 10 and 62~Pa at 394, 408 and 414~ms. Each event occurs one image earlier (Fig.~\ref{fig:radial}(c)). A single arch can thus produce two peaks at a fixed probe as its leading and trailing sides cross the sampled interval.

The pressure excess above the pole in the transverse $y$--$z$ section falls halfway from its 350~ms value to its later level by about 380~ms (Appendix~\ref{app:profiles}). Between 380 and 400~ms the bubble gains 5.85~\mms{} of the 9.00~\mms{} recorded by 416~ms. At 400~ms the crest is still only $47^\circ$ from the pole. Changes in the liquid above the pole and on the upper flank thus accompany the acceleration well before the crest reaches the equator.

\FloatBarrier
\subsection{Changes at the rear and front during and after equatorial passage}\label{sec:passage}
\begin{figure}[htbp]\centering
\begin{minipage}[t]{.302\linewidth}\centering
{\footnotesize\sffamily\color{marine}(a) 444~ms\par}\vspace{1pt}%
\includegraphics[width=\linewidth]{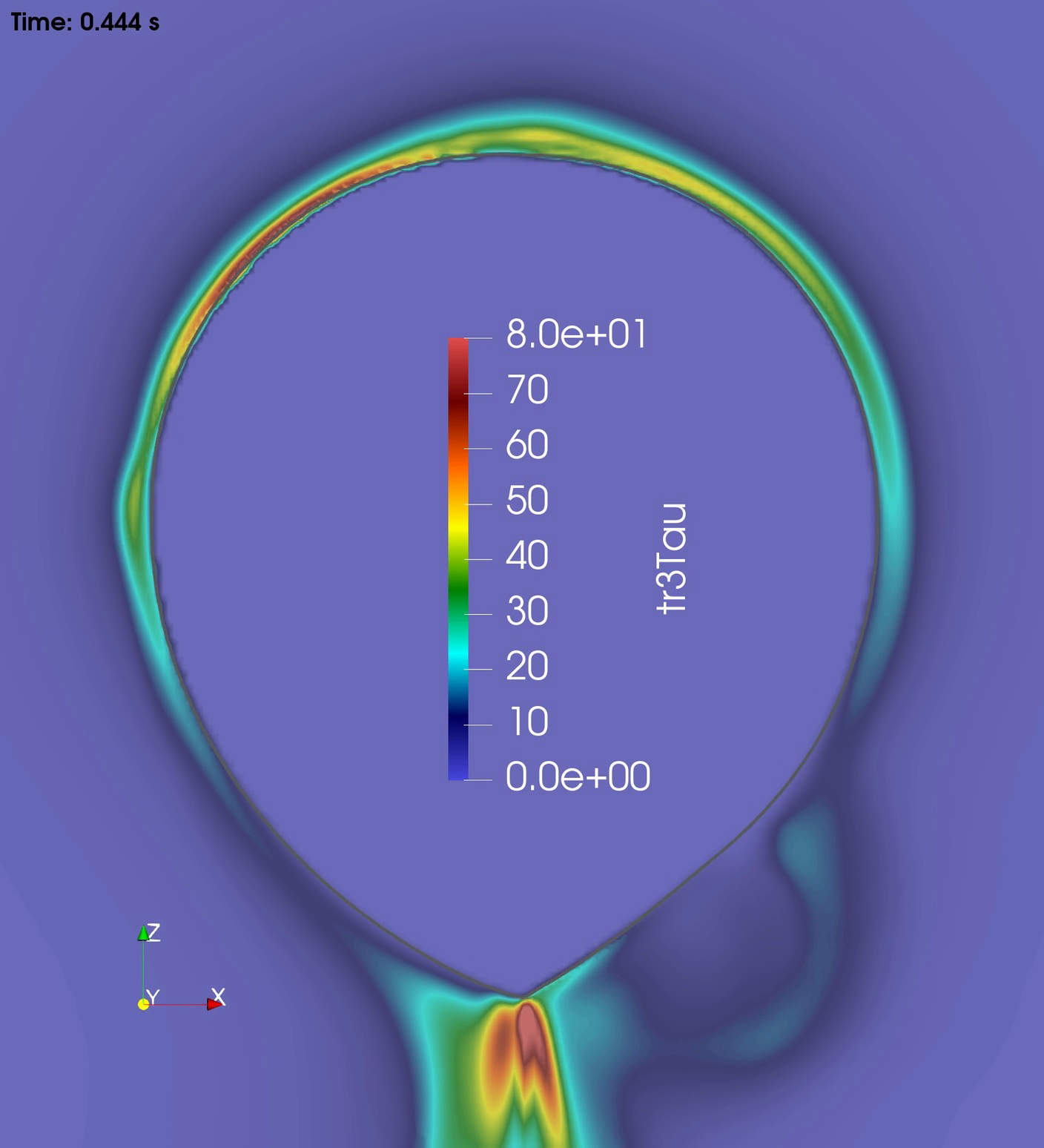}%
\end{minipage}\hfill%
\begin{minipage}[t]{.302\linewidth}\centering
{\footnotesize\sffamily\color{marine}(b) 456~ms\par}\vspace{1pt}%
\includegraphics[width=\linewidth]{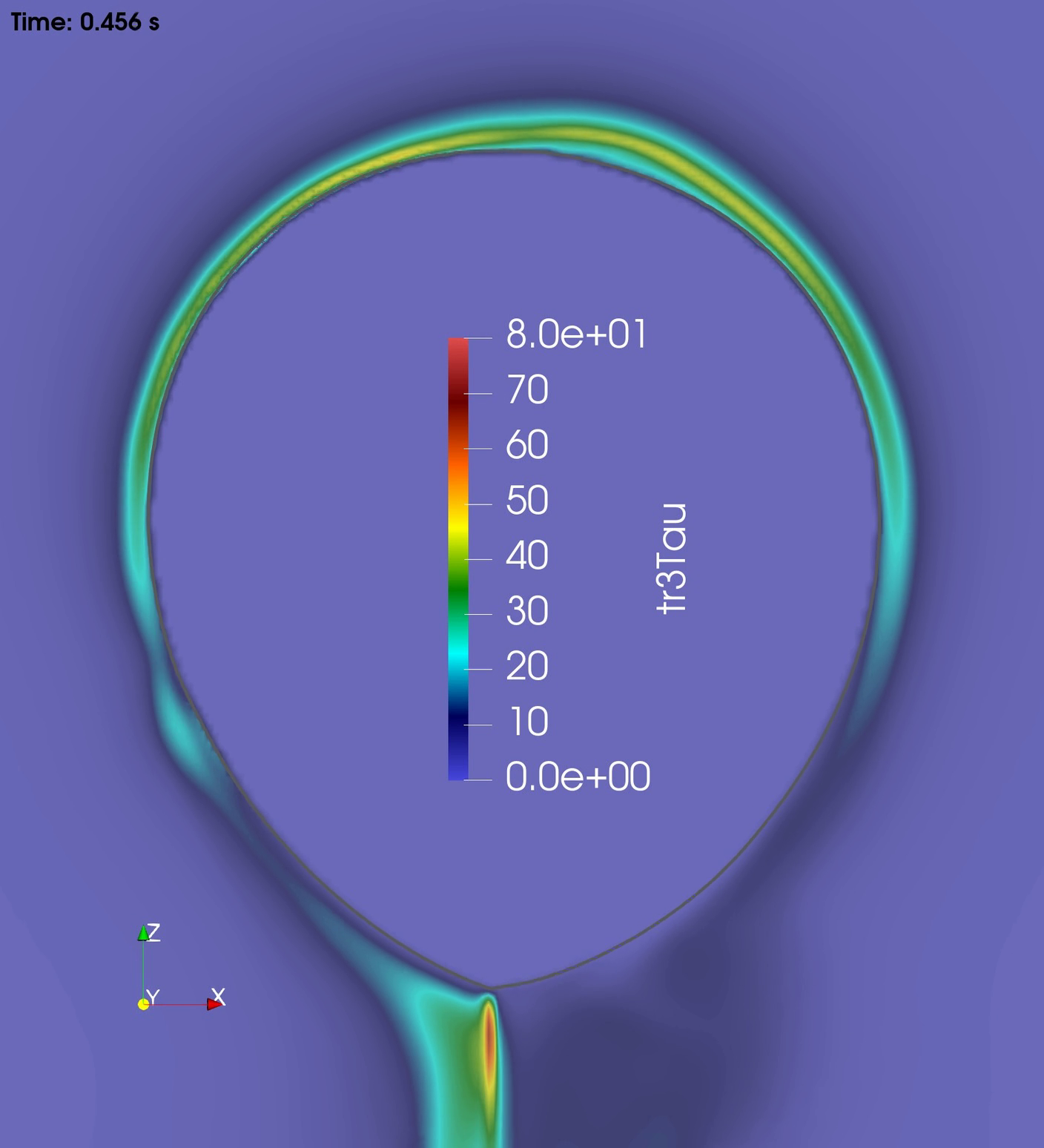}%
\end{minipage}\hfill%
\begin{minipage}[t]{.302\linewidth}\centering
{\footnotesize\sffamily\color{marine}(c) 514~ms\par}\vspace{1pt}%
\includegraphics[width=\linewidth]{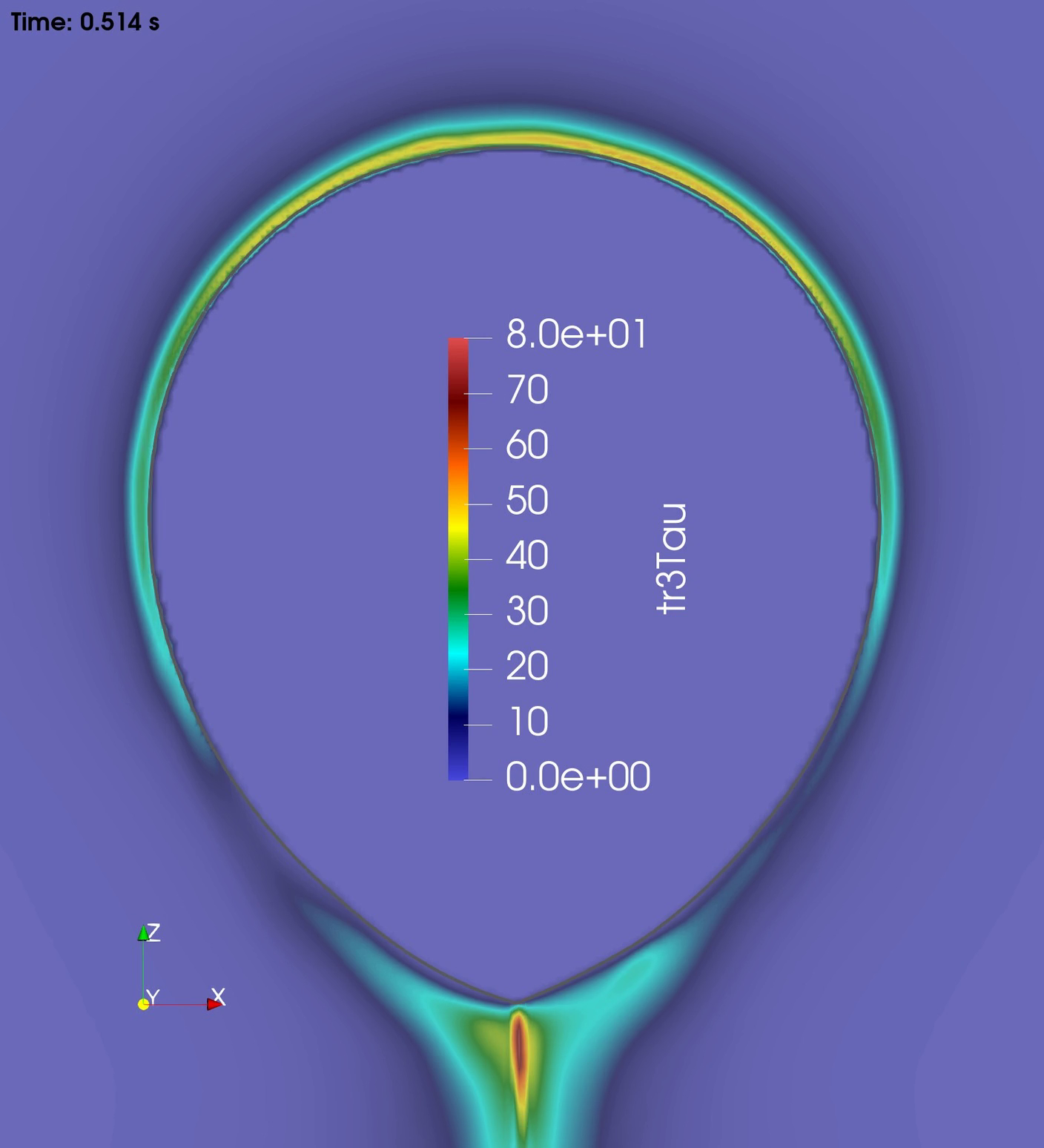}%
\end{minipage}\\[4pt]
\includegraphics[width=1\linewidth]{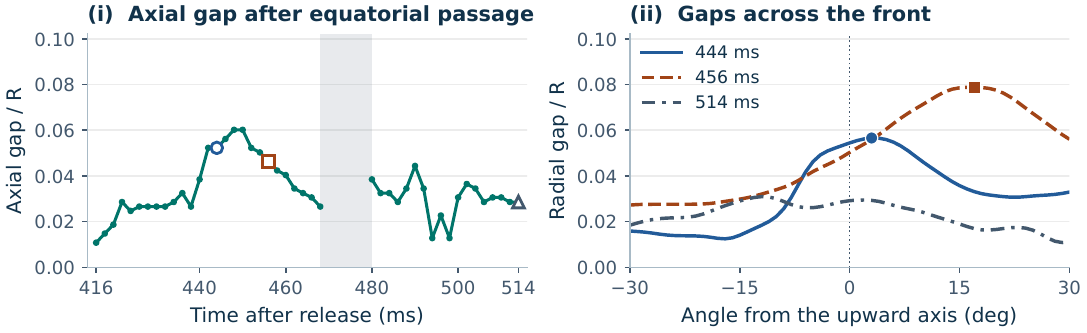}
\caption{Stress near the two poles of the 60~\mmc{} bubble. In (a--c) the colours show $q$ on the same 0--80~Pa scale. The narrow region of high $q$ behind the tip shifts between (a) and (b). (i) Distance from the north pole to the dominant axial maximum of $q$, scaled by $R$, after equatorial passage. Open symbols mark the three sections above. Shading marks missing sections. (ii) Radial distance from the interface to the strongest maximum of $q$ on each ray near the front. Positive angles point to the right. Filled symbols mark the largest radial separations at 444 and 456~ms.}
\label{fig:late}\end{figure}

As the crest moves down one side, the rear tip and the region of high $q$ below it also move laterally (Figs.~\ref{fig:sweep} and~\ref{fig:late}). We track the latter by its \emph{stress centroid}, weighting positions by the excess of $q$ above half the colour scale in a strip below the tip (Appendix~\ref{app:colour}). The largest rightward offsets of the tip and centroid from the initial axis occur at 406~ms ($0.046R$) and 410~ms ($0.044R$), respectively. Both cross the axis near 446~ms. At 462~ms the centroid lies about $0.07R$ to the left of the axis and the tip about $0.02R$ to the left.

The crest passes the equator between the largest rightward offsets at the rear and the return across the axis. Redistribution of stress below the tip can contribute to the larger excursion of the centroid. This sequence does not establish whether the lateral departure of the crest drives the return of the rear tip or whether both respond to a common change in the flow.

After equatorial passage the distance $h$ from the north pole to the strongest axial maximum of $q$ increases again, reaches $0.060R$ at 448--450~ms and falls to $0.029R$ by 514~ms (Fig.~\ref{fig:late}(i)). From 416~ms to the last numerical velocity sample at 499.9~ms the bubble rises at 99--104~\mms{}.

The angular profiles reveal a change that the axial measurement alone would miss. From 444 to 456~ms the axial gap decreases slightly, yet the greatest distance from the interface to the peak of $q$ along any ray within $30^\circ$ of the upward axis increases from about $0.06R$ to $0.08R$ and shifts to the right (Fig.~\ref{fig:late}(ii)). At 514~ms the largest gap in this sector is about $0.03R$. The stress maximum has shifted within a region close to the surface. The much larger separation of the first arch has not recurred in the recorded sections.

\FloatBarrier
\subsection{How the axial stress maximum can move against the liquid flow}
The leading strain rates on the axis near an axisymmetric forward stagnation point are $(\dot\epsilon_t,\dot\epsilon_t,-2\dot\epsilon_t)$, with $\dot\epsilon_t>0$ for axial compression. Here $\dot\epsilon_t$ denotes the local tangential strain rate in each of two directions. It is distinct from the material parameter $\epsilon$ in~\eqref{eq:relax}. In this biaxial extension, the common tangential and the axial conformation eigenvalues $C_t,C_n$ obey
\begin{align}
 D_t C_t&=2(1-\zeta)\dot\epsilon_t C_t-\frac{f}{\lambda}(C_t-1),\\
 D_t C_n&=-4(1-\zeta)\dot\epsilon_t C_n-\frac{f}{\lambda}(C_n-1).
\end{align}
Tangential stretching can thus coexist with axial compression. On the axis the two tangential eigenvalues coincide, so the associated eigenvectors have no unique orientation in the tangent plane. Extension in both tangential directions is consistent with the circumferential and meridional stresses in Fig.~\ref{fig:fields}.

Could the small increase and decrease of the axial gap after passage reflect a periodic stress response to steady stretching? Fix $\dot\epsilon_t\geq0$ and denote the right-hand sides of the two eigenvalue equations by $F_t$ and $F_n$. The two tangential directions contribute equally to the trace. Substitution of $\tr\CC=2C_t+C_n$ into~\eqref{eq:relax} gives
\[
 a_\epsilon=\frac{\epsilon}{1-\zeta},\qquad
 f=\exp[a_\epsilon(2C_t+C_n-3)] .
\]
When $C_t$ varies, both equal tangential eigenvalues vary together. With $C_n$ fixed, the exponent therefore has derivative $2a_\epsilon$. Varying $C_n$ at fixed $C_t$ changes only one eigenvalue. The chain rule gives
\[
 \frac{\partial f}{\partial C_t}=f\,a_\epsilon\frac{\partial(2C_t+C_n-3)}{\partial C_t}=2a_\epsilon f,
 \qquad
 \frac{\partial f}{\partial C_n}=f\,a_\epsilon\frac{\partial(2C_t+C_n-3)}{\partial C_n}=a_\epsilon f.
\]
Using the product rule on each relaxation term $f(C_i-1)$ gives the divergence in the $(C_t,C_n)$ plane,
\[
 \partial_{C_t}F_t+\partial_{C_n}F_n=-2(1-\zeta)\dot\epsilon_t
 -\frac{f}{\lambda}\left[2+\frac{\epsilon}{1-\zeta}(2C_t+C_n-3)\right]<0 .
\]
The bracket exceeds $2-3a_\epsilon>0$ throughout the positive quadrant for the parameters in Table~\ref{tab:mat}. By the Bendixson criterion this excludes periodic orbits of $(C_t,C_n)$ in the prescribed extension. This local result leaves open the dynamics of the stress field in the coupled flow.

To see what moves a stress maximum, consider a smooth outer maximum on the axis before it moves laterally. Let $\xi$ be the distance from the moving pole, $v_\xi$ the liquid velocity relative to it along the axis and $S_q$ the local net production of $q$. The subscripts $\xi$ and $\xi\xi$ on $q$ denote its first and second spatial derivatives. If transverse transport is negligible,
\begin{equation}
 \partial_t q+v_\xi\partial_\xi q=S_q,\qquad
 q_\xi(h,t)=0,\qquad q_{\xi\xi}(h,t)<0 .
\end{equation}
Following this same local maximum gives $0=\dd q_\xi(h(t),t)/\dd t=\partial_t q_\xi+\dot h q_{\xi\xi}$. Differentiating the transport equation in $\xi$ eliminates $\partial_t q_\xi$. Since $q_\xi=0$ there, we obtain
\begin{equation}
 \dot h=v_\xi(h,t)-\frac{\partial_\xi S_q(h,t)}{q_{\xi\xi}(h,t)},\qquad
 \frac{\mathrm d}{\mathrm d t}q(h(t),t)=S_q(h,t).
 \label{eq:ridge}
\end{equation}
By the trace balance~\eqref{eq:production}, $S_q=\tfrac23(1-\zeta)\PP:\mathbf D-fq/\lambda$.

The two relations in~\eqref{eq:ridge} distinguish a change in the value of $q$ at the peak from a change in its position. Here $f=\exp(3\epsilon\lambda q/\eta_p)$, so $\partial_\xi(fq/\lambda)=(f/\lambda)(1+3\epsilon\lambda q/\eta_p)q_\xi=0$ at the axial maximum of $q$. For liquid approaching the pole ($v_\xi<0$), the peak moves outwards if and only if
\[
 \tfrac{2}{3}(1-\zeta)\,\partial_\xi(\PP:\mathbf D)>|v_\xi|\,|q_{\xi\xi}|\qquad\text{at }\xi=h .
\]
Thus the outward increase in polymer stress power must be sufficient to overcome inward transport.

The growth of the arch from 240 to 350~ms (Fig.~\ref{fig:gap}(iii)) illustrates this distinction. The gap increases by about 64\% while the peak value of $q$ inferred from the colours decreases from 66.7 to 62.3~Pa. From~\eqref{eq:relax} and~\eqref{eq:q}, $\lambda/f=\lambda\exp(-3\epsilon\lambda q/\eta_p)$ ranges from about 51 to 56~ms. Over these 110~ms, trapezoidal integration of $fq/\lambda$ along the maximum gives 137.8~Pa. The time integral of the production term in the axial balance is therefore $(137.8+62.3-66.7)$~Pa, or about 133~Pa. Sustained stretching can maintain the peak while its position changes considerably.

Both tangential stresses follow the curvature of the arch (Fig.~\ref{fig:fields}). Tension along a curved layer can sustain a pressure difference across it. If the elevated pressure beneath the arch slows the approaching liquid, the strongest extension may shift outwards into less deformed liquid. The resulting change in stress production could account for the growth of the gap.

A longer residence time by itself would be insufficient. For a tangential separation $l$ evolving at a rate $\dot l=\dot\epsilon_t l$, the accumulated strain is $\int\dot\epsilon_t\dd t=\ln(l/l_0)$. Reducing the strain rate while increasing the time can leave this integral unchanged and allow more time for relaxation.

\section{Discussion}\label{sec:discussion}
\subsection{A common origin of the first rebound}
The first velocity peak occurs before much of the liquid close to the bubble can travel from the north pole to the rear. The instantaneous convective Deborah number is already between 4.47 and 4.66 at the peak. This estimate omits the short deformation history of the liquid. Even at the first velocity minimum a liquid element starting at $5^\circ$ would have accumulated at most 1.91 of the 3.13 required to reach the equator under the transport laws tested in Section~\ref{sec:mechanisms}.

The stress integrals suggest how a rebound can begin earlier. In both imaged cases the polymer contribution becomes less negative before the velocity reaches its minimum. The spatial partition in Section~\ref{sec:rearload} places most of the decrease in meridional resistance above the equator. Newly stretched liquid from the north pole need not already be assisting the rise from below. Liquid initially close to the equator can cross it much earlier than liquid starting near the pole.

Weakening resistance therefore offers an explanation for the rebound of slow and fast bubbles alike. At 40 and 50~\mmc{} even the next brief slowdown is similar. The trajectories separate over a longer interval.

\clearpage
\subsection{Transport of strain and motion of the stress arch}\label{sec:cresttest}
In the model, faster transport helps sustain rapid rise (Section~\ref{sec:tests}). We use the DNS to test how closely the crest of the stress arch follows this transport. Liquid carries strain along a path, whereas a spatial maximum can shift as polymer stretches at one position and relaxes at another.

At 60~\mmc{} the crest takes about 35~ms to travel from $17^\circ$ to the equator. In the model a path carrying strain along the surface is a characteristic of~\eqref{eq:meridional}. Starting at the same time and angle, the characteristic takes 18~ms with the rounded coefficients and 21~ms with the history fit (numerical supplement, Section~10 and Fig.~S7). The crest moves appreciably more slowly.

Between 380 and 416~ms the DNS rise velocity increases by 9~\mms{}, while both model velocities change by less than 0.1~\mms{}. Figure~\ref{fig:radial} shows a redistribution of hoop stress that the single strain $y$ at each angle cannot describe. Close to the surface the hoop stress falls as the crest passes, yet highly stretched polymer persists farther out. The model therefore cannot determine how much this redistribution contributes to the late acceleration.

\subsection{Relation to the velocity jump and the negative wake}
During sustained recovery, faster transport can leave more residual stretch at the equator, as proposed for steady rise in~\cite{Mol}. If a tensile circumferential stress persists into liquid moving towards the vertical axis ($u_r<0$), the corresponding contribution to polymer work can change sign. How much this favours translation depends on the distribution of stress and the surrounding flow.

A negative wake requires downward liquid motion in the laboratory frame. In the translating window even undisturbed liquid at rest in the laboratory moves towards the rear. The sign of the laboratory velocity behind the bubble is consequently essential in comparing wake formation with stress and velocity~\cite{Mol,Ji,JCP,Yang}. For the 60~\mmc{} bubble the vertical liquid velocity changes from upward to downward at $0.20R$ and $0.45R$ below the moving rear tip about 10 and 20~ms after the first velocity minimum, respectively. The development of the wake overlaps with sharpening of the rear, long before the crest of the stress arch leaves the north pole. The timing is consistent with a common influence of polymer deformation on the rear shape and flow. It does not locate the first arrival of stretched polymer below the widest section.

By following a stationary solution as the prescribed volume changes, numerical continuation~\cite{Fra} reveals the possible steady velocities, including unstable ones. Release from rest tests which velocity the bubble approaches. Whether the stress field becomes steady in the frame of the bubble is a separate question. Consider a small lateral perturbation of an axisymmetric base state. If the perturbation is proportional to $\cos\varphi$, its first-order contribution to the vertical resultant vanishes upon integration over the azimuth $\varphi$. It can therefore change the local stress distribution with little effect on the rise velocity.

\clearpage
\section{Conclusions}\label{sec:conclusions}
When do the rise histories of bubbles on opposite sides of the velocity jump separate, and what sustains the difference? We followed single air bubbles of 40, 50, 60 and 70~\mmc{} from rest by three-dimensional direct numerical simulation. We compared the four rise histories with a linear calculation for a spherical bubble, measured the evolving shape and stresses at 40 and 60~\mmc{}, and tested the roles of transport and deformation in a reduced model.

The distinction emerges during recovery. The spherical calculation predicts all four first velocity maxima to within 4~\mms{}, yet the bubbles subsequently lose 84--91\% of their velocity. All four accelerate again. At 150~ms after the first minimum of the rise velocity they have recovered 5, 39, 80 and 94\% of the preceding loss in order of increasing volume. The same ordering persists after each has travelled one initial radius from its velocity minimum.

Returning to the same velocity reveals what has changed in the meantime. At 60~\mmc{} the bubble has almost the same elongation on both passages through 50~\mms{}, yet the rear slope is 2.7 times as large on the second passage. The recorded pressure and polymer contributions increase by comparable amounts. Their changes survive a constant shift of the pressure integral. Possible momentum exchange across the moving integration surface precludes identifying their sum directly with the force accelerating the gas.

The reduced model separates the mechanism that starts the rebound from the feedback that sustains fast rise. At the first velocity minimum, resistance on the upper half weakens rapidly while the lower half still opposes rise. At longer times, the effect of shape on transport and the faster renewal of stretched liquid at high velocity allow slow and fast rise to persist. With one set of coefficients the model approaches 18~\mms{} at 40~\mmc{} and exceeds 80~\mms{} at the three larger volumes. Its transition for release from rest lies near 48.3~\mmc{}, within the 40--50~\mmc{} interval bracketed by the simulations.

The liquid ahead of the bubble continues to change even when both velocity and rear slope are nearly the same. At 208 and 350~ms the 60~\mmc{} bubble rises at about 92~\mms{}, yet the distance from its north pole to the stress arch grows from 0.35 to 0.79~mm. From the north pole, the crest of the stress arch moves down one bubble flank, but most of the next increase in rise velocity occurs before the crest reaches the equator. At $64^\circ$ the mean hoop stress near the surface beneath the crest is only 36\% of the value on the opposite flank, whereas the integral over a wider radial interval is 76\% larger. The coupled model of Section~\ref{sec:coupled} assigns a single strain $y$ to each angular position and misses this late acceleration.

A single passing arch can produce two maxima at a fixed probe. The stress images extend only 98~ms beyond the first image with the crest below the equator, compared with 194~ms from the first dominance of the outer peak at 156~ms to the large gap at 350~ms. No comparable separation from the north pole occurs again in the recorded sections.

\FloatBarrier
\appstart
\setlength{\parskip}{3.5pt}
\setlength{\abovedisplayskip}{6pt}\setlength{\belowdisplayskip}{6pt}
\setlength{\abovedisplayshortskip}{3pt}\setlength{\belowdisplayshortskip}{4pt}
\section{Force contributions on a moving volume-fraction contour}
\label{app:forces}\appnumbers{A}
\subsection{Stress integrals on the liquid-rich contour}
To relate the three force records in~\eqref{eq:sum} to the acceleration of the bubble, we first write the traction resultant required by the momentum balance.

The contour used for the force plots lies on the liquid-rich side of the numerical transition at $\alpha_*=0.90$. Let $\Omega_*$ be the connected region $\alpha<\alpha_*$ enclosing the bubble, with outward unit normal $\mathbf n$. For the three contributions in the one-field momentum balance~\eqref{eq:one}, we define the upward traction integrals
\begin{equation}
 F_j=\int_{\partial\Omega_*}\mathbf e_z\cdot(\mathbf T_j\cdot\mathbf n)\,{\rm d}A,
 \quad
  \mathbf T_j\in\{-p\mathbf I,\,2\eta_{\rm mix}\mathbf D,\,\alpha\PP\},
 \qquad \Omega_*=\{\alpha<\alpha_*\}.
\label{eq:mixtureforces}
\end{equation}
With the full pressure and the mixture stresses, the resultant is $T_z=\sum_j F_j$. On $\Sigma_*=\partial\Omega_*$ the polymer contribution to this balance is
\[
 F_{\rm pol}=\int_{\Sigma_*}\mathbf e_z\cdot[(\alpha\PP)\cdot\mathbf n]\dd A
 =\alpha_*\int_{\Sigma_*}\mathbf e_z\cdot(\PP\cdot\mathbf n)\dd A .
\]
The last equality follows because $\alpha$ is constant on the level surface. It applies to the continuum fields.

The original force record gives the integral $S_{\rm pol}$ at each time. It does not specify whether the tensor $\mathbf T_{p,\rm rec}$ in Section~\ref{sec:discretization} already includes the liquid fraction. We therefore use $S_{\rm pol}$ to quantify changes in the reported force and reserve $F_{\rm pol}$ for the mixture contribution in~\eqref{eq:mixtureforces}. The balance in Appendix~\ref{app:mass} uses $T_z$.

For an axisymmetric surface of radius $r_\perp(z)$, integration over the azimuth gives $\dd A=2\pi r_\perp\sqrt{1+(\mathrm dr_\perp/\mathrm dz)^2}\,\mathrm dz$. Inferring an integral from one meridian requires the projected traction as well as the surface to be axisymmetric. This assumption becomes questionable once the flow changes on one flank. The three-dimensional solver allows such variations.

\subsection{Force changes between two passages through the same velocity}
The solvent, pressure and polymer contributions reach their minima in that order (Fig.~\ref{fig:parts} and Table~\ref{tab:order}). Using the adjusted pressure integral (series~2), we compare the changes between passages through the same velocity so that any constant shift cancels separately for each contribution.

For the bubble volume of 60~\mmc{} this evolution continues well into recovery. The pressure contribution in series~2 reaches a broad maximum near 145~ms. The polymer integral becomes more negative again as the velocity approaches 96~\mms{} near 240~ms.

\begin{center}\small
\captionof{table}{Changes with the late-time pressure adjustment (series~2) between passages at the same velocity, later minus earlier. Subscripts denote pressure, solvent and polymer contributions. Values are rounded after subtraction.}\label{tab:components}
\begin{tabular}{@{}rrrrrrr@{}}
\toprule
$V$ (\mmc) & $U$ (\mms) & $t_1,t_2$ (ms) & $\Delta S_{\rm press}$ & $\Delta S_s$ & $\Delta S_{\rm pol}$ & $\Delta S$\\
&&&\multicolumn{4}{c}{Changes in \microN}\\
\midrule
40 &14 &36.1, 56.5  & $+14$ & $-3$ & $+17$ & $+28$\\
60 &50 &33.6, 147.2 & $+94$ & $-4$ & $+90$ & $+180$\\
\bottomrule
\end{tabular}
\end{center}

For the 60~\mmc{} bubble, linear interpolation of the series~2 polymer force at 33.64 and 147.21~ms gives $-190.6$ and $-100.9$~\microN{}, respectively. Thus $S_{\rm pol}$ still acts downwards on the second passage, although its magnitude has fallen by 47\%. The increase of $89.7$~\microN{} is close to the increase of $94.1$~\microN{} in the pressure contribution. Any constant offset cancels in each difference.

\subsection{How the pressure integral was adjusted}\label{app:pressures}
The original record (series~1) was adjusted on the assumption that the sum of the three reported contributions should vanish once the rise velocity became constant. A fixed upward correction was applied to the integrated pressure contribution for each bubble, producing series~2. Over the common intervals from 20~ms to 122 and 261~ms, respectively, the median increases measured from the curves are 67~\microN{} for 40~\mmc{} and 145~\microN{} for 60~\mmc{}. The independently digitized solvent and polymer integrals agree to about 1~\microN{} or better over most of these intervals.

The adjustment acts on an integrated force. Adding a spatially uniform constant to $p$ would leave the integral over a closed surface unchanged since $\int_{\partial\Omega_*} n_z\,\dd A=0$. Removing a hydrostatic gradient is a different operation. If $p_d=p+\rho gz$, the full and reduced resultants on a constant-density surface satisfy $T_z=T_{d,z}+\rho(\alpha_*)gV(\alpha_*)$, where $V(\alpha_*)$ is the enclosed volume.

\subsection{Momentum balances for the material gas volume and the moving contour}\label{app:mass}
Consider first the material gas volume in a sharp-interface description with no mass transfer. For constant surface tension on a closed surface the integrated capillary force vanishes. For gas mass $m_g$ and vertical velocity $U_g$ of its centre of mass, the full exterior traction obeys
\begin{equation}
 T^{\rm sharp}_z-m_g g=m_g\dot U_g .
\end{equation}
At zero vertical acceleration the resultant of traction and gravity vanishes, so the integrated exterior traction balances the gas weight. An effective inertia containing part of the surrounding liquid belongs to a different partition of the momentum balance.

For the moving contour let $M_*=\int_{\Omega_*}\rho\,{\rm d}V$, use the window velocity $U$, and retain laboratory velocities. Define relative momentum $P_{\rm rel}$, outward mass flow rate $J$ and net rate of outward transport of relative vertical momentum $\Phi_{\rm rel}$ by
\begin{align}
 P_{\rm rel}&=\int_{\Omega_*}\rho(u_z-U)\,{\rm d}V, \qquad
 j=\rho(\uu-\mathbf w_*)\cdot\mathbf n,\\
 J&=\int_{\partial\Omega_*} j\,{\rm d}A,\qquad
 \Phi_{\rm rel}=\int_{\partial\Omega_*}(u_z-U)j\,{\rm d}A ,
\end{align}
where $\mathbf w_*$ is the local velocity of the contour. The outward mass flux $j$ is measured per unit area in $\mathrm{kg\,m^{-2}\,s^{-1}}$. The net outward mass flow rate $J$ has units of $\mathrm{kg\,s^{-1}}$ and $\dot M_*=-J$. The surface-tension force represented inside the volume by~\eqref{eq:one} has vertical component $C_z=\int_{\Omega_*}\mathbf e_z\cdot\mathbf f_\sigma\,\dd V$. It is separate from $T_z$. The transport theorem applied to vertical laboratory momentum gives
\begin{align}
 T_z+C_z-M_* g&=\frac{{\rm d}}{{\rm d}t}(M_* U+P_{\rm rel})
       +\int_{\partial\Omega_*} u_z j\,{\rm d}A,\\
 T_z&=M_*(g+\dot U)+\dot P_{\rm rel}+\Phi_{\rm rel}-C_z .
 \label{eq:contour}
\end{align}
The term $U\dot M_*$ cancels $UJ$. Even at $\dot U=0$, the enclosed mass, the rate of change of relative momentum and the flux of relative momentum enter the traction balance. Under pure advection the regular level sets of a smooth phase fraction would be material. Numerical phase transport can induce motion of these levels relative to the fluid. The thickness of the transition layer alone does not determine the associated momentum flux. A discrete test of~\eqref{eq:contour} would require the changes in cell momentum and the conservative face fluxes for the actual time steps. A gradient of the plotted colour field cannot supply those fluxes.

For the mixture law $\rho=\rho_g+(\rho_l-\rho_g)\alpha$, the mass depends on the spatial distribution of liquid fraction inside the surface. With $V(\alpha_0)=|\{\alpha<\alpha_0\}|$ over the same isolated bubble region,
\begin{equation}
 M_*=\rho(\alpha_*)V(\alpha_*)-(\rho_l-\rho_g)\int_0^{\alpha_*} V(\alpha_0)\dd\alpha_0 .
\end{equation}
This follows by integrating $\alpha_*-\alpha$ inside the contour. For illustrative densities of 1000.9 and 1.2~kg\,m$^{-3}$, $\rho(0.9)\simeq901$~kg\,m$^{-3}$. A uniform outward increment of only $1.08~\mu$m at this density over the initial spherical area of a 60~\mmc{} bubble would add about one gas mass. The estimate illustrates the sensitivity to contour position.

\subsection{Does the late-time adjustment apply during acceleration?}\label{app:offset}
Can a constant pressure adjustment make the sum of the recorded forces proportional to the acceleration throughout the rise? Allow the proportionality factor $m$ to depend on the rise velocity $U$. If $S=S_0+m(U)\dot U$ for a constant $S_0$, every pair of times $t_1<t_2$ with $U(t_1)=U(t_2)$ must satisfy
\begin{equation}
 \overline S_{U_0}= \frac{1}{t_2-t_1}\int_{t_1}^{t_2}S(t)\,{\rm d}t=S_0 ,\qquad U_0=U(t_1)=U(t_2).
\end{equation}
To see this, define $M_0(u)=\int_0^u m(s)\dd s$. Then $\dd M_0(U(t))/\dd t=m(U)\dot U$. The time integral of the acceleration term is $M_0(U(t_2))-M_0(U(t_1))=0$ because both endpoints have the same velocity. This test avoids differentiating the velocity data.

\begin{center}
\includegraphics[width=.91\linewidth]{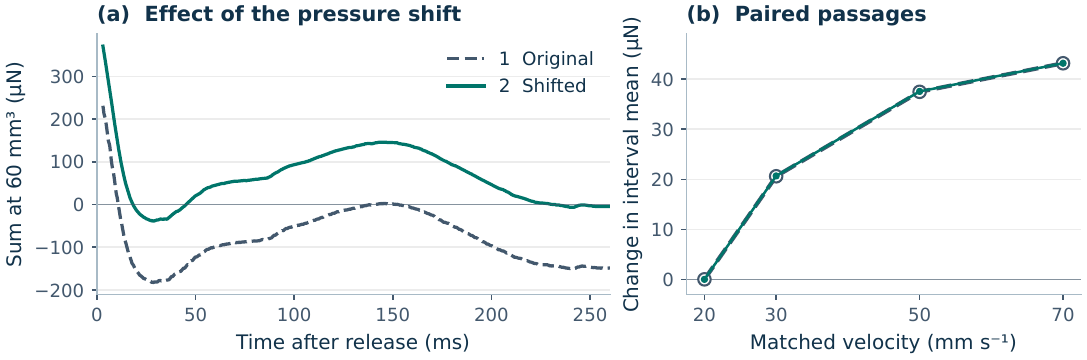}
\captionof{figure}{Testing the pressure adjustment at 60~\mmc{}. (a) Sum of the three vertical forces before and after the adjustment. (b) Mean force between the two passages through each selected velocity, relative to the mean for 20~\mms{}. The law $S=S_0+m(U)\dot U$ predicts zero difference for every pair.}\label{fig:offset}
\end{center}

\begin{center}\begin{minipage}{\linewidth}\centering\small
\captionof{table}{Mean vertical force $\overline S_{U_0}$ between the two passages through $U_0$ for the 60~\mmc{} bubble. The digitized rise velocity decreases through $U_0$ at $t_1$ and increases through it at $t_2$.}\label{tab:means}
\begin{tabular}{@{}rrrrr@{}}
\toprule
$U_0$ (\mms) & $t_1$ (ms) & $t_2$ (ms) & Series 1 (\microN) & Series 2 (\microN)\\
\midrule
20 & 44.7 & 74.0 & $-105.7$ & 38.3\\
30 & 39.9 &114.8 & $-85.1$ & 59.0\\
50 & 33.6 &147.2 & $-68.2$ & 75.9\\
70 & 28.3 &171.0 & $-62.5$ & 81.5\\
\bottomrule
\end{tabular}
\end{minipage}\end{center}

\textit{Two intervals around the same velocity minimum.}
The 60~\mmc{} bubble slows through 50~\mms{} at 33.6~ms and regains this velocity at 147.2~ms. Between these times it passes through 20~\mms{} at 44.7 and 74.0~ms (Table~\ref{tab:means}). We average the piecewise linear force record over each interval, including the interpolated endpoint values. In series~2 the longer interval gives 75.9~\microN{} and the shorter one 38.3~\microN{}. Thus
\[
 \Delta\overline S=\overline S_{50}-\overline S_{20}
                 =(75.9-38.3)~\microN=37.6~\microN .
\]
Here the subscripts give $U_0$ in \mms{} (Fig.~\ref{fig:offset}(b)). The pressure, solvent and polymer contributions to this difference of means are $+18.24$, $-4.86$ and $+24.20$~\microN{}, respectively. Table~\ref{tab:components} compares the forces at the two ends of a single interval.

For series~1 we obtain $\Delta\overline S=37.5$~\microN{}. Locating the passages from the numerical window velocities gives 37.2 and 37.3~\microN{} in series~1 and~2 (numerical supplement, Section~11).

\textit{Sensitivity to the passage times.}
We repeated the comparison for each of the nine pairs obtained by choosing one velocity from 19, 20 and 21~\mms{} and one from 49, 50 and 51~\mms{}. For each pair we located the two passages through each velocity. We then shifted each of these four times independently by $-2,-1,0,1$ or $2$~ms to test the effect of timing uncertainty. Over the $9\times5^4=5625$ choices per series, the longer interval always gave the larger mean. The differences ranged from 29.5 to 46.3~\microN{}.

\textit{Sensitivity to reading the force curve.}
The shorter interval lies entirely within the longer one in every comparison. Let $f_I$ be the fraction of the longer interval covered by the shorter one, and let $\overline S_{\rm out}$ be the time average over the two remaining portions taken together. At the nominal velocities,
\[
 f_I=\frac{29.3}{113.6}\simeq0.258,\qquad
 \overline S_{50}=f_I\overline S_{20}+(1-f_I)\overline S_{\rm out}.
\]
Thus $\Delta\overline S=(1-f_I)(\overline S_{\rm out}-\overline S_{20})$. A constant shift of the pressure force cancels. If the error in reading $S(t)$ is at most $e$ in magnitude, the absolute error in either average in parentheses is also at most $e$. Even with errors of opposite signs, the change in $\Delta\overline S$ cannot exceed $2(1-f_I)e$. To account for the entire difference would require $e$ of at least 25.3~\microN{} at the nominal times, or 19.9~\microN{} in the most favourable timing test. These are required error magnitudes. The plots give no independent estimate of the actual error.

The measured interval means therefore disagree with the common value predicted by $S=S_0+m(U)\dot U$. The three force records alone cannot determine the momentum stored inside the contour, its flux across the contour or the capillary contribution in~\eqref{eq:contour}.

\FloatBarrier
\section{DNS image measurements and sampling sensitivity}\label{app:measure}\appnumbers{B}
\subsection{Geometry and correspondence of observations}
For each time label in the image sequences at 14 frames per second we used the middle frame, rounding forward. At bubble volumes of 40 and 60~\mmc{} the initial circular sections have equivalent radii of 423 and 507 pixels and centres at $(695,703)$ and $(693,727)$, respectively, with the abscissa increasing to the right and the ordinate downwards. We located the narrow grey transition from the gas side and used a fixed centre for early comparisons. We tracked late lateral shifts separately.

We interpolated linearly, first in velocity on each branch to obtain the passage times, then in the shape measurements at these times. Shifting each passage independently by $-2$, 0 or $+2$~ms leaves a minimum slope ratio of about 1.94 over the eight matched velocities from 35 to 70~\mms{} and the nine pairs of time shifts at each velocity. Each shift spans at most one image interval.

For the late comparison at 60~\mmc{} the digitized velocities at 208 and 350~ms are 91.83 and 91.99~\mms{}, with $Q_{0.2}=0.412$ in both sections. We compared every pair drawn from 206, 208, 210~ms and 348, 350, 352~ms. The nine velocity differences are below 0.8~\mms{}. The slopes range from 0.402 to 0.417 and the ratios of later to earlier gap from 2.19 to 2.30. The overall elongation changes from 1.185 to 1.134 for the central pair.

\begin{table}[htbp]\centering\small
\caption{Sensitivity to the secant width at 60~\mmc. The slopes at 50~\mms{} use pixel ordinates at the given offsets. The last column gives the range of rising-to-falling slope ratios across all eight velocities.}
\label{tab:width}
\begin{tabular}{rrrrr}\toprule
$\delta$ &Offset (px)& Falling & Rising & Ratio range\\\midrule
0.15&76 &0.097&0.346&2.75--3.96\\
0.20&102&0.141&0.390&2.30--3.10\\
0.25&127&0.179&0.430&2.01--2.63\\
0.30&152&0.224&0.471&1.78--2.35\\\bottomrule
\end{tabular}
\end{table}
Table~\ref{tab:width} gives slopes evaluated directly from the stored profiles. The small difference from the tracked value 0.386 in Section~\ref{sec:equal} illustrates the effect of boundary sampling. The slope during recovery exceeds that during deceleration over a twofold range of secant widths. A secant over a finite interval cannot distinguish a cusp from a tip rounded on a smaller scale.

\subsection{Colour maxima and lateral displacement}\label{app:colour}
We average the axial profiles from seven columns spaced three pixels apart around the reference axis. Before matching the image colours to their nearest colours on the displayed scale, we multiply the 8-bit red, green and blue components of the colour bar by 0.60 and add 63. The resulting colour fraction estimates $q/q_{\rm scale}$. A Gaussian of width two pixels smooths the profile. Excluding five pixels next to the interface gives peak positions of 12 and 25 pixels at 154~ms and 13 and 27 pixels at 156~ms. The colour fractions of 0.258--0.267 lie well inside the scale. For the seven available individual sections at 140, 156, 170, 200, 240, 300 and 350~ms, we repeated the test on each of the seven unsmoothed columns with the original conversion and two alternatives, $(0.56,67)$ and $(0.64,57)$. The largest retained colour fraction was below 0.90 in all cases. At 154~ms the averaged profile alone is available. Varying the conversion, lateral position and smoothing gives $h/R=0.317$--0.330 at 350~ms.

If the 108-cell reference diameter applied locally, one cell would span 9.4 pixels in the 60~\mmc{} images. The five-pixel exclusion is only 0.53 nominal cells. We therefore repeated maximum selection at cutoffs of 10, 19 and 29 pixels. A maximum at the cutoff cannot be distinguished from a peak inside the excluded region. At 154~ms a 19-pixel exclusion removes the inner maximum, and the 25-pixel outer peak remains. The 29-pixel exclusion removes both maxima at both times. The maxima at 100, 142 and 164 pixels at 240, 300 and 350~ms, respectively, remain interior for every cutoff. Similarly, the $0.2R$ rear secant spans about 10.8 nominal cells, supporting a finite-width geometric measure. Neither pixel precision nor these conversions establishes local DNS convergence of stresses or tip curvature.

On rays spaced by one degree up to $130^\circ$ either side of the vertical we located the strongest signal of $q$ outside the gas. We smoothed its distance from the interface with a five-degree median and a Gaussian width of $1.7^\circ$ and tracked the largest gap. For comparison, on the right of the section we measured the fraction of dark pixels in the total stress arrows (all channels below 62) between $1.08R$ and $1.38R$ and smoothed the angular position over three degrees. The angular interval and duration of the sequence of total stress projections limit this check.

For Fig.~\ref{fig:late}(ii) we search within $30^\circ$ of the upward axis. Angular smoothing makes the central value slightly different from the seven-column estimate in (i). We vary both origin coordinates (horizontal shifts $0,\pm10$ pixels and vertical shifts $0,\pm20$), the three colour conversions, the blue minus red threshold (40, 50, 60), and the radial and angular Gaussian widths (1, 2, 3 pixels and $1.2^\circ$, $1.7^\circ$, $2.5^\circ$). Across these 729 choices, the largest gap lies at $2$--$6^\circ$ at 444~ms and $14$--$19^\circ$ at 456~ms. At the nominal angles of $3^\circ$ and $17^\circ$ the peaks lie 29 and 41 pixels from the interface. A 29-pixel exclusion reaches the former peak while the latter remains distinct.

For the late tip position we weighted contour points within 155 pixels on either side of the axis exponentially with height above the lowest point (decay length three pixels). The stress centroid is the mean horizontal coordinate weighted by the positive part of $q/q_{\rm scale}-0.5$ in a strip $0.04R$ to $0.16R$ below the rear. We subtract column 693 from both positions in Fig.~\ref{fig:sweep}(ii) and divide by 507 pixels. Changes in the distribution of intensity can move the centroid relative to the tip.

\subsection{Velocity and stress samples around the moving contour}\label{app:profiles}
For all four bubbles we linearly interpolate the numerical output to each time of the matched plot records (numerical supplement, Table~S12). At 60~\mmc{} the discrepancies at 208, 350, 380, 400, 406, 416 and 436~ms are below 0.15~\mms{}. Between 380 and 416~ms the velocity gain is 9.06~\mms{} from the plot and 9.00~\mms{} from the numerical output. The latter supplies the velocity gains in Section~\ref{sec:hoop}.

In the laboratory velocity section ($R=271.5$ pixels) we register the rear position from the corresponding contour. At each depth below the rear we take the median over 21 columns centred on the initial axis and 11 rows centred at the prescribed depth. The same 2~ms brackets for reversal result when we match normalized colours or adjust the colour bar brightness by a factor of 0.78.

In the hoop stress section ($R=117$ pixels) we follow rays from the registered centre to the edge of the grey gas region and then outward into the liquid. We match colours to the displayed scale after multiplying the colour bar intensities by 0.78. We average seven rays at one-degree spacing and sample every pixel in radial distance from the local contour. Figure~\ref{fig:radial} uses offsets 7--14 for the near-surface average. Summing over offsets 5--51 with the same radial increment on both sides gives the integral ratio 1.76. Moving the outer limit to 46 or 59 pixels gives 1.55 or 1.90. These are line integrals in a section. They carry neither a volume weight nor a projection on the rise direction. The two time histories in panel (c) use the same seven-ray average centred at $60^\circ$ and $64^\circ$, respectively, at offsets 7--14.

For the pressure comparison we sample 21 pixels vertically above the local contour ($R=266$ pixels) in the transverse $y$--$z$ section, averaging five rows. At each lateral coordinate $y$ we subtract the median pressure of more distant liquid at the same height ($420$--$479$ pixels from the axis on both sides), then remove the median residual over $150\leq|y|\leq194$ pixels. We integrate this excess with weight $|y|$ over $|y|\leq0.5R$ and reference it to the 350~ms value and the mean over 400--416~ms. Varying the height (10, 21, 32 pixels), half-width ($0.35R,0.5R,0.65R$) and colour conversion (normalized colours or brightness factors 0.75 and 0.81) gives 377.5--382.4~ms for the halfway point. The weighting defines a timing measure for the transverse section. It cannot give the axial pressure force once symmetry is lost.

\FloatBarrier
\setcounter{equation}{0}\renewcommand{\theequation}{C\arabic{equation}}
\section{Linear unsteady motion of the spherical bubble}\label{app:lin}
With zero initial polymer stress, $\widehat{\PP}=2\eta_p\widehat{\mathbf D}/(1+\lambda s)$. Adding the solvent stress therefore gives $2\eta^*(s)\widehat{\mathbf D}$. For each $s$ the transformed velocity satisfies the unsteady Stokes equations with this viscosity. This substitution is the linear viscoelastic correspondence principle. Take the polar axis along translation. At spherical distance $r_s$ from the centre, a streamfunction $f(r_s)\sin^2\theta$ gives the velocity components $\widehat u_r=2f\cos\theta/r_s^2$ and $\widehat u_\theta=-f'\sin\theta/r_s$. A solution decaying at infinity is
\begin{equation}
 f(r_s)=F_1\frac{R}{r_s}+F_2\frac{1+1/(\omega_s r_s)}{1+1/(\omega_s R)}
 \exp[-\omega_s(r_s-R)],\qquad
 \omega_s^2=\frac{\rho_l s}{\eta^*(s)},\quad \mathrm{Re}\,\omega_s>0 .
\end{equation}
Here $\omega_s$ is an inverse length. With $H_s=R^2\widehat U/2$ and $\Lambda_s=\omega_s R$, normal velocity continuity and vanishing tangential traction require
\begin{equation}
 F_1+F_2=H_s,\qquad R^2 f''(R)-2Rf'(R)+2 f(R)=0,\qquad
 \frac{F_2}{H_s}=-\frac{6(1+\Lambda_s)}{\Lambda_s^2(3+\Lambda_s)} .
\end{equation}
The term proportional to $F_1$ describes potential flow. It yields a pressure amplitude $\rho_l s F_1/R$ at the surface after removal of the hydrostatic part. Integration of the normal traction over the sphere gives the dynamic force
\begin{equation}
 \widehat F_{\rm dyn}=-m_a s\widehat U
 -12\pi\eta^*(s)R\frac{1+\Lambda_s}{3+\Lambda_s}\widehat U,\qquad
 m_a=\tfrac12\rho_l V.
\end{equation}
Neglecting gas inertia, we set $\widehat F_{\rm dyn}+\rho_l Vg/s=0$. Dividing by $m_a$ gives
\[
 \left[s+\frac{12\pi\eta^*(s)R}{m_a}
 \frac{1+\Lambda_s}{3+\Lambda_s}\right]\widehat U=\frac{2g}{s}.
\]
Since $m_a=2\pi\rho_l R^3/3$, the coefficient of the viscosity is $18/(\rho_l R^2)$ before multiplication by the frequency-dependent ratio. This gives~\eqref{eq:sphere}. The viscous resistance tends to $4\pi\eta_0R$ at low frequency and $12\pi\eta_sR$ at high frequency for $\eta_s>0$. The leading inertial term gives the initial acceleration $2g$.

We evaluate~\eqref{eq:inverse} along $s=15~\mathrm{s^{-1}}+i\omega$ using equally spaced frequencies $\omega_k=2\pi k/T$ with $T=1.6$~s. An inverse discrete Fourier transform with 65\,536 points yields values every $T/65\,536\simeq0.0244$~ms. We restore the initial ramp $2gt$ at each time. Convolution quadrature for the same linear response agrees to about 0.002~\mms{} through 95~ms. As a second check, the accelerated Fourier inversion of de~Hoog et al.~\cite{deHoog} gives 90.92, 100.02, 108.06 and 115.29~\mms{} at the respective times of the first spherical velocity maxima in Table~\ref{tab:early}.

\FloatBarrier
\section{Resistance to rise from polymer deformation on a sphere}\label{app:scalar}
\setcounter{equation}{0}\renewcommand{\theequation}{D\arabic{equation}}
Let $\ell(t,\theta)$ represent the signed circumferential strain of the polymer in liquid next to a spherical bubble. We retain only this dimensionless measure of deformation. The bubble and the relaxed liquid start from rest. We now give the equations for the spherical model described qualitatively in Section~\ref{sec:sphericaltransport}. With $\theta$ measured from the north pole, they read
\begin{align}
 \dot U +\gamma_s U &= 2g-k_s\int_0^\pi \ell(t,\theta)\cos\theta\dd\theta,\label{eq:scalar}\\
 \partial_t\ell+(U/R)\sin\theta\,\partial_\theta\ell
 &=-\ell/\lambda+\beta_s U J(\theta),\qquad \ell(0,\theta)=0 .
\label{eq:scalardef}
\end{align}
Here $\gamma_s,k_s,\beta_s$ are positive coefficients, $\ell$ is dimensionless, and $J(\theta)$ is either $\cos\theta$ or its positive part. The latter confines generation of polymer strain to the upper hemisphere. The angular projection gives opposite signs to the same positive deformation above and below the equator. This is a phenomenological projection, independent of the traction integrals of Appendix~\ref{app:forces}.

For the illustrative radius $R=2.45$~mm ($V=61.6$~\mmc{}) we choose $\gamma_s=125~\mathrm{s^{-1}}$, $k_s=5.5~\mathrm{m\,s^{-2}}$, $\beta_s=1250~\mathrm{m^{-1}}$ and $\lambda=0.203$~s. A characteristic follows a liquid element with $\dot\theta=(U/R)\sin\theta$. With the full cosine, integration along these paths gives a first peak of about 95~\mms{} at 11~ms and a velocity minimum near 4~\mms{} at 51~ms. Loading only on the upper half gives about 108~\mms{} at 14~ms and 16~\mms{} at 79~ms. Confining the generation of strain to the upper hemisphere improves agreement in peak velocity but delays the calculated velocity minimum. Agreement for one extremum therefore does not establish agreement for the subsequent transient.

For the angular transport law in this model, let $\vartheta $ be the polar angle at an earlier time $t_0$ of an element now at $\theta$. Write $\mathcal D=R^{-1}\int_{t_0}^t U(t')\dd t'$. Integration of the angular velocity from $t_0$ to $t$ gives $\tan(\vartheta /2)=e^{-\mathcal D}\tan(\theta/2)$. With zero initial deformation, the opposing acceleration is
\begin{equation}
 P(t)=k_s\beta_s\int_0^t U(t_0)e^{-(t-t_0)/\lambda}K_J(\mathcal D)\dd t_0,\qquad
 K_J(\mathcal D)=\int_0^\pi J(\vartheta )\cos\theta\dd\theta .
\end{equation}
We used trapezoidal quadrature of this history integral in the equation $\dot U=2g-\gamma_sU-P(t)$ to compute the transient extrema above. For steps of 0.20, 0.10 and 0.05~ms the last two estimates of both extreme velocities differ by less than 0.01~\mms{}.
Integration by parts has no endpoint term since $\sin\theta=0$ at the poles. Using $\sin\theta=\sin \vartheta /(\cosh \mathcal D-\cos \vartheta \,\sinh \mathcal D)$ yields
\begin{equation}
 K_J(\mathcal D)=\int_0^{\vartheta _*}\frac{\sin^2 \vartheta }{\cosh \mathcal D-\cos \vartheta \,\sinh \mathcal D}\dd \vartheta ,
 \qquad \vartheta _*=\begin{cases}\pi& J(\vartheta )=\cos \vartheta ,\\
 \pi/2 & J(\vartheta )=\max(0,\cos \vartheta ).\end{cases}
\end{equation}
The kernel is nonnegative in both cases. For the full cosine it equals $\pi/(1+\cosh \mathcal D)$. For constant $U>0$ the elapsed time $s_0=t-t_0$ gives $\mathcal D=Us_0/R$ and $\dd s_0=(R/U)\dd\mathcal D$. Substituting into the memory integral and letting $t\to\infty$ gives
\begin{equation}
 P_\infty(U)=k_s\beta_s R\int_0^\infty
e^{-R\mathcal D/(\lambda U)} K_J(\mathcal D)\dd \mathcal D .
\end{equation}
The exponential increases with $U$ for $\mathcal D>0$. The left side of $\gamma_s U+P_\infty(U)=2g$ thus increases strictly from zero to infinity for $\gamma_s>0$. There is exactly one positive root. The argument assumes regular poles and positive constants. Each liquid element carries its strain continuously past the equator. We never set the strain to zero at a prescribed angle or time during its passage. It addresses neither stability nor a conformation-dependent mobility law.

\FloatBarrier

\section{Physical assumptions, work balance and solution of the reduced model}
\label{app:coupled}\appnumbers{E}
\setcounter{equation}{0}\renewcommand{\theequation}{E\arabic{equation}}
The construction has three steps. The first is geometric. Virtual work suggests a sign for the contribution of circumferential tension, and the measured meridians constrain a shape approximation. The second is a choice of model. We prescribe the angular weights, rates of transport and renewal, and the stored energy. The third is a deduction. Once these choices are made, the exchange of work fixes the reaction terms, and the chosen weights give a closed set of moment equations. This appendix separates those deductions from assumptions about the liquid.

\subsection{Surface orientation in the virtual work of circumferential stress}

We ask how circumferential tension can influence axial motion despite having zero direct traction on an axisymmetric bubble surface. To isolate one term, multiply the liquid momentum equation by a dimensionless, divergence-free test field $\widehat{\mathbf u}$ and integrate over the liquid. A hat here denotes a virtual velocity divided by the chosen translation velocity. Its symmetric gradient $\widehat{\mathbf D}=(\grad\widehat{\mathbf u}+\grad\widehat{\mathbf u}^{\top})/2$ has units of inverse length. Integration by parts gives the weak form of the stress term,
\[
 \int_{\Omega_l}\widehat{\mathbf u}\cdot(\grad\cdot\mathbf T)\dd V
 =\int_{\partial\Omega_l}\widehat{\mathbf u}\cdot(\mathbf T\cdot\mathbf n_l)\dd A
 -\int_{\Omega_l}\mathbf T:\widehat{\mathbf D}\dd V ,
\]
where $\mathbf n_l$ is outward from the liquid. The volume integral now contains only first derivatives of the test field and no derivatives of stress.

On the generating meridian $\Sigma$, let the test field have unit vertical translation plus tangential slip,
\[
 \widehat{\mathbf u}=\mathbf e_z+\chi_t(s_\Sigma)n_r\mathbf t,\qquad
 \mathbf t=n_z\mathbf e_r-n_r\mathbf e_z .
\]
Here $\chi_t\geq0$ prescribes slip towards the rear. The normal component is that of unit translation and the radial component is $\widehat u_r=\chi_t n_r n_z$. The circumferential component of the test strain rate is $\widehat D_{\varphi\varphi}=\widehat u_r/r_\perp$. The extra stress in this direction is $\tau_h=2\eta_s D_{\varphi\varphi}+\polyhoop$.

Consider only the part of the stress supported in a thin liquid layer $\Omega_{\rm layer}$ along the surface. To leading order at normal distance $\ell_n$ the volume element is $r_\perp\,\dd\varphi\,\dd s_\Sigma\,\dd\ell_n$. Its factor $r_\perp$ cancels the denominator in $\widehat D_{\varphi\varphi}$. Integrating over the azimuth and approximating the test field by its surface value gives
\begin{equation}
 -\int_{\Omega_{\rm layer}} \tau_h\frac{\widehat u_r}{r_\perp}\dd V
 \simeq -2\pi\int_\Sigma \mathcal T(s_\Sigma)\chi_t(s_\Sigma)n_r n_z\dd s_\Sigma,
 \qquad \mathcal T=\int_{\rm layer} \tau_h\dd\ell_n .
 \label{eq:virtual}
\end{equation}
Both sides have units of force. On the left the units are $\mathrm{Pa\,m^{-1}\,m^3}$, and on the right $\mathcal T$ is a tension in $\mathrm{N\,m^{-1}}$ integrated over arc length. Multiplying by the reference test velocity gives virtual power. With constant $\chi_t$ and nearly uniform $\mathcal T$ on the rear, the rear term is proportional to $RB_-$ of~\eqref{eq:rearweight}. The approximation requires small thickness compared with the local curvature radii and small variation of the test field across the layer. The detached stress arch requires the volume integral.

For a graph with absolute slope $p_s=|\dd z/\dd r_\perp|$, the product $n_r|n_z|=p_s/(1+p_s^2)$ attains its largest value at slope one. By contrast, the axial projection of an element of normal pressure uses $|n_z|\dd A=2\pi r_\perp|\dd r_\perp|$. A prescribed pressure distribution as a function of $r_\perp$ over a fixed projected area would give the same axial resultant for different inclinations. Equation~\eqref{eq:virtual} isolates the circumferential term in the integrated momentum balance for this particular choice of test field. A force calculation would also require the velocity field elsewhere, the remaining stress components and the inertial terms.

\subsection{Fitting the meridians}\label{app:meridians}

For the modal comparison we used the unobstructed left meridian of the images of $q$ through 114 and 300~ms at 40 and 60~\mmc{}, respectively. The radii along 181 rays at one-degree intervals were read from the registered centres in Appendix~\ref{app:measure}. On each outward ray we used the first crossing below 50 of the blue minus red intensity in 8-bit channels. After interpolation over gaps and replacement of isolated deviations exceeding eight pixels from a five-point median, the radii were smoothed in angle with a Gaussian of standard deviation two degrees. The profiles were scaled by the initial radius. We shifted the observed and model profiles separately to the volume centroid of the corresponding surface of revolution and minimized the unweighted squared radial differences on the common angular grid.

The exponent 48 in~\eqref{eq:radialshape} sets the angular resolution of the smooth rear extension. The amplitude of its basis function decreases to half its maximum about $14^\circ$ from the lower pole. At 60~\mmc{} through 224~ms the root-mean-square radial discrepancy in units of $R$ is 0.031 with the quadrupole alone and 0.013 with both functions. Exponents 32 and 64 give 0.011 and 0.015, respectively. At 40~\mmc{} through 114~ms the discrepancy decreases from 0.0083 to 0.0059. A smooth cap cannot represent a singular tip. We retain the original secant measure in~\eqref{eq:sec} for the comparison of local slopes.

We use $1+c_b b$ with $c_b=1.25$ as an approximation to $2B_-$. For the shape coefficients extracted from the images its root-mean-square discrepancy from the contour integral is 0.0075 at 40~\mmc{} and 0.0178 at 60~\mmc{} through 114 and 224~ms, respectively. Using $b$ from the reduced model with the rounded coefficients of Table~\ref{tab:parameters} gives discrepancies of 0.0237 and 0.0235 over the same intervals. The front weight is held at its spherical value. At 60~\mmc{} the root-mean-square error of this latter approximation to twice the corresponding front integral grows from 0.062 through 224~ms to 0.125 over 226--300~ms.

\subsection{Angular weights and the two strain variables}

We now specify the functions used in~\eqref{eq:Bmain}--\eqref{eq:renewal}. Here $R_*=2.42859$~mm, $t_*=R_*/U_*=24.286$~ms and $r=R/R_*$. In this appendix $r$ denotes a radius ratio and $r_\perp$ the cylindrical coordinate. The logarithmic coordinate has its origin at $\theta_i=2\arctan(\exp(-4\ell_X))$. This places the equator at $X=4\ell_X$. The width parameter $\ell_X=0.48$ gives $\theta_i\simeq16.7^\circ$. The width from the history fit (numerical supplement, Table~S7) gives $14.6^\circ$. On a deformed surface $X$ is a label for position along the meridian. The transport law~\eqref{eq:drift} approximates the change of transport with geometry.

On the interval $0\le X<\infty$ we describe the spatial distribution of $y$ by weighted integrals, its \emph{moments}. The weight functions and moments for $j=0,1,\ldots$ are
\begin{equation}
 \phi_j(X)=\sqrt{\frac{2^{2j+1}}{\ell_X(2j)!}}
       \left(\frac{X}{\ell_X}\right)^j e^{-X/\ell_X},
 \qquad m_j=\langle\phi_j,y\rangle .
 \label{eq:moments}
\end{equation}
The normalization gives $\int_0^\infty\phi_j^2\,\dd X=1$, so differences of scale among the moments do not simply reflect different norms of the weights. These functions overlap. We use them in two ways. They specify the spatial dependence of the source of polymer strain in~\eqref{eq:meridional}, through~\eqref{eq:Bmain} and~\eqref{eq:sources}. They also serve as test functions when we integrate that equation over $X$. The point $X=0$ represents the inlet and $X\to\infty$ corresponds to approach to the rear pole. We impose $y(0,\tau)=0$, start with $y(X,0)=0$ and take $y$ to decay at infinity.

For example, the front and rear weights in the translation term peak at $X=\ell_X$ and $7\ell_X$. Their moments enter the signed terms $-L_f$ and $L_b$ in~\eqref{eq:modal}. The width parameter sets their distance in $X$ from the equator. It is an effective angular scale of the model, independent of the thickness of the numerical interface. The surrounding strain $\Pi$ in~\eqref{eq:renewal} has no angular dependence.

For clarity, the signed strain $y$ and the surrounding deformation $\Pi$ represent two different histories. Along a transport path the molecular relaxation term $-\beta y$ is linear. Liquid entering the angular domain is taken to be relaxed at $\theta_i$ even if material could have been stretched closer to the pole. In the equation for $\Pi$ we additionally remove stored deformation as liquid is replaced. The power $n$ and scale $\mathrm{De}_{\rm r}$ specify that empirical loss. The ePTT tensor equation supplies neither of them. The estimates obtained by varying $n$ in Section~8 of the numerical supplement test the consequences of this freedom.

\subsection{Shape dynamics and the power balance}\label{app:power}

The two shape amplitudes describe different motions. The global distortion $a$ stores kinetic and surface energy. In the local tip motion $b$ we neglect inertia but retain surface energy and viscous dissipation. We first specify these energies and then determine which exchange terms must accompany the strain equations.

\textit{Inertia and surface energy.}
Let $\boldsymbol\eta=(a,b)^\top$. With the spherical added mass as mass scale, the dimensionless translational inertia $M$, drag coefficient $\Gamma$ and inertia $I$ for the global shape are
\begin{equation}
 M=e^{-\kappa_a a},\qquad \Gamma=\gamma e^{d_a a+d_b b}/r^2,
 \qquad I=0.4r^2 .\label{eq:massdrag}
\end{equation}
The exponential form keeps the inertia and resistance positive. The excess capillary energy relative to a sphere, in units of $\rho_l V U_*^2/2$, is approximated by $\boldsymbol\eta^\top  H\boldsymbol\eta/2$, where
\begin{equation}
 H=\frac{3\sigma}{\rho_l U_*^2R_* r}
 \begin{pmatrix}1.6&0.14444178\\ 0.14444178&0.45527422\end{pmatrix}.
\end{equation}
We expand the area $2\pi\int_{-1}^1\rho_s\sqrt{\rho_s^2+(1-\mu^2)(\partial_\mu\rho_s)^2}\,\dd\mu$ to second order in $a,b$ at fixed volume. The normalization in~\eqref{eq:radialshape} removes the mean of each first-order perturbation. With $F_i=\partial F/\partial\eta_i$, the $(i,j)$ entry of the matrix in parentheses is
\begin{equation}
 \int_{-1}^1 \left[(1-\mu^2)F_{i,\mu} F_{j,\mu}
        -2(F_i-\bar F_i)(F_j-\bar F_j)\right]\dd\mu,\quad
 \bar F_i=\tfrac12\int_{-1}^1 F_i\dd\mu .
\end{equation}
For the coefficients in Table~\ref{tab:parameters} we computed the area of the volume-normalized surface in~\eqref{eq:radialshape} and compared its excess over the sphere with the quadratic expansion. The largest absolute difference divided by the maximum exact excess is 3.95, 5.41, 5.81 and 5.89\% in order of increasing volume, over 225, 370, 370 and 225~ms from release, respectively. With $b$ fixed, small undamped oscillations of $a$ have dimensional squared angular frequency $H_{11}/(I t_*^2)$. Choosing $I=0.4r^2$ gives the capillary value $12\sigma/(\rho_l R^3)$.

\textit{Work exchanged with the two strains.}
Multiplying~\eqref{eq:meridional} by $Ky$ and integrating over $X$ gives the rate of stored energy in the surface strain. The transport term integrates to zero because $v$ is independent of $X$ and $y$ vanishes at both ends. With $m=\langle\Psi,y\rangle$, the two strain balances are
\begin{align*}
 \tfrac K2 \frac{\dd}{\dd\tau}\langle y,y\rangle
 &=\frac{K\widetilde U}{r}\langle B,y\rangle
 -K A_a m^2 a'-K A_b e^{-\xi_b b}m_5 b'-\beta K\langle y,y\rangle,\\
 \tfrac{K_o}2(\Pi^2)'&=\frac{K_o\widetilde U}{r}\Pi
 +K_o\mu_o\Pi^2 b'-\beta K_o f_o\Pi^2 .
\end{align*}
The terms proportional to $\widetilde U$ have the signs opposite to those in the power of the translational loads. The terms proportional to $a'$ and $b'$ likewise determine the reaction loads on the two shape amplitudes. Finally, the translational inertia depends on $a$, so
\[
 \widetilde U(M\widetilde U)'=
 \left(\tfrac12 M\widetilde U^2\right)'
 +\tfrac12 M_{,a}a'\widetilde U^2,\qquad M_{,a}=\dd M/\dd a .
\]
The second term is power exchanged with the global shape. Combining these reactions with the restoring loads $-H\boldsymbol\eta$ and linear damping gives~\eqref{eq:globalshape} and~\eqref{eq:rearshape} in Section~\ref{sec:closure}.
Since $M_{,a}<0$, the inertial load favours flattening. The term $K A_a m^2$ favours elongation as strain accumulates. In the second equation the difference between the two polymer loads and the capillary restoring load determines how quickly the rear extends.

\textit{Power balance.}
Multiply~\eqref{eq:redmotion} by $\widetilde U$, \eqref{eq:globalshape} by $a'$ and~\eqref{eq:rearshape} by $b'$. On adding the two strain balances, each exchange term cancels with its reaction. The capillary terms contribute the derivative of $\boldsymbol\eta^\top H\boldsymbol\eta/2$. This gives the dimensionless energy and its rate of change,
\begin{align}
 \mathcal E&=\tfrac12\left[M\widetilde U^2+I(a')^2+\boldsymbol\eta^\top H\boldsymbol\eta+
                K\langle y,y\rangle+K_o\Pi^2\right],\label{eq:redenergy}\\
 \mathcal E'&=g_*\widetilde U-\Gamma \widetilde U^2-\nu_a(a')^2-\nu_b(b')^2
             -\beta K\langle y,y\rangle-\beta K_o f_o\Pi^2 .
 \label{eq:redpower}
\end{align}
Only buoyancy supplies power. Drag, damping, molecular relaxation and liquid renewal remove it. The delayed velocity $w$ changes the transport rate, which has no net boundary contribution. This calculation checks internal consistency of the assumed couplings. It does not derive the constitutive choices from the three-dimensional free energy in~\eqref{eq:work}.

\subsection{Computing the strain moments and checking them along transport paths}
\label{app:moments}
A moment $m_j$ is a weighted integral of the same strain field $y$. For example, $m_1$ emphasizes the upper flank, $m_5$ enters the rear shape equation and $m_7$ emphasizes the lower flank. They do not represent three separate polymer populations.

The translational and shape equations require only a few weighted integrals of the strain. We obtain equations for these moments directly. Set $S_y=(\widetilde U/r)B-a'C_a-b'C_b$. Multiply~\eqref{eq:meridional} by the weight $\phi_j$ of~\eqref{eq:moments} and integrate. Integration by parts gives $-v\langle\phi_j,\partial_X y\rangle=v\langle\partial_X\phi_j,y\rangle$ because $y$ vanishes at the ends. The derivative $\ell_X\partial_X\phi_j=d_j\phi_{j-1}-\phi_j$ yields
\begin{align}
 m_j'&=(v/\ell_X)(d_jm_{j-1}-m_j)-\beta m_j+\langle\phi_j,S_y\rangle,
 \label{eq:recurrence}\\
 d_0&=0,\quad m_{-1}=0,\quad d_j=\sqrt{2j/(2j-1)}\quad(j\geq1),\qquad
 \mathsf G_{ij}=\langle\phi_i,\phi_j\rangle
       =\frac{(i+j)!}{\sqrt{(2i)!(2j)!}} .\nonumber
\end{align}
Since each derivative involves only the function and its predecessor, the equations for $m_0,\ldots,m_7$ close exactly. We also advance $m_8$ for diagnostics.

\textit{Why the finite energy check has an extra loss.}
The moments determine the model loads exactly, but the norm of the entire function $y$ cannot be obtained from nine moments alone. For this check we project $y$ onto the span of $\phi_0,\ldots,\phi_8$. Write $y_N=\sum_{j=0}^8 h_j\phi_j$ and require $\langle\phi_i,y_N\rangle=m_i$. The matrix of inner products in~\eqref{eq:recurrence} then gives
\[
 \mathsf G\boldsymbol h=\boldsymbol m,\qquad
 \langle y_N,y_N\rangle=\boldsymbol h^\top\mathsf G\boldsymbol h
 =\boldsymbol m^\top\mathsf G^{-1}\boldsymbol m .
\]
Matching these integrals does not enforce the point value $y_N(0)=0$. Multiplying the moment equations by $Kh_j$ and summing gives the following transport contribution to the projected energy rate,
\[
 Kv\int_0^\infty(\partial_X y_N)y_N\,\dd X
 =-\tfrac12 Kv y_N(0)^2=-Kv h_0^2/\ell_X .
\]
Only $\phi_0$ is nonzero at the inlet. Thus forward transport introduces a nonnegative loss in this projected balance. The term arises from the representation of the strain and does not add a free parameter to the evolution equations.

We replace $\langle y,y\rangle$ by $\langle y_N,y_N\rangle$ in~\eqref{eq:redenergy} and~\eqref{eq:redpower} and include the projection loss in the power balance. The absolute residual is below $10^{-8}$ at 1~ms intervals through 3~s for all four volumes. Halving the time step from 0.5 to 0.25~ms changes the velocities at these times by less than $4.1\times10^{-5}$~\mms{}. Only this check requires solving for $\boldsymbol h$.

\textit{Independent check along characteristics.} A characteristic is a path satisfying $\dd X/\dd\tau=v(\tau)$. Along this path the strain satisfies $\dd y/\dd\tau=S_y-\beta y$. Let $\Delta(\tau,\tau_0)=\int_{\tau_0}^\tau v(\tau')\dd\tau'$ be the distance transported since time $\tau_0$ in the angular coordinate. Zero inlet and initial conditions give
\begin{equation}
 m_i(\tau)=\int_0^\tau e^{-\beta(\tau-\tau_0)}
    \int_0^\infty\phi_i(X+\Delta(\tau,\tau_0))\,S_y(X,\tau_0)\dd X\,\dd\tau_0 .
 \label{eq:transkernel}
\end{equation}
The inner integral weights a source at $X$ and time $\tau_0$ by its position $X+\Delta$ at time $\tau$. To count only contributions now below the equator, require $X+\Delta\ge X_e$, giving the lower integration limit $\max(0,X_e-\Delta)$. With zero lower limit we recover the full moments. Combining $m_1$ and $m_7$ as in~\eqref{eq:modal} then gives the signed meridional load. We expand the shifted basis functions, integrate in $X$ using upper incomplete gamma functions and integrate numerically in time. Section~4 of the numerical supplement compares the times at which $L_b$ and $L_{\rm lower}$ change sign.

\subsection{Common coefficients and scope of the model tests}
\label{app:branches}
For the reference trajectories we integrate from rest by fourth-order Runge--Kutta with a 0.5~ms step and the coefficients in Table~\ref{tab:parameters}. For the comparison at 60~\mmc{} in Section~\ref{sec:rearload} we locate the velocity extrema, the maximum polymer resistance and both passages through 50~\mms{} by cubic spline interpolation of the state computed at 0.1~ms intervals. Halving this step changes each of these times by less than 0.001~ms. We locate the critical volume $V_c$ by bisection between 40 and 50~\mmc{} with the velocity criterion in Section~\ref{sec:outcomes} (numerical supplement, Section~2).

\textit{Steady solutions and linear stability.}
At fixed $r$, setting $w'=0$ and $\Pi'=b'=0$ gives $w=\widetilde U$ and $\Pi=\widetilde U/(r\beta f_o)$. With $a'=b'=0$, equation~\eqref{eq:recurrence} with $m_j'=0$ gives $m_0,\ldots,m_7$ successively. We solve the remaining translation and shape balances~\eqref{eq:redmotion}, \eqref{eq:globalshape} and~\eqref{eq:rearshape} for $(\widetilde U,a,b)$ from several initial guesses. We retain positive velocities and positive radial profiles, allowing either sign of $a$ and $b$.

To test stability we restore the time derivatives. Write the system as $\boldsymbol z'=\boldsymbol F(\boldsymbol z)$ with $\boldsymbol z=(\widetilde U,a,a',b,m_0,\ldots,m_7,\Pi,w)^\top$. About a steady state $\boldsymbol z_s$, a perturbation $\boldsymbol p\,e^{st}$ in dimensional time satisfies
\[
 s\boldsymbol p=J\boldsymbol p,\qquad
 J=\frac{1}{t_*}\left.\frac{\partial\boldsymbol F}{\partial\boldsymbol z}\right|_{\boldsymbol z_s}.
\]
We evaluate each column by centred differences with a step of $10^{-6}$ in the corresponding scaled variable. The additional diagnostic moment $m_8$ has no feedback and adds only the negative eigenvalue $-(\beta+v/\ell_X)/t_*$. The largest real part of $s$ determines linear stability at fixed volume. If it is negative all modes decay. If it is positive at least one mode grows.
\begin{table}[!htbp]\centering\small\renewcommand{\arraystretch}{1.01}
\caption{Common dimensionless coefficients used to compute rise velocity, shape and polymer deformation from rest and to determine the stationary solutions. The history fit varies the first eight entries and holds the other fourteen fixed.}
\label{tab:parameters}
\begin{tabular}{@{}lrp{.49\linewidth}l@{}}\toprule
Coefficient & Value & Role & Equation\\\midrule
$\gamma$ & 1.9 & Drag for a spherical bubble at the reference radius & \eqref{eq:massdrag}\\
$K$ & 5.5 & Load from strain transported along the surface & \eqref{eq:redmotion}\\
$\ell_X$ & 0.48 & Width parameter for the angular basis & \eqref{eq:moments}\\
$c_r$ & 0.42 & Relative rear weight for a sphere & \eqref{eq:Bmain}\\
$\chi_b$ & 4.6 & Effect of rear extension on transport & \eqref{eq:drift}\\
$d_b$ & 2.9 & Effect of rear extension on drag & \eqref{eq:massdrag}\\
$K_o$ & 0.9 & Load from the surrounding liquid & \eqref{eq:redmotion}\\
$\mathrm{De}_{\rm r}$ & 2.2 & $\mathrm{De}$ at equal renewal and relaxation rates & \eqref{eq:renewal}\\\midrule
$A_a$ & 1 & Coupling of deformation to elongation rate & \eqref{eq:sources}\\
$A_b$ & 1 & Coupling of deformation to rear extension rate & \eqref{eq:sources}\\
$\kappa_a$ & 1.8 & Effect of elongation on added mass & \eqref{eq:massdrag}\\
$d_a$ & $-1$ & Effect of elongation on drag & \eqref{eq:massdrag}\\
$\nu_a$ & 2.25 & Damping of elongation & \eqref{eq:globalshape}\\
$\nu_b$ & 0.4 & Damping of rear extension & \eqref{eq:rearshape}\\
$\chi_a$ & $-1.4$ & Effect of elongation on transport & \eqref{eq:drift}\\
$\xi_b$ & 3 & Attenuation of the rear load with extension & \eqref{eq:sources}\\
$\omega$ & $1/3$ & Relative contribution of $\phi_3$ to $\Psi$ & \eqref{eq:sources}\\
$c_b$ & 1.25 & Dependence of the rear weight on extension & \eqref{eq:Bmain}\\
$\mu_o$ & 0.75 & Coupling of $\Pi$ to rear extension rate & \eqref{eq:renewal}\\
$n$ & 3 & Exponent in the renewal law & \eqref{eq:renewal}\\
$\delta_w$ & 0.5 & Weight of the recent velocity average in transport & \eqref{eq:drift}\\
$\tau_w$ & 0.5 & Response time of $w$ at $r=1$ in units of $t_*$ & \eqref{eq:lag}\\\bottomrule
\end{tabular}
\end{table}

\FloatBarrier

We used ChatGPT (OpenAI) to help write and check the Python and C++ code that solves the reduced equations, tests individual couplings, extracts recovery measures from the recorded velocities and plots the comparisons. The code runs independently of ChatGPT.

\clearpage
\setlength{\parskip}{5pt}
\pdfbookmark[1]{Acknowledgements and declarations}{declarations}
\section*{Acknowledgements}
This work was supported in part by the German Research Foundation (Deutsche Forschungsgemeinschaft), project 265191195, Collaborative Research Centre 1194, and by the Austrian Science Fund, project P 17624-N07. We gratefully acknowledge the computing time provided by Technische Universit\"at Darmstadt on its Lichtenberg~II HPC system.

\section*{Data and supplementary material}
The \emph{Numerical supplement} presents the reduced-model calculations and tests of the fitted coefficients. Its Section~11 compares the digitized velocities with the numerical velocities of the translating window. The \emph{Supplementary field atlas} contains fifteen plates of registered sections with eight views per plate. The material accompanying this preprint is limited to these two documents. It does not include separate data files or analysis code, the full three-dimensional time steps, the conservative face fluxes or the original routine that integrated stresses on the volume-fraction surface.

\section*{Declaration of competing interest}
The authors declare that they have no competing interests.

\section*{Declaration of generative AI and AI-assisted technologies in the manuscript preparation process}
The reduced model in Section~\ref{sec:coupled} builds on an earlier model and a \emph{Mathematica} notebook, both developed by the first author, Dieter Bothe. We used ChatGPT (OpenAI) extensively to formulate, implement and test extensions of that model, particularly the coupling between bubble shape, polymer deformation and rise velocity.

We also used ChatGPT to help check mathematical derivations, numerical results and references, and to draft and revise the manuscript. The authors take full responsibility for the content of this article.

\clearpage
\small
\pdfbookmark[1]{References}{paperreferences}

\clearpage
\normalsize
\pagenumbering{arabic}
\setcounter{section}{0}
\setcounter{subsection}{0}
\setcounter{equation}{0}
\setcounter{figure}{0}
\setcounter{table}{0}
\renewcommand{\thesection}{\arabic{section}}
\renewcommand{\theequation}{\arabic{equation}}
\clubpenalty=150\widowpenalty=150\displaywidowpenalty=50
\lefthyphenmin=2\righthyphenmin=3
\fancyhead[R]{\sffamily\footnotesize\color{marine}Supplementary calculations}
\fancyfoot[L]{\sffamily\footnotesize Reduced model and sensitivity}
\setlength{\parskip}{5pt}
\pdfbookmark[0]{Numerical supplement}{numericalsupplement}
{\sffamily\bfseries\color{sea}\small NUMERICAL SUPPLEMENT\par}\smallskip
{\sffamily\bfseries\color{marine}\LARGE Reduced model and sensitivity of the transient bubble rise measurements\par}
\medskip
Dieter Bothe \quad Matthias Niethammer \quad G\"unter Brenn\par
\smallskip
Supplement to \emph{Stages and features of the transient rise of a single bubble in a viscoelastic liquid}.\par
\renewcommand{\thefigure}{S\arabic{figure}}\renewcommand{\thetable}{S\arabic{table}}
\section{Recovery after the first velocity minimum}
We compare the coupled model of Section~7 and Appendix~E of the article with four velocity histories from the direct numerical simulations (DNS). All cases start with a relaxed liquid and a spherical bubble at rest. For event times and recovery in Section~1.1 we use the numerical window velocities. The calibration and its error measures retain the original digitizations of the velocity plots. Section~11 compares the two records and tests the model beyond the calibration intervals.

The \emph{rounded model} uses the coefficients in Table~E1 of the article. The \emph{history fit} uses the same equations with eight coefficients estimated from the velocity and shape histories. Comparing the two shows which conclusions hold when the coefficients change.

\subsection{Event amplitudes at the four volumes}
The delays in Table~S1 start at the first minimum of the rise velocity in each trajectory. Between 76 and 109~ms after release, the 50~\mmc{} bubble loses 3.13~\mms{} in the numerical output and 3.41~\mms{} in the digitized history. The rounded model gains 2.43~\mms{}. The rise velocity stays positive in all three records. The small second slowdown was outside the criteria for selecting coefficients.
\begin{center}\begin{minipage}{\linewidth}\centering\small\captionof{table}{Percentage of the velocity loss recovered and minimum velocity. Each pair gives DNS followed by the rounded model.}
\begin{tabular}{@{}rrrrr@{}}\toprule
$V$ (\mmc{}) & 20 ms & 60 ms & 150 ms & $U_{\rm min}$, DNS / model (\mms{})\\\midrule
40 & 7.3 / 5.7 & 3.0 / 7.2 & 4.8 / 12.1 & 8.7 / 5.4\\
50 & 7.9 / 5.5 & 5.4 / 9.3 & 38.7 / 32.4 & 10.0 / 9.7\\
60 & 7.7 / 6.6 & 17.9 / 19.7 & 79.8 / 79.1 & 12.3 / 16.5\\
70 & 13.7 / 11.2 & 49.0 / 52.1 & 94.0 / 91.2 & 18.3 / 26.7\\
\bottomrule\end{tabular}\end{minipage}\end{center}
The delay to half recovery decreases with volume in both calculations. At 40, 60 and 70~\mmc{} the first minimum velocity in the model is respectively about 38\% low, 35\% high and 46\% high relative to the numerical output. At 40~\mmc{} the difference is only 3.3~\mms{} in absolute terms because the minimum velocity is small.

\subsection{Discrepancies within each stage}
We use the first maximum and minimum of the DNS rise velocity to define the acceleration and deceleration intervals. We then compare the next 60~ms and the remaining rise separately. The digitized velocities at neighbouring milliseconds are correlated.
\begin{center}\begin{minipage}{\linewidth}\centering\small\captionof{table}{Root-mean-square velocity differences in \mms{} for the rounded model and the history fit. The last column gives DNS and rounded-model velocities at the endpoint.}
\begin{tabular}{@{}rrrrrr@{}}\toprule
$V$ (\mmc{}) & To peak & To $t_{\rm min}$ & Next 60 ms & Remainder & Final DNS / rounded\\\midrule
40 & 1.4 / 0.7 & 2.1 / 1.7 & 3.9 / 4.0 & 2.4 / 3.0 & 14.6 / 18.4\\
50 & 2.3 / 1.4 & 3.1 / 2.5 & 2.2 / 2.5 & 10.2 / 2.2 & 76.4 / 77.7\\
60 & 1.9 / 1.1 & 2.4 / 1.5 & 3.9 / 1.3 & 3.0 / 1.3 & 90.9 / 95.3\\
70 & 1.8 / 1.1 & 3.4 / 1.8 & 9.1 / 3.2 & 6.5 / 2.5 & 110.6 / 106.0\\
\bottomrule\end{tabular}\end{minipage}\end{center}
These errors refer to the fitted plot intervals, which end at 225, 370, 370 and 225~ms, respectively. At 60~\mmc{} the later interval includes lateral motion of the stress arch (Section~10). At 70~\mmc{} the attribution of the plotted curve after 225~ms is ambiguous. The tabulated window velocities resolve the subsequent motion independently of the graph.

\FloatBarrier
\section{Slow rise and the critical volume for release from rest}
The initial radius is $R=[3V/(4\pi)]^{1/3}$. We classify release using model velocity after a prescribed long interval. Starting with the bracket 40--50~\mmc{}, a 1~\mmc{} scan checks the local ordering and bisection refines the change. At 5, 10 and 20~s with a divider of 55~\mms{} and a 0.5~ms time step, the bracket is 48.276--48.281~\mmc{}. The same bracket is obtained at 10~s with dividers of 45 and 65~\mms{} or with a 0.25~ms integration step and the 55~\mms{} divider. The bracket describes the stated numerical test for fixed coefficients. The meaningful physical comparison is about 48~\mmc{} against the DNS interval 40--50~\mmc{} and the separate bulk rise reference near 46~\mmc{}.
\begin{center}\begin{minipage}{\linewidth}\centering\small\captionof{table}{Maximum and late rise velocities in the rounded model, in \mms{}.}
\begin{tabular}{@{}rrrrr@{}}\toprule
$V$ (\mmc{}) & Maximum after 225 ms & Maximum after 1 s & $U(5~\mathrm s)$ & $U(20~\mathrm s)$\\\midrule
40 & 34.2 & 18.6 & 18.0 & 18.0\\
46 & 47.8 & 21.2 & 20.3 & 20.3\\
48 & 54.7 & 21.9 & 21.0 & 21.0\\
48.18 & 55.7 & 22.0 & 21.1 & 21.1\\
48.38 & 83.4 & 79.7 & 79.7 & 79.7\\
49 & 84.3 & 80.7 & 80.7 & 80.7\\
50 & 85.9 & 82.3 & 82.3 & 82.3\\
60 & 99.3 & 95.3 & 95.3 & 95.3\\
70 & 106.0 & 105.6 & 105.6 & 105.6\\
\bottomrule\end{tabular}\end{minipage}\end{center}
The model maxima extend to 20~s. Just below the critical volume a trajectory can enter the gap between the two late velocities before settling on the slow branch. At 40~\mmc{} the numerical velocity is still increasing at 357.5~ms, a few milliseconds before the predicted secondary maximum. Its magnitude is smaller than the model value (Section~11).

For each volume we solve the stationary balances for $(\widetilde U,a,b)$ after eliminating $w$, $\Pi$ and the moments by their stationary recurrences. We use multiple initial guesses and check eigenvalues of the linearized dynamics. At 45~\mmc{} we find velocities 19.92, 59.19 and 73.06~\mms{}, with leading real parts $-3.53$, $+12.71$ and $-13.19~\mathrm{s^{-1}}$. At 48~\mmc{} the corresponding roots are 21.02, 56.76 and 79.06~\mms{}. At both volumes two stable rise velocities coexist. The critical volume for release from rest marks a change in the solution reached from this initial state. Both stable solutions can persist through that change.

Both shape amplitudes can have either sign. We retain roots with positive velocity and positive radial profile. In addition to a grid of starting values we use the state reached at 20~s to initialize a stationary solve. For the 40, 50, 60 and 70~\mmc{} releases the leading real parts are $-3.48$, $-22.93$, $-36.02$ and $-45.86~\mathrm{s^{-1}}$, respectively. The global mode has $a=-0.0113$ and $-0.0384$ in the last two states. The positive rear extensions $b=0.216$ and 0.226 persist. The negative growth rates establish linear stability within the reduced model.

\FloatBarrier
\section{Couplings sustaining the separation of rise velocities}
With the other coefficients fixed, each change isolates the effect of one coupling. The last two columns measure its influence on recovery and on the minimum rise velocity.
\begin{center}\begin{minipage}{\linewidth}\centering\small\captionof{table}{Model velocities in \mms{} at 10~s, delay to half recovery at 50~\mmc{} and first velocity minimum at 40~\mmc{}.}
\begin{tabular}{@{}lrrrr@{}}\toprule
Change & $U_{40}(10~\mathrm s)$ & $U_{50}(10~\mathrm s)$ & $\Delta t_{1/2,50}$ (ms) & $U_{\rm min,40}$\\\midrule
All terms & 18.0 & 82.3 & 200 & 5.4\\
Remove outer load & 83.0 & 93.6 & 25 & 23.4\\
No replacement of liquid & 16.5 & 19.3 & --- & 2.3\\
Transport independent of shape & 10.5 & 13.5 & --- & 6.4\\
Constant downstream weight & 19.1 & 75.5 & 169 & 5.8\\
No transport delay & 18.0 & 82.3 & 173 & 1.6\\
\bottomrule\end{tabular}\end{minipage}\end{center}
Without the surrounding load both small volumes become fast in this parameter set. Retaining the load with $f_o=1$ allows only molecular relaxation of $\Pi$ and makes both bubbles slow. We implement this limit by taking $\mathrm{De}_{\rm r}=10^7$, so that $f_o$ equals unity to machine precision over the computed range. Suppressing the transport delay changes the first velocity minima, while leaving the stationary equations unchanged. Removal of the shape dependence of transport changes both transient and long-time results. These comparisons distinguish roles of terms within this closure. Other transport or stress-release laws could produce the same class separation.

\subsection{Coefficient ranges and tests without the surrounding load}
The rounded case uses the angular and shape coefficients given in the article. Using coefficient ranges informed by the same four histories, we varied $K_o=0.5,\ldots,1.0$ in steps of 0.1, $\mathrm{De}_{\rm r}=1.8,\ldots,3.2$ in steps of 0.2 and either instantaneous transport or $\delta_w=0.5$ with $\tau_w=0.5,1,1.5,2$. For each of the 240 combinations we checked whether the solution remained valid and the bubble continued to rise. We used a persistent slow 40~\mmc{} trajectory, a fast outcome at 50~\mmc{} and the approximate peak and minimum velocities and recovery time at 60~\mmc{} as selection criteria. These criteria constrain the neighbouring outcomes. The equations determine the intermediate volume at which the selected state changes, conditional on those constraints.

In a separate study we retained both shape variables, set $K_o=\delta_w=0$, fixed $c_r=1/2$, $\chi_a=-1.5$ and chose $\theta_i=15^\circ$. We tried common $\gamma=1.5,1.75,2,2.25,2.5$, $K=4,4.5,\ldots,7.5$ and $\chi_b=0,1,\ldots,5$ using the original exploratory shape constants. Four of 240 combinations put the 60~\mmc{} peak velocity, time and value of the first velocity minimum, and delay to half recovery within 25\% of the rounded landmarks 110~\mms{}, 55~ms, 13~\mms{} and 110~ms. All four give 59--69~\mms{} at 10~s for 40~\mmc{}. These results concern the sampled coefficients of the coupled model. The spherical scalar model in Appendix~D of the article is a separate calculation.

\FloatBarrier
\section{Two definitions of downstream assistance}
The signs refer to the dimensionless translational balance of the reduced model. A positive contribution acts upwards. The modal contribution $L_b$ uses the moment $m_7$ over the whole half-line. The signed spatial term integrates $-KBy/r$ from $4\ell_X$ to infinity. Their complements are different. Both decompositions have the same total. The rounded results below come from integrating the same trajectory and evaluating incomplete-gamma integrals of the translated basis functions along characteristics. Using zero as the lower integration limit recovers the full signed load to $1.5\times10^{-8}$ or better on the four test times per volume for the 0.1~ms history quadrature. The two methods do not assume a separate rear force in the DNS. Halving the history step from 0.2 to 0.1~ms with the corresponding refinement of the trajectory changes the two reversal times by less than $10^{-5}$~ms in all four cases. This is a numerical consistency check for the given coefficients.
\begin{center}\begin{minipage}{\linewidth}\centering\small\captionof{table}{First minimum of the rise velocity and sign changes of the two downstream contributions. Times are in ms. The final column gives $M\widetilde U^{\prime\prime}$ at the first velocity minimum. Both load and derivative are dimensionless.}
\begin{tabular}{@{}rrrrrr@{}}\toprule
$V$ (\mmc{}) & Model $t_{\rm min}$ & Modal zero & Lower-domain zero & $L_{\rm lower}$ at modal zero & $M \widetilde U''$\\\midrule
40 & 45.6 & 226.5 & 284.5 & -0.455 & 0.440\\
50 & 49.8 & 151.2 & 188.2 & -0.491 & 0.396\\
60 & 52.8 & 105.4 & 130.5 & -0.530 & 0.396\\
70 & 54.0 & 78.2 & 95.8 & -0.557 & 0.494\\
\bottomrule\end{tabular}\end{minipage}\end{center}
We differentiate the translation balance at the first minimum of the model rise velocity with respect to dimensionless time. The last two columns of Table~S6 give the derivatives of the loads above and below the equator.
\begin{center}\begin{minipage}{\linewidth}\centering\small\captionof{table}{Dimensionless derivatives of the loads at the first velocity minimum.}
\begin{tabular}{@{}rrrrrrrr@{}}\toprule
$V$ (\mmc{}) & $(-\Gamma \widetilde U)'$ & $(-L_f)'$ & $L_b'$ & $(-K_o\Pi/r)'$ & $(-M'\widetilde U)'$ & Upper & Lower\\\midrule
40 & -0.014 & 0.403 & 0.040 & 0.010 & 0.002 & 0.436 & 0.007\\
50 & -0.030 & 0.384 & 0.066 & -0.027 & 0.003 & 0.449 & 0.001\\
60 & -0.063 & 0.392 & 0.141 & -0.078 & 0.004 & 0.507 & 0.025\\
70 & -0.130 & 0.457 & 0.315 & -0.146 & -0.002 & 0.633 & 0.138\\
\bottomrule\end{tabular}\end{minipage}\end{center}
At the first velocity minimum, weakening resistance above the equator contributes most to the increase in acceleration at each volume. At 60~\mmc{}, for example, a positive lower-domain derivative coexists with a still opposing integrated load. The two signs answer different mechanical questions.

\subsection{Independent integration of the history-fit case}
For the coefficients of the history fit the independent integration uses the eighth-order Dormand--Prince method with relative and absolute tolerances $10^{-10}$ and $10^{-12}$, then repeats with a halved maximum step. Restricted-domain quadrature transports the whole upstream source history. At 60~\mmc{} shifting the spatial cut to $3.5\ell_X$ and $4.5\ell_X$ gives reversal times of 146.15 and 141.62~ms, versus 142.02~ms at $4\ell_X$. The mode changes sign at 118.54~ms. At the velocity minimum the modal upstream derivative is $+0.389$ and the spatial upper and lower derivatives are $+0.488$ and $+0.002$. The ordering and the largest positive modal term agree across the two coefficient choices. The times respond to the choice of coefficients and definition.
\par\smallskip\noindent\begin{minipage}{\linewidth}\centering\includegraphics[width=.94\linewidth]{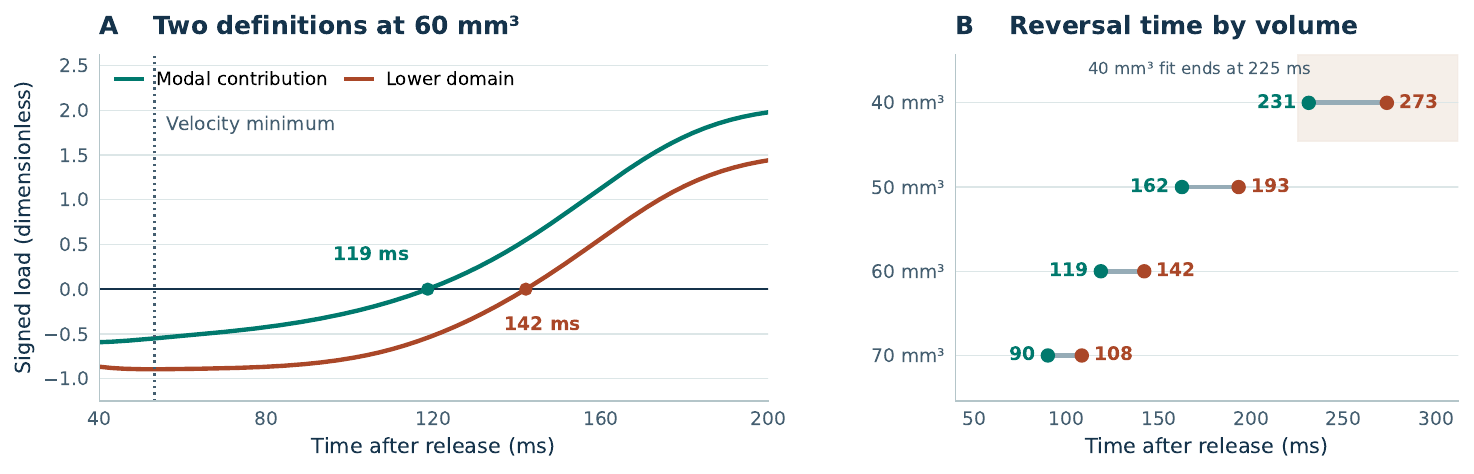}\captionof{figure}{Signed loads and zero crossings for the history-fit coefficients. The grey interval at 40~\mmc{} is outside the fitted interval.}\end{minipage}\par\smallskip
\FloatBarrier

\FloatBarrier
\section{Fitting complete velocity and shape histories}
This comparison estimates eight coefficients against the four velocity graphs and two image-based shape histories. The velocity readings used in the fit begin at 4~ms and end at 225, 370, 370 and 225~ms. Shape measurements end at 114 and 224~ms for 40 and 60~\mmc{}. There are 1,178 correlated velocity readings and 57 and 112 shape observations for each mode. Velocity residuals through 70~ms have factor 1.15. Shape residuals are $1.15(300\Delta a,200\Delta b)$ at each image time. These are objective weights. Both the rounded model and the history fit use information from these same trajectories.
\begin{center}\begin{minipage}{\linewidth}\centering\small\captionof{table}{Coefficients estimated jointly from the velocity and shape histories.}

\begin{tabular}{rrrrrrrr}\toprule
$\gamma$ & $K$ & $\ell_X$ & $c_r$ & $\chi_b$ & $d_b$ & $K_o$ & $\mathrm{De}_{\rm r}$\\\midrule
1.86562 & 5.58198 & 0.51421 & 0.41198 & 4.59420 & 3.15566 & 0.62876 & 2.62312\\\bottomrule
\end{tabular}\end{minipage}\end{center}
The full graph fit gives half-recovery delays of 170, 108 and 68~ms for the three larger volumes. Using only 40 and 60~\mmc{} for calibration gives 178 and 65~ms for the two omitted cases. The terminal velocities and the small 50~\mmc{} secondary dip do not enter the objective as specified targets. The late 40~\mmc{} model maximum of 54.6~\mms{} illustrates the limitation of extrapolating this fit. Adding a penalty for a large late excursion at 40~\mmc{} gives 38.0~\mms{} at its largest after 225~ms and a long-time velocity of 18.9~\mms{}. This penalty expresses the additional assumption that the smaller bubble stays slow.
\par\smallskip\noindent\begin{minipage}{\linewidth}\centering\includegraphics[width=.94\linewidth]{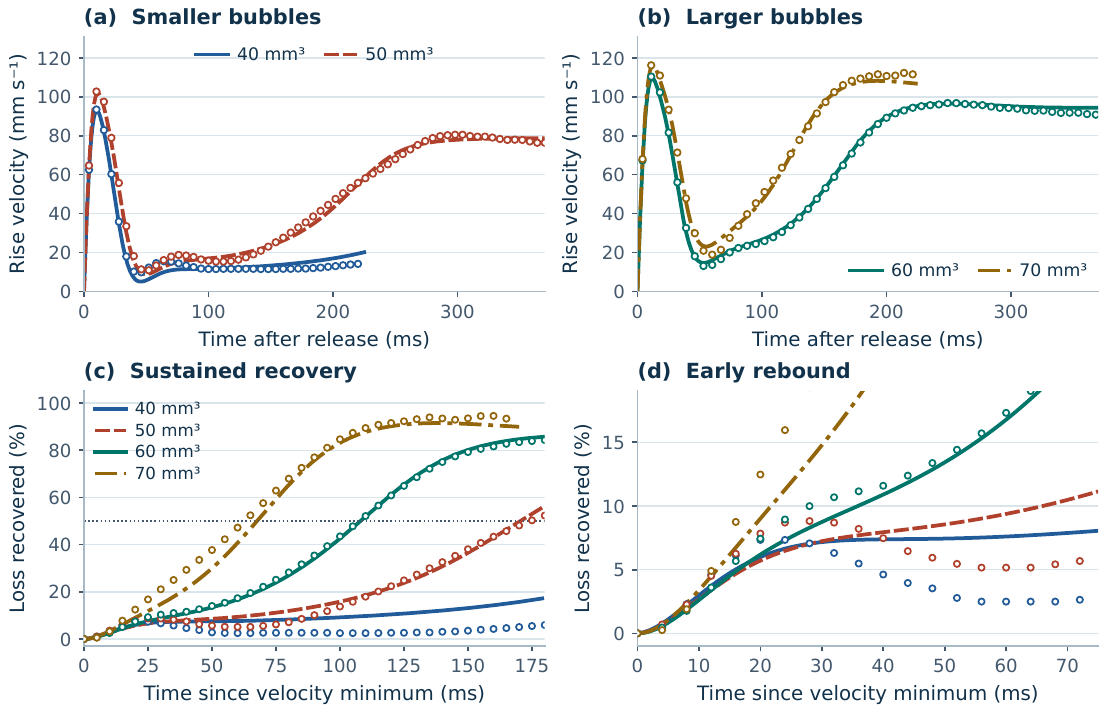}\captionof{figure}{Rise and recovery obtained with the history-fit coefficients. The enlarged panel shows the discrepancies in the first rebound at the two smaller volumes.}\end{minipage}\par\smallskip
\par\smallskip\noindent\begin{minipage}{\linewidth}\centering\includegraphics[width=.94\linewidth]{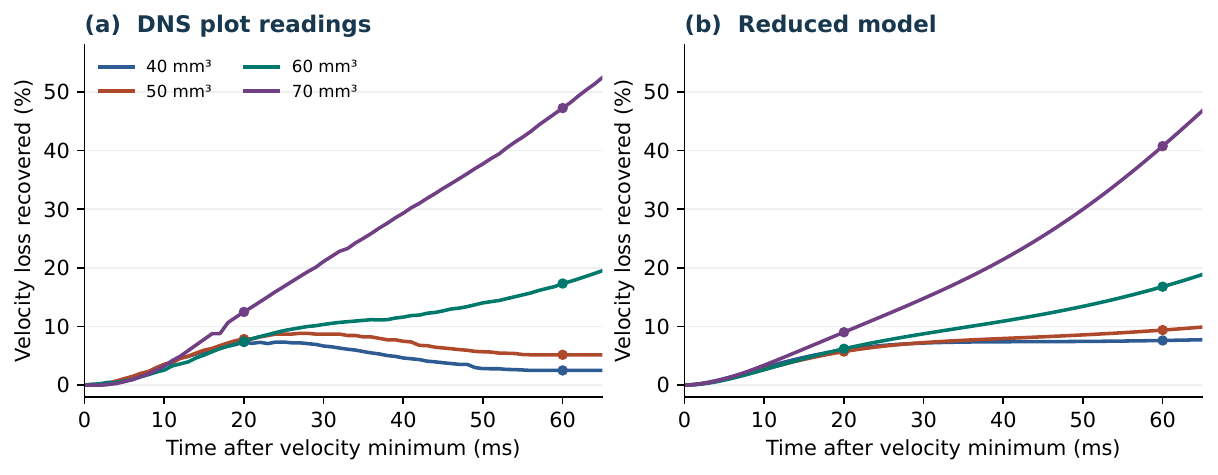}\captionof{figure}{Percentage of the velocity loss recovered in the DNS and the history fit. Symbols mark 20 and 60~ms after each trajectory's first velocity minimum.}\end{minipage}\par\smallskip
\FloatBarrier
\FloatBarrier
\section{Compensation among fitted coefficients}
We pool the velocity residuals over all volumes to calculate the root-mean-square error in \mms{}. Removing a term with all other coefficients fixed tests its role on that trajectory. A new fit with the term suppressed tests how closely the remaining terms can compensate.
\begin{table}[htbp]\centering\small
\caption{Root-mean-square velocity errors for the history fit in \mms{} after removing one coupling at a time. The first column keeps all remaining parameters fixed. The second repeats the calibration with the remaining adjustable coefficients.}

\begin{tabular}{@{}lrr@{}}\toprule
Modification&Fixed&Refitted\\\midrule
Full system&2.29&2.29\\
Constant normal multiplier, $c_b=0$&5.92&2.39\\
Transport independent of shape, $\chi_a=\chi_b=0$&46.75&8.62\\
Rear weight removed, $c_r=0$&38.79&14.89\\
Instantaneous transport response, $\delta_w=0$&8.42&3.07\\
Surrounding memory removed, $K_o=0$&38.40&4.00\\
No replacement of liquid, $f_o=1$&28.51&3.89\\\bottomrule
\end{tabular}
\end{table}
For equal-volume fits we multiply each velocity residual by $\sqrt{\bar N/N_i}$, where $N_i$ is the number of velocity samples for volume $i$ and $\bar N$ is the mean count over the training volumes. We apply the same rule to the available shape histories using their own sample counts. The early-time and relative shape weights are unchanged. Each of seven structural variants is fitted for four training sets, using two starts and bounded local least squares. The first four numerical columns below give the root mean square of the four \emph{per-volume} RMS velocity errors, with equal weight for each volume. The last two columns give the individual omitted-volume errors for training on 40 and 60~\mmc{}.
\begin{center}\begin{minipage}{\linewidth}\centering\small\captionof{table}{Velocity errors in \mms{} with equal weight for each volume. The last two columns use only the 40 and 60~\mmc{} cases for calibration.}
\begin{tabular}{@{}lrrrrrr@{}}\toprule
Model & All trained & 40/60 trained & Omit 50 & Omit 70 & Test 50 & Test 70\\\midrule
Full & 2.41 & 3.10 & 2.59 & 2.58 & 4.1 & 3.5\\
Constant normal multiplier & 2.51 & 3.45 & 2.85 & 2.68 & 4.5 & 4.0\\
Shape-independent drift & 8.68 & 9.39 & 9.10 & 8.79 & 10.5 & 11.8\\
Downstream lobe removed & 14.84 & 19.12 & 15.35 & 19.01 & 12.7 & 29.3\\
Instantaneous drift & 3.16 & 5.92 & 3.58 & 4.25 & 6.4 & 9.2\\
Outer memory removed & 3.97 & 5.49 & 4.27 & 5.25 & 4.9 & 8.6\\
No replacement of liquid & 4.03 & 4.77 & 4.20 & 4.95 & 3.4 & 7.8\\
\bottomrule\end{tabular}\end{minipage}\end{center}
The full system's two-volume transfer gives 4.1 and 3.5~\mms{} at 50 and 70~\mmc{}. Removing the angular dependence of transport on shape gives 10.5 and 11.8~\mms{}. The constant normal multiplier performs much closer to the full system. The equal-volume and pooled calculations both suggest that transport matters more than this specific multiplier for the fitted velocity curves. The four histories cannot identify unique constitutive laws.
\FloatBarrier
\section{Geometry and source histories in the history fit}
\par\smallskip\noindent\begin{minipage}{\linewidth}\centering\includegraphics[width=.94\linewidth]{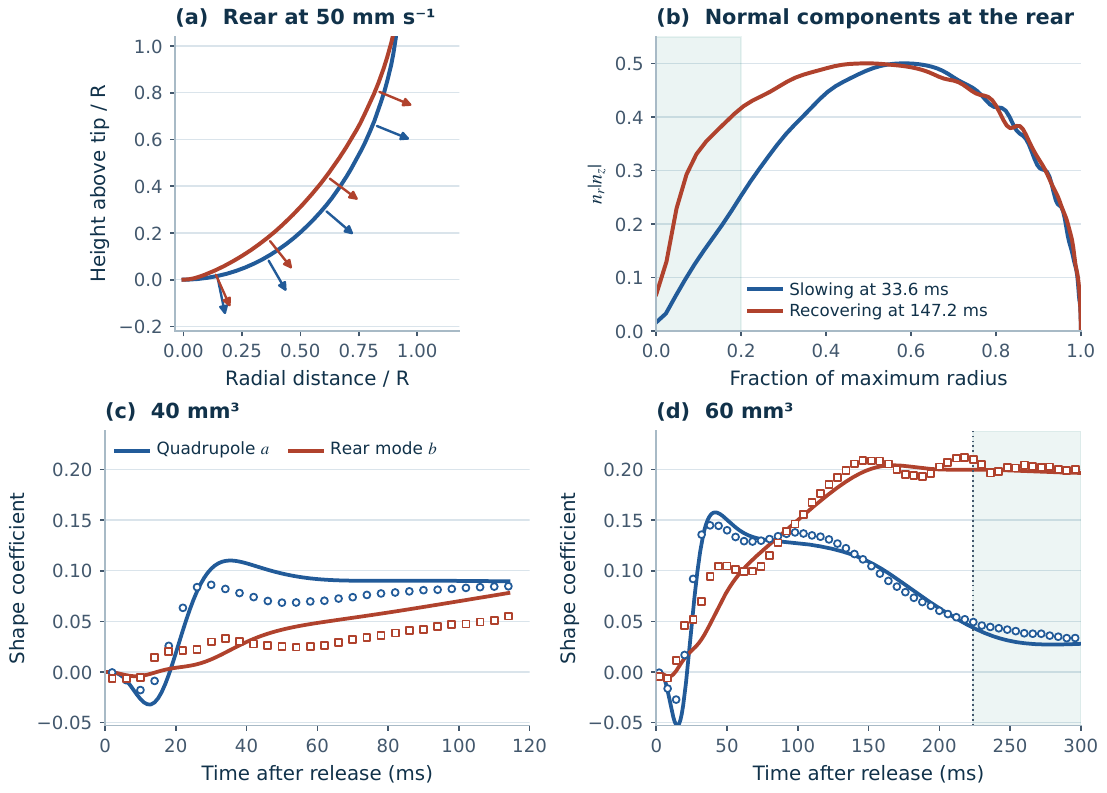}\captionof{figure}{Measured meridians and local normal weights, with the history-fit shape trajectories. The late shaded part of the 60~\mmc{} shape record was omitted from the shape residual.}\end{minipage}\par\smallskip
\par\smallskip\noindent\begin{minipage}{\linewidth}\centering\includegraphics[width=.94\linewidth]{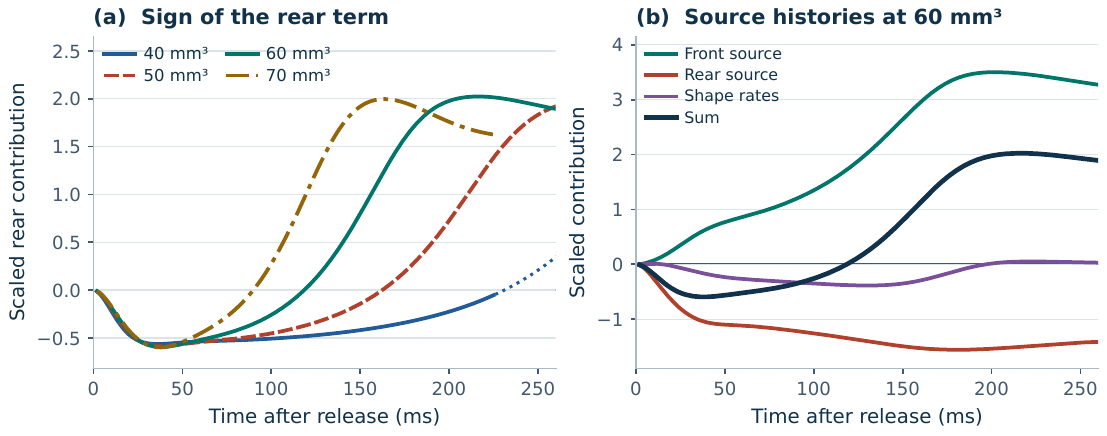}\captionof{figure}{Downstream modal contribution and the contributions of its source histories, evaluated on the same calculated trajectory with the coefficients of the history fit.}\end{minipage}\par\smallskip
Around 94~ms the upstream source exceeds the magnitude of the local downstream contribution. Including both shape-rate source histories moves the zero of the resulting modal sum approximately 25~ms later. At 119~ms the four source contributions are $+1.734,-1.346,-0.114,-0.266$. Because the spatial bases overlap, an upstream source can contribute to the downstream moment before substantial translation. Setting the travel distance to zero with the source histories held fixed leaves the modal term negative at all sampled times from 2 to 400~ms. Switching off the corresponding dynamic coupling would also alter the source histories.
\FloatBarrier
\FloatBarrier
\section{Stationary solutions in the history fit}
For this parameter set the largest real parts of the eigenvalues at the three 50~\mmc{} stationary velocities 29.53, 64.44 and 78.94~\mms{} are $-3.14,+11.01,-9.25~\mathrm{s^{-1}}$. Perturbing the velocity of the middle state by $-1\%$ or $+1\%$ leads to the slow or fast root, respectively. Release from the spherical state reaches the fast state. This calculation and the curve below use the history-fit coefficients throughout.
\par\smallskip\noindent\begin{minipage}{\linewidth}\centering\includegraphics[width=.94\linewidth]{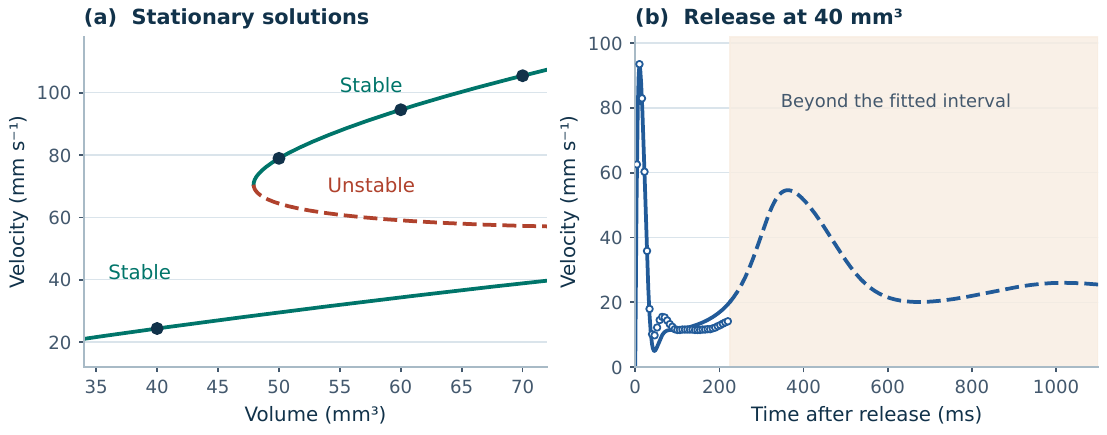}\captionof{figure}{Stationary continuation and release trajectories for the history fit. The 40~\mmc{} curve past 225~ms lies outside the fitted interval.}\end{minipage}\par\smallskip
The steady resistance associated with $\Pi$ at fixed radius is proportional to $\widetilde U/[1+(\mathrm{De}/\mathrm{De}_{\rm r})^n]$. For $n>1$ its derivative becomes negative above $\mathrm{De}=\mathrm{De}_{\rm r}(n-1)^{-1/n}$. With the rounded coefficients $n=3$ and $\mathrm{De}_{\rm r}=2.2$ this gives $\mathrm{De}_{\rm r}/\sqrt[3]{2}\simeq1.75$ (article, Section~7.2). Re-estimating the coefficients at $n=2,3,4$ gives pooled velocity discrepancies of 2.21, 2.29 and 2.37~\mms{}, while the critical volumes for release from rest obtained with the 5~s, 55~\mms{} criterion are 43.5, 47.9 and 48.8~\mmc{}. A comparable transient error consequently allows distinct critical volumes. Truncating the original fit at 150~ms gives 68.3~\mms{} for 40~\mmc{} at 3~s. Extending the training interval to 175~ms gives 26.2~\mms{}. Together these comparisons show why the selected late class matters alongside the initial maximum and minimum of the rise velocity.
\clearpage
\section{Numerical checks for the rounded coefficients}
All results in this section use the coefficients of Table~E1 in the article. The two geometric tests compare independently measured meridians with the reduced description. The numerical tests compare two evaluations of the same model.

\subsection{Rear orientation and global elongation}
For a meridian measured in the DNS let $B_-$ be the integral of $n_r|n_z|$ along the rear divided by the initial radius. The geometric approximation is $2B_-\simeq1+1.25b$. The last two columns below give its root-mean-square error using first the fitted section value of $b$ and then the dynamical model value. The two middle columns compare model and section amplitudes. Times are in ms.
\begin{center}\small
\captionof{table}{Root-mean-square errors in shape and in the geometric weight at the rear.}
\begin{tabular}{@{}rrrrrr@{}}\toprule
$V$ (\mmc) & Interval & Error in $a$ & Error in $b$ & Section weight & Model weight\\\midrule
40 & 2--114 & 0.0148 & 0.0173 & 0.0075 & 0.0237\\
60 & 2--224 & 0.0160 & 0.0207 & 0.0178 & 0.0235\\
\bottomrule\end{tabular}
\end{center}
At 60~\mmc{} the root-mean-square discrepancy in global elongation rises to 0.0514 over 226--300~ms. The approximation of the front weight by its spherical value also becomes less accurate. Its root-mean-square discrepancy from twice the measured front integral increases from 0.062 to 0.125. These observations identify a specific limitation of the global shape description during sustained fast rise.

\subsection{Surface energy and numerical accuracy}
The area error is the largest absolute difference between the exact excess area of the normalized radial shape and its quadratic approximation, divided by the largest exact excess area over the indicated interval. The power residual includes the loss due to the nonzero inlet value of the projected field. Its maximum and the maximum change of rise velocity on halving the integration step from 0.5 to 0.25~ms are evaluated every millisecond through 3~s.
\begin{center}\small
\captionof{table}{Surface area, power balance and time-step checks for the common rounded coefficients.}
\begin{tabular}{@{}rrrrr@{}}\toprule
$V$ (\mmc) & Area interval (ms) & Area error & Power residual & Velocity change (\mms)\\\midrule
40 & 0--225 & 3.95\% & $5.09\times10^{-10}$ & $3.45\times10^{-5}$\\
50 & 0--370 & 5.41\% & $1.63\times10^{-9}$ & $3.67\times10^{-5}$\\
60 & 0--370 & 5.81\% & $4.01\times10^{-9}$ & $3.86\times10^{-5}$\\
70 & 0--225 & 5.89\% & $7.91\times10^{-9}$ & $4.02\times10^{-5}$\\\bottomrule
\end{tabular}
\end{center}
The power residual checks the transfer of work between variables in the moment system. The area comparison tests the finite deformation approximation entering that system. The two errors answer different questions.
\clearpage
\section{Transport and the stress maximum during rapid rise}
We follow the crest of the stress arch in the sections of the DNS and a characteristic of the angular transport equation in the model. We use the coefficients of Table~E1 in the article and, separately, those of the history fit in Section~5 of this supplement. We integrate from release with both sets of coefficients unchanged.

\subsection{Time to the equator}
At $t_s=380$~ms the observed crest angle is $\theta_s=17^\circ$, just beyond the inlet for both coefficient sets. Starting a characteristic at this angle fixes its initial position only. The calculated velocity and shape histories determine its subsequent motion. From the logarithmic coordinate $X$ in the article, the time $t_c$ at which the characteristic reaches the equator satisfies
\[
 \int_{t_s}^{t_c}v(t/t_*)\,\frac{\mathrm dt}{t_*}
   =\ln\cot(\theta_s/2).
\]
Linear interpolation between the measured crest angles of $85^\circ$ and $93^\circ$ at 414 and 416~ms gives passage near 415~ms. The two model characteristics reach the equator at 398 and 401~ms. Repeating the comparison from each measured angle at 2~ms intervals from 380 to 390~ms gives ratios of calculated to observed travel time of 0.50--0.51 and 0.59--0.60, respectively. Halving the integration step from 0.5 to 0.25~ms changes the calculated times by less than 0.001~ms.

\begin{center}\begin{minipage}{.99\linewidth}\centering
\includegraphics[width=\linewidth]{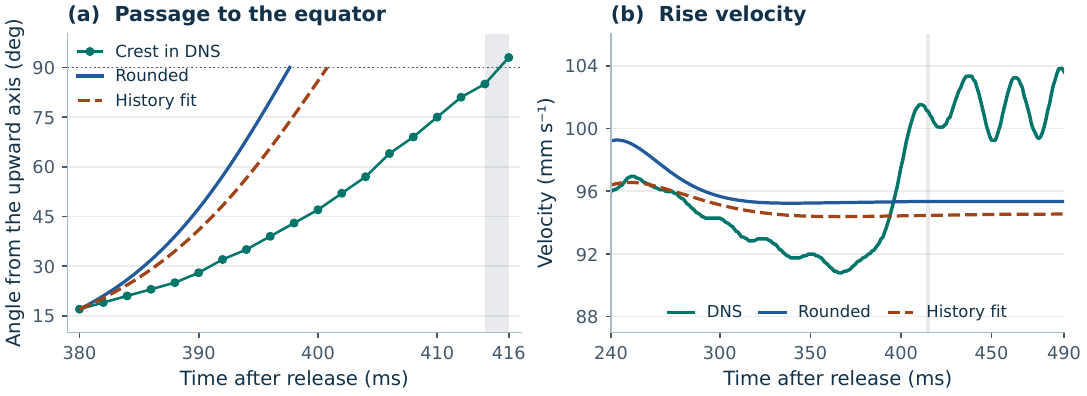}
\captionof{figure}{Two comparisons for the same bubble. (a) The dots follow the crest in the DNS. The other curves follow characteristics carrying deformation along the model meridian. (b) Digitized window velocity and model rise velocities. Shading in both panels marks the observed equatorial passage.}
\end{minipage}\end{center}

\subsection{Translation during and after passage}
The numerical output gives 91.78 and 100.78~\mms{} at 380 and 416~ms. By 400~ms the gain is 5.85~\mms{}. Figure~S7(b) uses the plot readings, with gains of 5.7 and 9.06~\mms{}. Shifting the plotted readings at 380 and 400~ms independently by up to one image interval gives 4.3--7.0~\mms{}. Both calculated velocities change by less than 0.1~\mms{} from 380 to 416~ms. From 416 to 490~ms the mean plotted velocity is 101.5~\mms{}, compared with 95.3 and 94.5~\mms{} for the rounded coefficients and history fit, respectively. The root-mean-square discrepancies divided by the mean plotted velocity are 6.2 and 7.0\%.

The model describes the sustained velocity but misses the late acceleration. The angular position of an off-surface maximum depends on production and relaxation as well as transport. It therefore cannot directly prescribe the meridional drift $v$.
\clearpage
\section{Cross-check against the numerical velocity records}
\subsection{Common times and longer records}
We linearly interpolate the numerical window velocity to the 1,298 digitized times. These include the 1,178 readings used in the fit (Section~5) and 120 additional readings for 60~\mmc{} from 371 to 490~ms. The numerical records begin at 0.0178~ms and the plots at 4~ms. The last two columns of Table~S12 compare the final numerical sample at each volume with the model at the same time. All velocities are in \mms{}.

\begin{center}\small
\captionof{table}{Coverage and differences between plotted and numerical velocities. The two errors on the common grid are the root-mean-square and maximum absolute difference. The model uses Table~E1 of the article.}
\begin{tabular}{@{}rrrrrrrr@{}}\toprule
& \multicolumn{2}{c}{Numerical output} &\multicolumn{3}{c}{Common grid} & \multicolumn{2}{c}{Velocity at last sample}\\
\cmidrule(lr){2-3}\cmidrule(lr){4-6}\cmidrule(lr){7-8}
$V$ (\mmc{})& Samples& End (ms)& Samples & RMS& Max.& Numerical &Model\\ \midrule
40&2,226&357.52&222&0.45&1.13&23.0&34.2\\
50&2,144&376.35&367&0.26&0.86&76.3&79.2\\
60&2,846&499.87&487&0.23&1.98&98.6&95.3\\
70&2,246&394.46&222&0.30&1.53&116.0&105.6\\ \bottomrule
\end{tabular}
\end{center}

We locate the first maximum and minimum of the rise velocity separately in each record and interpolate to the same delay from each $t_{\rm min}$. At 150~ms the two estimates of the percentage recovered differ by at most 1.3 percentage points. Small timing differences matter more during rapid acceleration. For example, the two estimates at 60~ms after the velocity minimum at 70~\mmc{} are 49.0 and 47.2\%.

The original calibration ends at 225~ms for the smallest and largest bubbles. At 40~\mmc{} the numerical velocity increases by 7.3~\mms{} from 225 to 357.5~ms, compared with 15.8~\mms{} in the model. At 70~\mmc{} the numerical velocity rises from 104.82 to 117.16~\mms{} between 350 and 389~ms. A second case thus shows a late increase during fast rise. There is no corresponding sequence of stress sections for this volume.

\subsection{Comparisons at equal rise velocity}
For the 60~\mmc{} bubble we replace only the velocity curve in the comparisons of Section~5 and Appendix~A of the article. Linear interpolation at 50~\mms{} gives crossings at 33.55 and 147.31~ms, compared with 33.64 and 147.21~ms on the plot. Interpolation of the slopes at the new times gives a ratio of 2.71, compared with 2.74. For 20~\mms{} the crossings move from 44.68 and 74.00~ms to 44.36 and 75.25~ms. We integrate the same piecewise linear sums of vertical forces between each pair, including the interpolated endpoints. The difference between interval means changes by less than 0.4~\microN{} for either pressure series.

\subsection{Scope of the comparison}
Changing the velocity record changes the times at which we sample the rear slope and the limits of the force integrals. We use the same measured contours and digitized forces in both calculations. The comparison therefore tests the sensitivity to the velocity record alone. It leaves open the question of how the polymer stress was weighted in the original force integration (Appendix~A of the article).

\clearpage
\newgeometry{layoutwidth=297mm,layoutheight=210mm,left=16mm,right=16mm,top=13mm,bottom=12mm}
\setlength{\paperwidth}{297mm}\setlength{\paperheight}{210mm}
\pdfpagewidth=\paperwidth
\pdfpageheight=\paperheight
\pagestyle{empty}
\normalsize
\setlength{\parskip}{0pt plus 1pt}
\setlength{\emergencystretch}{0pt}
\renewcommand{\arraystretch}{1}
\definecolor{marine}{HTML}{11324A}\definecolor{teal}{HTML}{007464}
\pdfbookmark[0]{Supplementary field atlas}{supplementaryfieldatlas}
\barhead{D. Bothe \quad M. Niethammer \quad G. Brenn}{30 December 2026}
{\color{marine}\sffamily\LARGE\bfseries Stages and features of the transient rise of a single bubble in a viscoelastic liquid\par}
\bigskip
\begin{minipage}[t]{.445\linewidth}
{\sffamily\Large\color{teal}Field representations}\par\medskip
Each plate shows eight views of a vertical section through the same three-dimensional simulation at one instant. Time is measured from release. The inset marks the vertical velocity of the window tracking the bubble. The liquid fraction is transported relative to the moving window. The momentum balance uses laboratory velocities and thus requires no force due to acceleration of the window.\par\bigskip
\textbf{Upper row, from left.} Principal-direction and maximum-eigenvalue visualization, total stress projection, extra-stress visualization and flow-type parameter. The inset marks the position in the velocity record.\par\bigskip
\textbf{Lower row, from left.} Circumferential and polar normal stresses, liquid velocity relative to the window and pressure. The four panels show the same section at the indicated time.\par\bigskip
The views differ in magnification and colour scale. The pressure images show spatial differences within each section. A negative wake requires downward liquid motion in the laboratory frame.\par
\par\medskip\textbf{Field labels.} The original renderings use \texttt{tr3Tau} for the mean polymer normal stress $q$, \texttt{nTau2etaD} for the extra stress projection and \texttt{nStressCauchy} for the total stress projection. The labels \texttt{tau\_PP} and \texttt{tau\_TT} denote the circumferential and meridional components, respectively.
\end{minipage}\hfill
\begin{minipage}[t]{.51\linewidth}
{\sffamily\Large\color{teal}Plate index}\par\medskip
\renewcommand{\arraystretch}{1.26}
\begin{tabular}{@{}lrl@{}}
\toprule
Case &Time (ms)& Event or comparison\\\midrule
40 mm$^3$ &4, 10& S01--S02 \quad Acceleration and velocity peak\\
&22, 44& S03--S04 \quad Deceleration and velocity minimum\\
&64, 114& S05--S06 \quad Rebound and slowing\\\midrule
60 mm$^3$ &6, 14& S07--S08 \quad Acceleration and velocity peak\\
&30, 56& S09--S10 \quad Deceleration and velocity minimum\\
&70, 160& S11--S12 \quad Recovery and outer maximum\\
&240, 300& S13--S14 \quad Growth of the arch\\
&380& S15 \quad Lateral displacement\\\bottomrule
\end{tabular}\par\bigskip
\textbf{Limits of the comparison.} The last field section at 40~mm$^3$ is at 114~ms. For 60~mm$^3$ the last composite view is at 380~ms. The article follows the crest across the equator at 414--416~ms and the stress near the pole through 514~ms in the section on the motion of the arch.\par\medskip
The plates follow the stress arch in a section. Its three-dimensional topology remains open.
\end{minipage}
\clearpage\pdfbookmark[1]{S01 / 40 mm3 / 4 ms}{S01}
\barhead{S01}{$V=40~{\rm mm}^3$ \quad $t=4~{\rm ms}$}
{\sffamily\bfseries\Large\color{marine} Early translation\par}\medskip
\includegraphics[width=\linewidth]{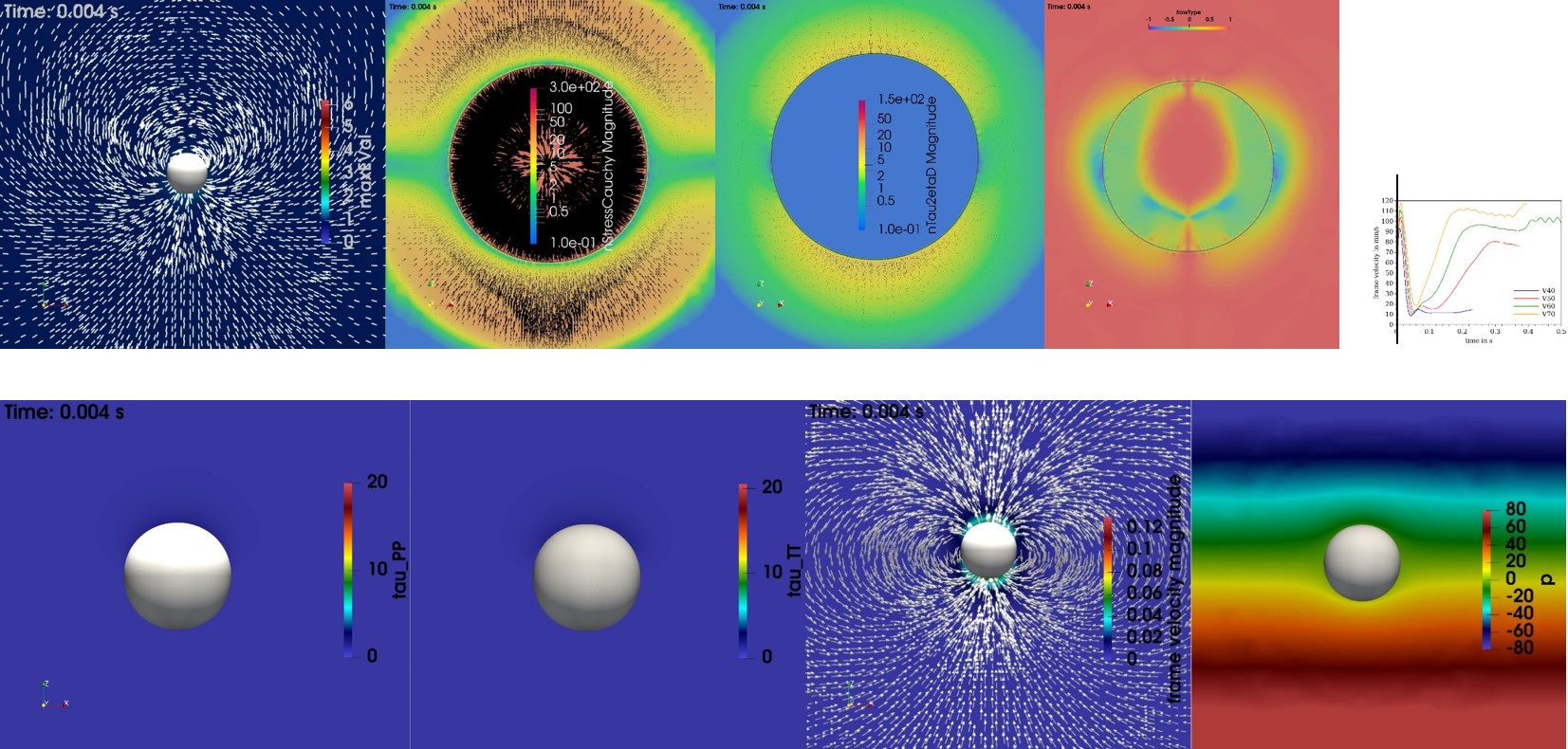}%
\par\medskip
{\sffamily\color{marine}The initial pressure distribution accompanies the start of motion. The bubble is still nearly spherical.\par}
\clearpage\pdfbookmark[1]{S02 / 40 mm3 / 10 ms}{S02}
\barhead{S02}{$V=40~{\rm mm}^3$ \quad $t=10~{\rm ms}$}
{\sffamily\bfseries\Large\color{marine} Near the first velocity maximum\par}\medskip
\includegraphics[width=\linewidth]{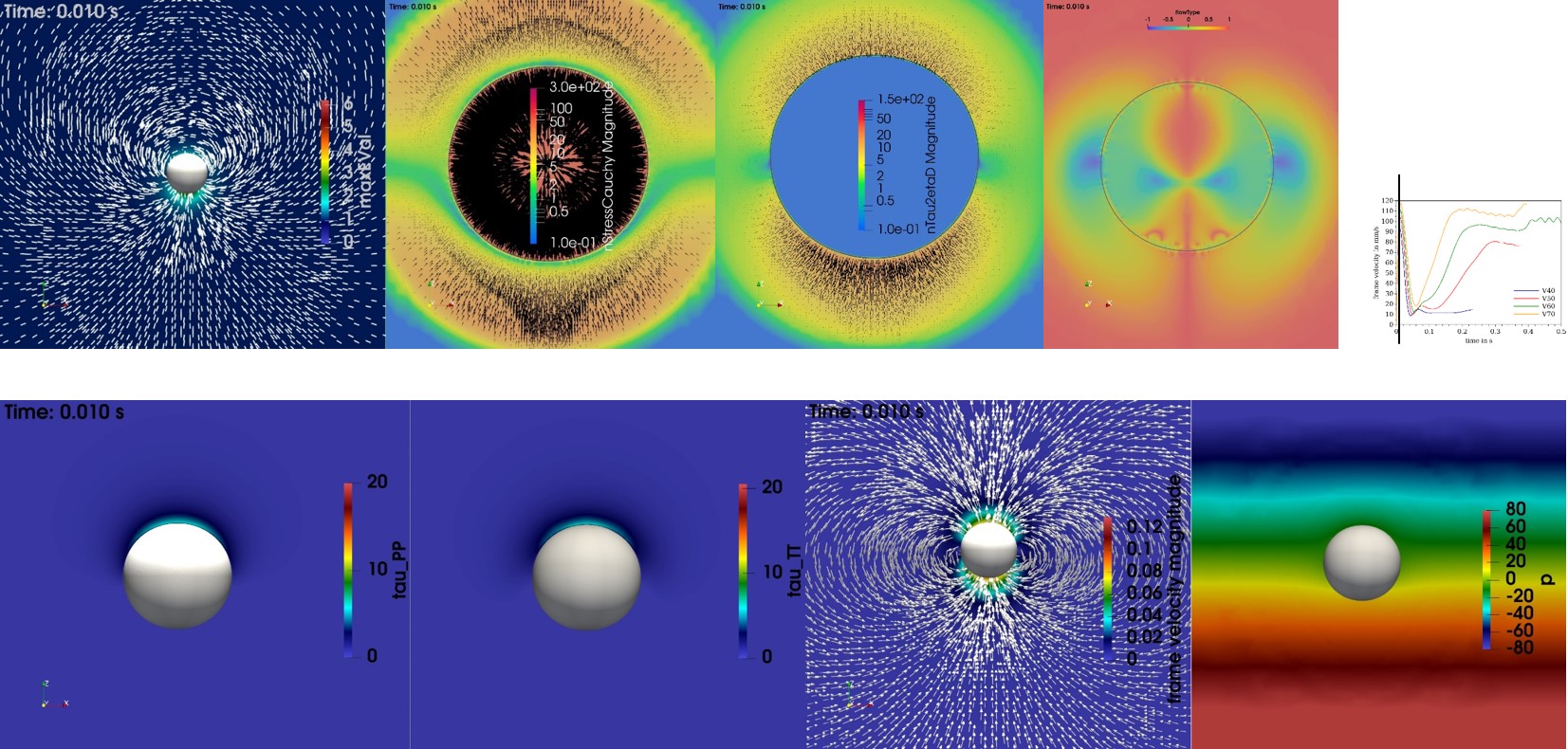}%
\par\medskip
{\sffamily\color{marine}The axial height has fallen slightly below the central width. The two tangential components are still weak relative to their later distribution.\par}
\clearpage\pdfbookmark[1]{S03 / 40 mm3 / 22 ms}{S03}
\barhead{S03}{$V=40~{\rm mm}^3$ \quad $t=22~{\rm ms}$}
{\sffamily\bfseries\Large\color{marine} Deceleration and axial elongation\par}\medskip
\includegraphics[width=\linewidth]{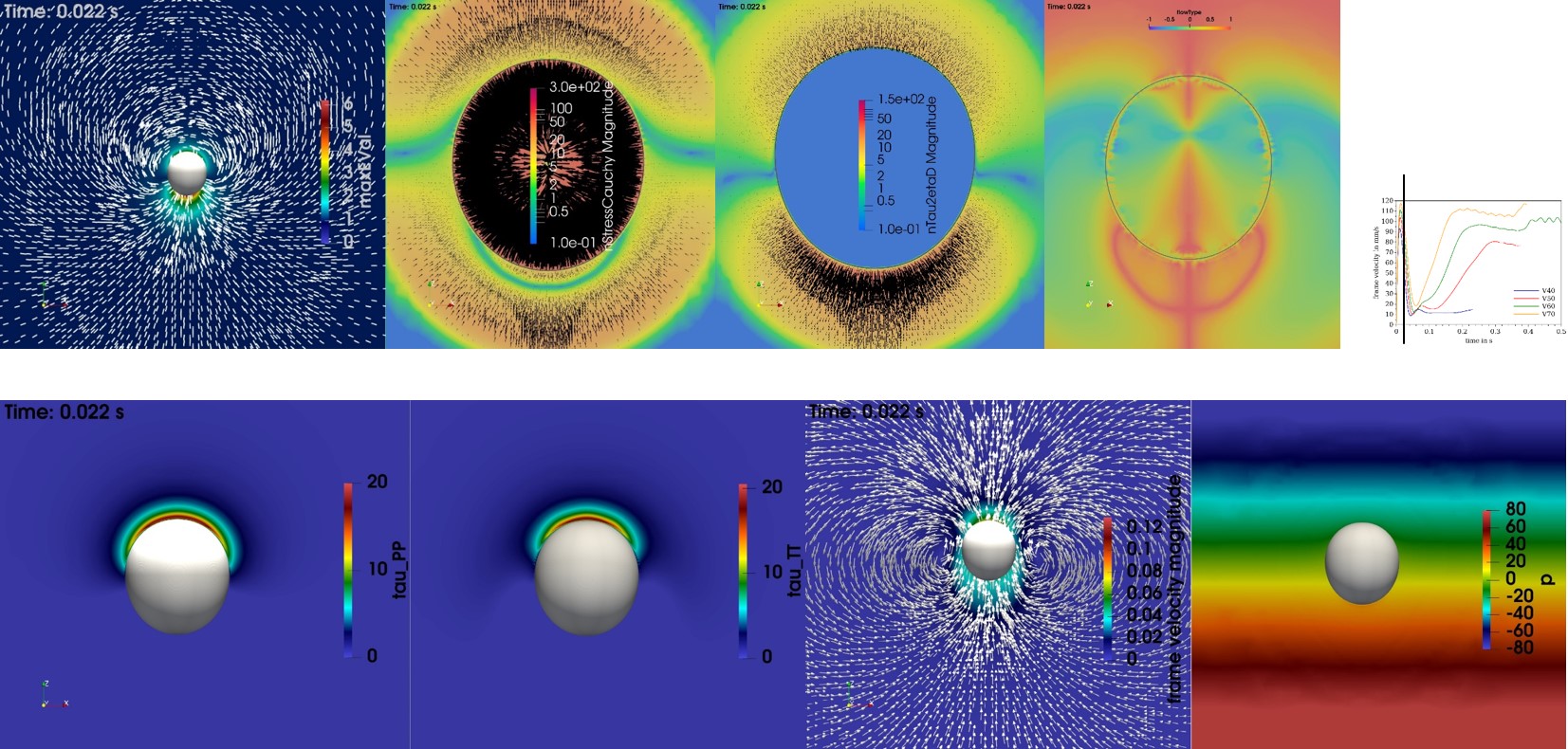}%
\par\medskip
{\sffamily\color{marine}A region of high stress at the front has developed. The pressure integral is near its first minimum. The minimum of the polymer integral occurs later.\par}
\clearpage\pdfbookmark[1]{S04 / 40 mm3 / 44 ms}{S04}
\barhead{S04}{$V=40~{\rm mm}^3$ \quad $t=44~{\rm ms}$}
{\sffamily\bfseries\Large\color{marine} Near the first velocity minimum\par}\medskip
\includegraphics[width=\linewidth]{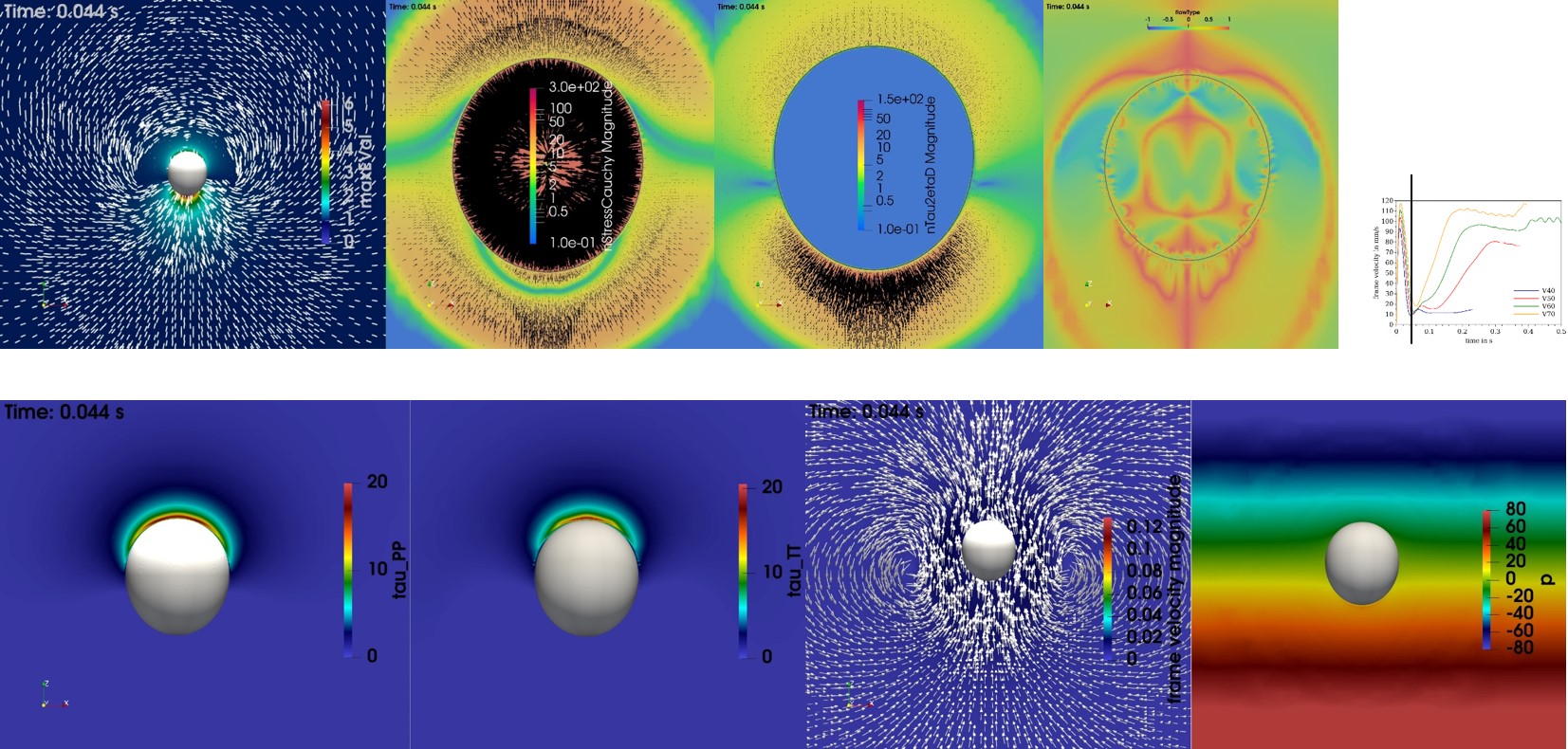}%
\par\medskip
{\sffamily\color{marine}High stress persists above the bubble while the rise velocity is small. The first maximum of elongation precedes this time.\par}
\clearpage\pdfbookmark[1]{S05 / 40 mm3 / 64 ms}{S05}
\barhead{S05}{$V=40~{\rm mm}^3$ \quad $t=64~{\rm ms}$}
{\sffamily\bfseries\Large\color{marine} The first rebound\par}\medskip
\includegraphics[width=\linewidth]{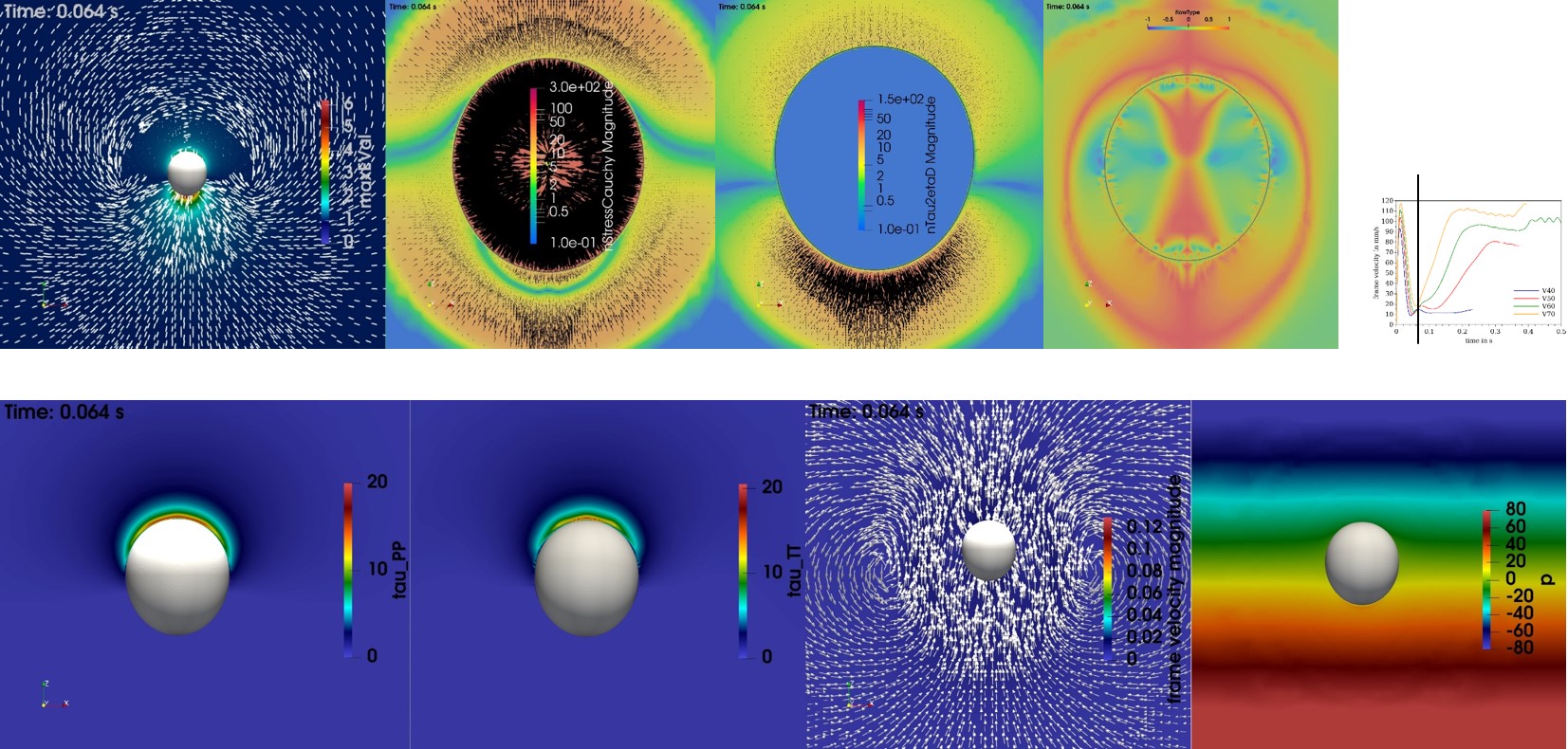}%
\par\medskip
{\sffamily\color{marine}Only a small fraction of the initial velocity loss has been recovered. Both tangential stress components are shown near the north pole.\par}
\clearpage\pdfbookmark[1]{S06 / 40 mm3 / 114 ms}{S06}
\barhead{S06}{$V=40~{\rm mm}^3$ \quad $t=114~{\rm ms}$}
{\sffamily\bfseries\Large\color{marine} End of the smaller-bubble sequence\par}\medskip
\includegraphics[width=\linewidth]{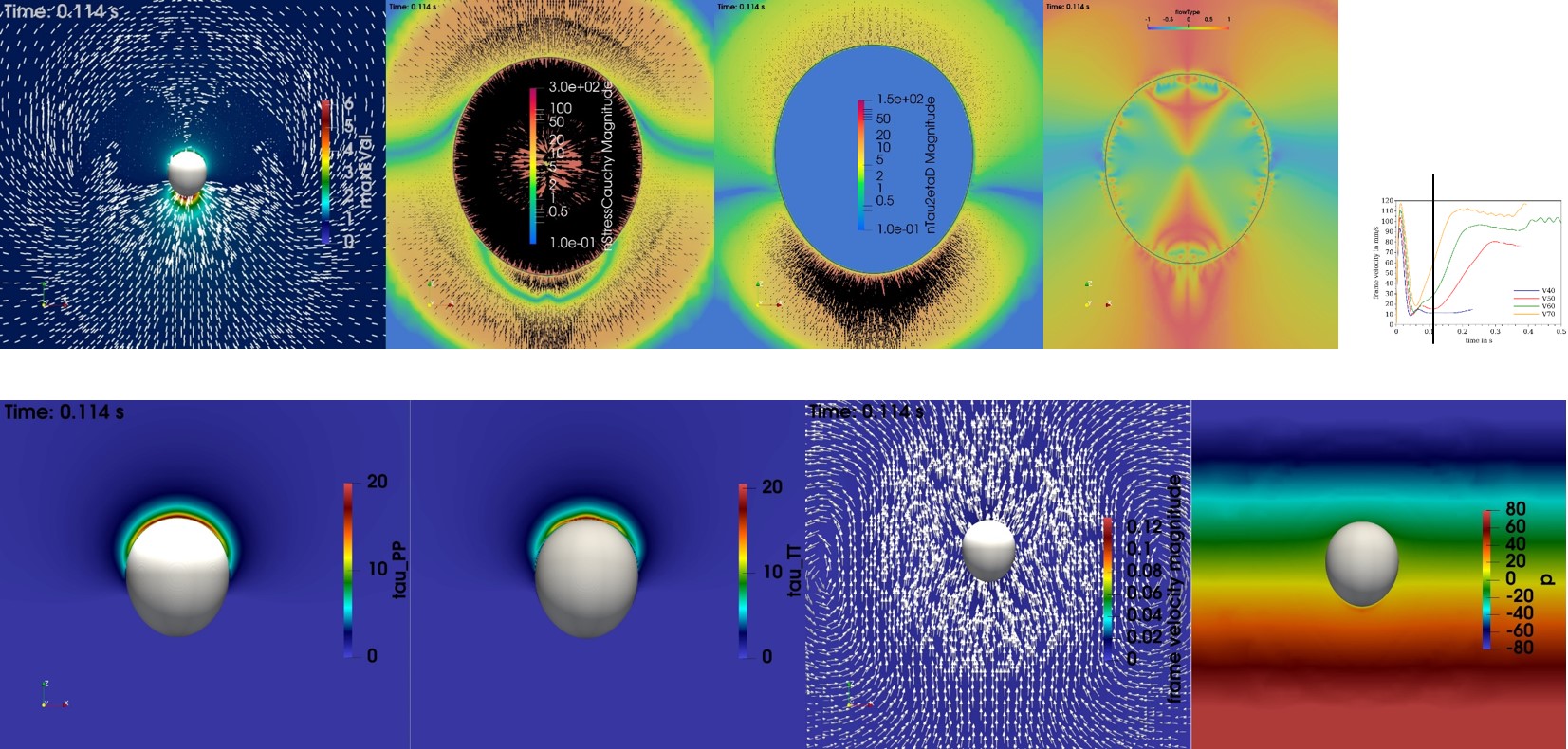}%
\par\medskip
{\sffamily\color{marine}A broad region of elevated stress persists at the rear. The field sequence ends here. The numerical velocity record continues to 357.5~ms.\par}
\clearpage\pdfbookmark[1]{S07 / 60 mm3 / 6 ms}{S07}
\barhead{S07}{$V=60~{\rm mm}^3$ \quad $t=6~{\rm ms}$}
{\sffamily\bfseries\Large\color{marine} Early translation of the larger bubble\par}\medskip
\includegraphics[width=\linewidth]{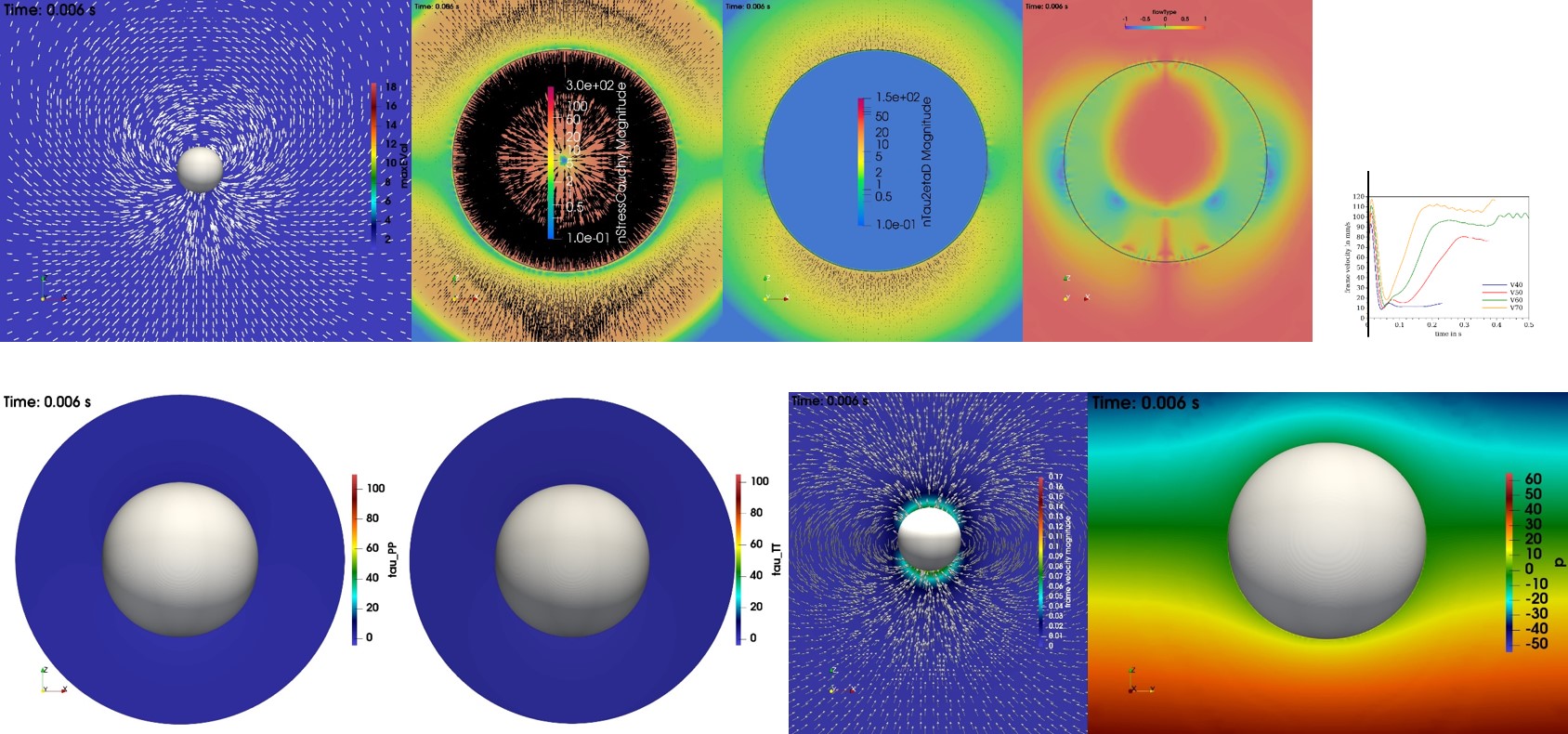}%
\par\medskip
{\sffamily\color{marine}The pressure panel and the velocity view show the initial flow adjustment. The time is 6 ms, compared with 4 ms on plate S01.\par}
\clearpage\pdfbookmark[1]{S08 / 60 mm3 / 14 ms}{S08}
\barhead{S08}{$V=60~{\rm mm}^3$ \quad $t=14~{\rm ms}$}
{\sffamily\bfseries\Large\color{marine} Just after the first velocity maximum\par}\medskip
\includegraphics[width=\linewidth]{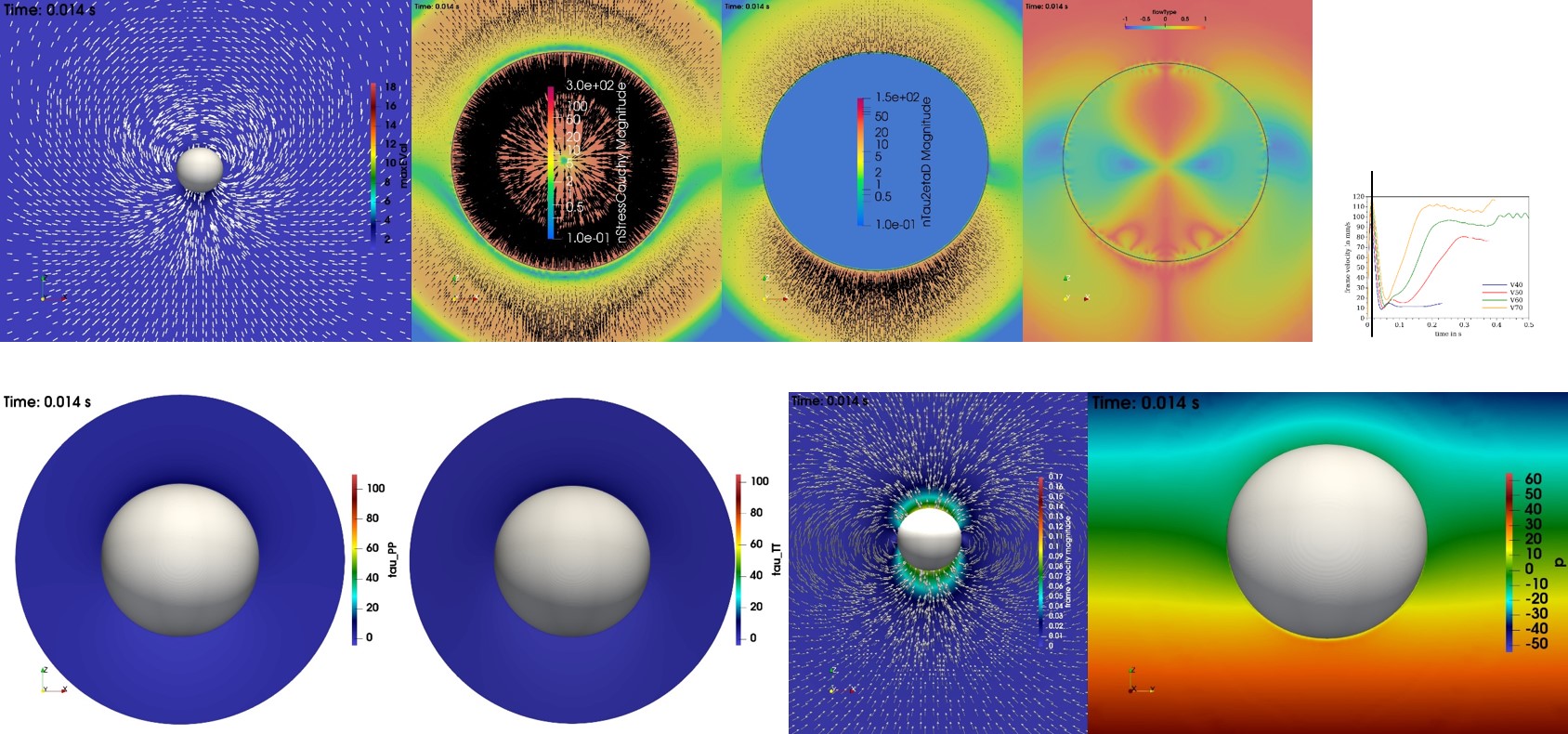}%
\par\medskip
{\sffamily\color{marine}The initial flattening and the change in the pressure field precede the development of a pointed rear. Plate S02 shows the smaller bubble near its first velocity maximum.\par}
\clearpage\pdfbookmark[1]{S09 / 60 mm3 / 30 ms}{S09}
\barhead{S09}{$V=60~{\rm mm}^3$ \quad $t=30~{\rm ms}$}
{\sffamily\bfseries\Large\color{marine} Rapid deceleration\par}\medskip
\includegraphics[width=\linewidth]{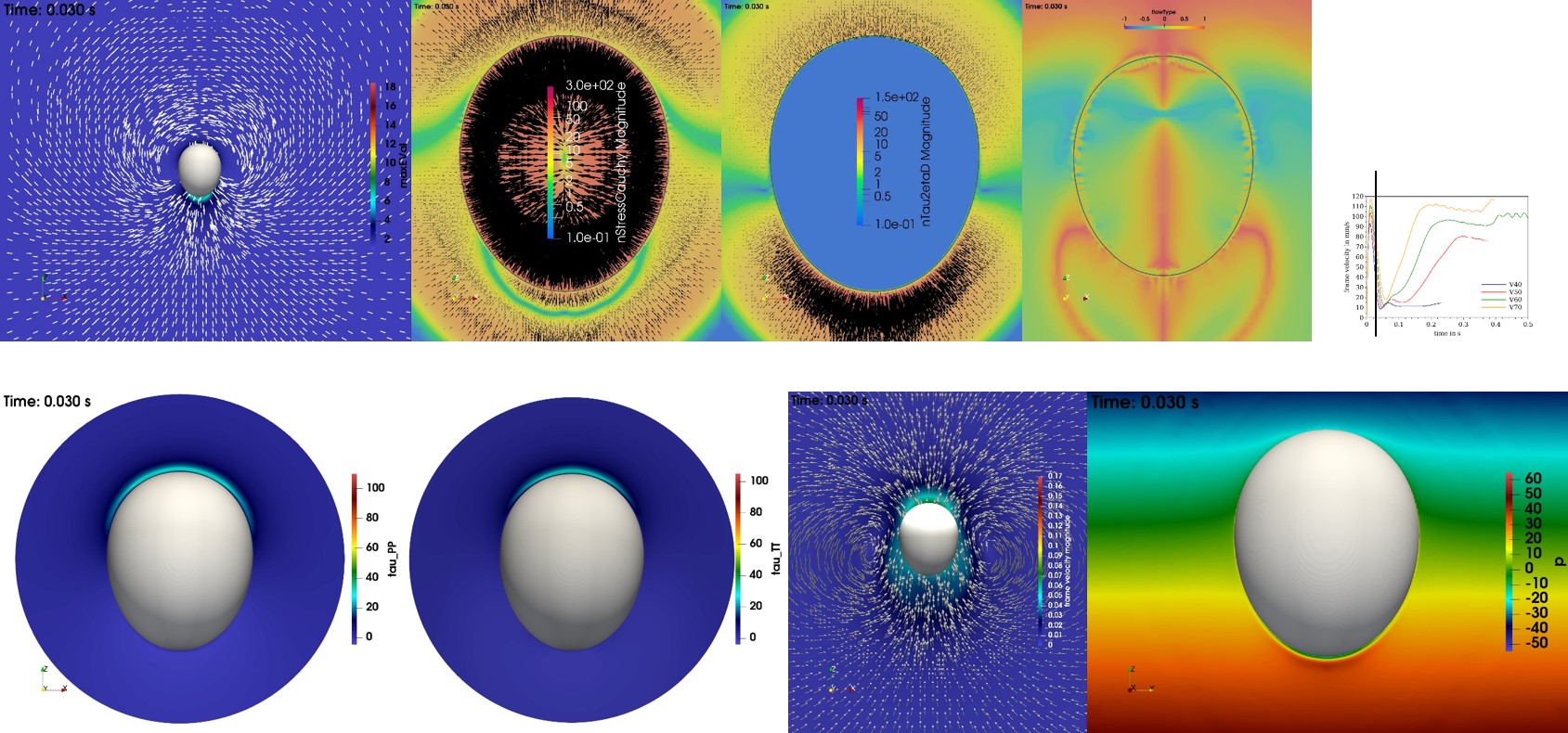}%
\par\medskip
{\sffamily\color{marine}The bubble has reached pronounced elongation. The pressure integral is close to its minimum. This time is also used in the matched-elongation comparison.\par}
\clearpage\pdfbookmark[1]{S10 / 60 mm3 / 56 ms}{S10}
\barhead{S10}{$V=60~{\rm mm}^3$ \quad $t=56~{\rm ms}$}
{\sffamily\bfseries\Large\color{marine} Near the first velocity minimum\par}\medskip
\includegraphics[width=\linewidth]{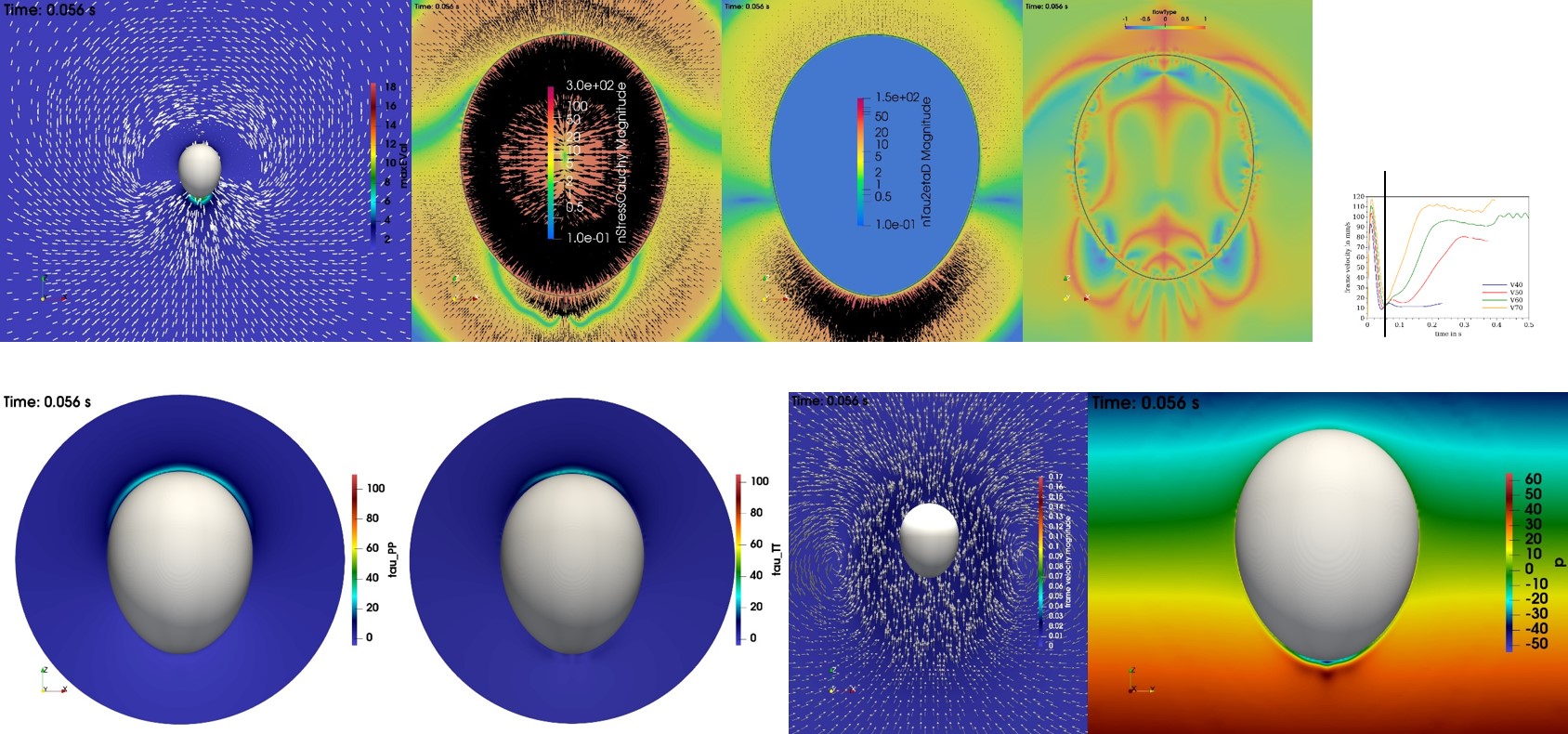}%
\par\medskip
{\sffamily\color{marine}A narrow structure develops below the rear. The front maximum remains close to the surface. Plate S04 shows the smaller bubble near its first velocity minimum.\par}
\clearpage\pdfbookmark[1]{S11 / 60 mm3 / 70 ms}{S11}
\barhead{S11}{$V=60~{\rm mm}^3$ \quad $t=70~{\rm ms}$}
{\sffamily\bfseries\Large\color{marine} Early recovery\par}\medskip
\includegraphics[width=\linewidth]{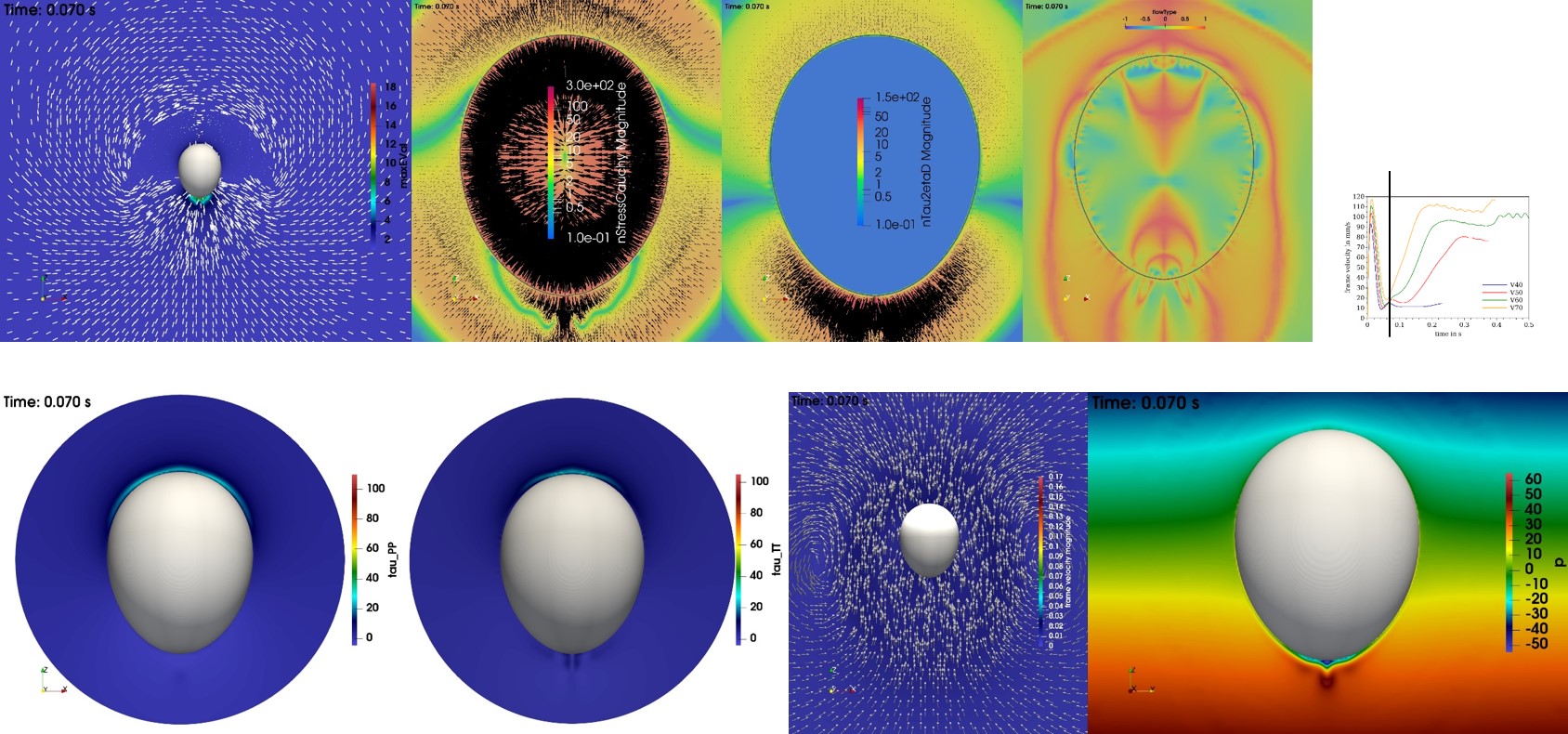}%
\par\medskip
{\sffamily\color{marine}The rear and the adjacent liquid are changing while the rise velocity is still low. The next composite is 90 ms later.\par}
\clearpage\pdfbookmark[1]{S12 / 60 mm3 / 160 ms}{S12}
\barhead{S12}{$V=60~{\rm mm}^3$ \quad $t=160~{\rm ms}$}
{\sffamily\bfseries\Large\color{marine} Emergence of the outer maximum\par}\medskip
\includegraphics[width=\linewidth]{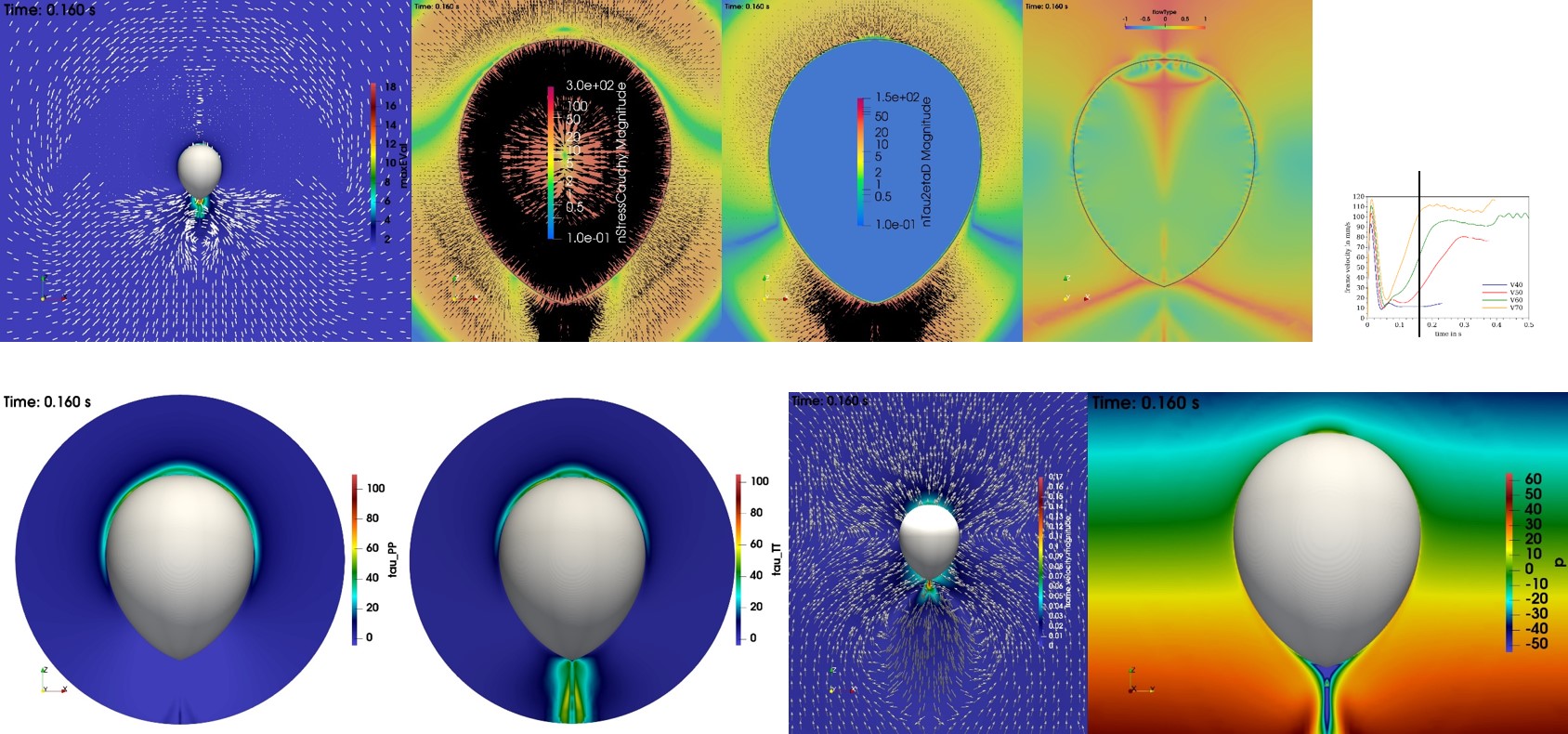}%
\par\medskip
{\sffamily\color{marine}At this time the axial maximum is about 0.07 initial radii from the north pole. The rise velocity has already exceeded $50~\mathrm{mm\,s^{-1}}$ during recovery.\par}
\clearpage\pdfbookmark[1]{S13 / 60 mm3 / 240 ms}{S13}
\barhead{S13}{$V=60~{\rm mm}^3$ \quad $t=240~{\rm ms}$}
{\sffamily\bfseries\Large\color{marine} Fast translation and continued growth\par}\medskip
\includegraphics[width=\linewidth]{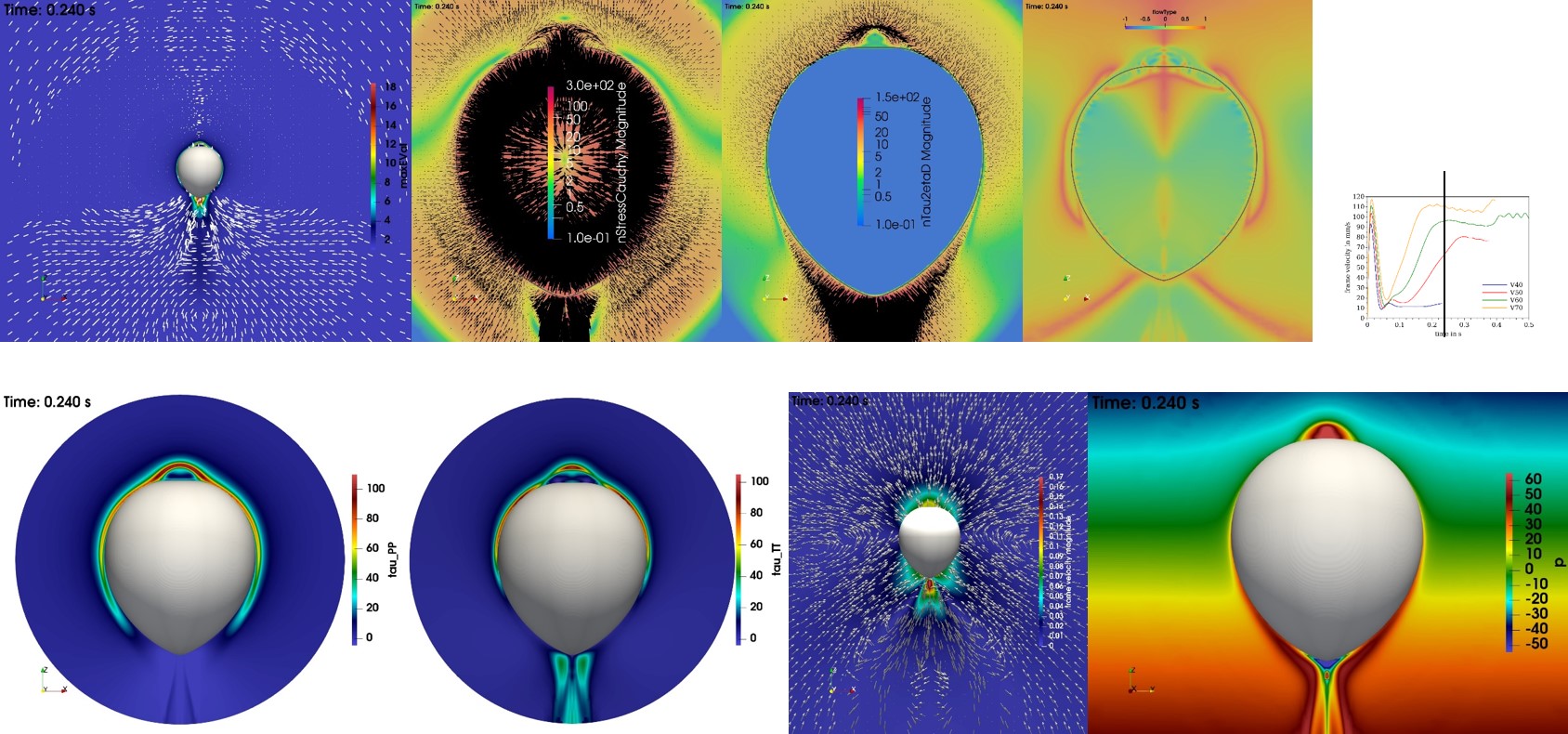}%
\par\medskip
{\sffamily\color{marine}The maximum ahead of the north pole is now separated by about 0.20 initial radii. The two tangential fields and pressure provide complementary views.\par}
\clearpage\pdfbookmark[1]{S14 / 60 mm3 / 300 ms}{S14}
\barhead{S14}{$V=60~{\rm mm}^3$ \quad $t=300~{\rm ms}$}
{\sffamily\bfseries\Large\color{marine} A distinct stress arch above the north pole\par}\medskip
\includegraphics[width=\linewidth]{figures/TransientBubbleRise_DNSAtlas_V60Time300ms_20261231_163244_CET.jpg}%
\par\medskip
{\sffamily\color{marine}The arch curves around a region of elevated pressure and lower mean polymer normal stress. See Figs.~2 and 20 of the article for the axial gap and enlarged fields.\par}
\clearpage\pdfbookmark[1]{S15 / 60 mm3 / 380 ms}{S15}
\barhead{S15}{$V=60~{\rm mm}^3$ \quad $t=380~{\rm ms}$}
{\sffamily\bfseries\Large\color{marine} Lateral displacement of the crest\par}\medskip
\includegraphics[width=\linewidth]{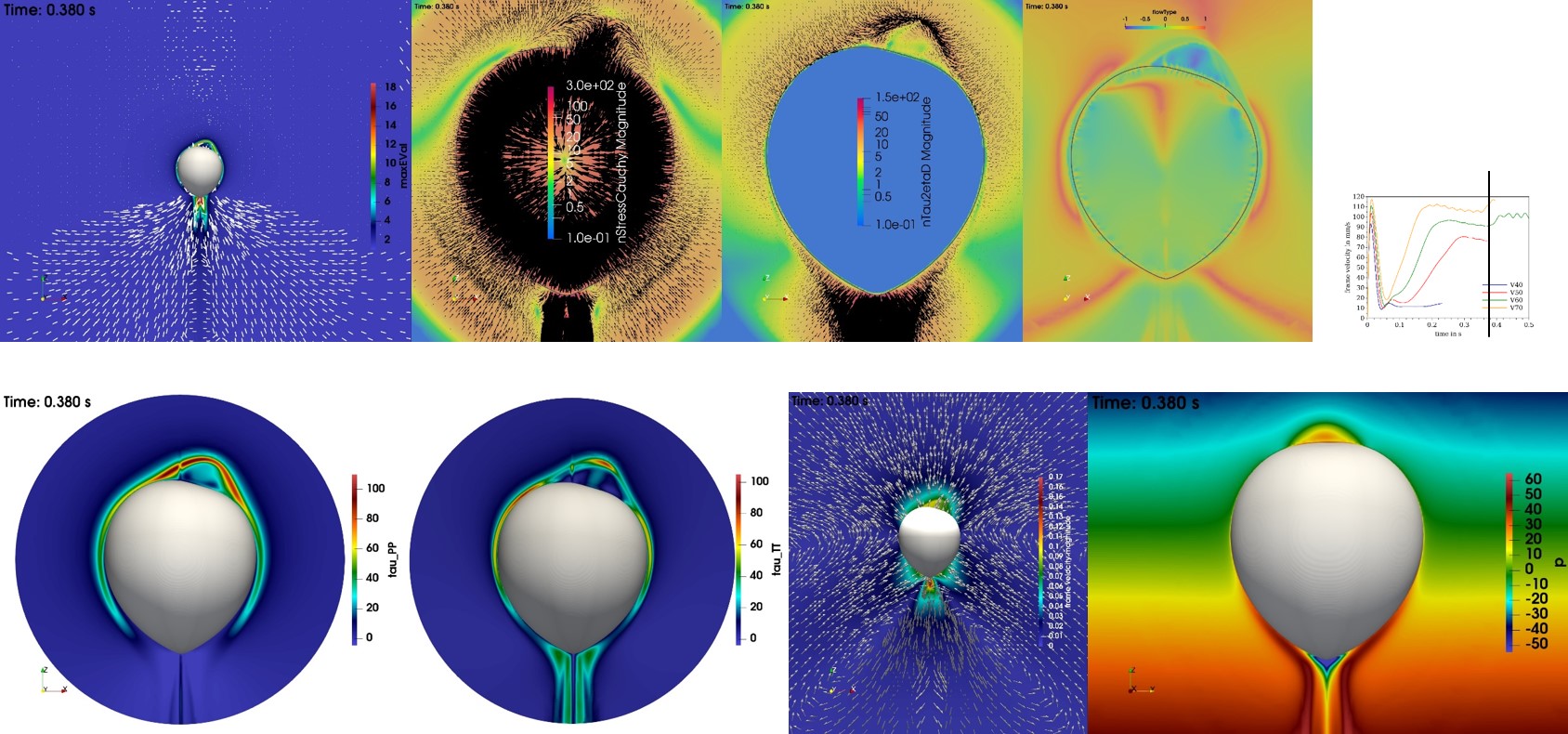}%
\par\medskip
{\sffamily\color{marine}The crest of the arch has moved towards the right of the section. The axial distance alone now underestimates its separation from the local surface.\par}
\end{document}